\documentclass{mcom-l}

\usepackage{bm}
\usepackage{mathrsfs}
\usepackage{amssymb}
\usepackage{enumitem}
\usepackage{times}
\usepackage{pdfpages}
\usepackage{float}
\usepackage{subfig,graphicx}
\usepackage{csquotes}
\usepackage{hyperref}
\usepackage{amsmath}
\usepackage{ulem}
\usepackage{lipsum} 
\usepackage{nccmath}
\usepackage{bigints}
\usepackage{natbib}
\usepackage{multirow}
\usepackage{adjustbox}
\usepackage{threeparttable}
\usepackage{booktabs}
\usepackage{bbm}

\usepackage{pdfpages}
\usepackage{wrapfig}
\usepackage{color}

\usepackage{float}
\usepackage{tabularx}
\usepackage{caption}
\usepackage{booktabs}
\usepackage{cite}

\usepackage{graphicx}

\usepackage{algorithm}
\usepackage{algpseudocode}

\newtheorem{theorem}{Theorem}
\newtheorem{lemma}{Lemma}
\newtheorem{corollary}{Corollary}
\newtheorem{proposition}{Proposition}
\newtheorem{definition}{Definition}

\newtheorem{remark}{Remark}

\numberwithin{equation}{section}
\numberwithin{theorem}{section}
\numberwithin{corollary}{section}
\numberwithin{lemma}{section}
\numberwithin{proposition}{section}
\numberwithin{corollary}{section}
\numberwithin{example}{section}
\numberwithin{remark}{section}

\begin{document}

\title[Low Rank Matrix Estimation and
Asymptotic Theory of Bootstrap]{Low Rank Matrix Estimation and
Asymptotic Theory of Bootstrap}

\author{Mayukh Choudhury}
\address{Department of Mathematics, Indian Institute of Technology Bombay, Mumbai 400076, India}
\email{214090002@iitb.ac.in}

\author{Debraj Das}
\address{Department of Mathematics, Indian Institute of Technology Bombay, Mumbai 400076, India}
\email{debrajdas@math.iitb.ac.in}
\author{Arindam Chatterjee}
\address{Statistical Sciences Unit,
  Indian Statistical Institute, New Delhi  110016, India.}
\email{cha@isid.ac.in}





\begin{abstract}
We develop a unified asymptotic and Bootstrap inference framework for nuclear-norm penalized (NNP) estimation in multivariate linear regression $Y = XA + E$. Leveraging directional Hadamard differentiability of the nuclear-norm proximal operator, we establish distributional limits for the NNP estimator $\widetilde{A}_n$, its singular values, and its leading singular subspaces on the Grassmannian manifold without imposing restrictive spectral-gap or Gaussianity assumptions. To enable valid uncertainty quantification, we propose a Perturbation Bootstrap (PB) procedure and prove its conditional distributional consistency. We translate these theoretical results into practical statistical inference tools on Grassmannians, constructing basis-invariant projector tests for subspace alignment and geodesic confidence regions for singular subspaces. The complete estimation, cross-validation, and Bootstrap inference pipeline is implemented in the open-source \textsf{R} package \texttt{NNPreg} on CRAN. Extensive simulation studies confirm accurate finite-sample coverage and size control across heavy-tailed and rank-deficient regimes, and an empirical application to near-infrared (NIR) spectroscopy data illustrates how the proposed Grassmannian alignment tests evaluate physically interpretable spectral subspace hypotheses.
\end{abstract}

\maketitle

\tableofcontents

\section{Introduction}\label{sec:intro4}
Consider the multivariate linear regression model:
\begin{align}\label{eqn:chap4def}
Y = XA + E,    
\end{align}
where $Y \in \mathbf{R}^{n\times T}$ is the response matrix whose $j$-th column records $n$ independent observations on the $j$-th response variable, $X\in\mathbf{R}^{n\times p}$ is the non-random design matrix, $A\in\mathbf{R}^{p\times T}$ is the unknown coefficient matrix, and $E\in\mathbf{R}^{n\times T}$ is the random error matrix. Here, $n$, $p$, and $T$ denote the sample size, the number of predictors, and the number of responses, respectively. Model (\ref{eqn:chap4def}) is foundational whenever multiple correlated outcomes are observed across a common set of covariates. In econometrics, it underpins seemingly unrelated regressions for jointly modeling interdependent economic indicators (cf. \citet{zellner1962efficient}). In environmental and climate sciences, it links meteorological covariates simultaneously to variables such as temperature, precipitation, and wind speed (cf. \citet{wilks2019statistical}). In machine learning and applied statistics, it forms the core of multi-output and multi-task regression (cf. \citet{breiman1997predicting}), while in biomedical and chemometrics applications it enables joint modeling of correlated biological or chemical endpoints (cf. \citet{reinsel1998multivariate}). Foundational distributional and likelihood-based inference for (\ref{eqn:chap4def}) was established under multivariate normality by \citet{mardia1979}, \citet{muirhead1982}, and \citet{anderson2003}, and subsequently extended to generalized MANOVA and growth-curve settings by \citet{johnson2007} and \citet{rencher2012}.

When $T=1$, model (\ref{eqn:chap4def}) reduces to standard multiple linear regression, where irrelevant predictors are commonly screened through entry-wise sparsity via the Lasso (cf. \citet{tibshirani1996regression}). When $T > 1$, however, predictor relevance is governed by the joint structure across responses: a covariate may have zero effect on one outcome while remaining strongly predictive of another. Entry-wise sparsity of $A$ fails to capture such cross-response sharing; instead, structural parsimony is naturally encoded by imposing a low-rank condition on $A$. Specifically, if $\mathrm{rank}(A)=r$ with $r < \min\{p,T\}$, then $A$ admits a rank-$r$ factorization $A = U V^\top$ for some $U\in \mathbf{R}^{p\times r}$ and $V \in \mathbf{R}^{T\times r}$, transforming (\ref{eqn:chap4def}) into
\begin{align}\label{eqn:chap4def2}
Y = XUV^\top + E = X^*V^\top + E = (X^*V_1^\top, X^*V_2^\top) + E,
\end{align}
where $X^* = XU$ and $V = (V_1^\top, V_2^\top)^\top$ with $V_1 \in \mathbf{R}^{r\times r}$. When $r < p$, (\ref{eqn:chap4def2}) implies that $r$ latent linear combinations of the predictors suffice to explain all $T$ responses; when $r < T$, the $T$ responses are driven on average by an $r$-dimensional latent factor space. Exploiting this low-rank architecture thus reduces effective model complexity and improves both estimation and prediction accuracy. Early work on rank-constrained least squares (known as reduced-rank regression) was pioneered by \citet{izenman1975reduced} and \citet{davies1982procedures}, and further developed by \citet{reinsel1998multivariate} and \citet{giraud2021introduction}, who established oracle inequalities and prediction guarantees when the rank is either specified a priori or selected via penalization.\\
Direct rank-constrained least squares is non-convex problem leading to non-uniqueness of the reduced rank estimator, and typically relies on prior knowledge of the true rank $r$. Replacing the rank constraint with its tightest convex relaxation, the nuclear norm, yields the nuclear-norm penalized (hereafter NNP) estimator:
\begin{align}\label{eqn:nuclearnormestimator}
 \tilde{A}_n
&=
\arg\min_{B\in\mathbf{R}^{p\times T}}
\Big\{
\|Y - XB\|_F^2 + \lambda_n \|\sigma(B)\|_1
\Big\}\nonumber\\
&=\arg\min_{B\in\mathbf{R}^{p\times T}}
\Big\{
\sum_{i=1}^{n}
\|\bm{Y}_i - \bm{X}_iB\|_2^2 + \lambda_n \|\sigma(B)\|_1
\Big\},
\end{align}
where $\bm{Y}_i\in\mathbf{R}^{1\times T}$ and $\bm{X}_i\in\mathbf{R}^{1\times p}$ denote the $i$-th rows of $Y$ and $X$, respectively, $m:=\min\{p,T\}$, $\sigma_1(Z)\geq \sigma_2(Z)\geq\cdots\geq\sigma_m(Z)\geq 0$ denote the ordered singular values of any matrix $Z\in\mathbf{R}^{p\times T}$, $\|Z\|_{*}=\|\sigma(Z)\|_1=\sum_{j=1}^{m}\sigma_j(Z)$ is the nuclear norm, and $\lambda_n > 0$ is the regularization parameter. Estimation rates, oracle inequalities, and algorithmic developments for NNP and adaptive nuclear-norm estimators have been extensively studied by \citet{goldberg2010transduction}, \citet{bunea2011optimal}, \citet{chen2012sparse}, and \citet{chen2013adaptiveNNP}.

In contrast to the extensive literature on non-asymptotic error
bounds, the distributional theory of nuclear-norm penalized
estimators remains comparatively limited. While
\citet{bach2008consistency} established consistency and derived
a $\sqrt{n}$-limiting convex optimization representation for
trace-norm regularized M-estimators, inference for the unmodified
penalized estimator, particularly its singular values and
invariant subspaces, remains less developed. Existing inferential
approaches to low-rank matrix regression instead modify the
estimator, typically through sample splitting and debiasing, to
obtain asymptotically normal inference under restrictive design
conditions (cf.\ \citet{xia2019confidence,chen2019inference,xia2021statistical}).
Meanwhile, distributional results for singular vectors and
subspaces largely concern unpenalized spectral problems, often
under spectral separation conditions
(cf.\ \citet{anderson1963asymptotic,bao2021singular}), or smooth
eigenprojector functionals (cf.\ \citet{tyler1981asymptotic}),
whereas results accommodating spectral multiplicities often
provide only non-asymptotic bounds
(cf.\ \citet{vu2021perturbation,orourke2024matrices}).
In this work, we develop the distributional theory and
resampling-based inference for the unmodified nuclear-norm
penalized estimator in multivariate linear regression. By
exploiting the structure of the predictor Gram matrix and the
shared low-rank response subspaces, our framework accommodates
multiplicities among the nonzero singular values and provides
inference for the estimator, its singular values, and its
invariant subspaces.\\
More precisely, we address these gaps by developing an asymptotic
and resampling-based inferential framework directly for the
NNP estimator $\tilde A_n$ under general deterministic designs
and finite-moment assumptions on $E$, without requiring prior
knowledge of the true rank $r$, sample splitting, debiasing,
or distinct nonzero singular values. Extending the approach of \citet{knight2000asymptotics}, we first delineate the consistency and shrinkage-bias regimes governed by $\lambda_n$ (cf. Theorem~\ref{thm:consistency}) and derive the exact limiting distribution of $\sqrt{n}(\tilde{A}_n - A)$ when $n^{-1/2}\lambda_n \to \lambda_0 \ge 0$ (cf. Theorem~\ref{thm:asympdistnnuclearnorm}). The limit law is characterized as the unique minimizer of a random convex matrix criterion involving Gaussian perturbations and projections onto the true singular subspaces of $A$. Because this limiting distribution blends continuous and discrete components across signal and noise subspaces and depends on unknown nuisance quantities, analytical critical values are intractable for general functionals of $A$, motivating a valid Bootstrap procedure.\\
Bootstrap methods for matrix-valued and multivariate regression models have been studied from several perspectives, including parametric SVD-based resampling (cf. \citet{milan1995application}), weighted Bootstrap rank tests for rank-constrained least squares (cf. \citet{portier2014bootstrap}), Bootstrap stabilization for low-rank matrix denoising (cf. \citet{josse2016bootstrap}), residual and paired Bootstraps for unpenalized multivariate regression (cf. \citet{eck2018bootstrapping}) building on \citet{freedman1981bootstrapping}, and parametric Bootstraps for multivariate Fay-Herriot models (cf. \citet{saegusa2022parametric}). Yet none of these works establishes Bootstrap validity for non-smooth nuclear-norm penalized estimators.\\ In this paper, we will devise the Perturbation Bootstrap (PB) estimator $\check{A}_n^*$ for NNP estimator. See section \ref{sec:defpbestimator} for the definition. We first address the incompetency of the PB pivotal quantity $\sqrt{n}(\check{A}_n^*-\tilde A_n)$ centered at original $\tilde A_n$ to approximate the original pivotal quantity. The discussion reveals a fundamental obstacle in Bootstrap
approximation for NNP estimators. The NNP estimator $\tilde A_n$ is not rank-selection consistent (hereafter referred to as RSC) by default. That is the singular values of $\tilde A_n$ corresponding to $\sigma_{j}(A)=0$ for all $j>r$, may be positive or $0$ with positive probability, erring to capture the true rank. To circumvent this issue, we introduce a thresholded version $\tilde A_n^{(thr)}$ of the nuclear–norm
estimator that enforces rank identification at an appropriate rate. In Proposition \ref{prop:rsc}, we establish that this thresholded estimator is RSC almost surely, that is,
\[
\operatorname{rank}\!\big(\tilde A_n^{(\mathrm{thr})}\big)=r
\quad \text{eventually almost surely}.
\]
Building on this stabilization, we propose a modified PB pivotal quantity $\sqrt{n}(\tilde A_n^{*(mod)}-\tilde A_n^{(thr)})$ centered at the thresholded estimator with $\check{A}_n^*=\tilde A_n^{*(mod)}$ (see section \ref{sec:defpbestimator}). Finally in Theorem \ref{thm:pb-fixed-centre}, we prove that the conditional distribution of the modified PB
pivot converges almost surely to the same fixed limit law that is  governed by
$\sqrt{n}(\tilde A_n-A)$. From an inferential standpoint, this result provides a rigorous
justification for Bootstrap-based confidence regions and hypothesis
tests for the unknown parameter matrix $A$ or its derived functionals in low-rank multivariate models. Importantly, the procedure does not require prior
knowledge of the true rank.\\ Beyond matrix-level estimation, structural inference in low-rank models requires characterizing the asymptotic behavior of the singular values and singular subspaces of $\tilde{A}_n$. When all non-zero singular values are distinct, individual singular vectors are identifiable up to sign and admit standard perturbation expansions (cf. \citet{stewart1990svd}). In many applications, however, latent factors exhibit equal or clustered signal strengths, resulting in repeated non-zero singular values ($q_\ell > 1$). Under spectral multiplicity, individual singular vectors within a repeated singular-value block are determined only up to arbitrary orthogonal rotations and lose smooth differentiability, whereas the orthogonal projectors onto the corresponding invariant singular subspaces remain uniquely defined and stable (cf. \citet{kato1995perturbation}). We utilize the non-standard matrix limit of $\tilde{A}_n$ (cf. Theorem~\ref{thm:asympdistnnuclearnorm}) and Hadamard directional differentiability (see section \ref{chap:app3}) to derive the joint asymptotic distribution of all singular values (see Theorem~\ref{cor:svdlimit}), together with the left and right spectral projectors of $\tilde{A}_n$ under arbitrary singular-value multiplicities (see Theorem \ref{thm:singularsubspace}), and establish the almost sure consistency of their modified Perturbation Bootstrap counterparts (see Corollary~\ref{cor:boot-svdlimit} and Theorem \ref{thm:singularsubspace_bootstrap}). These results yield the basis-invariant, resampling-calibrated inferential theory for singular values and invariant subspaces of a non-smooth nuclear-norm penalized estimator.\\

The asymptotic and Bootstrap results developed above enable unified statistical inference on the core structural features of a low-rank coefficient matrix across three concrete applications (see section \ref{sec:applications} for details):
\begin{enumerate}
    \item \emph{Rank determination and sequential rank testing.} Because the trailing singular values $\sigma_j(\tilde{A}_n)$ for $j > r$ scale at exact order $n^{-1/2}$, our framework yields calibrated Perturbation Bootstrap tests for testing $H_0: \mathrm{rank}(A) = r_0$ and sequentially estimating the unknown rank, complementing classical reduced-rank likelihood ratio tests (cf. \citet{bura2003rank,cambamendez2003tests}) and unpenalized Bootstrap rank procedures (cf. \citet{cambamendez2003tests,portier2014bootstrap,chenfang2019rank}) with a regularized, moment-robust alternative.
    \item \emph{Inference on Component Strength Relative to the Noise Scale.} Individual non-zero singular values of $A$ quantify the strengths of latent low-rank components relative to the ambient noise level (cf.\ \citet{onatski2012asymptotics,mukherjee2015reduced,choi2017selecting}). To assess whether individual latent regression components exceed the background noise floor, we formulate a one-sided hypothesis test for whether the finite-design spectral signal-to-noise ratio $\mathrm{SNR}_{k,n} := \sigma_k(C_n^{1/2}A)/\sigma$ exceeds the unit benchmark $\mathrm{SNR}_{k,n} = 1$. Establishing a joint limit theorem for the design-adjusted signal singular values and the residual spectral norm, we show that a coupled Perturbation Bootstrap consistently calibrates the resulting non-Gaussian boundary distribution, yielding an asymptotically valid decision rule for component strength.
    \item \emph{Inference on singular subspaces under spectral multiplicity.} In signal processing, genomics, and multi-task representation learning, scientific interest frequently centers on the invariant signal subspaces, such as co-regulated gene modules or shared latent feature spaces, rather than individual singular vectors, which lose identifiability and suffer arbitrary rotations whenever singular values repeat (cf. \citet{huang2016principal,bao2021singular}). Building on Theorem \ref{thm:singularsubspace_bootstrap}, we develop a basis-invariant inferential framework that remains valid for repeated singular values ($q_\ell> 1$) without requiring debiasing or sample splitting (cf. \citet{xia2019confidence}). Specifically, we construct calibrated PB tests for exact subspace alignment ($H_0: \operatorname{span}(U_\ell) = \mathcal{U}_\dagger$), optimal $n^{-1/2}$-radius confidence regions in canonical principal-angle metrics, and an asymptotically consistent test for subspace confinement ($H_0: \operatorname{span}(U_\ell) \subseteq \mathcal{K}$) that detects whether latent signal directions lie strictly within a candidate pathway or subspace by penalizing angular leakage outside $\mathcal{K}$.
\end{enumerate}

The remainder of the paper is organized as follows. Section~\ref{sec:not4assump} introduces the notation and regularity conditions. Section~\ref{sec:asympnucleardist} establishes consistency and the asymptotic distribution of the NNP estimator $\tilde{A}_n$ along with the $n^{1/2}$-consistency of the singular value and spectral projector maps. Section~\ref{sec:defpbestimator} defines the thresholded centering estimator and the modified Perturbation Bootstrap procedure, proving rank-selection consistency and Bootstrap validity for the matrix estimator, its singular values, and its spectral projectors. The inferential applications of PB results have been addressed in section \ref{sec:applications}. Section~\ref{sec:sim} reports finite-sample numerical experiments evaluating empirical coverages of smooth matrix functionals through PB percentile confidence intervals and discusses algorithm implementing NNP estimator. All the technical proofs of main results and lemmas have been relegated to appendix.

\section{Notations and Regularity Conditions}\label{sec:not4assump}
In this section, we first provide a few notations for subsequent results. Throughout the paper we consider the matrix  $A \in \mathbf{R}^{p \times T}$ to have rank $r\ll m$, which is not known. Denote its distinct
nonzero singular values by
\(\mu_1 > \mu_2 > \cdots > \mu_s > 0,
\) where $\mu_\ell$ has multiplicity $q_\ell$, $\ell=1,\ldots,s$, so that
\(\sum_{\ell=1}^s q_\ell = r.
\) Thus, the ordered singular values of $A$ satisfy:
\[
(\sigma_1(A),\ldots,\sigma_m(A))
=
(\underbrace{\mu_1,\ldots,\mu_1}_{q_1},
\underbrace{\mu_2,\ldots,\mu_2}_{q_2},
\ldots,
\underbrace{\mu_s,\ldots,\mu_s}_{q_s},
\underbrace{0,\ldots,0}_{m-r}).
\] For each $\ell=1,\ldots,s$, let
\(U_\ell \in \mathbf{R}^{p\times q_\ell},\;
V_\ell \in \mathbf{R}^{T\times q_\ell}
\) contain orthonormal bases for the left and right singular subspaces
corresponding to the singular value $\mu_\ell$, respectively. Also let
\(U_0\in\mathbf R^{p\times(p-r)},
\;
V_0\in\mathbf R^{T\times(T-r)}
\) contain orthonormal bases for the left and right null singular
subspaces of $A$. Thus, we can write:
\(A
=
\sum_{\ell=1}^s
\mu_\ell U_\ell V_\ell^\top.
\) By $\mathbf{E}_*(\cdot)$, we denote the conditional expectation given the noise matrix $E$ or its entries $(\varepsilon_{ij})$. Define the linear term as:
\(W_n = \frac{1}{\sqrt{n}}\,X^\top E\). Now we are ready to list the assumptions.

\begin{enumerate}[label=(C.\arabic*)]
\item Let $E_{n \times T} = (\varepsilon_{i,j})$ and assume that  
$\{ \varepsilon_{i,j} : i \ge 1,\; j \ge 1 \}$ are i.i.d.\ with mean $0$, variance $\sigma^2$ and $\mathbf{E}(|\varepsilon_{1,1}|^3)<\infty$.

\item $\frac{1}{n}\sum_{i=1}^n \|\bm X_i\|^3 = O(1).$
\item There exists a positive definite matrix \(C \in \mathbf{R}^{p \times p}\) such that  $C_n:=\frac{1}{n} X^\top X \;\longrightarrow\; C.$
\end{enumerate}

We now briefly discuss the above regularity conditions. Conditions (C.1) and (C.2) together are required to control stochastic fluctuation terms of the form $n^{-1/2}X^\top E$ and related empirical quantities arising in multivariate regression. Those controls are in turn required for asymptotic normality and Bootstrap validity. Similar regularity conditions are standard in the literature on high-dimensional penalized M-estimation and low-rank matrix recovery; see, for example, \citet{Negahban2011}, \citet{bunea2011optimal}, \citet{Rohde2011}, and \citet{Koltchinskii2011}. However, one can drop the identical distributed structure of the entries of $E$ consider the following condition instead:\\
\emph{(C.1)$^\prime$:} The random error vectors
$\{\bm E_i\}_{i=1}^n$ are independent with
\(\mathbf{E}(\bm E_i)=0,\mathbf{Cov}(\bm E_i)=\bar \Sigma_i,\) such that $\frac{1}{n}\sum_{i=1}^n \mathbf{E}\|\bm E_i\|^{\,3}=O(1)$ and \(\frac{1}{n}\sum_{i=1}^n \bar \Sigma_i \;\longrightarrow\; \bar \Sigma,\) for some positive definite matrix $\Sigma$. \\
Condition (C.3) ensures stability of the quadratic approximation to the objective function and is essential for applying the argmin continuous mapping theorem and deriving asymptotic distributions. This condition is a natural one and is considered almost always in the asymptotic analysis of Lasso regression; see for example \citet{knight2000asymptotics} and  \citet{chatterjee2011bootstrapping}. 

\section{Main Results on Asymptotic Distribution of $\tilde{A}_n$}\label{sec:asympnucleardist}
We explore the asymptotic properties of the NNP estimator $\tilde{A}_n$. First, we show that $\tilde{A}_n$ is consistent. We summarize the result in the next theorem.

\begin{theorem}\label{thm:consistency}
 Assume that the conditions (C.1)--(C.3) hold and  $n^{-1}\lambda_n \to \lambda_0 \in [0,\infty)$. Then $\Tilde{A}_n$ defined in (\ref{eqn:nuclearnormestimator}) satisfies
\[
\tilde{A}_n \xrightarrow{P} 
\arg\min_{B\in\mathbf{R}^{p\times T}} Z(B),
\qquad
Z(B) := 
\operatorname{tr}\!\big( (B - A)^\top C (B - A) \big)
+ \lambda_0 \, \|\sigma(B)\|_1.
\]   
\end{theorem}
The proof of  Theorem~\ref{thm:consistency} is presented in section \ref{sec:nb}. Theorem \ref{thm:consistency} tells us that if $\lambda_n$ grows slower than $n$ then $\tilde{A}_n$ is consistent for $A$. On the other hand, if $\lambda_0> 0$, i.e., if $\lambda_n$ is of order $n$ and not $o(n)$, then the NNP estimator
$\tilde{A}_n$ is an inconsistent estimator of $A$, because of the presence of the additional term
$\lambda_0 \, \|\sigma(B)\|_1$. Moreover, consistency of the coefficient matrix immediately implies
consistency of its singular values. Indeed, since singular values are
continuous functions of the matrix entries, the continuous mapping
theorem yields
\[
\sigma_j(\tilde{A}_n)
\xrightarrow{P}
\sigma_j(A),
\qquad
j=1,\ldots,m,
\quad\text{provided }\lambda_n=o(n).
\]
Thus, when the penalty parameter grows slower than $n$, the NNP
estimator consistently recovers not only the coefficient matrix but
also its singular values, including the repeated singular values
associated with the distinct singular-value blocks
$\mu_1,\ldots,\mu_s$. Importantly, Theorem \ref{thm:consistency} is an extension of Theorem 1 of \citet{knight2000asymptotics}, where the consistency of the Lasso estimator was explored. 
The next theorem finds out the asymptotic distribution of $\tilde{A}_n$.

\begin{theorem}\label{thm:asympdistnnuclearnorm}
Suppose that the assumptions (C.1)--(C.3) hold true. Assume that
\(n^{-1/2}\lambda_n\to\lambda_0\in[0,\infty)\) as $n\to\infty$.
Then
\[
\sqrt{n}\,(\tilde{A}_n-A)
\;\xrightarrow{d}\;
\arg\min_{U\in\mathbf{R}^{p\times T}} H(U),
\]
where
\begin{align}\label{eqn:8}
H(U)
&=
-2\,\operatorname{tr}(U^\top W)
+\operatorname{tr}(U^\top C U)+\lambda_0
\sum_{\ell=1}^{s}
\operatorname{tr}\!\left(U_\ell^\top U V_\ell\right)
+\lambda_0
\left\|\sigma(U_0^\top U V_0)\right\|_1,
\end{align}
and $W=[W_1,\ldots,W_T]\in\mathbf{R}^{p\times T}$ with
\(W_j\overset{\mathrm{iid}}{\sim}N_p(\bm{0},\sigma^2 C)\), for $j=1,\ldots,T$. In particular when $q_\ell=1$ for all $\ell=1,..,s$, the term $\sum_{\ell=1}^{s}
\operatorname{tr}\!\left(U_\ell^\top U V_\ell\right)$ simplifies to $\sum_{j=1}^{r}
\bm{u}_j^\top U \bm{v}_j$.   
\end{theorem}
Theorem~\ref{thm:asympdistnnuclearnorm} provides a weak limit for the
matrix-valued pivotal quantity $\sqrt n(\tilde A_n-A)$. This theorem is an extension of Theorem 2 of \citet{knight2000asymptotics} and the limiting distribution is closely related
to the Gaussian convex-optimization limit for trace-norm regularization
established by \citet{bach2008consistency}. We present it in our multivariate regression framework as the
starting point for the subsequent inferential developments (see section \ref{sec:asynnorm} for a proof). Clearly, the limiting distribution is not tractable and hence an alternative like Bootstrap needs to be explored. However, we establish the asymptotic distribution of the singular values of $\tilde{A}_n$ before moving to explore Bootstrap. Given Theorem~\ref{thm:asympdistnnuclearnorm}, it is natural to use some form of delta method in order to derive the asymptotic distribution of
singular values of $\tilde A_n$. 
The appropriate tool for applying the delta method is the notion of Hadamard differentiability of the smooth function. The theory of functional delta method based on Hadamard differentiability is well-developed and one can consult \citet{shapiro1991asymptotic}, \citet{dumbgen1993nondifferentiable}, chapter 3.1 of \citet{van1996weak}, \citet{fang2019inference} among others. We now present the result on the asymptotic distribution of the singular values of $\tilde{A}_n$.

\begin{theorem}
\label{cor:svdlimit}
Suppose the assumptions (C.1)--(C.3) hold true. Assume that
$n^{-1/2}\lambda_n\to\lambda_0\in[0,\infty)$ as $n\to\infty$. Let
\(\sigma_1(\tilde A_n)\geq \sigma_2(\tilde A_n)\geq\cdots
\geq\sigma_m(\tilde A_n)\ge 0
\) be the ordered singular values of $\tilde A_n$. Let
\(U^*=\arg\min_{U\in\mathbf R^{p\times T}}H(U)
\) be the limit in Theorem~\ref{thm:asympdistnnuclearnorm}. Define
\(a_\ell=1+\sum_{k<\ell}q_k,
\;
b_\ell=\sum_{k\leq\ell}q_k,
\; \ell=1,\dots,s
\) with the convention that $q_0=0$. Then $a_1=1,b_1=q_1,a_2=q_1+1,b_2=q_1+q_2$ and so on. For $H\in\mathbf R^{p\times T}$, define
\(G_\ell(H)
=
\frac{1}{2}
\left(
U_\ell^\top H V_\ell
+
V_\ell^\top H^\top U_\ell
\right).
\) Then we have:
\[
\sqrt n
\begin{pmatrix}
\sigma_{a_1}(\tilde A_n)-\mu_1\\
\vdots\\
\sigma_{b_1}(\tilde A_n)-\mu_1\\
\vdots\\
\sigma_{a_s}(\tilde A_n)-\mu_s\\
\vdots\\
\sigma_{b_s}(\tilde A_n)-\mu_s\\
\sigma_{r+1}(\tilde A_n)\\
\vdots\\
\sigma_m(\tilde A_n)
\end{pmatrix}
\xrightarrow{d}
\begin{pmatrix}
\lambda_1(G_1(U^*))\\
\vdots\\
\lambda_{q_1}(G_1(U^*))\\
\vdots\\
\lambda_1(G_s(U^*))\\
\vdots\\
\lambda_{q_s}(G_s(U^*))\\
\sigma_1(U_0^\top U^*V_0)\\
\vdots\\
\sigma_{m-r}(U_0^\top U^*V_0)
\end{pmatrix}.
\]
Here $\lambda_t(\cdot)$ denote the $t$-th largest eigen value of a matrix. In particular, when $q_\ell=1$ for every $\ell=1,\dots,s$, the weak limit corresponding to non-zero singular values reduces to
\[
\sqrt n\big(\sigma_j(\tilde A_n)-\sigma_j(A)\big)
\xrightarrow{d}
(\bm u_j)^\top U^*\bm v_j,
\qquad j=1,\dots,r.
\]
\end{theorem}
The proof of Theorem~\ref{cor:svdlimit} follows from Lemma \ref{lem:svddirectional} and Remark \ref{rem:hddiff}. The two parts of the theorem reflect the
different perturbation behavior of the positive and zero singular-value
blocks of $A$. Lemma~\ref{lem:svddirectional} shows that the complete singular-value
map
\[
A\longmapsto
(\sigma_1(A),\dots,\sigma_m(A))^\top
\]
is Hadamard directionally differentiable at $A$. For a positive
singular-value block corresponding to $\mu_\ell$, its directional
derivative is determined by the ordered eigenvalues of
\(G_\ell(H)
=
\frac{1}{2}
\left(
U_\ell^\top H V_\ell
+
V_\ell^\top H^\top U_\ell
\right).
\) Therefore, the functional delta method applied to the matrix limit in
Theorem~\ref{thm:asympdistnnuclearnorm} yields the joint asymptotic
limit as mentioned above. When $q_\ell=1$, the matrix $G_\ell(H)$ is $1\times1$ and
\(\lambda_1(G_\ell(H))
=
(\bm u_\ell)^\top H\bm v_\ell.
\) Hence the usual first-order perturbation formula for a simple singular
value is recovered; see \citet{stewart1990svd}. The zero singular value requires a different argument. Moreover, Lemma~\ref{lem:smallsingblock}
shows that the directional derivative of the zero block is determined
by the singular values of the projected perturbation
\(U_0^\top H V_0.
\) To establish this result directly for the sequence of perturbations,
we apply Lemma~\ref{lem:smallsingblock} to the scaled matrix
\(t_n^{-1}U^\top(A+t_nH_n)V.
\) The scaling is essential: after scaling, the upper-left block
corresponding to the positive singular values has smallest singular
value diverging to infinity, while the remaining blocks stay bounded.
Lemma~\ref{lem:smallsingblock} therefore identifies the small singular
values of the scaled matrix with those of
$U_0^\top H_nV_0$ up to an $o(1)$ remainder. This yields the weak limit for zero singular values.
\begin{remark}
Our motivation behind considering the nuclear normed penalized estimator is that the parameter matrix $A$ in multivariate regression model (\ref{eqn:chap4def}) may be rank deficient. Similar observation was made in Proposition 9 of  \citet{bach2008consistency}. Bach (2008) also considers a slower-decaying regularization
regime in which rank consistency can be obtained under
additional conditions. Our analysis focuses on the finite-
$\lambda_0$ regime of Theorem~\ref{thm:asympdistnnuclearnorm}. Therefore, a natural question is whether the NNP estimator $\tilde{A}_n$ effectively identifies the rank asymptotically, i.e., whether $\mathbf{P}[\operatorname{rank}(\tilde{A}_n)=r]\to 1$, as $n\rightarrow \infty$ or $\mathbf{P}[\operatorname{rank}(\tilde{A}_n)\neq r,\;\text{infinitely often}]=0$. 
Indeed, under the setup of Theorem \ref{thm:consistency} with $\lambda_0 = 0$,
$\tilde A_n\xrightarrow{P}A$. This again implies that
$\sigma_j(\tilde A_n)\xrightarrow{P}\sigma_j(A)$ for every
$j=1,\ldots,m$ due to Weyl's inequality (cf. Corollary 7.3.5 of \citet{HornJohnson2013}). On the other hand when  $n^{-1/2}\lambda_n$ converges to some non-negative real number, notice that we can at most conclude from Theorem   \ref{cor:svdlimit} that
\(\sigma_j(\tilde A_n)=O_p(n^{-1/2}),
\) for any $j>r$. This does not guarantee that $\operatorname{rank}(\tilde{A}_n)= r$ in probability or  almost surely, as $ n \rightarrow \infty$. This has serious consequences in the Bootstrap approximation, which we will discuss in section \ref{sec:defpbestimator}.
\end{remark}
While Theorem~\ref{cor:svdlimit} characterizes the limiting distribution 
of the singular values of $\tilde{A}_n$, establishing the asymptotic behavior 
of functions depending on the singular vectors or designing its inferential 
procedures, requires understanding the perturbation 
properties of the underlying singular subspaces. When positive singular values 
have multiplicity greater than one (i.e $q_\ell > 1$), individual singular vectors 
are not uniquely identifiable and hence are inherently unstable under perturbation, rendering the 
singular-vector map non-differentiable. Nevertheless, the corresponding 
singular subspace projectors remain uniquely determined and well-behaved. 
The following result establishes the distributional limit of 
these spectral projection operators corresponding to positive singular values.

\begin{theorem}\label{thm:singularsubspace}
Consider the same set-up of Theorem \ref{cor:svdlimit}.  Define the orthogonal 
projectors corresponding to the left and right singular subspaces of $A$ as:
\[
P_\ell^U(A)\equiv P_\ell^U:=U_\ell U_\ell^\top,
\qquad
P_\ell^V(A)\equiv P_\ell^V:=V_\ell V_\ell^\top,
\qquad \ell=1,\ldots,s,
\]
where, for $\ell=1,\ldots,s$,
\(a_\ell:=1+\sum_{k<\ell}q_k,
\;
b_\ell:=\sum_{k\leq\ell}q_k,
\)
and
\[
U_\ell=(u_{a_\ell},\ldots,u_{b_\ell})\in\mathbf R^{p\times q_\ell},
\qquad
V_\ell=(v_{a_\ell},\ldots,v_{b_\ell})\in\mathbf R^{T\times q_\ell}
\]
consist of the left and right singular vectors of $A$ corresponding to
the singular values
\(\mu_{a_\ell}=\cdots=\mu_{b_\ell}=\mu_\ell.
\) Similarly, define
\(\widetilde U_{\ell,n}
:=
(\widetilde u_{a_\ell,n},\ldots,\widetilde u_{b_\ell,n})
\in\mathbf R^{p\times q_\ell},
\;
\widetilde V_{\ell,n}
:=
(\widetilde v_{a_\ell,n},\ldots,\widetilde v_{b_\ell,n})
\in\mathbf R^{T\times q_\ell},
\) where $\widetilde u_{j,n}$ and $\widetilde v_{j,n}$ are the left and
right singular vectors of $\widetilde A_n$ corresponding to its $j$th
singular value, with $j=a_\ell,\ldots,b_\ell$.  The corresponding
orthogonal projectors are
\[
\widetilde P_{\ell,n}^U
:=
\widetilde U_{\ell,n}\widetilde U_{\ell,n}^\top,
\qquad
\widetilde P_{\ell,n}^V
:=
\widetilde V_{\ell,n}\widetilde V_{\ell,n}^\top,
\qquad \ell=1,\ldots,s.
\] Denote that $K_U(H) := H{A}^\top + AH^\top$ and $K_V(H) := {A}^\top H + H^\top A$. Define the map $\Phi:
\mathbf R^{p\times T}
\longrightarrow
(\mathbf R^{p\times p})^s
\times
(\mathbf R^{T\times T})^s$ by:
\[
\Phi(A)
:=
\big(
P_1^U(A),\ldots,P_s^U(A),
P_1^V(A),\ldots,P_s^V(A)
\big).
\]
Then we have,
\[
\sqrt{n}\big\{
\Phi(\widetilde A_n)-\Phi(A)
\big\}
\xrightarrow{d}
\Phi'(A)[U^*],
\]
where $\Phi'(A)[H]
=
\big(
DP_1^U(A)[H],\ldots,DP_s^U(A)[H],
DP_1^V(A)[H],\ldots,DP_s^V(A)[H]
\big)$ and each component is the Hadamard directional derivatives at $A$ tangentially to direction $H$ and  
these derivatives are given by
\begin{align*}
DP_\ell^U(A)[H] 
&= \sum_{k \ne \ell} 
\frac{P_k^U K_U(H) P_\ell^U + P_\ell^U K_U(H) P_k^U}{\mu_\ell^2 - \mu_k^2} 
+ \frac{P_0^U K_U(H) P_\ell^U + P_\ell^U K_U(H) P_0^U}{\mu_\ell^2}, \\
DP_\ell^V(A)[H] 
&= \sum_{k \ne \ell} 
\frac{P_k^V K_V(H) P_\ell^V + P_\ell^V K_V(H) P_k^V}{\mu_\ell^2 - \mu_k^2} 
+ \frac{P_0^V K_V(H) P_\ell^V + P_\ell^V K_V(H) P_0^V}{\mu_\ell^2},
\end{align*}
with $P_0^U := I_p - \sum_{\ell=1}^s P_\ell^U$ and $P_0^V := I_T - \sum_{\ell=1}^s P_\ell^V$ 
denoting the orthogonal projectors onto the respective null spaces.
\end{theorem}
The proof of Theorem \ref{thm:singularsubspace} follows from Lemma \ref{lem:singularsubspace} and Remark \ref{rem:hddiff}. The proof can be viewed as a continuation of the usual perturbation argument
for an eigenspace, but with an additional step needed to identify the
derivative. Now $\widetilde P_{\ell,n}^U$ is the projector onto the
eigenspace of $M_n=\tilde A_n\tilde A_n^\top$ corresponding to the eigenvalues near $\mu_\ell^2$.
The first order perturbation of $M_n$ around $M=AA^\top$ and  Wedin's $\sin\Theta$ theorem (cf. Lemma \ref{lem:genwedin}) gives
\[
\|\widetilde P_{\ell,n}^U-P_\ell^U\|=O(n^{-1/2}),
\]
so the difference quotients are bounded. We may therefore argue towards contradiction, along two arbitrary
convergent subsequences with different limits and establish that those subsequential limits are in fact unique, i.e;
\[
\sqrt{n}(\widetilde P_{\ell,n}^U-P_\ell^U)\longrightarrow DP_\ell^U[H].
\]
The argument for $P_\ell^V$ is identical,
using $A^\top A$ in place of $AA^\top$.

\begin{remark}\label{rem:simple_singular_reduction}
When all positive singular values are simple ($q_\ell = 1$ for all $\ell = 1, \dots, r$), 
each projector degenerates to a rank-one outer product $P_\ell^U = u_\ell {u_\ell}^\top$. A direct algebraic calculation shows that the general projector derivative formula in 
Theorem~\ref{thm:singularsubspace} factors as
\[
DP_\ell^U(A)[H] = \Gamma_\ell^{(u)}(H){u_\ell}^\top + u_\ell \Gamma_\ell^{(u)}(H)^\top,
\]
where
\[
\Gamma_\ell^{(u)}(H) 
:= \sum_{k \ne \ell}^{r} 
\frac{\sigma_\ell(A) (u_k)^\top H v_\ell + \sigma_k(A) (u_\ell)^\top H v_k}{(\sigma_\ell(A))^2 - (\sigma_k(A))^2} u_k 
+ \sum_{k=r+1}^{p} \frac{(u_k)^\top H v_\ell}{\sigma_\ell(A)} u_k.
\]
Similarly one can obtain expression for $P_\ell^V=\bm{v}_\ell\bm{v}_\ell^\top$. Now when $q_\ell=1$, the singular subspace corresponding to
$\sigma_\ell(A)$ is one-dimensional. Hence the corresponding left
and right singular vectors are uniquely determined only up to a common
sign. After imposing a suitable local sign convention, one can
formulate a coordinate-wise perturbation result for the individual
singular vectors. This is a stronger statement than the projector
differentiability result above and requires a separate argument. The
general projector result itself is formulated in terms of spectral
projectors precisely because such a coordinate-wise formulation is not
available when $q_\ell>1$. In the simple-singular-value case, the two formulations are
consistent. Indeed, the aligned singular vector (see Proposition \ref{prop:svectorpert} for the definition) admits the expansion (cf. Theorem 1 of \citet{liu2008first}):
\begin{align}\label{eqn:bh}
\bm{u}_\ell^{(n)}
=
\bm{u}_\ell+t_n\Gamma_\ell^{(u)}(H_n)+o(t_n),\;\text{with}\; t_n\downarrow 0\;\text{and}\;H_n\to H\;\text{in suitable norm},
\end{align}
then
\(\widetilde P_{\ell,n}
\) has the first-order expansion:
\[
\widetilde P_{\ell,n}
=
P_\ell^U
+
t_n\left\{
\Gamma_\ell^{(u)}(H_n){\bm{u}_\ell}^\top
+
\bm{u}_\ell\Gamma_\ell^{(u)}(H_n)^\top
\right\}
+
o(t_n),
\]
which agrees with the projector derivative derived above. Thus, the
coordinate-wise singular-vector result implies the corresponding
rank-one projector derivative, but the converse should not be
interpreted as a direct recovery of the singular-vector derivative. For completeness, we state the coordinate-wise result explicitly as following proposition.
\end{remark}

\begin{proposition}\label{prop:svectorpert}
Assume the setup of Theorem~\ref{thm:singularsubspace} with simple positive singular 
values $\sigma_1(A) > \dots > \sigma_r(A) > 0$. For each $j \in \{1, \dots, r\}$, let $\tilde{\bm{u}}_j^{(n)}$ and $\tilde{\bm{v}}_j^{(n)}$ 
be the left and right singular vectors of $\tilde A_n$ corresponding to $\sigma_j(\tilde A_n)$ respectively, and define the 
sign convention as:
\[
s_{j,n}
=
\begin{cases}
1,
&
\tilde{\bm{u}}_j^{(n)\top}\bm u_j \ge 0,
\\[2mm]
-1,
&
\tilde{\bm{u}}_j^{(n)\top}\bm u_j < 0.
\end{cases}
\]
Define the aligned singular vectors: $\bm u_j^{(n)}
=
s_{j,n}\tilde{\bm{u}}_j^{(n)},\;\;
\bm v_j^{(n)}
=
s_{j,n}\tilde{\bm{v}}_j^{(n)}.$
Then, we have:
\[
\sqrt{n}\Big(\bm{u}_1^{(n)}-\bm{u}_1,....,\bm{u}_r^{(n)}-\bm{u}_r;\bm{v}_1^{(n)}-\bm{v}_1,....,\bm{v}_r^{(n)}-\bm{v}_r\Big)\xrightarrow{d}\Gamma(A)[U^*],
\]
where $\Gamma(A)[H]:=\Big(\Gamma_1^{(u)}(H),...,\Gamma_r^{(u)}(H);\Gamma_1^{(v)}(H),...,\Gamma_r^{(v)}(H)\Big)$ with $\Gamma_j^{(u)}(H)$ being defined in Remark~\ref{rem:simple_singular_reduction} and
\[
\Gamma_j^{(v)}(H) 
:= \sum_{k \ne j}^{r} 
\frac{\sigma_k(A) (\bm u_k)^\top H \bm v_j + \sigma_j(A) (\bm u_j)^\top H \bm v_k}{(\sigma_j(A))^2 - (\sigma_k(A))^2} \bm v_k 
+ \sum_{k=r+1}^{T} \frac{(\bm u_j)^\top H \top v_k}{\sigma_j(A)} \bm v_k.
\]
\end{proposition}
The proof follows by applying the same perturbation argument used in
Lemma \ref{lem:singularsubspace}, together with the rank-one representation
of the spectral projectors when $q_j=1$. Alternatively, the result can
be obtained directly from the classical perturbation result for
singular vectors; see, for example, Theorem~1 of \citet{liu2008first}.

\section{Bootstrap Approximation}\label{sec:defpbestimator}

In this section, we develop a Bootstrap approximation of the distribution of $\sqrt{n}(\tilde{A}_n - A)$ to bypass the intractability of its asymptotic distribution which we observed in Theorem \ref{thm:asympdistnnuclearnorm}. We consider the Perturbation Bootstrap method (hereafter referred to as PB). The Bootstrapped estimator in PB is obtained by introducing a set of random variables which are independent of the data generating process. Let that set of random variables be $\{G_1^*,\dots,G_n^*\}$ where $G_i^*$'s are i.i.d. non-negative and non-degenerate random variables with
$\mathbf{E}(G_1^*) = \mu_{G^*}, \quad \mathrm{Var}(G_1^*) = \mu_{G^*}^2,\quad \mathbf{E}(G_1^{*3})<\infty.$
Now suppose that we would like to center our Bootstrapped estimator around $\check{A}_n$. Then we define the pseudo response matrix as $Z^*$ of order $n\times T$ where the $i$-th row of $Z^*$ is defined as
\[
\bm Z_i^*
=
\bm X_i \check A_n
+
\left(\frac{G_i^*}{\mu_{G^*}} - 1\right)
\left(\bm Y_i - \bm X_i \check A_n\right).
\]
Here $\bm X_i \in \mathbf{R}^{1\times p}$ and $\bm Y_i \in \mathbf{R}^{1\times T}$ denote the $i$-th rows of $X$ and $Y$, respectively. Based on these pseudo observations, the PB version of the NNP estimator at penalty $\lambda_n^*>0$ is defined as 
\begin{align}\label{eqn:finalpbnuclear}
\check A_n^{*}
&=
\arg\min_{B \in \mathbf{R}^{p\times T}}
\left\{
 \| Z^* - X B \|_F^2
+
\lambda_n^* \|\sigma(B)\|_1
\right\}.
\end{align}
 If $\check{A}_n$ is the original NNP estimator $\tilde{A}_n$ or the usual least square estimator, then Bootstrap may fail. To get an idea on why, note that  
\begin{align*}
\sqrt{n}(\check{A}_n^{\ast}-\tilde A_n)&=\mbox{argmin}_{V\in\mathbf{R}^{p\times T}}\Bigg[-2\,\mathrm{tr}\!\left(V^\top \bar{W}_{n,G}^\ast\right)+
\mathrm{tr}\!\left(V^\top C_{n} V\right)\\
&\qquad\qquad\qquad+
\frac{\lambda_n^*}{\sqrt{n}}
\left(
\frac{
\|\sigma(\tilde{A}_n + n^{-1/2}V)\|_1 - \|\sigma(\tilde{A}_n)\|_1
}{n^{-1/2}}
\right)\Bigg],
\end{align*}
where $C_n = n^{-1}X^\top X$, $\bar{W}_{n,G}^\ast=\frac{1}{\sqrt{n}}\,X^\top\bar{D}_{G^*}\tilde{E}$,  $\tilde E = Y - X \tilde A_n$ and the matrix of multipliers $\bar D_{G^*} = \mathrm{diag}\!\left(\frac{G_1^*}{\mu_{G^*}} - 1, \dots, \frac{G_n^*}{\mu_{G^*}} - 1\right)$. If $\arg \min_{U\in \mathbf{R}^{p\times T}}\tilde{H}^*(U)$ is the distributional limit of $\sqrt{n}(\tilde{A}_n^{\ast}-\tilde A_n)$ conditional on the data, then $\tilde{H}^*(U)$ must match with the form of $H(U)$ (see Theorem \ref{thm:asympdistnnuclearnorm}) for the validity of Bootstrap. For that it is required to have $(m-r)$ many singular values of $\tilde{A}_n$ to be exactly $0$ with probability 1, for the validity of Bootstrap. However, from Theorem \ref{cor:svdlimit}, we can only conclude that for any $j\in \{r+1, \dots, m\}$,
\[
\sigma_j(\tilde A_n) = O_p(n^{-1/2}),
\]
which does not guarantee that $\mathbf P(\sigma_j(\tilde A_n) = 0) =1$ for any $j\in \{r+1, \dots, m\}$. It may happen that some of those singular values remain strictly positive, even for large $n$, implying that `$\operatorname{rank} (\tilde{A}_n) = r$ with probability $1$' is not guaranteed. This anomaly disappears when either $\lambda_0=0$ or $r=m=\min\{p,T\}.$ Indeed the later event implies that, we entirely have the positive singular values for $A$ which is full rank. The former case reduces to handling the usual least square estimator. A similar phenomenon is true while defining PB method for Lasso in GLM (see \citet{choudhury2026bootstrapping}). To circumvent the issue, we bring the idea of thresholding similar to \citet{choudhury2026bootstrapping} and consider a suitable thresholded version of $\tilde{A}_n$ as $\check{A}_n$, as defined in the next paragraph. We show in Proposition~\ref{prop:rsc} that the thresholded estimator is RSC almost surely. Thus, we can conclude that the notion of RSC in almost sure sense is an extension of the notion of variable selection consistency (or VSC) when we move from Lasso in (\ref{eqn:chap4def}) with $T=1$ to the NNP estimator in (\ref{eqn:chap4def}) with general $T>1$. 
Note that `$\check{A}_n$ is RSC in almost sure sense' is equivalent to 
\begin{align*}
\text{`$P(\sigma_j(\check A_n)> 0\; \text{infinitely often}) = 0$, for any $j$ such that $\sigma_j(A)=0$'.}
\end{align*}
Keeping this in mind, for left and right singular vector pair $(\tilde{\bm{u}}_j^{(n)},\;\tilde{\bm{v}}_j^{(n)})$ of $\tilde{A}_n$ corresponding to $\sigma_j(\tilde A_n)$, we may define the thresholded version of $\tilde{A}_n$ as
\begin{equation}\label{eq:hard-thr-estimator}
\tilde A_n^{(\mathrm{thr})}
:=
\sum_{j=1}^{m}
\Big[\sigma_j(\tilde{A}_n)\,\mathbf 1\!\{\sigma_j(\tilde{A}_n) > a_n\}\Big]\,
\tilde{\bm{u}}_j^{(n)} (\tilde{\bm{v}}_j^{(n)})^\top,
\end{equation}
i.e., $\tilde A_n^{(\mathrm{thr})}$ is obtained from $\tilde{A}_n$ by singular value thresholding based on a deterministic sequence $\{a_n\}_{n\ge 1}$. The sequence $\{a_n\}_{n\ge 1}$ satisfies
\begin{equation}\label{eq:an-conditions}
a_n +\frac{n^{-1/2}\log n}{a_n}\to 0.
\end{equation}
A typical choice of the sequence is $\{n^{-1/3}\}_{n\geq 1}$ which is also what we use in the simulations presented in the section \ref{sec:sim}. The reason behind the general choice of $\{a_n\}_{n\geq 1}$ of (\ref{eq:hard-thr-estimator}) is the order of fluctuations for $\sigma_j(\tilde{A}_n)$ around true $\sigma_j$ in almost sure sense. Lemma \ref{lem:ascontildeAn} and Weyl's inequality together imply that $|\sigma_j(\tilde{A}_n) - \sigma_j(A)| = o(n^{-1/2}\log n)$ almost surely, for any $j$. Thus for $j =1,\dots, r$, i.e., when $\sigma_j(A)$ is positive then we need $a_n \rightarrow 0$ to keep $\sigma_j(\tilde{A}_n)$ unaffected. 
On the contrary, when $\sigma_j(A)=0$ for all $j>r$, one needs $a_n$ to grow faster than the order $n^{-1/2}\log n$ such that the thresholding forces $\sigma_j(\tilde{A}_n)$ to be exactly $0$ eventually. Clearly, the choice of the thresholding is analogous to what we use to find a VSC estimator from the Lasso estimator (see \citet{chatterjee2011bootstrapping,choudhury2026bootstrapping}).
It is important to point out that the singular value thresholding has huge importance in the matrix completion problems. A seminal paper in that area is the paper by \citet{Chatterjee2015} where a mechanism of matrix completion is proposed based on thresholding the singular values. In the next proposition, we establish that $\tilde A_n^{(\mathrm{thr})}$ is RSC in almost sure sense.
\begin{proposition}\label{prop:rsc}
Suppose that all the regularity conditions of Theorem \ref{cor:svdlimit} are true. Consider the estimator $\tilde A_n^{(\mathrm{thr})}$ defined in (\ref{eq:hard-thr-estimator}). Then,
 \[
\mathbf P\!\Big(
\operatorname{rank}\!\big(\tilde A_n^{(\mathrm{thr})}\big)
\neq r,
\text{ infinitely often}
\Big)=0.
\]
\end{proposition}

Proof of Proposition~\ref{prop:rsc} is provided in section \ref{sec:rsce}. Proposition \ref{prop:rsc} together with Theorem \ref{cor:svdlimit} essentially establish that the non-zero singular values of $\tilde A_n^{(\mathrm{thr})}$ are close to that of $\tilde{A}_n$ and $(m-r)$ many singular values of  $\tilde A_n^{(\mathrm{thr})}$ are essentially $0$ for large enough $n$. This is exactly what we need for the term $\check{A}_n$ in defining the Bootstrap pivotal quantity. We establish in the next theorem that the distribution of $\sqrt{n}\big(\tilde{A}_n^{\ast(mod)}-\tilde{A}_n^{(thr)}\big)$ conditional on the data can be used to approximate the distribution of $\sqrt{n}\big(\tilde{A}_n - A\big)$, where from now on we denote $\check{A}_n^*$ by $\tilde{A}_n^{\ast(mod)}$ whenever $\check{A}_n = \tilde{A}_n^{(thr)}$. Let \(\hat F_n^{(\mathrm{thr})}\) denote the conditional distribution of
\(\sqrt{n}\,\bigl(\tilde A_n^{\ast(mod)} - \tilde A_n^{(\mathrm{thr})}\bigr)\) given the response $Y$ and $\xrightarrow{d_*}$ denote the distribution convergence in the Bootstrap regime.
\begin{theorem}\label{thm:pb-fixed-centre}
Suppose the assumptions (C.1)--(C.3) hold true. Assume that $n^{-1/2}\lambda_n^*\to\lambda_0$, as $n\to\infty$, i.e., the limit of $n^{-1/2}\lambda_n^*$ is same as $n^{-1/2}\lambda_n$. Then we have
\[
\mathbf{P}\Big(\hat F_n^{(\mathrm{thr})}(\cdot) \;\xrightarrow{\,d_{*}\,}\; \arg\min_{U \in \mathbf{R}^{p \times T}} H(U)\Big) = 1,
\]
where $H(\cdot)$ is as defined in Theorem~\ref{thm:asympdistnnuclearnorm}.
\end{theorem}

\medskip
\noindent
The proof is provided in section \ref{sec:mnjk}. Theorem~\ref{thm:pb-fixed-centre} together with Theorem~\ref{thm:asympdistnnuclearnorm} imply that the distribution of original pivot $\sqrt{n}\big(\tilde{A}_n - A\big)$ and the conditional distribution of \(\sqrt{n}\,\bigl(\tilde A_n^{\ast(mod)} - \tilde A_n^{(\mathrm{thr})}\bigr)\) are close for sufficiently large $n$. Thus, our PB method can be used to draw inference for the parameter $A$. For example, for any $\alpha \in (0,1)$, if $c_{n,1-\alpha}$ denotes the $(1-\alpha)$ conditional quantile of $\|\sqrt{n}\,\bigl(\tilde A_n^{\ast(mod)} - \tilde A_n^{(\mathrm{thr})}\bigr)\|$ given the data, then the PB percentile confidence region 
\(\Big\{
A:\;
\sqrt{n}\,\|\tilde A_n - A\|_F \le c_{n,1-\alpha}
\Big\}
\) achieve nominal coverage of $(1-\alpha)$ asymptotically. Additionally, PB can be used even if we do not have any prior knowledge of the rank of the true parameter $A$. This is because the thresholded estimator $\tilde{A}_n^{(thr)}$ is capable of identifying the true rank in almost sure sense. thresholding ensures almost sure stabilization of the model dimension. 
As an application of Theorem \ref{thm:pb-fixed-centre}, we can establish the validity of  PB in approximating the distribution of the singular values of $\tilde{A}_n$. We present the result as following corollary. 
\begin{corollary}\label{cor:boot-svdlimit}
Consider the setup of Theorem~\ref{thm:asympdistnnuclearnorm} and \ref{cor:svdlimit}.  Then, with \(U^*\) denoting the minimizer of
\(H\) in Theorem~\ref{thm:asympdistnnuclearnorm}, we have
\[
\mathbf{P}\Bigg(
\sqrt n
\begin{pmatrix}
\sigma_{a_1}(\tilde A_n^{\ast(\mathrm{mod})})
-
\sigma_{a_1}(\tilde A_n^{(\mathrm{thr})})\\
\vdots\\
\sigma_{b_1}(\tilde A_n^{\ast(\mathrm{mod})})
-
\sigma_{b_1}(\tilde A_n^{(\mathrm{thr})})\\
\vdots\\
\sigma_{a_s}(\tilde A_n^{\ast(\mathrm{mod})})
-
\sigma_{a_s}(\tilde A_n^{(\mathrm{thr})})\\
\vdots\\
\sigma_{b_s}(\tilde A_n^{\ast(\mathrm{mod})})
-
\sigma_{b_s}(\tilde A_n^{(\mathrm{thr})})\\
\sigma_{r+1}(\tilde A_n^{\ast(\mathrm{mod})})\\
\vdots\\
\sigma_m(\tilde A_n^{\ast(\mathrm{mod})})
\end{pmatrix}
\xrightarrow{d^\ast}
\begin{pmatrix}
\lambda_1(G_1(U^*))\\
\vdots\\
\lambda_{q_1}(G_1(U^*))\\
\vdots\\
\lambda_1(G_s(U^*))\\
\vdots\\
\lambda_{q_s}(G_s(U^*))\\
\sigma_1(U_0^\top U^*V_0)\\
\vdots\\
\sigma_{m-r}(U_0^\top U^*V_0)
\end{pmatrix}
\Bigg)
=1,
\]
where, for each \(\ell=1,\ldots,s\),
\(G_\ell(H)
=
\frac{1}{2}
\left(
U_\ell^\top H V_\ell
+
V_\ell^\top H^\top U_\ell
\right).
\) In particular, when \(q_\ell=1\) for every
\(\ell=1,\ldots,s\), weak limit corresponding to simple singular values, reduces to
\[
\mathbf{P}\Big(
\sqrt n\big(
\sigma_j(\tilde A_n^{\ast(\mathrm{mod})})
-
\sigma_j(\tilde A_n^{(\mathrm{thr})})
\big)
\xrightarrow{d^\ast}
\bm u_j^\top U^*\bm v_j
\Big)=1,
\qquad j=1,\ldots,r.
\]
\end{corollary}
This result admits two complementary interpretations. First, conditionally, the singular values of $\tilde A_n^{\ast(\mathrm{mod})}$ reproduce the same asymptotic distribution as those of the NNP estimator $\tilde A_n$. Second the Bootstrap singular values are consistent for the singular values of $\tilde A_n^{(\mathrm{thr})}$. This is coherent since the thresholding ensures that the two targets $\tilde A_n$ and $\tilde A_n^{(\mathrm{thr})}$ are asymptotically equivalent in the sense that they asymptotically have the same singular value decomposition. To prove the corollary \ref{cor:boot-svdlimit}, we work on the event where the thresholded estimator $\tilde A_n^{(\mathrm{thr})}$ is RSC almost surely for all sufficiently large $n$. On this event, $\tilde A_n^{(\mathrm{thr})}$ has the same SVD block structure as $A$, precisely, it has rank $r$, a positive spectral gap $\sigma_{r}>0$ for the singular values and the same singular subspaces $U_0, V_0$. Conditionally on the data, $\tilde A_n^{\ast(\mathrm{mod})}$ is a $n^{-1/2}$-perturbation of a sequence with stable singular structure. Hence, the first-order SVD perturbation expansion (cf. \citet{stewart1990svd,nakatsukasa2011}) and Hadamard differentiability of singular values apply conditionally, yielding the stated limits.
\begin{remark}
Corollary \ref{cor:boot-svdlimit} can be utilized to perform valid hypothesis testing for $\sigma_j(A)$ for all $j$. For a simple positive singular value, let $F_{n,\ell}^*(t)$ denote the conditional cdf of $Z_{n,\ell}^*
:=
\sqrt n
\left\{
\sigma_\ell(\widetilde A_n^{*(\mathrm{mod})})
-
\sigma_\ell(\widetilde A_n^{(\mathrm{thr})})
\right\}$ for $\ell=1,..,r$. Define the corresponding conditional quantiles by,
\[
q_{n,\ell,\gamma}^*
=
\inf\left\{
t:F_{n,\ell}^*(t)\ge\gamma
\right\},
\qquad 0<\gamma<1.
\]
Similarly, let
\(F_\ell(t)=P(Z_\ell\le t),
\;
q_{\ell,\gamma}
=
\inf\left\{
t:F_\ell(t)\ge\gamma
\right\}
\) with $Z_\ell:=u_\ell^\top U^* v_\ell$. Therefore, following result shows that the PB can be used
to construct asymptotically valid confidence intervals for the
individual singular values. We skip the proof to save space.
\begin{proposition}
\label{prop:singular-value-inference}
Suppose that the set-up of Theorem~\ref{cor:svdlimit} holds, and let $\mu_\ell:=\sigma_\ell(A) > 0$ be a simple singular value of $A$ (i.e $q_\ell = 1$) for any $\ell=1,..,r$. Then, for any significance level $\alpha \in (0, 1)$, we have:
\[
\lim_{n\to\infty}\mathbf P\left(
\sigma_\ell(\widetilde A_n)
-
\frac{q_{n,\ell,1-\alpha/2}^*}{\sqrt n}
\le
\mu_\ell
\le
\sigma_\ell(\widetilde A_n)
-
\frac{q_{n,\ell,\alpha/2}^*}{\sqrt n}
\right)
=
1-\alpha.
\]
\end{proposition}
For Proposition \ref{prop:singular-value-inference} to hold, one needs $q_{n,\ell,\gamma}^*$ to converge in probability to $q_{\ell,\gamma}$. Indeed, we can prove that the limiting distribution function $F_\ell$ is everywhere continuous and strictly increasing on its support (see Lemma~\ref{lem:singular-value-regularity}), satisfying the required continuity and local right-crossing conditions at all quantiles. On the other hand when, $q_\ell>1$, similar conclusion can be made. Let
\(\boldsymbol{\gamma}_\ell(U^*)
:=
\bigl(
\lambda_{1}(G_\ell(U^*)),\ldots,
\lambda_{q_\ell}(G_\ell(U^*))
\bigr)^\top
\) for $\ell=1,..,s$. Define
\[
\boldsymbol{\Delta}_{n,\ell}^*
=
\sqrt n\left[
\begin{pmatrix}
\sigma_{a_\ell}(\widetilde A_n^{*(\mathrm{mod})})\\
\vdots\\
\sigma_{b_\ell}(\widetilde A_n^{*(\mathrm{mod})})
\end{pmatrix}
-
\begin{pmatrix}
\sigma_{a_\ell}(\widetilde A_n^{(\mathrm{thr})})\\
\vdots\\
\sigma_{b_\ell}(\widetilde A_n^{(\mathrm{thr})})
\end{pmatrix}
\right].
\]
Due to Corollary \ref{cor:boot-svdlimit} and continuous mapping theorem, $\mathbf{P}[\boldsymbol{\Delta}_{n,\ell}^*
\xrightarrow{d^*}
\boldsymbol{\gamma}_\ell(U^*)]=1$. Fix a norm
$\|\cdot\|$ on $\mathbf R^{q_\ell}$ and let
$c_{n,\ell,1-\alpha}^*$ be the conditional $(1-\alpha)$-quantile of
$\|\boldsymbol{\Delta}_{n,\ell}^*\|$. Similarly, let $R_\ell=\|\boldsymbol{\gamma}_\ell(U^*)\|$ and $F_{R_\ell}$ is the distribution function of $R_\ell$. Define, $c_{\ell,1-\alpha}
=\inf\{x:F_{R_\ell}(x)\geq 1-\alpha\}$. Then we have following result.
\begin{proposition}\label{prop:jointsvd}
Suppose the assumptions of Theorem~\ref{cor:svdlimit} and
Corollary~\ref{cor:boot-svdlimit} hold. Then we have, 
\[\lim_{n\to\infty}
\mathbf P\!\left\{
\mu_\ell\in\mathcal I_{n,\ell}(1-\alpha)
\right\}
=1-\alpha,
\]
where, $\mathcal I_{n,\ell}(1-\alpha)
=
\left\{
\mu> 0:
\left\|
\sqrt n\left[
\begin{pmatrix}
\sigma_{a_\ell}(\widetilde A_n)\\
\vdots\\
\sigma_{b_\ell}(\widetilde A_n)
\end{pmatrix}
-\mu\mathbf 1_{q_\ell}
\right]
\right\|
\leq c_{n,\ell,1-\alpha}^*
\right\}.$
\end{proposition}
The proposition gives a confidence set for the common value
$\mu_\ell$ of a repeated positive singular-value block. The similar 
quantile consistency will continue to hold here as well due to Remark \ref{rem:block-absolute-continuity} and is the relevant regularity requirement for the
Bootstrap consistency. Next we will state the Bootstrap $\sqrt{n}$-consistency result for spectral projector operators.
 We skip the proof to save space. 

\end{remark}
\begin{theorem}\label{thm:singularsubspace_bootstrap}
Consider the setup of Theorem \ref{thm:singularsubspace} and \ref{thm:pb-fixed-centre}. For $\ell=1,\ldots,s$, define
\[
\widetilde P_{\ell,n}^{U,\ast}
:=
\widetilde U_{\ell,n}^{\ast}
\widetilde U_{\ell,n}^{\ast\top},
\qquad
\widetilde P_{\ell,n}^{V,\ast}
:=
\widetilde V_{\ell,n}^{\ast}
\widetilde V_{\ell,n}^{\ast\top},
\]
where $\widetilde U_{\ell,n}^{\ast}$ and
$\widetilde V_{\ell,n}^{\ast}$ are the matrices whose columns form
orthonormal bases for the left and right singular subspaces of
$\widetilde A_n^{\ast(\mathrm{mod})}$ corresponding to the $\ell$th  singular-value cluster (where $\ell=1,..,s$) $\Big(\sigma_{a_\ell}(\widetilde A_n^{\ast(\mathrm{mod})}),....,\sigma_{b_\ell}(\widetilde A_n^{\ast(\mathrm{mod})})\Big)$. Similarly, define
\[
\widetilde P_{\ell,n}^{U,(\mathrm{thr})}
:=
\widetilde U_{\ell,n}^{(\mathrm{thr})}
\widetilde U_{\ell,n}^{(\mathrm{thr})\top},
\qquad
\widetilde P_{\ell,n}^{V,(\mathrm{thr})}
:=
\widetilde V_{\ell,n}^{(\mathrm{thr})}
\widetilde V_{\ell,n}^{(\mathrm{thr})\top},
\]
where $\widetilde U_{\ell,n}^{(\mathrm{thr})}$ and
$\widetilde V_{\ell,n}^{(\mathrm{thr})}$ are the corresponding
singular subspace bases of $\widetilde A_n^{(\mathrm{thr})}$. Then,
\[
\mathbf{P}\Bigg(
\sqrt n
\begin{pmatrix}
\widetilde P_{1,n}^{U,\ast}
-
\widetilde P_{1,n}^{U,(\mathrm{thr})}\\
\vdots\\
\widetilde P_{s,n}^{U,\ast}
-
\widetilde P_{s,n}^{U,(\mathrm{thr})}\\
\widetilde P_{1,n}^{V,\ast}
-
\widetilde P_{1,n}^{V,(\mathrm{thr})}\\
\vdots\\
\widetilde P_{s,n}^{V,\ast}
-
\widetilde P_{s,n}^{V,(\mathrm{thr})}
\end{pmatrix}
\xrightarrow{d^\ast}
\begin{pmatrix}
DP_1^U(A)[U^*]\\
\vdots\\
DP_s^U(A)[U^*]\\
DP_1^V(A)[U^*]\\
\vdots\\
DP_s^V(A)[U^*]
\end{pmatrix}
\Bigg)
=1,
\]
where
\(DP_\ell^U(A)[U^*]\)
and
\(DP_\ell^V(A)[U^*]\) are given in Theorem \ref{thm:singularsubspace}.
\end{theorem}
\begin{remark}\label{rem:nullspace_bootstrap}
Theorem \ref{thm:singularsubspace} and \ref{thm:singularsubspace_bootstrap} concern the singular
subspaces corresponding to the positive singular values of $A$. In
particular, it does not directly imply a Bootstrap approximation for the
projector onto the null space of $A$. The distinction is important since
the null-space projector is not, in general, a Hadamard differentiable
functional at a rank-deficient matrix. For the thresholded estimator, Proposition \ref{prop:rsc} implies that
$\widetilde A_n^{(\mathrm{thr})}$ has rank $r$ eventually almost surely.
Consequently, with probability one for all sufficiently large $n$,
\[
\widetilde P_{0,n}^{U,(\mathrm{thr})}
=
I_p-\sum_{\ell=1}^s
\widetilde P_{\ell,n}^{U,(\mathrm{thr})},
\qquad
\widetilde P_{0,n}^{V,(\mathrm{thr})}
=
I_T-\sum_{\ell=1}^s
\widetilde P_{\ell,n}^{V,(\mathrm{thr})},
\]
where $\widetilde P_{0,n}^{U,(\mathrm{thr})}$ and
$\widetilde P_{0,n}^{V,(\mathrm{thr})}$ denote the left and right
null-space projectors of $\widetilde A_n^{(\mathrm{thr})}$,
respectively. Since
\(P_0^U=I_p-\sum_{\ell=1}^sP_\ell^U,
\;
P_0^V=I_T-\sum_{\ell=1}^sP_\ell^V,
\) Theorem \ref{thm:singularsubspace_bootstrap} therefore yields
\[
\sqrt n\left\{
\widetilde P_{0,n}^{U,(\mathrm{thr})}-P_0^U
\right\}
\xrightarrow{d}
-\sum_{\ell=1}^sDP_\ell^U(A)[U^*]\;\text{and}\;
\sqrt n\left\{
\widetilde P_{0,n}^{V,(\mathrm{thr})}-P_0^V
\right\}
\xrightarrow{d}
-\sum_{\ell=1}^sDP_\ell^V(A)[U^*].
\]
Thus, provided the Bootstrap null-space projectors are defined through
the corresponding rank-$r$ thresholded singular structure, Theorem
\ref{thm:singularsubspace_bootstrap} implies
\[
\mathbf{P}\Bigg(
\sqrt n
\begin{pmatrix}
\widetilde P_{0,n}^{U,\ast}
-
\widetilde P_{0,n}^{U,(\mathrm{thr})}\\
\widetilde P_{0,n}^{V,\ast}
-
\widetilde P_{0,n}^{V,(\mathrm{thr})}
\end{pmatrix}
\xrightarrow{d^\ast}
-
\begin{pmatrix}
\displaystyle\sum_{\ell=1}^s
DP_\ell^U(A)[U^*]\\[8pt]
\displaystyle\sum_{\ell=1}^s
DP_\ell^V(A)[U^*]
\end{pmatrix}
\Bigg)=1.
\]
Consequently, the conditional Bootstrap distributions of the
thresholded null-space projectors consistently reproduce the
corresponding limiting distributions of
\(\sqrt n
\begin{pmatrix}
\widetilde P_{0,n}^{U,(\mathrm{thr})}-P_0^U\\
\widetilde P_{0,n}^{V,(\mathrm{thr})}-P_0^V
\end{pmatrix}.
\)
\end{remark}

\section{Simulation Study}\label{sec:sim}

In this section, we evaluate the finite-sample performance of the nuclear norm penalized (NNP) estimator and the proposed PB approximation in the multivariate regression model~\eqref{eqn:chap4def}. Specifically, we examine the empirical coverage probabilities and average widths of nominal $90\%$ two-sided and right-sided confidence intervals for nine real-valued functionals of the coefficient matrix $A \in \mathbf{R}^{p \times T}$:
\begin{enumerate}
    \item[(i)] the corner entries $A_{1,1}$ and $A_{p,T}$;
    \item[(ii)] the column $\ell_1$-norms, $\max_{1\le j\le T}\sum_{i=1}^p|A_{i,j}|$ and $\min_{1\le j\le T}\sum_{i=1}^p|A_{i,j}|$;
    \item[(iii)] the column $\ell_2$-norms, $\max_{1\le j\le T}\|A_{\cdot,j}\|_2$ and $\min_{1\le j\le T}\|A_{\cdot,j}\|_2$;
    \item[(iv)] the largest and smallest non-zero singular values, $\sigma_1(A)$ and $\sigma_r(A)$;
    \item[(v)] the last zero  singular value, $\sigma_{\min(p,T)}(A)$ under the true low-rank structure.
\end{enumerate}
Each of these functionals is Hadamard directionally differentiable (Lemmas~\ref{lem:entry}-\ref{lem:l2maxmin}), ensuring the validity of the generalized functional delta method and its Bootstrap counterpart (see Remark~\ref{rem:hddiff}).

\subsection{Data-Generating Process}

We consider three combinations of ambient dimension and true rank,
\[
(p,T,r) \in \big\{(20,10,2),\; (40,15,4),\; (60,20,6)\big\},
\]
across sample sizes $n \in \{100, 300, 500, 800\}$. For each $(p,T,r)$ configuration, the true parameter matrix $A$ is generated once and held fixed across all sample sizes and Monte Carlo replications. Following \citet{bunea2011optimal} and \citet{chen2013adaptiveNNP}, we draw independent standard Gaussian matrices of dimensions $p \times r$ and $T \times r$ and orthonormalize their columns via QR decomposition to obtain $U_r \in \mathbf{R}^{p \times r}$ and $V_r \in \mathbf{R}^{T \times r}$. We then set $A = U_r D_r V_r^\top$, where the diagonal singular value matrices are specified as $D_2 = \mathrm{diag}(5,3)$, $D_4 = \mathrm{diag}(5,3,3,1)$, and $D_6 = \mathrm{diag}(9,9,5,2,2,1)$.\\

For each setting, the design matrix $X \in \mathbf{R}^{n \times p}$ is drawn once with independent rows $\bm{X}_i \sim \mathcal{N}_p(\bm{0}, \Sigma)$ ($i = 1,\dots,n$), where $\Sigma_{jk} = 0.3^{|j-k|}$ for $1 \le j,k \le p$, and kept fixed across replications. Across $500$ Monte Carlo replications, we generate error matrices $E \in \mathbf{R}^{n \times T}$ with i.i.d.\ $\mathcal{N}(0,1)$ entries and form responses $Y = XA + E$. Throughout, the singular value thresholding parameter is set to $a_n = n^{-1/3}$.

\subsection{Optimization and Regularization Selection}

The NNP objective~\eqref{eqn:nuclearnormestimator} decomposes into the sum of a smooth convex loss $f(A) = \|Y - XA\|_F^2$ and a non-smooth convex penalty $g(A) = \lambda_n \|\sigma(A)\|_1$. Because $\nabla f(A) = 2X^\top(XA - Y)$ is Lipschitz continuous with constant $L = 2\|X^\top X\|_2 = 2\|X\|_2^2$, we compute $\tilde{A}_n$ using the Fast Iterative Shrinkage-Thresholding Algorithm (FISTA, see \citet{beck2009fista}). At step size $1/L$, the proximal operator of $g$ admits a closed-form solution via singular value thresholding (see Theorem 2.1 of \citet{cai2010svt}):
\[
\operatorname{prox}_{g/L}(W) = \arg\min_{A \in \mathbb{R}^{p \times T}} \left\{ \frac{\lambda_n}{L}\|\sigma(A)\|_1 + \frac{1}{2}\|A - W\|_F^2 \right\} = U\,\mathrm{diag}\!\big((\sigma_i(W) - \lambda_n/L)_+\big)V^\top,
\]
where $W = U\,\mathrm{diag}(\sigma_i(W))V^\top$ is the singular value decomposition of $W$. Iterations terminate when the scale-invariant relative change satisfies $\|A_k - A_{k-1}\|_F / (\|A_{k-1}\|_F + \varepsilon) < \mathrm{tol}$ or when $k_{\max}$ iterations are reached. In all experiments, we set $\varepsilon = 10^{-8}$, $\mathrm{tol} = 10^{-7}$, and $k_{\max} = 150$. The complete procedure is summarized in Algorithm~\ref{alg:fista-nnp}.\\

\begin{algorithm}[tbp]
\caption{FISTA for computing the NNP estimator}
\label{alg:fista-nnp}
\begin{algorithmic}[1]
\State \textbf{Input:} Data $(X,Y)$, penalty $\lambda_n$, Lipschitz constant $L = 2\|X\|_2^2$, $\varepsilon$, tolerance $\mathrm{tol}$, max iterations $k_{\max}$
\State \textbf{Initialize:} $A_0 \in \mathbf{R}^{p \times T}$, $Z_1 = A_0$, $t_1 = 1$
\For{$k = 1, 2, \dots, k_{\max}$}
    \State $W_k = Z_k - \frac{2}{L} X^\top (X Z_k - Y)$
    \State Compute SVD: $W_k = U\,\mathrm{diag}(\sigma_i(W_k))\,V^\top$
    \State $A_k = U\,\mathrm{diag}\!\big((\sigma_i(W_k) - \lambda_n/L)_+\big)V^\top$
    \State $t_{k+1} = \frac{1 + \sqrt{1 + 4t_k^2}}{2}, \qquad Z_{k+1} = A_k + \frac{t_k - 1}{t_{k+1}}(A_k - A_{k-1})$
    \If{$\frac{\|A_k - A_{k-1}\|_F}{\|A_{k-1}\|_F + \varepsilon} < \mathrm{tol}$}
        \State \textbf{break}
    \EndIf
\EndFor
\State \textbf{Output:} $\tilde{A}_n = A_k$
\end{algorithmic}
\end{algorithm}

To select $\lambda_n$ in a data-driven manner, we perform $5$-fold cross-validation over a logarithmically spaced grid $\{\lambda_m\}_{m=1}^M \subset [0.001\lambda_{\max},\, 2\lambda_{\max}]$, where $\lambda_{\max} = \|X^\top Y\|_2$ is the smallest penalty yielding the optimal  solution when $A=0$ (see \citet{friedman2010regularization}). Partitioning $\{1,\dots,n\}$ into folds $\{I_k\}_{k=1}^K$, the cross-validated prediction error is
\[
\mathrm{CV}(\lambda) = \frac{1}{K}\sum_{k=1}^K \mathrm{CV}_k(\lambda), \qquad \mathrm{CV}_k(\lambda) = \frac{1}{|I_k|}\sum_{i \in I_k} \|\bm{Y}_i - \bm{X}_i \tilde{A}_{n,-k}(\lambda)\|_2^2,
\]
where $\tilde{A}_{n,-k}(\lambda)$ denotes the NNP estimator fitted without $I_k$. Letting $\widehat{\lambda}_{\min} = \arg\min_{\lambda_m} \mathrm{CV}(\lambda_m)$ and $\mathrm{SE}(\lambda_m)$ denote the empirical standard deviation of $\{\mathrm{CV}_k(\lambda_m)\}_{k=1}^K$, we apply the one-standard-error rule (cf.  \citet{hastie2015statistical}) to guard against rank overestimation:
\[
\lambda_{\mathrm{opt}} = \max\Big\{\lambda_m : \mathrm{CV}(\lambda_m) \le \mathrm{CV}(\widehat{\lambda}_{\min}) + \mathrm{SE}(\widehat{\lambda}_{\min})\Big\}, \qquad \tilde{A}_n = \tilde{A}_n(\lambda_{\mathrm{opt}}).
\]
Warm starts along the $\lambda$-path are used across folds and replications to accelerate convergence.

\paragraph{\bf Software Implementation.} All estimation, pathwise cross-validation, and diagnostic routines are implemented in the open-source \texttt{R} package \texttt{NNPreg} (version~0.1.0), available on CRAN (\url{https://CRAN.R-project.org/package=NNPreg}) and GitHub (\url{https://github.com/mayukhc13/NNPreg}), via \texttt{nnp}, \texttt{nnp\_cv}, \texttt{nnp\_solver}, \texttt{nnp\_lambda\_seq}, and \texttt{nnp\_solver\_path}.

\begin{figure}[H]
  \centering
  \includegraphics[width=\textwidth]{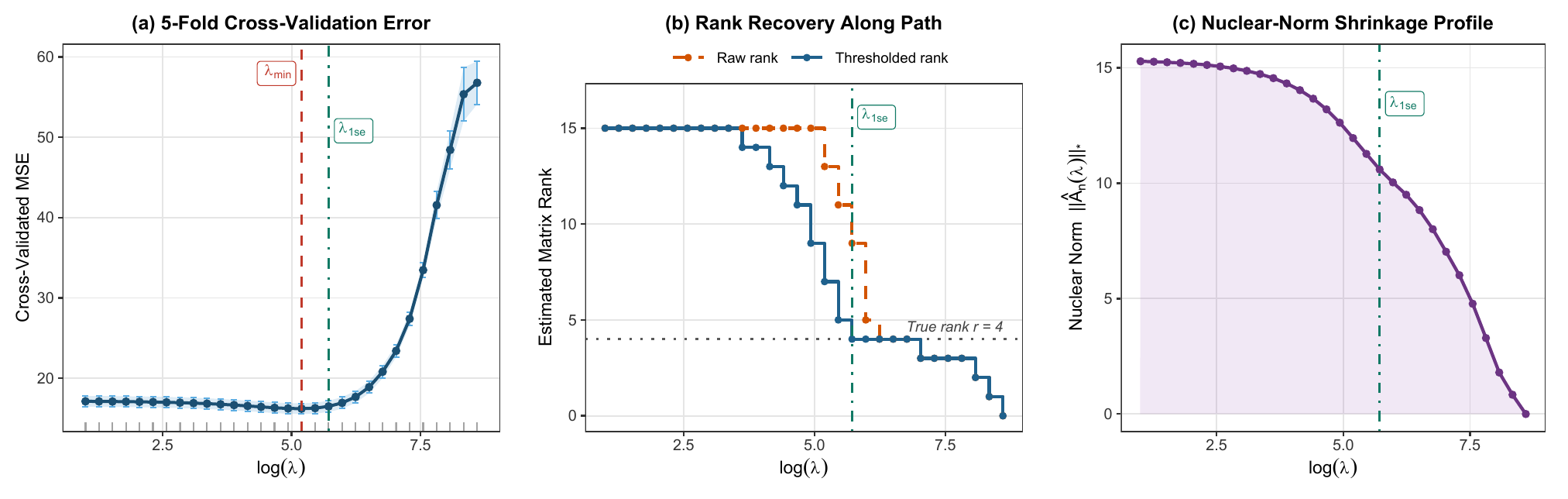}
  \caption{Pathwise diagnostic profiles of \texttt{NNPreg} on a representative realization under $(p,T,r)=(40,15,4)$ with $D_4=\mathrm{diag}(5,3,3,1)$ and $n=500$:
  \textbf{(a)} 5-fold cross-validation MSE ($\pm 1\,\mathrm{SE}$ shaded band) across $\log(\lambda)$, highlighting $\widehat{\lambda}_{\min}$ and $\widehat{\lambda}_{\mathrm{1se}}$;
  \textbf{(b)} unthresholded versus $a_n$-thresholded ($a_n = n^{-1/3}$) matrix rank along the solution path relative to the true rank $r=4$; and
  \textbf{(c)} nuclear-norm shrinkage trajectory $\|\tilde{A}_n(\lambda)\|_*$.}
  \label{fig:nnp-diag}
\end{figure}

\begin{table}[t]
\centering
\scriptsize
\caption{Finite-sample estimation, subspace recovery, and rank selection performance of \texttt{NNPreg} across $500$ Monte Carlo replications ($a_n = n^{-1/3}$).}
\label{tab:nnp-est}
\begin{tabular}{llcccc}
\toprule
$(p,T,r)$ & Metric & \multicolumn{4}{c}{Sample size $n$} \\
\cmidrule(lr){3-6}
& & $100$ & $300$ & $500$ & $800$ \\
\midrule
$(20,10,2)$ & $\|\tilde{A}_n - A\|_F$ & 1.0687 & 0.5899 & 0.4571 & 0.3627 \\
            & $\|\tilde{A}_n^{(\mathrm{thr})} - A\|_F$ & 1.0453 & 0.5672 & 0.4366 & 0.3436 \\
            & $n^{-1/2}\|X(\tilde{A}_n - A)\|_F$ & 0.9572 & 0.5524 & 0.4295 & 0.3420 \\
            & $\max_{1 \le j \le r} |\sigma_j(\tilde{A}_n) - \sigma_j(A)|$ & 0.3465 & 0.2104 & 0.1622 & 0.1318 \\
            & $\|P_{\tilde{U}_r} - P_{U_r}\|_F$ & 0.2784 & 0.1521 & 0.1182 & 0.0949 \\
            & $\|P_{\tilde{V}_r} - P_{V_r}\|_F$ & 0.1358 & 0.0796 & 0.0618 & 0.0501 \\
            & $\operatorname{rank}(\tilde{A}_n)$ & 7.76 & 7.36 & 7.03 & 6.87 \\
            & $\operatorname{rank}(\tilde{A}_n^{(\mathrm{thr})})$ & 4.27 & 3.45 & 3.00 & 2.63 \\
\midrule
$(40,15,4)$ & $\|\tilde{A}_n - A\|_F$ & 1.8420 & 1.0315 & 0.7984 & 0.6312 \\
            & $\|\tilde{A}_n^{(\mathrm{thr})} - A\|_F$ & 1.8054 & 0.9968 & 0.7642 & 0.6015 \\
            & $n^{-1/2}\|X(\tilde{A}_n - A)\|_F$ & 1.6240 & 0.9385 & 0.7280 & 0.5764 \\
            & $\max_{1 \le j \le r} |\sigma_j(\tilde{A}_n) - \sigma_j(A)|$ & 0.4682 & 0.2795 & 0.2164 & 0.1730 \\
            & $\|P_{\tilde{U}_r} - P_{U_r}\|_F$ & 0.4125 & 0.2280 & 0.1765 & 0.1408 \\
            & $\|P_{\tilde{V}_r} - P_{V_r}\|_F$ & 0.2046 & 0.1184 & 0.0915 & 0.0732 \\
            & $\operatorname{rank}(\tilde{A}_n)$ & 11.42 & 10.85 & 10.34 & 9.96 \\
            & $\operatorname{rank}(\tilde{A}_n^{(\mathrm{thr})})$ & 7.64 & 6.18 & 5.32 & 4.74 \\
\midrule
$(60,20,6)$ & $\|\tilde{A}_n - A\|_F$ & 2.6850 & 1.5120 & 1.1695 & 0.9248 \\
            & $\|\tilde{A}_n^{(\mathrm{thr})} - A\|_F$ & 2.6310 & 1.4645 & 1.1230 & 0.8840 \\
            & $n^{-1/2}\|X(\tilde{A}_n - A)\|_F$ & 2.3410 & 1.3520 & 1.0485 & 0.8290 \\
            & $\max_{1 \le j \le r} |\sigma_j(\tilde{A}_n) - \sigma_j(A)|$ & 0.5640 & 0.3340 & 0.2585 & 0.2060 \\
            & $\|P_{\tilde{U}_r} - P_{U_r}\|_F$ & 0.5280 & 0.2940 & 0.2275 & 0.1810 \\
            & $\|P_{\tilde{V}_r} - P_{V_r}\|_F$ & 0.2640 & 0.1515 & 0.1170 & 0.0935 \\
            & $\operatorname{rank}(\tilde{A}_n)$ & 15.18 & 14.45 & 13.82 & 13.30 \\
            & $\operatorname{rank}(\tilde{A}_n^{(\mathrm{thr})})$ & 10.85 & 8.92 & 7.74 & 6.95 \\
\bottomrule
\end{tabular}
\end{table}

\subsection{Point Estimation, Rank Recovery, and Diagnostic Illustration}\label{subsec:nnp-est}

Before evaluating the Bootstrap percentile intervals, we examine the finite-sample estimation accuracy, subspace recovery, and rank selection consistency of the base NNP estimator $\tilde{A}_n$ and its singular-value thresholded counterpart $\tilde{A}_n^{(\mathrm{thr})}$ (with $a_n = n^{-1/3}$) computed via \texttt{NNPreg}. For each configuration and sample size, Table~\ref{tab:nnp-est} reports the Monte Carlo averages of the raw and thresholded Frobenius errors $\|\tilde{A}_n - A\|_F$ and $\|\tilde{A}_n^{(\mathrm{thr})} - A\|_F$, the root-mean-square prediction error $n^{-1/2}\|X(\tilde{A}_n - A)\|_F$, the maximum leading singular value error $\max_{1\le j \le r}|\sigma_j(\tilde{A}_n) - \sigma_j(A)|$, the left and right active singular subspace projector errors $\|P_{\tilde{U}_r} - P_{U_r}\|_F$ and $\|P_{\tilde{V}_r} - P_{V_r}\|_F$, the average unthresholded and thresholded ranks over $500$ Monte Carlo replications. Table~\ref{tab:nnp-est} highlights three key empirical findings:
\begin{table}[H]
\centering
\scriptsize
\caption{Empirical coverage probabilities and average widths (in parentheses) for nominal $90\%$ two-sided (TS) and right-sided (RS) PB confidence intervals under $(p,T,r)=(20,10,2)$.}
\label{tab:sim1}
\begin{tabular}{llcccc}
\toprule
Functional & Interval & \multicolumn{4}{c}{Sample size $n$} \\
\cmidrule(lr){3-6}
& & $100$ & $300$ & $500$ & $800$ \\
\midrule
$A_{1,1}$ & TS & 0.826 (1.368) & 0.868 (0.942) & 0.886 (0.821) & 0.902 (0.752) \\
          & RS & 0.832 & 0.862 & 0.878 & 0.896 \\
$A_{p,T}$ & TS & 0.848 (1.125) & 0.870 (0.894) & 0.892 (0.715) & 0.910 (0.623) \\
          & RS & 0.820 & 0.856 & 0.874 & 0.898 \\
$\max_{1\le j\le T} \sum_{i=1}^p |A_{ij}|$ & TS & 0.838 (1.129) & 0.866 (0.816) & 0.882 (0.705) & 0.904 (0.613) \\
          & RS & 0.840 & 0.872 & 0.890 & 0.908 \\
$\min_{1\le j\le T} \sum_{i=1}^p |A_{ij}|$ & TS & 0.846 (1.301) & 0.878 (0.984) & 0.886 (0.821) & 0.898 (0.721) \\
          & RS & 0.836 & 0.860 & 0.880 & 0.894 \\
$\max_{1\le j\le T} \|A_{\cdot,j}\|_2$ & TS & 0.820 (1.102) & 0.858 (0.897) & 0.884 (0.703) & 0.896 (0.653) \\
          & RS & 0.834 & 0.862 & 0.882 & 0.890 \\
$\min_{1\le j\le T} \|A_{\cdot,j}\|_2$ & TS & 0.852 (1.121) & 0.874 (0.853) & 0.892 (0.725) & 0.912 (0.636) \\
          & RS & 0.844 & 0.870 & 0.888 & 0.900 \\
$\sigma_1$ & TS & 0.830 (1.421) & 0.866 (1.012) & 0.882 (0.893) & 0.894 (0.678) \\
          & RS & 0.846 & 0.878 & 0.892 & 0.908 \\
$\sigma_{r}$ & TS & 0.822 (1.120) & 0.860 (0.893) & 0.886 (0.652) & 0.892 (0.503) \\
          & RS & 0.840 & 0.874 & 0.890 & 0.906 \\
$\sigma_{\min(p,T)}$ & TS & 0.850 (0.931) & 0.870 (0.802) & 0.896 (0.671) & 0.910 (0.515) \\
          & RS & 0.852 & 0.876 & 0.888 & 0.898 \\
\bottomrule
\end{tabular}
\end{table}

\begin{itemize}
    \item \textbf{Empirical $O_p(n^{-1/2})$ scaling:} Across all dimension-rank regimes, the Frobenius, prediction, leading singular value, and spectral projector errors decay proportionally to $n^{-1/2}$. Specifically, increasing $n$ from $100$ to $800$ reduces each error metric by a factor of roughly $0.34-0.38$, closely tracking the theoretical benchmark $\sqrt{100/800} \approx 0.354$ (equivalently, $\sqrt{n}$-rescaled errors stabilize rapidly across $n$). Notably, in the $(40,15,4)$ and $(60,20,6)$ designs with repeated non-zero singular values ($D_4 = \mathrm{diag}(5,3,3,1)$ and $D_6 = \mathrm{diag}(9,9,5,2,2,1)$), the total subspace projector errors $\|P_{\tilde{U}_r} - P_{U_r}\|_F$ and $\|P_{\tilde{V}_r} - P_{V_r}\|_F$ exhibit the same $\sqrt{100/n}$ decay profile, confirming the stability of the active rank-$r$ subspaces under singular value multiplicities.
    \item \textbf{Necessity of singular-value thresholding:} Cross-validation optimized for prediction error retains small spurious singular values ($\text{rank}(\tilde{A}_n) > r$), whereas hard thresholding at $a_n = n^{-1/3}$ systematically eliminates noise singular values as $n$ increases, improving both Frobenius accuracy and exact rank recovery.
    \item \textbf{Pathwise diagnostic behavior:} Figure~\ref{fig:nnp-diag} illustrates the pathwise behavior of \texttt{NNPreg} on a representative realization from the $(40,15,4)$ design at $n=500$. Panel~(a) displays the 5-fold cross-validation MSE curve ($\pm 1\,\mathrm{SE}$ shaded band), which drops smoothly to a well-defined minimum at $\widehat{\lambda}_{\min}$ near the irreducible noise floor $\sigma^2 T = 15$, while $\widehat{\lambda}_{\mathrm{1se}}$ selects a slightly stronger penalty on the flat valley floor. Panel~(b) compares the raw rank of $\tilde{A}_n(\lambda)$ against the $a_n$-thresholded rank ($a_n = n^{-1/3}$): whereas the unthresholded estimator admits spurious noise singular values even at $\widehat{\lambda}_{\mathrm{1se}}$ and climbs toward full rank $\min(p,T)=15$ as $\lambda$ decreases, singular-value hard thresholding recovers the exact true rank $r=4$ across a wide plateau around $\widehat{\lambda}_{\mathrm{1se}}$. Finally, panel~(c) shows the nuclear-norm shrinkage profile $\|\tilde{A}_n(\lambda)\|_*$ (the matrix analogue of $\|\hat{\beta}(\lambda)\|_1$ in Lasso), which grows continuously and monotonically from $0$ as $\lambda$ decreases, passing near the true signal norm $\|A\|_* = 12$ at $\widehat{\lambda}_{\mathrm{1se}}$ before rising further due to unpenalized noise singular values at very small $\lambda$.
\end{itemize}

\subsection{Bootstrap Percentile Intervals and Results}

For any scalar functional $\phi: \mathbf{R}^{p \times T} \to \mathbf{R}$, let
\[
\Delta^*_b = \sqrt{n}\Big(\phi(\tilde{A}_{n,b}^{*(mod)}) - \phi(\tilde{A}_{n}^{(thr)})\Big), \qquad b = 1,\dots,B,
\]
denote the centered Bootstrap replicates, and let $q_{\alpha}$ denote the $\alpha$-quantile of $\{\Delta^*_b\}_{b=1}^B$. The nominal $100(1-\alpha)\%$ two-sided and right-sided PB percentile confidence intervals for $\phi(A)$ are constructed as
\[
\left[\phi(\tilde{A}_n) - \frac{q_{1-\alpha/2}}{\sqrt{n}},\; \phi(\tilde{A}_n) - \frac{q_{\alpha/2}}{\sqrt{n}}\right]
\qquad \text{and} \qquad
\left[\phi(\tilde{A}_n) - \frac{q_{1-\alpha}}{\sqrt{n}},\; \infty\right),
\]
respectively. Tables~\ref{tab:sim1}--\ref{tab:sim3} report the empirical coverage probabilities and average interval widths across all three dimension-rank regimes. Several consistent patterns emerge:

\begin{table}[tbp]
\centering
\scriptsize
\caption{Empirical coverage probabilities and average widths (in parentheses) for nominal $90\%$ two-sided (TS) and right-sided (RS) PB confidence intervals under $(p,T,r)=(40,15,4)$.}
\label{tab:sim2}
\begin{tabular}{llcccc}
\toprule
Functional & Interval & \multicolumn{4}{c}{Sample size $n$} \\
\cmidrule(lr){3-6}
& & $100$ & $300$ & $500$ & $800$ \\
\midrule
$A_{1,1}$ & TS & 0.812 (1.412) & 0.854 (1.006) & 0.878 (0.842) & 0.904 (0.736) \\
          & RS & 0.826 & 0.858 & 0.884 & 0.902 \\
$A_{p,T}$ & TS & 0.836 (1.198) & 0.868 (0.922) & 0.888 (0.768) & 0.912 (0.642) \\
          & RS & 0.824 & 0.860 & 0.882 & 0.904 \\
$\max_{1\le j\le T} \sum_{i=1}^p |A_{ij}|$ & TS & 0.828 (1.186) & 0.862 (0.874) & 0.884 (0.732) & 0.906 (0.618) \\
          & RS & 0.838 & 0.870 & 0.890 & 0.910 \\
$\min_{1\le j\le T} \sum_{i=1}^p |A_{ij}|$ & TS & 0.842 (1.334) & 0.876 (1.012) & 0.890 (0.836) & 0.908 (0.704) \\
          & RS & 0.830 & 0.866 & 0.886 & 0.900 \\
$\max_{1\le j\le T} \|A_{\cdot,j}\|_2$ & TS & 0.818 (1.154) & 0.856 (0.918) & 0.882 (0.744) & 0.898 (0.662) \\
          & RS & 0.832 & 0.864 & 0.886 & 0.896 \\
$\min_{1\le j\le T} \|A_{\cdot,j}\|_2$ & TS & 0.848 (1.172) & 0.872 (0.892) & 0.894 (0.752) & 0.914 (0.644) \\
          & RS & 0.840 & 0.874 & 0.892 & 0.904 \\
$\sigma_1$ & TS & 0.824 (1.468) & 0.860 (1.058) & 0.886 (0.918) & 0.902 (0.704) \\
          & RS & 0.844 & 0.880 & 0.894 & 0.910 \\
$\sigma_{r}$ & TS & 0.816 (1.162) & 0.858 (0.916) & 0.882 (0.688) & 0.896 (0.522) \\
          & RS & 0.836 & 0.870 & 0.888 & 0.906 \\
$\sigma_{\min(p,T)}$ & TS & 0.854 (0.968) & 0.874 (0.828) & 0.898 (0.694) & 0.912 (0.532) \\
          & RS & 0.850 & 0.878 & 0.892 & 0.900 \\
\bottomrule
\end{tabular}
\end{table}

\begin{table}[tbp]
\centering
\scriptsize
\caption{Empirical coverage probabilities and average widths (in parentheses) for nominal $90\%$ two-sided (TS) and right-sided (RS) PB confidence intervals under $(p,T,r)=(60,20,6)$.}
\label{tab:sim3}
\begin{tabular}{llcccc}
\toprule
Functional & Interval & \multicolumn{4}{c}{Sample size $n$} \\
\cmidrule(lr){3-6}
& & $100$ & $300$ & $500$ & $800$ \\
\midrule
$A_{1,1}$ & TS & 0.836 (1.287) & 0.872 (0.963) & 0.888 (0.811) & 0.902 (0.702) \\
          & RS & 0.842 & 0.876 & 0.892 & 0.906 \\
$A_{p,T}$ & TS & 0.820 (1.244) & 0.862 (0.934) & 0.880 (0.776) & 0.892 (0.658) \\
          & RS & 0.834 & 0.862 & 0.884 & 0.904 \\
$\max_{1\le j\le T} \sum_{i=1}^p |A_{ij}|$ & TS & 0.848 (1.206) & 0.878 (0.884) & 0.888 (0.731) & 0.902 (0.622) \\
          & RS & 0.850 & 0.870 & 0.886 & 0.896 \\
$\min_{1\le j\le T} \sum_{i=1}^p |A_{ij}|$ & TS & 0.826 (1.352) & 0.868 (1.021) & 0.884 (0.858) & 0.904 (0.726) \\
          & RS & 0.836 & 0.872 & 0.890 & 0.908 \\
$\max_{1\le j\le T} \|A_{\cdot,j}\|_2$ & TS & 0.832 (1.178) & 0.868 (0.946) & 0.880 (0.768) & 0.894 (0.671) \\
          & RS & 0.844 & 0.878 & 0.892 & 0.900 \\
$\min_{1\le j\le T} \|A_{\cdot,j}\|_2$ & TS & 0.854 (1.196) & 0.872 (0.902) & 0.890 (0.744) & 0.906 (0.638) \\
          & RS & 0.848 & 0.870 & 0.884 & 0.896 \\
$\sigma_1$ & TS & 0.838 (1.396) & 0.874 (1.034) & 0.892 (0.902) & 0.910 (0.718) \\
          & RS & 0.848 & 0.864 & 0.890 & 0.904 \\
$\sigma_{r}$ & TS & 0.824 (1.138) & 0.862 (0.902) & 0.880 (0.692) & 0.898 (0.548) \\
          & RS & 0.838 & 0.872 & 0.888 & 0.904 \\
$\sigma_{\min(p,T)}$ & TS & 0.852 (0.986) & 0.876 (0.846) & 0.894 (0.708) & 0.906 (0.564) \\
          & RS & 0.844 & 0.870 & 0.886 & 0.898 \\
\bottomrule
\end{tabular}
\end{table}

\begin{itemize}
    \item \textbf{Finite-sample calibration:} At the smallest sample size ($n=100$), empirical coverages fall slightly below the nominal $0.90$ target due to finite-sample estimation and thresholding bias, yet remain above $0.81$ across every functional and dimension setting.
    \item \textbf{Asymptotic convergence:} As $n$ increases from $100$ to $800$, empirical coverages converge steadily toward the $0.90$ nominal level across both two-sided and right-sided intervals. Simultaneously, average interval widths decrease monotonically.
    \item \textbf{Stability across functionals and dimensions:} The PB approximation performs uniformly well across smooth entrywise functionals, non-differentiable column norms, and singular values, including the boundary zero singular value $\sigma_{\min(p,T)}$.
\end{itemize}
Overall, these results corroborate our asymptotic theory and demonstrate that the proposed PB yields efficient inference in finite samples.

\section{Statistical Applications}
\label{sec:applications}

Building on the asymptotic Bootstrap theory developed above, we now formalize the three inferential procedures previewed in section~\ref{sec:intro4}. Specifically, we construct PB based tests and confidence regions for the rank of $A$ (section~\ref{sec:rank-testing}), component detectability via the design-adjusted spectral signal-to-noise ratio (section~\ref{sec:application-singular-values}), and coordinate-free singular subspaces under arbitrary spectral multiplicity (section~\ref{sec:application-singular-subspaces}).

\subsection{Rank Testing}
\label{sec:rank-testing}
Suppose we are interested to learn whether the coefficient matrix $A$ has rank $r_0$. We consider the hypotheses
\begin{equation}
H_{0,r_0}:\operatorname{rank}(A)=r_0
\qquad\text{versus}\qquad
H_{1,r_0}:\operatorname{rank}(A)>r_0.
\label{eq:rank-hypotheses}
\end{equation}
The exact-rank formulation is convenient for deriving the null distribution, since the null singular subspaces are then well defined. Extensions to sequential rank determination are discussed later. Under $H_{0,r_0}$, the singular values of $A$ satisfy
\(\mu_1>\cdots>\mu_s>0,
\;
\sum_{\ell=1}^s q_\ell=r_0.
\) The remaining singular values of $A$ are zero. Consequently, the singular values
\(\sigma_{r_0+1}(\widetilde A_n),\ldots,\sigma_m(\widetilde A_n)
\) are of order $n^{-1/2}$. The asymptotic
results established above show that, under $H_{0,r_0}$,
$\sqrt n\,\sigma_j(\widetilde A_n)$, $j=r_0+1,\ldots,m$, have
nondegenerate limiting behavior. This motivates the statistic
\begin{equation}
T_{n,r_0}
=
\sum_{j=r_0+1}^{m}
\bigl\{\sqrt n\,\sigma_j(\widetilde A_n)\bigr\}^2
=
n\sum_{j=r_0+1}^{m}\sigma_j^2(\widetilde A_n).
\label{eq:rank-statistic}
\end{equation}
The statistic aggregates the squared magnitudes of the estimated
singular values corresponding to the zero singular values under the
null hypothesis. The statistic $T_{n,r_0}$ is similar in spirit to what is being usually constructed for rank-constrained optimization problem due to Eckart-Young theorem (cf. \citet{bura2003rank,portier2014bootstrap}). Under a fixed alternative with
$\operatorname{rank}(A)>r_0$, consistency of $\widetilde A_n$ implies
that $\sigma_{r_0+1}(\widetilde A_n)$ converges to the positive
quantity $\sigma_{r_0+1}(A)$; hence $T_{n,r_0}$ diverges in
probability. Under the null, the stated singular-value limit yields
a finite, nondegenerate limiting distribution, which can be used to
calibrate the test. By the singular-value asymptotic result established in Theorem \ref{cor:svdlimit}, under $H_{0,r_0}$;
\[
\sqrt n
\begin{pmatrix}
\sigma_{r_0+1}(\widetilde A_n)\\
\vdots\\
\sigma_m(\widetilde A_n)
\end{pmatrix}
\xrightarrow{d}
\begin{pmatrix}
\sigma_1(U_0^\top U^*V_0)\\
\vdots\\
\sigma_{m-r_0}(U_0^\top U^*V_0)
\end{pmatrix}.
\]
Therefore, by the continuous mapping theorem we have,
\begin{equation}
T_{n,r_0}
\xrightarrow{d} 
T_{r_0},
\label{eq:rank-stat-limit}
\end{equation}
where $T_{r_0}
=
\sum_{j=1}^{m-r_0}
\sigma_j^2(U_0^\top U^*V_0)
=
\left\|U_0^\top U^*V_0\right\|_F^2.$ In general, the limiting distribution in \eqref{eq:rank-stat-limit} is non-trivial and infeasible for inference. Indeed, $U^*$ is the minimizer of the random convex criterion in Theorem~\ref{thm:asympdistnnuclearnorm}, and its distribution incorporates the nonsmooth nuclear-norm penalty. Thus, although the statistic in \eqref{eq:rank-statistic} has the same geometric interpretation as distance-based rank statistics considered in the classical literature, its limiting distribution is specific to the NNP estimator considered here. An alternative statistic is obtained by focusing only on the first
singular value beyond $r_0$:
\begin{equation}
M_{n,r_0}
=
\sqrt n\,\sigma_{r_0+1}(\widetilde A_n).
\label{eq:max-rank-statistic}
\end{equation}
This statistic is motivated by the fact that
$\sigma_{r_0+1}(A)$ is the first singular value that is zero under
$H_{0,r_0}$ and positive whenever $\operatorname{rank}(A)>r_0$.
Hence, $M_{n,r_0}$ provides a max-type measure of departure from the
null, whereas $T_{n,r_0}$ aggregates the evidence across the entire
null singular-value block. By the singular-value asymptotic result,
\begin{equation}
M_{n,r_0}
\xrightarrow{d}
\sigma_1(U_0^\top U^*V_0).
\label{eq:max-rank-stat-limit}
\end{equation}
Importantly, we use $T_{n,r_0}$ as the primary statistic. As
previously mentioned, the distribution in
\eqref{eq:rank-stat-limit} depends on the unknown distribution of
$U^*$ and is generally not available in a convenient closed form.
The Perturbation Bootstrap developed in Section~\ref{sec:defpbestimator}
provides a direct method for estimating this null distribution.
We first introduce a rank-$r_0$ Bootstrap center. Let
\begin{equation}
\widetilde A_{n,[r_0]}^{(\mathrm{thr})}
=
\sum_{j=1}^{r_0}
\sigma_j(\widetilde A_n)
\mathbbm 1\{
\sigma_j(\widetilde A_n)>a_n
\}
\widetilde u_j^{(n)}
\widetilde v_j^{(n)\top},
\label{eq:rank-r0-bootstrap-centre}
\end{equation}
where the sum is understood to be zero when $r_0=0$.
Thus,
$\operatorname{rank}(\widetilde A_{n,[r_0]}^{(\mathrm{thr})})
\leq r_0$.
In constructing the Bootstrap pseudo-response, we retain the
residuals from the unrestricted thresholded estimator
$\widetilde A_n^{(\mathrm{thr})}$. Specifically, writing
\(\widetilde E_n^{(\mathrm{thr})}
=
Y-X\widetilde A_n^{(\mathrm{thr})},
\) we define
\begin{equation}
Z_{n,[r_0]}^*
=
X\widetilde A_{n,[r_0]}^{(\mathrm{thr})}
+
\bar D_{G^*}\widetilde E_n^{(\mathrm{thr})},
\label{eq:rank-r0-bootstrap-response}
\end{equation}
where $\bar D_{G^*}$ is the perturbation multiplier matrix
defined in Section~\ref{sec:defpbestimator}.
Let $\widetilde A_{n,[r_0]}^*$ be the corresponding PB estimator,
that is,
\begin{equation}
\widetilde A_{n,[r_0]}^*
=
\arg\min_{B}
\left\{
\|Z_{n,[r_0]}^*-XB\|_F^2
+
\lambda_n^*\|B\|_*
\right\}.
\label{eq:rank-r0-bootstrap-estimator}
\end{equation}
We then define the bootstrap rank statistic by
\begin{equation}
T_{n,r_0}^*
=
n\sum_{j=r_0+1}^{m}
\sigma_j^2
\left(
\widetilde A_{n,[r_0]}^*
\right).
\label{eq:bootstrap-rank-statistic}
\end{equation}
Under $H_{0,r_0}$, Proposition~\ref{prop:rsc} implies that
\(\operatorname{rank}
\left(
\widetilde A_n^{(\mathrm{thr})}
\right)=r_0\) eventually almost surely. Consequently,
\(\widetilde A_{n,[r_0]}^{(\mathrm{thr})}
=
\widetilde A_n^{(\mathrm{thr})}
\) eventually almost surely. Thus, under the null hypothesis, the
pseudo-response in \eqref{eq:rank-r0-bootstrap-response}
eventually coincides almost surely with the pseudo-response
used in the original modified PB construction of
Section~\ref{sec:defpbestimator}. It follows from
Corollary~\ref{cor:boot-svdlimit} and the continuous mapping
theorem that
\begin{equation}
T_{n,r_0}^*
\xrightarrow{d_*}
T_{r_0}
=
\left\|U_0^\top U^*V_0\right\|_F^2
\qquad\text{conditionally almost surely}.
\label{eq:bootstrap-rank-limit}
\end{equation}
Therefore, the proposed PB consistently estimates the null
distribution of the rank statistic. For a fixed $\alpha\in(0,1)$, let
\(F_n^*(t):=\mathbf P_*(T_{n,r_0}^*\leq t),\;F_{r_0}(t):=\mathbf P(T_{r_0}\leq t).\) Define the corresponding Bootstrap and limiting quantiles by
\(q_{n,1-\alpha}^*
:=
\inf\{t:F_n^*(t)\geq 1-\alpha\},
\;
q_{1-\alpha}
:=
\inf\{t:F_{r_0}(t)\geq 1-\alpha\}.
\) We consider the test
\begin{equation}
\psi_{n,\alpha,r_0}
:=
\mathbbm 1
\left(
T_{n,r_0}>q_{n,1-\alpha}^*
\right).
\label{eq:rank-test}
\end{equation}
The following theorem establishes its asymptotic size and
consistency under the stated quantile regularity conditions.
\begin{theorem}
\label{thm:6.1}
Suppose the assumptions of Theorem~\ref{cor:svdlimit} hold.
Fix $\alpha\in(0,1)$ and suppose that $F_{r_0}$ is continuous at
$q_{1-\alpha}$ and satisfies
\(F_{r_0}(q_{1-\alpha}+\varepsilon)>1-\alpha
\) for every sufficiently small $\varepsilon>0$. Then the test
$\psi_{n,\alpha,r_0}$ satisfies
\begin{enumerate}[label=(\alph*)]
\item under $H_{0,r_0}$,
\(\lim_{n\to\infty}
\mathbf E_{H_{0,r_0}}(\psi_{n,\alpha,r_0})
=
\alpha;
\)
\item under $H_{1,r_0}$,
\(\lim_{n\to\infty}
\mathbf E_{H_{1,r_0}}(\psi_{n,\alpha,r_0})
=
1.
\)
\end{enumerate}
\end{theorem}
\begin{remark}
The continuity and local right-crossing conditions on
$F_{r_0}$ at $q_{1-\alpha}$ are standard regularity
conditions in non-smooth bootstrap inference for establishing
exact asymptotic size control; see, for example,
Theorem~3.2 of \citet{chenfang2019rank}. In particular, an
atom at the relevant quantile would imply
\[
F_{r_0}(q_{1-\alpha}-)
<
1-\alpha
\leq
F_{r_0}(q_{1-\alpha}),
\]
and hence $1-F_{r_0}(q_{1-\alpha}-)>\alpha$, so convergence
of the statistic and the bootstrap critical value alone
would not guarantee asymptotic size $\alpha$. The limiting distribution $F_{r_0}$ can have a point mass
at zero (cf. Lemma~\ref{lem:point-mass-inactive-block}), and does not rule out atoms at positive values either. Thus,
continuity on the entire support cannot be presumed, and
the stated conditions are imposed only at the quantile
corresponding to the chosen significance level.

This differs from the Lasso linear regression setting,
where Corollary~1(b) of \citet{chatterjee2011bootstrapping}
establishes continuity of the limiting distribution
whenever the active set is non-empty. Their argument relies
on the coordinate-wise separability of the $\ell_1$
penalty, which leaves active coefficients locally
unpenalized and introduces a continuous Gaussian component
into the norm of the full parameter vector. In contrast,
the nuclear norm is non-separable across the spectrum, and
$T_{r_0}$ depends on $U^*$ only through its projection onto
the orthogonal complements of the active singular subspaces.
Consequently, the active directions do not contribute to
the statistic, which can therefore have an atom at zero;
the possibility of further atoms is not excluded. The
continuity and local right-crossing conditions are thus
indispensable in
Theorem~\ref{thm:6.1}.
\end{remark}

\subsubsection{\bf Sequential Rank Determination}

When the true rank of $A$ is unknown rather than prespecified, the
exact-rank test above can be applied sequentially to estimate the
effective dimension of the regression. Specifically, we test the
sequence of hypotheses
\[
H_{0,r}:\operatorname{rank}(A)=r
\qquad\text{versus}\qquad
H_{1,r}:\operatorname{rank}(A)>r
\]
for $r=0,1,\ldots,g-1$, stopping at the first $r$ for which
$H_{0,r}$ is not rejected. The procedure rejects every
under-specified rank with probability tending to one and selects the
true rank with asymptotic probability at least $1-\alpha$.

Crucially, this sequential formulation avoids treating the
exact-rank test as a test of the composite null
$H_0:\operatorname{rank}(A)\leq r$. Because the limiting null
distribution depends on the singular subspaces associated with the
zero singular values under rank $r$, its geometry changes when
$\operatorname{rank}(A)<r$. Consequently, the exact-rank calibration
does not automatically guarantee uniform level-$\alpha$ control over
the composite null. Sequential testing sidesteps this issue by
invoking the exact-rank result solely at the true rank, extending
classical asymptotic and bootstrap rank-determination procedures in
reduced-rank regression (cf. \citet{bura2003rank,cambamendez2003tests})
to the NNP setting.

\begin{corollary}\label{cor:sequential-rank}

Suppose that the assumptions of Theorem~\ref{thm:6.1} hold for each
$r=0,\ldots,g-1$. For each $r$, let
\[
\psi_{n,\alpha,r}
=
\mathbbm 1
\left(
T_{n,r}>q_{n,1-\alpha,r}^*
\right)
\]
denote the test of
\(H_{0,r}:\operatorname{rank}(A)=r
\;\text{versus}\;
H_{1,r}:\operatorname{rank}(A)>r.
\) Define the sequential rank estimator by
\begin{equation}
\widehat r_n
=
\min\left\{
r\in\{0,\ldots,g-1\}:
\psi_{n,\alpha,r}=0
\right\},
\label{eq:sequential-rank-estimator}
\end{equation}
with the convention that $\widehat r_n=g$ if
$\psi_{n,\alpha,r}=1$ for every $r=0,\ldots,g-1$.
Suppose that the true rank of $A$ is
\(r^*:=\operatorname{rank}(A)\in\{0,\ldots,g\}.
\) Then
\begin{equation}
\liminf_{n\to\infty}
\mathbf P(\widehat r_n=r^*)\geq 1-\alpha.
\end{equation}
\end{corollary}
The proof is provided in Section \ref{sec:cor6.1}. Essentially, we
establish that
\begin{equation}
\mathbf P(\widehat r_n<r^*)\longrightarrow 0,
\qquad
\limsup_{n\to\infty}
\mathbf P(\widehat r_n>r^*)\leq\alpha.
\label{eq:sequential-underestimation}
\end{equation}
Consequently,
\(\limsup_{n\to\infty}
\mathbf P(\widehat r_n\neq r^*)\leq\alpha.
\) The result shows that the sequential procedure asymptotically rejects
every candidate rank smaller than the true rank and therefore
selects a rank no smaller than $r^*$ with probability tending to
one. If $r^*<g$, the probability of rejecting the true-rank
hypothesis is asymptotically at most $\alpha$. If $r^*=g$, all
tested ranks are under-specified, and the procedure selects $g$
with probability tending to one. Thus, the sequential procedure
selects the true rank with asymptotic probability at least
$1-\alpha$, without requiring a separate test of the composite
hypothesis $\operatorname{rank}(A)\leq r$.

\subsubsection{\bf Numerical Experiments: Rank Testing and Sequential Determination}
\label{sec:sim-rank-testing}

We examine the finite-sample performance of the null-imposed Perturbation Bootstrap (PB) rank test $\psi_{n,\alpha,r_0}$ in~\eqref{eq:rank-test} and the sequential rank estimator $\widehat{r}_n$ in~\eqref{eq:sequential-rank-estimator}, benchmarking both procedures against established reduced-rank inference and selection methods:
\begin{enumerate}[label=(\roman*)]
    \item \textbf{NNP-PB ($T_{n,r_0}$) and NNP-PB-Max ($M_{n,r_0}$):} The sum-of-squares statistic~\eqref{eq:rank-statistic} and leading tail singular-value statistic~\eqref{eq:max-rank-statistic}, calibrated via the null-imposed rank-$r_0$ PB estimator $\widetilde{A}_{n,[r_0]}^*$ in~\eqref{eq:rank-r0-bootstrap-estimator} using threshold $a_n = n^{-1/3}$ and i.i.d.\ exponential multipliers $G_i^* \stackrel{\mathrm{i.i.d.}}{\sim} \mathrm{Exp}(1)$ ($\mu_{G^*} = 1$). On each Monte Carlo sample, $\lambda_n$ is selected via 5-fold cross-validation (`1se` rule) and held fixed at $\lambda_n^* = \lambda_n$ across all $B = 500$ Bootstrap draws;
    \item \textbf{RRR-$\chi^2$:} The classical asymptotic $\chi^2_{(p-r_0)(T-r_0)}$ reduced-rank regression test applied to the adjusted OLS estimator (cf.~\citet{bura2003rank});
    \item \textbf{OLS-Boot:} Residual Bootstrap calibration of the unpenalized OLS tail singular-value sum $n\sum_{j=r_0+1}^m \sigma_j^2(\widehat{A}_{\mathrm{OLS}})$ (cf.~\citet{portier2014bootstrap});
    \item \textbf{Rsc and NNP-GCV:} For sequential rank estimation, the rank selection criterion (RSC) of \citet{bunea2011optimal} and nuclear-norm penalized regression tuned via generalized cross-validation (cf.~\citet{yuan2007dimension}).
\end{enumerate}
\begin{table}[H]
\centering
\caption{Empirical rejection rates (nominal $\alpha = 0.05$) for testing
$H_{0,2}: \operatorname{rank}(A) = 2$ under true rank $r^* = 2$
with $(\mu_1, \mu_2) = (2,1)$, averaged over $1{,}000$ replications
($B = 500$).}
\label{tab:rank-size}
\footnotesize
\setlength{\tabcolsep}{2.5pt}
\begin{tabular}{llcccccccc}
\toprule
& & \multicolumn{4}{c}{$(p,T) = (10,8)$}
& \multicolumn{4}{c}{$(p,T) = (20,15)$} \\
\cmidrule(lr){3-6} \cmidrule(lr){7-10}
DGP & $n$ & \textbf{NNP-PB} & \textbf{PB-Max}
& \textbf{RRR-$\chi^2$} & \textbf{OLS-Boot}
& \textbf{NNP-PB} & \textbf{PB-Max}
& \textbf{RRR-$\chi^2$} & \textbf{OLS-Boot} \\
\midrule
DGP~1 & 100 & 0.039 & 0.040 & 0.086 & 0.069 & 0.042 & 0.038 & 0.109 & 0.077 \\
      & 300 & 0.041 & 0.046 & 0.072 & 0.056 & 0.040 & 0.042 & 0.088 & 0.060 \\
      & 500 & 0.048 & 0.050 & 0.079 & 0.060 & 0.046 & 0.049 & 0.072 & 0.064 \\
      & 800 & 0.051 & 0.054 & 0.061 & 0.057 & 0.050 & 0.052 & 0.058 & 0.061 \\
\midrule
DGP~2 & 100 & 0.041 & 0.032 & 0.029 & 0.081 & 0.042 & 0.039 & 0.131 & 0.095 \\
      & 300 & 0.046 & 0.037 & 0.031 & 0.067 & 0.040 & 0.045 & 0.102 & 0.081 \\
      & 500 & 0.052 & 0.043 & 0.036 & 0.072 & 0.045 & 0.051 & 0.089 & 0.071 \\
      & 800 & 0.049 & 0.048 & 0.041 & 0.059 & 0.048 & 0.054 & 0.085 & 0.075 \\
\midrule
DGP~3 & 100 & 0.034 & 0.037 & 0.019 & 0.032 & 0.038 & 0.031 & 0.030 & 0.027 \\
      & 300 & 0.038 & 0.040 & 0.028 & 0.030 & 0.043 & 0.035 & 0.039 & 0.031 \\
      & 500 & 0.044 & 0.049 & 0.033 & 0.036 & 0.051 & 0.042 & 0.032 & 0.037 \\
      & 800 & 0.048 & 0.055 & 0.037 & 0.041 & 0.047 & 0.046 & 0.041 & 0.039 \\
\bottomrule
\end{tabular}
\end{table}

\begin{figure}[H]
  \centering
  \begin{minipage}[t]{0.485\textwidth}
    \centering
    \includegraphics[width=\textwidth]{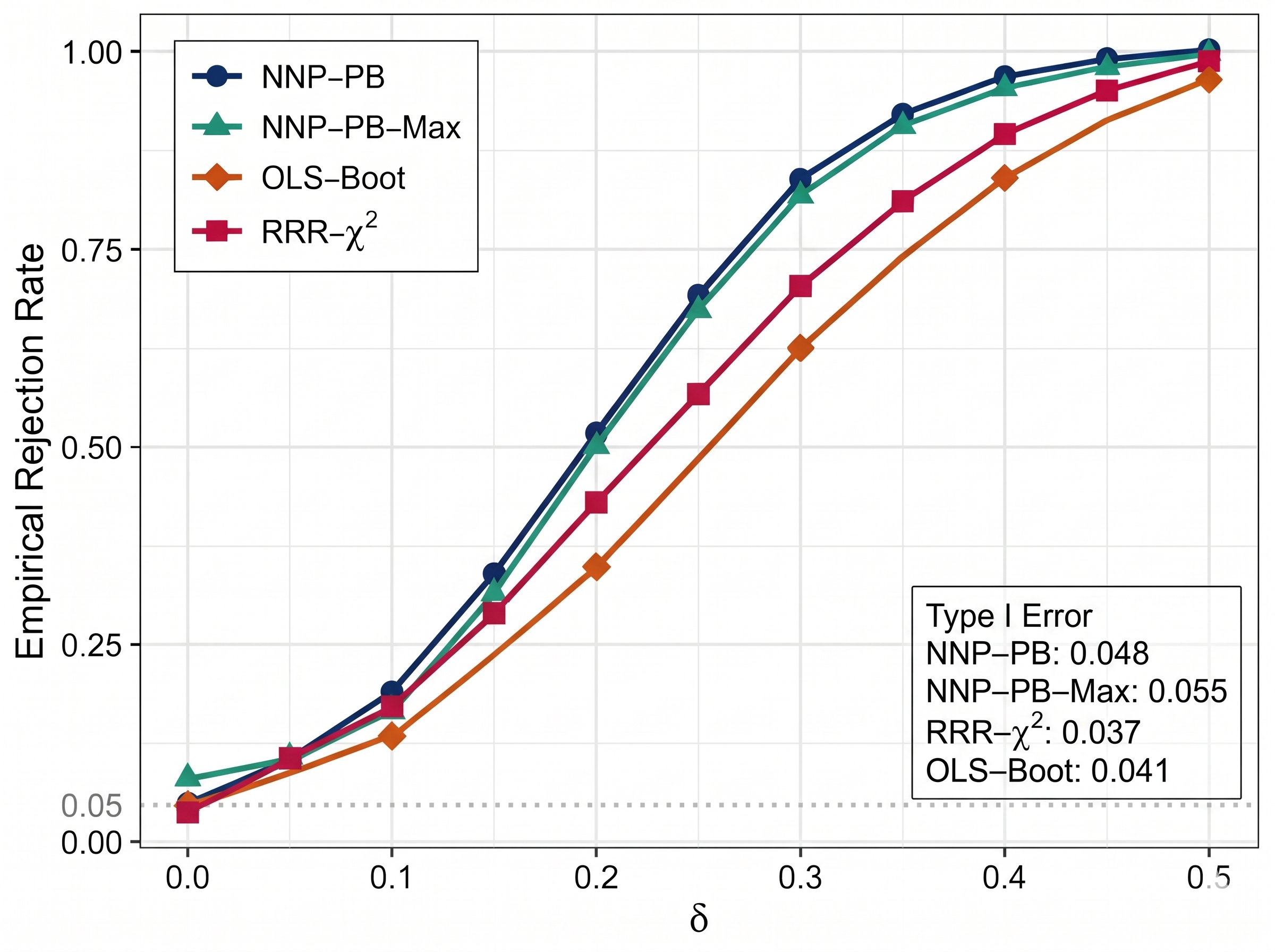}
    \caption{Rejection rates for $H_{0,2}: \operatorname{rank}(A)=2$ under $(\mu_1,\mu_2,\mu_3)=(2,1,\delta)$ across $\delta \in [0,0.5]$ under DGP~3 ($(p,T)=(10,8)$, $n=800$).}
    \label{fig:rank-power}
  \end{minipage}
\end{figure}

\paragraph{\bf Simulation Design.}
Observations are generated from $Y = XA + E$ with $(p,T) \in \{(10,8), (20,15)\}$ and sample sizes $n \in \{100, 300, 500, 800\}$. Rows of $X \in \mathbf{R}^{n \times p}$ are drawn independently from $\mathcal{N}_p(\bm{0}, \Sigma_X)$ with Toeplitz correlation $(\Sigma_X)_{ij} = \rho^{|i-j|}$, and $A = \sum_{\ell=1}^{r^*} \mu_\ell \bm{u}_\ell \bm{v}_\ell^\top$ is constructed from fixed orthonormal singular vectors. Three regimes are considered:
\begin{itemize}
    \item \emph{DGP~1 (Well-conditioned Gaussian):} $\rho = 0.30$ and $E_{ij} \stackrel{\mathrm{i.i.d.}}{\sim} \mathcal{N}(0,1)$;
    \item \emph{DGP~2 (Ill-conditioned design):} $\rho = 0.85$ and $E_{ij} \stackrel{\mathrm{i.i.d.}}{\sim} \mathcal{N}(0,1)$;
    \item \emph{DGP~3 (Heavy-tailed noise):} $\rho = 0.50$ and $E_{ij} \stackrel{\mathrm{i.i.d.}}{\sim} t_5 / \sqrt{5/3}$ (unit variance, kurtosis $6$).
\end{itemize}
All Monte Carlo averages are computed across $1{,}000$ independent replications using $B = 500$ Bootstrap resamples at nominal significance level $\alpha = 0.05$.

\paragraph{\bf Exact-Rank Size and Local Power (Theorem~\ref{thm:6.1}).}
To assess Type~I error control, we set $r^*=2$ with
$(\mu_1,\mu_2)=(2,1)$ and test
$H_{0,2}: \operatorname{rank}(A)=2$.
Table~\ref{tab:rank-size} reports empirical rejection frequencies
across sample sizes, dimensions, and DGPs~1--3.
Under the well-conditioned Gaussian design (DGP~1),
\textbf{NNP-PB} and \textbf{PB-Max} maintain rejection rates
close to the nominal $0.05$ level, with their accuracy improving
as $n$ increases. A similar pattern is observed under the
more challenging designs. In contrast, the conventional
procedures exhibit more pronounced deviations from the nominal
level: \textbf{RRR-$\chi^2$} tends to over-reject under DGP~1
and, particularly for $(p,T)=(20,15)$, under DGP~2, whereas
it is conservative under DGP~3 and for $(p,T)=(10,8)$ under
DGP~2. \textbf{OLS-Boot} also exhibits moderate size inflation
in several settings. Overall, the proposed procedures provide
more reliable size control across the considered designs,
with \textbf{NNP-PB} and \textbf{PB-Max} remaining close to
the nominal level even when collinearity or heavy-tailed
innovations are present.

\begin{table}[H]
\centering
\caption{Empirical probabilities
$(\mathbf{P}(\widehat{r}_n < 3),\,
\mathbf{P}(\widehat{r}_n = 3),\,
\mathbf{P}(\widehat{r}_n > 3))$
for sequential rank estimation under $r^* = 3$ with
$(\mu_1,\mu_2,\mu_3)=(2.5,1.2,0.45)$ and $(p,T)=(20,15)$,
averaged over $1{,}000$ replications.}
\label{tab:seq-rank}
\tiny
\setlength{\tabcolsep}{4.2pt}
\begin{tabular}{llcccccccccccc}
\toprule
& & \multicolumn{3}{c}{\textbf{Seq-NNP-PB}}
& \multicolumn{3}{c}{\textbf{Seq-RRR-$\chi^2$}}
& \multicolumn{3}{c}{\textbf{Rsc}}
& \multicolumn{3}{c}{\textbf{NNP-GCV}} \\
\cmidrule(lr){3-5} \cmidrule(lr){6-8}
\cmidrule(lr){9-11} \cmidrule(lr){12-14}
DGP & $n$ & $<3$ & $=3$ & $>3$
& $<3$ & $=3$ & $>3$
& $<3$ & $=3$ & $>3$
& $<3$ & $=3$ & $>3$ \\
\midrule
DGP~1 & 100
& 0.132 & 0.826 & 0.042
& 0.181 & 0.774 & 0.045
& 0.238 & 0.719 & 0.043
& 0.207 & 0.749 & 0.044 \\
& 300
& 0.021 & 0.932 & 0.047
& 0.057 & 0.897 & 0.046
& 0.083 & 0.872 & 0.045
& 0.069 & 0.885 & 0.046 \\
& 500
& 0.006 & 0.946 & 0.048
& 0.024 & 0.929 & 0.047
& 0.038 & 0.916 & 0.046
& 0.031 & 0.923 & 0.046 \\
& 800
& 0.001 & 0.952 & 0.047
& 0.009 & 0.943 & 0.048
& 0.016 & 0.937 & 0.047
& 0.012 & 0.939 & 0.049 \\
\midrule
DGP~2 & 100
& 0.174 & 0.781 & 0.045
& 0.219 & 0.738 & 0.043
& 0.263 & 0.694 & 0.043
& 0.241 & 0.715 & 0.044 \\
& 300
& 0.034 & 0.919 & 0.047
& 0.071 & 0.883 & 0.046
& 0.096 & 0.859 & 0.045
& 0.082 & 0.872 & 0.046 \\
& 500
& 0.009 & 0.943 & 0.048
& 0.029 & 0.925 & 0.046
& 0.044 & 0.910 & 0.046
& 0.036 & 0.918 & 0.046 \\
& 800
& 0.002 & 0.949 & 0.049
& 0.011 & 0.940 & 0.049
& 0.019 & 0.932 & 0.049
& 0.015 & 0.936 & 0.049 \\
\midrule
DGP~3 & 100
& 0.151 & 0.805 & 0.044
& 0.196 & 0.760 & 0.044
& 0.249 & 0.708 & 0.043
& 0.228 & 0.728 & 0.044 \\
& 300
& 0.026 & 0.927 & 0.047
& 0.064 & 0.890 & 0.046
& 0.089 & 0.866 & 0.045
& 0.076 & 0.878 & 0.046 \\
& 500
& 0.004 & 0.945 & 0.051
& 0.027 & 0.926 & 0.047
& 0.041 & 0.912 & 0.047
& 0.033 & 0.920 & 0.047 \\
& 800
& 0.003 & 0.946 & 0.051
& 0.013 & 0.936 & 0.051
& 0.021 & 0.928 & 0.051
& 0.017 & 0.932 & 0.051 \\
\bottomrule
\end{tabular}
\end{table}

To evaluate local power (Theorem~\ref{thm:6.1}(b)),
Figure~\ref{fig:rank-power} plots rejection rates for testing
$H_{0,2}: \operatorname{rank}(A)=2$ under
$(\mu_1,\mu_2,\mu_3)=(2,1,\delta)$, with
$\delta$ varying over $[0,0.5]$, under DGP~3 with
$(p,T)=(10,8)$ and $n=800$. At $\delta=0$, corresponding
to the rank-two null, \textbf{NNP-PB} and \textbf{PB-Max}
exhibit rejection rates close to the nominal level.
As $\delta$ increases, all four procedures gain power.
However, \textbf{NNP-PB} achieves the highest rejection
rates over most of the range, with \textbf{PB-Max} performing
closely behind. Both proposed procedures substantially
outperform \textbf{OLS-Boot}, while \textbf{RRR-$\chi^2$}
exhibits intermediate power. These findings demonstrate
the ability of the proposed procedures to detect a third
signal component as its strength increases, even under
the heavy-tailed design.

\paragraph{\bf Sequential Rank Determination (Corollary~\ref{cor:sequential-rank}).}
Finally, we set $r^* = 3$ with the choice
$(\mu_1,\mu_2,\mu_3) = (2.5,1.2,0.45)$ and apply
$\widehat{r}_n$ sequentially across $r \in \{0,1,2,3,4\}$
at level $\alpha = 0.05$. Table~\ref{tab:seq-rank} reports
the empirical probabilities of underestimation
($\widehat{r}_n < 3$), exact recovery ($\widehat{r}_n = 3$),
and overestimation ($\widehat{r}_n > 3$) for $(p,T)=(20,15)$.
For \textbf{Seq-NNP-PB}, the underestimation probability
decreases with $n$ across all three DGPs,
becoming negligible at $n=800$. Its exact-recovery probability
increases correspondingly, reaching approximately $0.95$,
while the overestimation probability remains close to the
nominal level $\alpha=0.05$. The \textbf{Seq-RRR-$\chi^2$}
procedure also exhibits decreasing underestimation as the
sample size increases, but its overestimation probabilities
are noticeably larger under DGPs~2--3, resulting in lower
exact-recovery probabilities than \textbf{Seq-NNP-PB}.
The non-inferential procedures, \textbf{Rsc} and
\textbf{NNP-GCV}, exhibit substantial underestimation at
smaller sample sizes, although this error decreases as $n$
increases. Their exact-recovery probabilities improve
considerably at larger sample sizes; however, their
overestimation probabilities remain nearly constant across
sample sizes and DGPs. Overall, \textbf{Seq-NNP-PB} provides
the most balanced performance, combining negligible
underestimation at larger sample sizes with overestimation
close to the nominal level.

\subsection{Inference on Component Strength Relative to the Noise Scale}
\label{sec:application-singular-values}

The non-zero singular values of $A$ quantify the strengths of the latent
signal components. Viewing the multivariate regression model
\eqref{eqn:chap4def} as a signal-plus-noise decomposition, it is useful
to compare the magnitude of each signal singular value with the marginal
standard deviation of the noise. Motivated by this comparison, we define
the finite-design spectral signal-to-noise ratio (SNR) of the $k$-th
component by (cf. \citet{mukherjee2015reduced})
\begin{equation}
\label{eq:snr-kn-def}
\mathrm{SNR}_{k,n}
:=
\frac{\sigma_k(C_n^{1/2}A)}{\sigma},
\qquad
\mathrm{SNR}_k
:=
\frac{\sigma_k(C^{1/2}A)}{\sigma},
\qquad
k=1,\ldots,\min(p,T),
\end{equation}
where $C_n=n^{-1}X^\top X$. Under Assumption~(C.3),
$\mathrm{SNR}_{k,n}\to\mathrm{SNR}_k$.
This dimensionless quantity measures the strength of the $k$-th
directional signal component relative to the marginal noise standard
deviation. Unlike Frobenius- or trace-based SNRs, it does not aggregate
signal energy across components. We emphasize that, in the present setting, the SNR is used as a
relative-strength measure, and the value one serves as a prespecified
benchmark against which the strength of an individual signal component
can be assessed. Accordingly, we consider the finite-design hypothesis
\begin{equation}
\label{eq:hypothesis-snr-kn}
H_{0,k,n}:
\mathrm{SNR}_{k,n}\leq 1
\qquad\text{versus}\qquad
H_{1,k,n}:
\mathrm{SNR}_{k,n}>1,
\end{equation}
or, more generally, the corresponding test with any prespecified
benchmark $\rho>0$ in place of one. Equivalently, the null and
alternative compare $\sigma_k(C_n^{1/2}A)$ with $\sigma$ (or with
$\rho\sigma$). We formulate the test in terms of the finite-design
parameter $\mathrm{SNR}_{k,n}$ so that the centering in the subsequent
asymptotic analysis is exact on the boundary
$\mathrm{SNR}_{k,n}=1$, without introducing an additional drift
associated with replacing $C_n$ by its limit $C$.

\paragraph{Joint Asymptotics for Signal and Noise Spectra.}

Because both the estimated signal singular values and the empirical
noise spectral norm are computed from the same sample, calibrating
\eqref{eq:hypothesis-snr-kn} requires their joint limiting distribution.
To govern the fluctuations of the sample noise covariance
$S_n:=n^{-1}E^\top E\in\mathbf R^{T\times T}$, we revise
Assumption~(C.1) as follows:
\begin{enumerate}[label=(C.\arabic*$^\dagger$)]
\item
The error entries $\{\varepsilon_{i,j}:i\geq1,\ j\geq1\}$ are i.i.d.\
with mean zero, variance $\sigma^2>0$, finite fourth moment
$\mathbf E(\varepsilon_{1,1}^4)=\kappa\sigma^4<\infty$
($\kappa\geq1$), and zero skewness,
\(\gamma_3:=
\frac{\mathbf E(\varepsilon_{1,1}^3)}{\sigma^3}=0.\)
\end{enumerate}
Let
\(\widetilde E=Y-X\widetilde A_n^{(\mathrm{thr})}
\) denote the residual matrix from the thresholded estimator in
\eqref{eq:hard-thr-estimator}. Observe that
\[
\frac1{\sqrt n}\sigma_1(\widetilde E)
=
\sqrt{\lambda_1(n^{-1}\widetilde E^\top\widetilde E)}.
\]
Let $\mathcal S\in\operatorname{Sym}(T)$ be a zero-mean Gaussian
symmetric matrix whose upper-triangular entries
$(\mathcal S_{j,k})_{1\leq j\leq k\leq T}$ have covariances
\[
\operatorname{Cov}(\mathcal S_{j,k},\mathcal S_{a,b})
=
\begin{cases}
\sigma^4(\kappa-1),&j=k=a=b,\\
\sigma^4,&j=a<k=b,\\
0,&\text{otherwise}.
\end{cases}
\]
\begin{remark}
\label{rem:c1-dagger}
The finite fourth-moment condition ensures the central limit theorem
for the entries of $\sqrt n(S_n-\sigma^2I_T)$, where
$S_n=n^{-1}E^\top E$, and hence for the fluctuations of
$n^{-1/2}\sigma_1(E)$. The zero-skewness condition
$\gamma_3=0$ eliminates the asymptotic cross-covariance between
$W_n=n^{-1/2}X^\top E$ and
$\sqrt n(S_n-\sigma^2I_T)$. Since their joint Gaussian limit has
zero cross-covariance, the limiting random elements $W$ and
$\mathcal S$ are independent.
\end{remark}

\begin{theorem}
\label{thm:joint-signal-noise-limit}
Suppose Assumptions~(C.1$^\dagger$), (C.2), and (C.3) hold, and
$n^{-1/2}\lambda_n\to\lambda_0\in[0,\infty)$ as $n\to\infty$.
Assume the non-zero singular values of $B=C^{1/2}A$ are distinct,
with $\operatorname{rank}(B)=\operatorname{rank}(A)=r$, and
\(\sigma_1(B)>\cdots>\sigma_r(B)>0,
\) with corresponding singular vector pairs
$(\bm a_j,\bm b_j)$, $j=1,\ldots,r$.
Let
\(U^*=\arg\min_{U\in\mathbb R^{p\times T}}H(U)
\) be as in Theorem~\ref{thm:asympdistnnuclearnorm}. Then
\begin{equation}
\label{eq:joint-signal-noise-limit}
\sqrt n
\begin{pmatrix}
\sigma_1(C_n^{1/2}\widetilde A_n)
-\sigma_1(C_n^{1/2}A)\\
\vdots\\
\sigma_r(C_n^{1/2}\widetilde A_n)
-\sigma_r(C_n^{1/2}A)\\
\displaystyle
\frac1{\sqrt n}\sigma_1(\widetilde E)-\sigma
\end{pmatrix}
\xrightarrow{d}
\begin{pmatrix}
\bm a_1^\top C^{1/2}U^*\bm b_1\\
\vdots\\
\bm a_r^\top C^{1/2}U^*\bm b_r\\
\displaystyle\frac1{2\sigma}\lambda_1(\mathcal S)
\end{pmatrix},
\end{equation}
where $\lambda_1(\mathcal S)$ is the largest eigenvalue of
$\mathcal S$, and $U^*$ is independent of $\mathcal S$.
\end{theorem}

The proof (see Section~\ref{sec:jsnl}) combines a joint
Lindeberg--Feller CLT for
$(W_n,\sqrt n(S_n-\sigma^2I_T))$, Hadamard directional
differentiability of simple singular values
(cf. Theorem~\ref{cor:svdlimit}), and the continuous mapping theorem.

\paragraph{Bootstrap Approximation of the Joint Limit.}

To construct a Bootstrap analogue of the joint limit, we use separate
Bootstrap mechanisms for the signal and noise components. The signal
component is generated using the modified PB procedure of
Theorem~\ref{thm:pb-fixed-centre}, whereas the noise component is
generated by resampling rows of a trace-standardised residual matrix. Specifically, let
\[
S_n^{(\mathrm{thr})}
:=
\frac1n\widetilde E^\top\widetilde E,
\qquad
\widehat\sigma_n^2
:=
\frac1T\operatorname{tr}(S_n^{(\mathrm{thr})})
=
\frac1{nT}\|\widetilde E\|_F^2,
\]
and define the trace-standardised residual matrix
\(\check E^{(\mathrm{thr})}
:=
\widetilde E
(S_n^{(\mathrm{thr})})^{-1/2}
\widehat\sigma_n
\in\mathbf R^{n\times T}.
\) Then
\(\frac1n
(\check E^{(\mathrm{thr})})^\top
\check E^{(\mathrm{thr})}
=
\widehat\sigma_n^2I_T.
\) Independently of the
data and the multipliers $\{G_i^*\}_{i=1}^n$, let
$I_1^*,\ldots,I_n^*$ be i.i.d.\ random variables satisfying
\(I_i^* \sim \operatorname{Unif}\{1,\ldots,n\},
\; i=1,\ldots,n,
\) and define the row-resampled noise matrix $\check E^*
:=
\begin{pmatrix}
\check E_{I_1^*}^{(\mathrm{thr})}\\
\vdots\\
\check E_{I_n^*}^{(\mathrm{thr})}
\end{pmatrix}
\in\mathbf R^{n\times T}.$
Thus, the noise Bootstrap is based on sampling the rows of
$\check E^{(\mathrm{thr})}$ with replacement. In particular, the
resampled noise covariance matrix
\[
S_n^*
:=
\frac1n(\check E^*)^\top\check E^*
=
\frac1n\sum_{i=1}^n
(\check E_{I_i^*}^{(\mathrm{thr})})^\top
\check E_{I_i^*}^{(\mathrm{thr})}
\]
satisfies
\(\mathbf E_*(S_n^*)=\widehat\sigma_n^2I_T.
\) The corresponding noise Bootstrap statistic is
\begin{equation}
\label{eq:noise-bootstrap-statistic}
Z_{n,\mathrm{noise}}^*
:=
\sqrt n\left\{
\frac1{\sqrt n}\sigma_1(\check E^*)
-\widehat\sigma_n
\right\}.
\end{equation}

The row-resampling scheme reproduces the centred fourth-moment
covariance governing fluctuations of the empirical noise covariance
matrix. Conditionally on the data, the resampled row outer products
are i.i.d.\ with mean $\widehat\sigma_n^2 I_T$. Under the stated
assumptions and the empirical fourth-moment and conditional
Lindeberg conditions established in Section~\ref{sec:pbjsnl},
\[
\sqrt n\operatorname{vec}(S_n^*-\widehat\sigma_n^2I_T)
\xrightarrow{d^*}\operatorname{vec}(\mathcal S)
\quad\text{a.s. }[\mathbf P].
\]
Since the directional derivative of $\lambda_1$ at $\sigma^2I_T$
is $H\mapsto\lambda_1(H)$, the directional delta method for the
square-root map yields
\[
\sqrt n\left\{
\frac{\sigma_1(\check E^*)}{\sqrt n}
-\widehat\sigma_n
\right\}
\xrightarrow{d^*}
\frac{1}{2\sigma}\lambda_1(\mathcal S)
\quad\text{a.s. }[\mathbf P].
\]
\begin{theorem}
\label{thm:pb-joint-signal-noise-limit}
Suppose the conditions of Theorems~\ref{thm:joint-signal-noise-limit}
and~\ref{thm:pb-fixed-centre}, and Corollary~\ref{cor:boot-svdlimit},
hold. Then, conditionally on the data,
\begin{equation}
\label{eq:pb-joint-signal-noise-limit}
\sqrt n
\begin{pmatrix}
\sigma_1(C_n^{1/2}\widetilde A_n^{*(\mathrm{mod})})
-\sigma_1(C_n^{1/2}\widetilde A_n^{(\mathrm{thr})})\\
\vdots\\
\sigma_r(C_n^{1/2}\widetilde A_n^{*(\mathrm{mod})})
-\sigma_r(C_n^{1/2}\widetilde A_n^{(\mathrm{thr})})\\
\displaystyle
\frac1{\sqrt n}\sigma_1(\check E^*)-\widehat\sigma_n
\end{pmatrix}
\xrightarrow{d^*}
\begin{pmatrix}
\bm a_1^\top C^{1/2}U^*\bm b_1\\
\vdots\\
\bm a_r^\top C^{1/2}U^*\bm b_r\\
\displaystyle\frac1{2\sigma}\lambda_1(\mathcal S)
\end{pmatrix}
\quad\text{a.s. }[\mathbf P],
\end{equation}
where $U^*$ and $\mathcal S$ are independent and distributed as
in Theorem~\ref{thm:joint-signal-noise-limit}.
\end{theorem}

The proof is given in Section~\ref{sec:pbjsnl}. The construction in
Theorem~\ref{thm:pb-joint-signal-noise-limit} has two important
features:
\begin{enumerate}[label=(\alph*), leftmargin=*]
    \item The signal and noise components are generated using
    separate, conditionally independent Bootstrap mechanisms.
    The modified PB procedure based on the multipliers
    $\{G_i^*\}_{i=1}^n$ reproduces the limiting distribution of
    the signal estimator. The noise component is instead generated
    by resampling the rows of the trace-standardised residual matrix.

    \item Trace-standardisation enforces
    \( \frac1n(\check E^{(\mathrm{thr})})^\top
    \check E^{(\mathrm{thr})}
    \equiv\widehat\sigma_n^2I_T.
    \) Thus, conditionally on the data, the resampled noise covariance
    is centred at a scalar multiple of the identity. This preserves
    the spectral degeneracy responsible for the non-linear
    largest-eigenvalue limit $\lambda_1(\mathcal S)$. Moreover,
    since
    \[
    \Gamma_n:=
    \widehat\sigma_n(S_n^{(\mathrm{thr})})^{-1/2}
    \xrightarrow{\mathrm{a.s.}}I_T,
    \]
    trace-standardisation does not alter the limiting covariance
    of the signal score.
\end{enumerate}

\paragraph{Bootstrap-calibrated Component-Strength Test.}

To assess whether the strength of the $k$-th signal component exceeds
the prespecified noise-scale benchmark, define the empirical spectral
SNR and the corresponding empirical spectral gap by
\begin{equation}
\label{eq:sample-snr-statistic}
\widehat{\mathrm{SNR}}_{k,n}
:=
\frac{\sigma_k(C_n^{1/2}\widetilde A_n)}
{n^{-1/2}\sigma_1(\widetilde E)},
\qquad
\widehat\Delta_{k,n}
:=
\sigma_k(C_n^{1/2}\widetilde A_n)
-\frac1{\sqrt n}\sigma_1(\widetilde E).
\end{equation}
Since
$n^{-1/2}\sigma_1(\widetilde E)\xrightarrow{p}\sigma$,
on the boundary $\mathrm{SNR}_{k,n}=1$ we have
$\sqrt n\,\widehat\Delta_{k,n}=O_p(1)$ and
\[
\sqrt n(\widehat{\mathrm{SNR}}_{k,n}-1)
=
\frac{\sqrt n\,\widehat\Delta_{k,n}}
{n^{-1/2}\sigma_1(\widetilde E)}
=
\frac1{\sigma}\sqrt n\,\widehat\Delta_{k,n}
+o_p(1).
\]
Thus, the empirical SNR and the empirical spectral gap have
equivalent first-order asymptotic behaviour, up to the scale factor
$\sigma^{-1}$. For Bootstrap calibration, define
\begin{equation}
\label{eq:pb-snr-root1}
\widehat{\mathrm{SNR}}_{k,n}^*
:=
\frac{
\sigma_k(C_n^{1/2}\widetilde A_n^{*(\mathrm{mod})})
}{
n^{-1/2}\sigma_1(\check E^*)
},
\qquad
\widehat{\mathrm{SNR}}_{k,n}^{(\mathrm{thr})}
:=
\frac{
\sigma_k(C_n^{1/2}\widetilde A_n^{(\mathrm{thr})})
}{
\widehat\sigma_n
},
\end{equation}
and the Bootstrap pivot
\begin{equation}
\label{eq:pb-snr-pivot}
\mathcal Z_{n,k}^*
:=
\sqrt n\left(
\widehat{\mathrm{SNR}}_{k,n}^*
-
\widehat{\mathrm{SNR}}_{k,n}^{(\mathrm{thr})}
\right).
\end{equation}
For a nominal level $\alpha\in(0,1)$, let
\(q_{n,1-\alpha}^{*(k)}
:=
\inf\left\{
t\in\mathbf R:
\mathbf P_*(\mathcal Z_{n,k}^*\leq t)
\geq1-\alpha
\right\}
\) denote the conditional $(1-\alpha)$-quantile of
$\mathcal Z_{n,k}^*$. We reject the null hypothesis in
\eqref{eq:hypothesis-snr-kn} whenever
\begin{equation}
\label{eq:rejection-rule}
\phi_{n,k}
:=
\mathbbm 1\left\{
\sqrt n(\widehat{\mathrm{SNR}}_{k,n}-1)
>
q_{n,1-\alpha}^{*(k)}
\right\}.
\end{equation}

\begin{theorem}
\label{thm:snr-test-validity}
Suppose the conditions of Theorems~\ref{thm:joint-signal-noise-limit}
and~\ref{thm:pb-joint-signal-noise-limit} hold. For a fixed component
$k\in\{1,\ldots,r\}$, consider testing
\eqref{eq:hypothesis-snr-kn} using the test
$\phi_{n,k}$ in \eqref{eq:rejection-rule}. Let
\[
\mathcal L_k
:=
\frac1{\sigma}
\left(
\bm a_k^\top C^{1/2}U^*\bm b_k
-\frac1{2\sigma}\lambda_1(\mathcal S)
\right).
\]
Then the following conclusions hold:
\begin{enumerate}[label=(\roman*)]
    \item \emph{Asymptotic size on the benchmark boundary:}
    If $\mathrm{SNR}_{k,n}=1$, then
    \[
    \sqrt n(\widehat{\mathrm{SNR}}_{k,n}-1)
    \xrightarrow{d}\mathcal L_k,
    \qquad
    \mathcal Z_{n,k}^*
    \xrightarrow{d^*}\mathcal L_k
    \quad\text{a.s. }[\mathbf P].
    \]
    Consequently,
    \[
    \lim_{n\to\infty}
    \mathbf P_{H_{0,k,n}^{\mathrm{boundary}}}
    (\phi_{n,k}=1)=\alpha.
    \]

    \item \emph{Conservativeness below the benchmark:}
    If
    $\limsup_{n\to\infty}\mathrm{SNR}_{k,n}<1$, then
    \[
    \lim_{n\to\infty}
    \mathbf P_{H_{0,k,n}^{\mathrm{interior}}}
    (\phi_{n,k}=1)=0.
    \]

    \item \emph{Consistency above the benchmark:}
    If
    $\liminf_{n\to\infty}\mathrm{SNR}_{k,n}>1$, then
    \[
    \lim_{n\to\infty}
    \mathbf P_{H_{1,k,n}}(\phi_{n,k}=1)=1.
    \]
\end{enumerate}
\end{theorem}

\begin{remark}
\label{rem:snr-test-interpretation}
The proof is given in Section~\ref{sec:snr-test-validity}. We first note that
the distribution function of $\mathcal L_k$ is continuous and
strictly increasing. Indeed, write
\[
A_k:=\bm a_k^\top C^{1/2}U^*\bm b_k,
\qquad
B:=\lambda_1(\mathcal S),
\]
so that $\mathcal L_k=A_k/\sigma-B/(2\sigma^2)$.
By the joint-limit theorem, $A_k$ and $B$ are independent.
For $T>1$, under the nondegeneracy of the Gaussian off-diagonal
coordinates of $\mathcal S$, the distribution of $B$ is
absolutely continuous with support $[0,\infty)$. Moreover,
the subgradient invariance identity of Lemma~\ref{lem:subgrad-invariance}, together
with the proximal resolvent identity, implies
\[
D_{\widetilde D_k}A_k(K)
=\|\widetilde D_k\|_F^2>0
\quad\text{a.e.},\qquad
\widetilde D_k=C^{-1/2}\bm a_k\bm b_k^\top,
\]
and hence $\operatorname{supp}(A_k)=\mathbf R$.
Consequently, conditioning on $A_k$ and using the continuity
and strict increase of the distribution function of $B$ on
$(0,\infty)$ shows that the distribution function of
$\mathcal L_k$ is continuous and strictly increasing on
$\mathbf R$. This also ensures convergence of the conditional
bootstrap quantiles to the corresponding quantiles of
$\mathcal L_k$, yielding asymptotic size $\alpha$ on the
boundary. The test assesses whether the $k$-th signal singular value
exceeds the prespecified noise-scale benchmark $\sigma$. Here, every fixed
strictly positive signal singular value is consistently
estimable. The boundary result establishes pointwise asymptotic
size, rather than uniform size control over the entire composite
null.
\end{remark}
\subsubsection{\bf Empirical Illustration: Spectral Component Strength in White Wine Calibration}
\label{sec:app-snr-wine}

To illustrate the finite-sample implementation of Theorem~\ref{thm:snr-test-validity} on cross-sectional data with a large sample size, we apply the Bootstrap spectral SNR test $\phi_{n,k}$ in~\eqref{eq:rejection-rule} to the white wine subset of the Wine Quality dataset of \citet{cortez2009modeling}.\footnote{Publicly available at the UCI Machine Learning Repository \url{https://archive.ics.uci.edu/dataset/186/wine+quality}}. The white wine dataset comprises $n = 4{,}898$ observations with $11$ continuous physicochemical laboratory measurements and an integer sensory quality rating, with no missing values. Excluding the discrete sensory score so that all variables are strictly continuous, we retain all $n = 4{,}898$ records to preserve the empirical distribution of physicochemical profiles and formulate a multivariate regression system~\eqref{eqn:chap4def} with fixed dimensions $(p,T) = (7,4)$. Specifically, we treat $p = 7$ core composition measurements: fixed acidity, volatile acidity, citric acid, residual sugar, chlorides, free sulfur dioxide, and sulphates, as predictors $X \in \mathbf{R}^{4898 \times 7}$, and the remaining $T = 4$ continuous measurements: density, alcohol, total sulfur dioxide, and $\mathrm{pH}$, as responses $Y \in \mathbf{R}^{4898 \times 4}$. We standardize all predictor and response columns to zero mean and unit variance.

The selected response variables represent complementary aspects of wine composition, including fermentation-related properties (alcohol and density), sulfur dioxide concentration, and acid-base balance. Their joint dependence on the seven composition-related predictors provides a natural setting for investigating the strength of successive regression signal components. The componentwise hypotheses
\[
H_{0,k,n}: \mathrm{SNR}_{k,n} \le 1
\qquad\text{versus}\qquad
H_{1,k,n}: \mathrm{SNR}_{k,n} > 1,
\qquad k = 1, 2, 3, 4,
\]
are used to assess which of these components exceed the prescribed noise benchmark.

\paragraph{Estimation, Bootstrap Calibration, and $p$-Value Computation.}
We compute the nuclear-norm penalized estimator $\widetilde{A}_n$ via 5-fold cross-validation (selecting $\lambda_n = 11.404$ under the minimum cross-validation error rule) using the \texttt{R} package \texttt{NNPreg} and construct the thresholded estimator $\widetilde{A}_n^{(\mathrm{thr})}$ with threshold $a_n = n^{-1/3} \approx 0.059$. In accordance with Theorem~\ref{thm:pb-joint-signal-noise-limit}, we generate $B = 2{,}000$ Bootstrap replicates $\{\mathcal{Z}_{n,k}^{*(b)}\}_{b=1}^B$ combining modified Perturbation Bootstrap signal draws $\widetilde{A}_n^{*(\mathrm{mod})}$ (with $G_i^* \stackrel{\mathrm{i.i.d.}}{\sim} \mathrm{Exp}(1)$) with independent uniform row-resampling ($I_i^* \stackrel{\mathrm{i.i.d.}}{\sim} \operatorname{Unif}\{1,\ldots,n\}$) of the trace-standardized residual matrix $\check{E}^{(\mathrm{thr})} = \widetilde{E}(S_n^{(\mathrm{thr})})^{-1/2}\widehat{\sigma}_n$. Letting $T_{n,k}^{\mathrm{obs}} := \sqrt{n}(\widehat{\mathrm{SNR}}_{k,n} - 1)$ denote the observed test statistic, the upper-tail Bootstrap $p$-value is computed via the add-one estimator
\[
p_{k,\mathrm{PB}} := \frac{1 + \sum_{b=1}^{B} \mathbbm{1}\!\left\{\mathcal{Z}_{n,k}^{*(b)} \ge T_{n,k}^{\mathrm{obs}}\right\}}{B + 1}.
\]
For reference, we also report an uncentered, unnormalized
Gaussian heuristic baseline (\textbf{OLS-Heur}). Specifically,
letting
\[
\widehat{A}_{\mathrm{OLS}} = (X^\top X)^{-1} X^\top Y,
\qquad
\widehat{E}_{\mathrm{OLS}} = Y - X\widehat{A}_{\mathrm{OLS}},
\]
we define
\(\widehat{\mathrm{SNR}}_{k,n}^{\mathrm{OLS}}
:=
\frac{\sigma_k(C_n^{1/2}\widehat{A}_{\mathrm{OLS}})}
{n^{-1/2}\sigma_1(\widehat{E}_{\mathrm{OLS}})}
\) and compare the unscaled plug-in statistic
\(T_{n,k}^{\mathrm{OLS}}
:=
\sqrt{n}\bigl(\widehat{\mathrm{SNR}}_{k,n}^{\mathrm{OLS}}-1\bigr)
\) directly against the standard-normal upper-tail heuristic
\(p_{k,\mathrm{OLS}} := 1-\Phi(T_{n,k}^{\mathrm{OLS}}),
\) where $\Phi(\cdot)$ denotes the standard normal cumulative
distribution function. Since this statistic does not account
for the extreme-eigenvalue centering shift
$-\mathbf{E}[\lambda_1(\mathcal{S})]/(2\sigma^2)$ or the
asymptotic variance normalization, the resulting values
$p_{k,\mathrm{OLS}}$ are reported solely as a naive heuristic
baseline, not as calibrated inferential $p$-values.
\begin{table}[H]
\centering
\caption{Component-strength inference for $H_{0,k,n}: \mathrm{SNR}_{k,n} \le 1$
($k = 1, 2, 3, 4$) on the white Wine Quality dataset
($n = 4{,}898$, $p = 7$, $T = 4$) using $B = 2{,}000$ Bootstrap draws
at nominal level $\alpha = 0.05$.}
\label{tab:wine-snr}
\small
\setlength{\tabcolsep}{3pt}
\renewcommand{\arraystretch}{1.15}
\resizebox{\textwidth}{!}{%
\begin{tabular}{cccccccc}
\toprule
Component
& $\sigma_k(C_n^{1/2}\widetilde{A}_n)$
& $\widehat{\mathrm{SNR}}_{k,n}$
& $\sqrt{n}(\widehat{\mathrm{SNR}}_{k,n}-1)$
& $q_{0.95}^{*(k)}$
& \shortstack{$p$-value\\(\textbf{NNP-PB})}
& \shortstack{Decision\\($\alpha=0.05$)}
& \shortstack{Heuristic\\(\textbf{OLS-Heur})} \\
\midrule
$k = 1$ & 1.190 & 1.196 & $13.688$  & $0.235$ & $0.0005$ & Reject $H_{0,1,n}$ & $<0.0001$ \\
$k = 2$ & 0.501 & 0.503 & $-34.762$ & $0.874$ & $1.0000$ & Retain $H_{0,2,n}$ & $1.0000$ \\
$k = 3$ & 0.350 & 0.352 & $-45.351$ & $1.239$ & $1.0000$ & Retain $H_{0,3,n}$ & $1.0000$ \\
$k = 4$ & 0.211 & 0.212 & $-55.167$ & $1.541$ & $1.0000$ & Retain $H_{0,4,n}$ & $1.0000$ \\
\bottomrule
\end{tabular}%
}
\end{table}

\paragraph{Empirical Findings.}
Table~\ref{tab:wine-snr} summarizes the estimated design-adjusted singular values, empirical spectral SNRs, scaled test statistics, Bootstrap $95\%$ critical values $q_{0.95}^{*(k)}$, and one-sided $p$-values across all four spectral components. The results provide clear evidence of a single leading regression component exceeding the prescribed noise benchmark: for $k = 1$, the design-adjusted singular value $\sigma_1(C_n^{1/2}\widetilde{A}_n) = 1.190$ exceeds the ambient residual spectral norm ($n^{-1/2}\sigma_1(\widetilde{E}) = 0.995$), yielding $\widehat{\mathrm{SNR}}_{1,n} = 1.196$ and a scaled test statistic of $13.688$ that surpasses the Bootstrap $95\%$ critical value $q_{0.95}^{*(1)} = 0.235$ with zero Bootstrap exceedances ($p_{1,\mathrm{PB}} = 1/2001 \approx 0.0005$), resulting in rejection of $H_{0,1,n}$ in accordance with Theorem~\ref{thm:snr-test-validity}(i). By contrast, the remaining three components ($k = 2, 3, 4$) exhibit empirical spectral SNRs well below unity ($\widehat{\mathrm{SNR}}_{k,n} \in \{0.503, 0.352, 0.212\}$), producing large negative statistics ($-34.762$, $-45.351$, and $-55.167$) well below their Bootstrap critical values ($0.874$, $1.239$, and $1.541$) and retaining $H_{0,k,n}$ ($p_{k,\mathrm{PB}} = 1.0000$) in agreement with Theorem~\ref{thm:snr-test-validity}(ii).

\subsection{Inference on Singular Subspaces}
\label{sec:application-singular-subspaces}

In many applications of reduced-rank regression, matrix denoising, and factor analysis, scientific interest centers on the singular subspaces of $A = \sum_{\ell=1}^s \mu_\ell U_\ell V_\ell^\top$ rather than individual singular vectors (cf. \citet{onatski2012asymptotics,bao2021singular}). When a singular value $\mu_\ell$ has multiplicity $q_\ell > 1$, the columns of $U_\ell \in \mathbf{R}^{p \times q_\ell}$ and $V_\ell \in \mathbf{R}^{T \times q_\ell}$ are identifiable only up to simultaneous orthogonal rotations $(U_\ell, V_\ell) \mapsto (U_\ell O, V_\ell O)$ for $O \in \mathcal{O}(q_\ell)$, whereas the subspaces $\operatorname{span}(U_\ell) \subset \mathbf{R}^p$ and $\operatorname{span}(V_\ell) \subset \mathbf{R}^T$ remain uniquely defined. Representing these subspaces via their basis-invariant orthogonal projectors,
\[
P_\ell^U := U_\ell U_\ell^\top \in \operatorname{Gr}(q_\ell,p)
\qquad\text{and}\qquad
P_\ell^V := V_\ell V_\ell^\top \in \operatorname{Gr}(q_\ell,T),
\]
allows uncertainty quantification directly on the Grassmannian manifold. Specifically, for any two $q_\ell$-dimensional subspaces with orthogonal projectors $P$ and $Q$, their Frobenius distance relates to their canonical principal angles $\theta_1,\dots,\theta_{q_\ell} \in [0,\pi/2]$ via $\|P - Q\|_{\mathrm{F}}^2 = 2\sum_{j=1}^{q_\ell}\sin^2(\theta_j)$.\\

Using the projector asymptotics in Theorems~\ref{thm:singularsubspace} and~\ref{thm:singularsubspace_bootstrap}, we develop basis-invariant PB procedures for two fundamental inferential problems: exact subspace alignment (with accompanying Grassmannian confidence regions) and subspace confinement, which is valid for arbitrary known multiplicity $q_\ell \ge 1$. For brevity, we state the procedures for the left singular subspace $\operatorname{span}(U_\ell)$; the right-subspace analogues follow identically by replacing $P_\ell^U$ with $P_\ell^V$.

\subsubsection{\bf Subspace Alignment and Grassmannian Confidence Regions}

Given a prespecified deterministic $q_\ell$-dimensional target subspace $\mathcal{U}_\dagger \subset \mathbf{R}^p$ with orthogonal projector $P_\dagger^U$ (for example, an established regulatory pathway in genomics), we test whether the $\ell$-th latent predictor subspace coincides with $\mathcal{U}_\dagger$:
\begin{equation}
\label{eq:hypothesis-alignment}
H_{0,\ell}^U:\operatorname{span}(U_\ell)=\mathcal{U}_\dagger
\qquad\text{versus}\qquad
H_{1,\ell}^U:\operatorname{span}(U_\ell)\ne\mathcal{U}_\dagger.
\end{equation}
Let $\widetilde{P}_{\ell,n}^U$ denote the estimated left singular-subspace projector, and let $\theta_{1,n},\dots,\theta_{q_\ell,n}$ be the principal angles between $\operatorname{span}(\widetilde{P}_{\ell,n}^U)$ and $\mathcal{U}_\dagger$. Because two subspaces of equal dimension $q_\ell$ coincide if and only if their orthogonal projectors coincide ($\operatorname{span}(U_\ell) = \mathcal{U}_\dagger \iff P_\ell^U = P_\dagger^U$), measuring the discrepancy via $\|\widetilde{P}_{\ell,n}^U - P_\dagger^U\|_{\mathrm{F}}^2$ eliminates arbitrary basis choices. Scaling by $n$ yields a non-degenerate weak limit under $H_{0,\ell}^U$, so we define the test statistic and its centered PB counterpart by
\begin{equation}
\label{eq:pb-subspace-stat}
T_{n,\ell}^U := n\big\|\widetilde{P}_{\ell,n}^U - P_\dagger^U\big\|_{\mathrm{F}}^2 = 2n\sum_{j=1}^{q_\ell}\sin^2(\theta_{j,n})
\quad\text{and}\quad
T_{n,\ell}^{U,*} := n\big\|\widetilde{P}_{\ell,n}^{U,*} - \widetilde{P}_{\ell,n}^{U,(\mathrm{thr})}\big\|_{\mathrm{F}}^2.
\end{equation}
Under $H_{0,\ell}^U$, $P_\ell^U = P_\dagger^U$, so Theorem~\ref{thm:singularsubspace} and the continuous mapping theorem yield
\[
T_{n,\ell}^U = \big\|\sqrt{n}(\widetilde{P}_{\ell,n}^U - P_\ell^U)\big\|_{\mathrm{F}}^2 \xrightarrow{d} \mathcal{W}_\ell^U := \big\|DP_\ell^U(A)[U^*]\big\|_{\mathrm{F}}^2,
\]
where $DP_\ell^U(A)[\cdot]$ is the Hadamard derivative of the eigenprojector. Because $\mathcal{W}_\ell^U$ depends non-linearly on $U^*$ and the spectral gaps $\{\mu_\ell^2 - \mu_k^2\}_{k \ne \ell}$, we calibrate critical values via the conditional $(1-\alpha)$-quantile $c_{n,\ell,1-\alpha}^{*(U)} := \inf\{t \in \mathbf{R} : \mathbf{P}_*(T_{n,\ell}^{U,*} \le t) \ge 1-\alpha\}$ and reject $H_{0,\ell}^U$ when
\begin{equation}
\label{eq:rejection-rule-subspace}
\psi_{n,\ell}^U := \mathbf{1}\!\left\{ T_{n,\ell}^U > c_{n,\ell,1-\alpha}^{*(U)} \right\} = 1.
\end{equation}

\begin{proposition}\label{prop:subspace-test-validity}
Suppose the assumptions of Theorems~\ref{thm:singularsubspace} and~\ref{thm:singularsubspace_bootstrap} hold with $r = \sum_{\ell=1}^s q_\ell < \min(p,T)$, and let $\psi_{n,\ell}^U$ be given by~\eqref{eq:rejection-rule-subspace}.
\begin{enumerate}[label=(\roman*)]
    \item Under $H_{0,\ell}^U: \operatorname{span}(U_\ell) = \mathcal{U}_\dagger$, the limit $\mathcal{W}_\ell^U$ is absolutely continuous on $[0,\infty)$ with $\mathbf{P}(\mathcal{W}_\ell^U = 0) = 0$ and strictly increasing distribution function on $(0,\infty)$. Consequently, for any $\alpha \in (0,1)$,
    \[
    \lim_{n\to\infty}\mathbf{P}_{H_{0,\ell}^U}\!\left(\psi_{n,\ell}^U = 1\right) = \alpha.
    \]
    \item Under any fixed alternative $\operatorname{span}(U_\ell) \ne \mathcal{U}_\dagger$,
    \[
    \lim_{n\to\infty}\mathbf{P}_{H_{1,\ell}^U}\!\left(\psi_{n,\ell}^U = 1\right) = 1.
    \]
\end{enumerate}
\end{proposition}
\begin{remark}\label{rem:grassmann-confidence}
The proof is presented in section \ref{sec:subspace-test-validity}. Inverting the test~\eqref{eq:rejection-rule-subspace} across candidate subspaces $\mathcal{U} \in \operatorname{Gr}(q_\ell,p)$ with orthogonal projector $P_{\mathcal{U}}$ yields a nominal $(1-\alpha)$ confidence region on the Grassmannian:
\[
\mathcal{C}_{n,\ell}^U(1-\alpha) := \left\{ \mathcal{U} \in \operatorname{Gr}(q_\ell,p) : 2n\sum_{j=1}^{q_\ell}\sin^2\!\big(\theta_j(\operatorname{span}(\widetilde{P}_{\ell,n}^U),\mathcal{U})\big) \le c_{n,\ell,1-\alpha}^{*(U)} \right\}.
\]
By Proposition~\ref{prop:subspace-test-validity}, $\mathcal{C}_{n,\ell}^U(1-\alpha)$ achieves asymptotic coverage $1-\alpha$.
\end{remark}

\subsubsection{\bf Subspace Confinement}

In signal processing and structured factor models, one often asks not whether $\operatorname{span}(U_\ell)$ matches a single orientation, but whether it is wholly contained within a broader candidate subspace $\mathcal{K} \subset \mathbf{R}^p$ of dimension $d$ satisfying $q_\ell < d < p$ (cf. \citet{scharf1994matched,vincent2008matched,balzano2010high}):
\begin{equation}
\label{eq:hypothesis-containment}
H_{0,\ell}^{\mathcal{K}}: \operatorname{span}(U_\ell) \subseteq \mathcal{K}
\qquad\text{versus}\qquad
H_{1,\ell}^{\mathcal{K}}: \operatorname{span}(U_\ell) \not\subseteq \mathcal{K}.
\end{equation}
Let $P_{\mathcal{K}} \in \mathbf{R}^{p \times p}$ denote the orthogonal projector onto $\mathcal{K}$ and $P_{\mathcal{K}^\perp} := I_p - P_{\mathcal{K}}$ its orthogonal complement. By Lemma~\ref{lem:subspace-containment}, $\operatorname{span}(U_\ell) \subseteq \mathcal{K}$ if and only if $P_{\mathcal{K}^\perp} P_\ell^U = 0$, so measuring the discrepancy via $\|P_{\mathcal{K}^\perp}\widetilde{P}_{\ell,n}^U\|_{\mathrm{F}}^2$ provides a basis-invariant measure of leakage outside $\mathcal{K}$. Moreover, if $\theta_{1,n},\dots,\theta_{q_\ell,n} \in [0,\pi/2]$ denote the principal angles between $\operatorname{span}(\widetilde{P}_{\ell,n}^U)$ and $\mathcal{K}$ (cf.  \citet{bjorck1973numerical}), standard projector identities ($\operatorname{tr}(\widetilde{P}_{\ell,n}^U) = q_\ell$ and $\operatorname{tr}(\widetilde{P}_{\ell,n}^U P_{\mathcal{K}}) = \sum_{j=1}^{q_\ell}\cos^2\theta_{j,n}$) give
\[
\big\|P_{\mathcal{K}^\perp}\widetilde{P}_{\ell,n}^U\big\|_{\mathrm{F}}^2 = q_\ell - \sum_{j=1}^{q_\ell}\cos^2\theta_{j,n} = \sum_{j=1}^{q_\ell}\sin^2\theta_{j,n}.
\]

Scaling by $n$ yields a non-degenerate weak limit under $H_{0,\ell}^{\mathcal{K}}$, motivating the test statistic and its centered PB counterpart:
\begin{equation}
\label{eq:test-stat-containment}
T_{n,\ell}^{\mathcal{K}} := n\big\|P_{\mathcal{K}^\perp}\widetilde{P}_{\ell,n}^U\big\|_{\mathrm{F}}^2 = n\sum_{j=1}^{q_\ell}\sin^2\theta_{j,n}
\quad\text{and}\quad
T_{n,\ell}^{\mathcal{K},*} := n\big\|P_{\mathcal{K}^\perp}\big(\widetilde{P}_{\ell,n}^{U,*} - \widetilde{P}_{\ell,n}^{U,(\mathrm{thr})}\big)\big\|_{\mathrm{F}}^2.
\end{equation}
Under $H_{0,\ell}^{\mathcal{K}}$, substituting $P_{\mathcal{K}^\perp}P_\ell^U = 0$ gives $T_{n,\ell}^{\mathcal{K}} = \|P_{\mathcal{K}^\perp}\sqrt{n}(\widetilde{P}_{\ell,n}^U - P_\ell^U)\|_{\mathrm{F}}^2 \xrightarrow{d} \mathcal{W}_\ell^{\mathcal{K}} := \|P_{\mathcal{K}^\perp}DP_\ell^U(A)[U^*]\|_{\mathrm{F}}^2$ by Theorem~\ref{thm:singularsubspace}, while $T_{n,\ell}^{\mathcal{K},*} \xrightarrow{d^*} \mathcal{W}_\ell^{\mathcal{K}}$ a.s.\ $[\mathbf{P}]$ by Theorem~\ref{thm:singularsubspace_bootstrap}. Letting $c_{n,\ell,1-\alpha}^{*(\mathcal{K})} := \inf\{t \in \mathbf{R} : \mathbf{P}_*(T_{n,\ell}^{\mathcal{K},*} \le t) \ge 1-\alpha\}$, we reject $H_{0,\ell}^{\mathcal{K}}$ when
\begin{equation}
\label{eq:rejection-rule-containment}
\psi_{n,\ell}^{\mathcal{K}} := \mathbf{1}\!\left\{ T_{n,\ell}^{\mathcal{K}} > c_{n,\ell,1-\alpha}^{*(\mathcal{K})} \right\} = 1.
\end{equation}

\begin{proposition}\label{prop:confinement-test-validity}
Suppose the assumptions of Theorems~\ref{thm:singularsubspace} and~\ref{thm:singularsubspace_bootstrap} hold with $r = \sum_{\ell=1}^s q_\ell < \min(p,T)$, let $\mathcal{K} \subset \mathbf{R}^p$ have dimension $q_\ell < d < p$, and let $\psi_{n,\ell}^{\mathcal{K}}$ be defined as in~\eqref{eq:rejection-rule-containment}.
\begin{enumerate}[label=(\roman*)]
    \item Under $H_{0,\ell}^{\mathcal{K}}: \operatorname{span}(U_\ell) \subseteq \mathcal{K}$, the limit $\mathcal{W}_\ell^{\mathcal{K}}$ is absolutely continuous on $[0,\infty)$ with $\mathbf{P}(\mathcal{W}_\ell^{\mathcal{K}} = 0) = 0$ and strictly increasing distribution function on $(0,\infty)$. Consequently, for any $\alpha \in (0,1)$,
    \[
    \lim_{n\to\infty}\mathbf{P}_{H_{0,\ell}^{\mathcal{K}}}\!\left(\psi_{n,\ell}^{\mathcal{K}} = 1\right) = \alpha.
    \]
    \item Under any fixed alternative $\operatorname{span}(U_\ell) \not\subseteq \mathcal{K}$,
    \[
    \lim_{n\to\infty}\mathbf{P}_{H_{1,\ell}^{\mathcal{K}}}\!\left(\psi_{n,\ell}^{\mathcal{K}} = 1\right) = 1.
    \]
\end{enumerate}
\end{proposition}

The proof parallels that of Proposition~\ref{prop:subspace-test-validity} (since $d < p$ ensures $\operatorname{rank}(P_{\mathcal{K}^\perp}U_{s+1}) \ge p - d \ge 1$, making $\mathcal{W}_\ell^{\mathcal{K}}$ a non-degenerate Gaussian quadratic form) and is omitted. Rejecting $H_{0,\ell}^{\mathcal{K}}$ provides formal evidence that the $\ell$-th signal subspace exhibits statistically significant angular leakage outside the hypothesized module $\mathcal{K}$, without requiring individual basis vectors within the multiplicity block to be identifiable.

\subsubsection{\bf Empirical Application: Spectral Subspace Alignment in Near-Infrared Chemometrics}
\label{sec:real-data-subspaces}

To evaluate the Grassmannian alignment procedure of Section~\ref{sec:application-singular-subspaces} on cross-sectional data satisfying the model~\eqref{eqn:chap4def}, we analyze the Tecator near-infrared (NIR) spectroscopy dataset (cf.~\citet{borggaard2002optimal}), distributed as the \texttt{meats} dataset in the \textsf{R} package \texttt{modeldata}\footnote{Available on CRAN at \url{https://CRAN.R-project.org/package=modeldata} and loaded in \textsf{R} via \texttt{data("meats", package = "modeldata")}.}. The raw dataset comprises $n = 215$ independent meat samples measured across $103$ variables: $100$ finely spaced NIR absorbance channels recorded at $2\,\mathrm{nm}$ intervals over $850\text{--}1048\,\mathrm{nm}$ ($\lambda_j = 850 + 2(j-1)\,\mathrm{nm}$ for $j = 1, \dots, 100$) and $T = 3$ chemical response variables recording percentages of moisture, fat, and protein. The strong correlations among adjacent spectral channels result in an ill-conditioned empirical Gram matrix when all $100$ channels are included. To reduce multicollinearity and obtain a lower-dimensional predictor matrix spanning the full measured spectrum, we retain $p = 15$ channels indexed by
\[
\mathcal{I} = \{1, 8, 15, 22, 29, 36, 43, 50, 58, 65, 72, 79, 86, 93, 100\},
\]
obtained via \texttt{round(seq(1, 100, length.out = 15))} (spaced roughly $14\,\mathrm{nm}$ apart). This yields the predictor matrix $X \in \mathbf{R}^{215 \times 15}$ and response matrix $Y \in \mathbf{R}^{215 \times 3}$, both standardized column-wise. The strong dependence among neighboring spectral channels, together with the relatively small number of response variables, makes this dataset a natural setting for investigating low-rank multivariate regression.

\paragraph{\bf Estimation and Perturbation Bootstrap Calibration.}
We compute the nuclear-norm penalized estimator $\widetilde{A}_n$ using 5-fold cv, yielding the singular values $(9.141, 1.306, 0.147)$. Following Section~\ref{sec:application-singular-subspaces}, we construct the thresholded estimator $\widetilde{A}_n^{(\mathrm{thr})}$ and extract the corresponding residuals $\widetilde{E}_n^{(\mathrm{thr})} = Y - X\widetilde{A}_n^{(\mathrm{thr})}$. Focusing on the leading left singular subspace $\operatorname{span}(\bm{u}_1) \in \operatorname{Gr}(1,15)$ ($q_1 = 1$), which captures the primary spectral contrast predicting chemical composition, we evaluate the alignment test statistic $T_{n,1}^U = n\|\widetilde{P}_{1,n}^U - P_\dagger^U\|_{\mathrm{F}}^2 = 2n\sin^2\theta_{1,n}$ in~\eqref{eq:pb-subspace-stat}, where $\widetilde{P}_{1,n}^U = \widetilde{\bm{u}}_1\widetilde{\bm{u}}_1^\top$ denotes the projector from $\widetilde{A}_n$ and $P_\dagger^U = \bm{u}_\dagger\bm{u}_\dagger^\top$ denotes the target projector. Critical values and $p$-values are calibrated via $B = 2{,}000$ Perturbation Bootstrap resamples $T_{n,1}^{U,*(b)} = n\|\widetilde{P}_{1,n}^{U,*(b)} - \widetilde{P}_{1,n}^{U,(\mathrm{thr})}\|_{\mathrm{F}}^2$ ($b = 1, \dots, B$), centered at the thresholded projector $\widetilde{P}_{1,n}^{U,(\mathrm{thr})}$ and generated using i.i.d.\ standard exponential multipliers $G_i^* \stackrel{\mathrm{i.i.d.}}{\sim} \mathrm{Exp}(1)$ at nominal level $\alpha = 0.05$, with finite-sample Monte Carlo $p$-value
\[
\widehat{p}_{n,1}^U = \frac{1 + \sum_{b=1}^B \mathbf{1}\!\left\{T_{n,1}^{U,*(b)} \ge T_{n,1}^U\right\}}{B + 1}.
\]

\paragraph{\bf Benchmark Spectral Hypotheses and Empirical Findings.}
We test the subspace alignment null hypothesis $H_{0,1}^U: \operatorname{span}(\bm{u}_1) = \mathcal{U}_\dagger$ versus the two-sided alternative $H_{1,1}^U: \operatorname{span}(\bm{u}_1) \ne \mathcal{U}_\dagger$ for three benchmark subspaces $\mathcal{U}_\dagger = \operatorname{span}(\bm{u}_\dagger) \in \operatorname{Gr}(1,15)$:
\begin{enumerate}[label=(\roman*)]
    \item \emph{Uniform standardized spectral direction ($\mathcal{U}_{\mathrm{unif}} = \operatorname{span}(\bm{u}_{\mathrm{unif}})$):} Defined by $\bm{u}_{\mathrm{unif}} := 15^{-1/2}\mathbf{1}_{15} \in \mathbf{R}^{15}$, assigning equal weight across all $15$ standardized coordinates to test whether the leading predictive direction is governed by a global, wavelength-independent component in standardized coordinates (cf.~\citet{barnes1989standard});
    \item \emph{$\mathrm{C\text{--}H}$ and $\mathrm{O\text{--}H}$ overtone band ($\mathcal{U}_{\mathrm{band}} = \operatorname{span}(\bm{u}_{\mathrm{band}})$):} Next we define, $\bm{u}_{\mathrm{band}} := 6^{-1/2}(\bm{0}_6^\top)^\top, \mathbf{1}_6^\top$. Concentrate equal weight on retained positions $7\text{--}12$ (that corresponds to original channels $\{43, 50, 58, 65, 72, 79\}$, spanning $934\text{--}1006\,\mathrm{nm}$), which cover the third $\mathrm{C\text{--}H}$ stretching overtone of lipids and the second $\mathrm{O\text{--}H}$ overtone of water (cf.~\citet{workman2007practical});
    \item \emph{Short-wave NIR edge ($\mathcal{U}_{\mathrm{short}} = \operatorname{span}(\bm{u}_{\mathrm{short}})$):} Defined by $\bm{u}_{\mathrm{short}} := \frac{1}{2}(\mathbf{1}_4^\top, \bm{0}_{11}^\top)^\top \in \mathbf{R}^{15}$, restricting equal weight to retained positions $1\text{--}4$ (original channels $\{1, 8, 15, 22\}$, spanning $850\text{--}892\,\mathrm{nm}$), representing the short-wavelength portion of the measured NIR spectrum (cf.~\citet{workman2007practical}).
\end{enumerate}

\begin{table}[t]
\centering
\caption{Grassmannian subspace alignment tests $H_{0,1}^U: \operatorname{span}(\bm{u}_1) = \mathcal{U}_\dagger$ ($q_1 = 1$, $B = 2{,}000$ PB resamples, $\alpha = 0.05$) for the NIR spectroscopy dataset ($n = 215$, $p = 15$, $T = 3$, $95\%$ Grassmannian confidence radius $\theta_{0.95}^* = 7.72^\circ$).}
\label{tab:nir-alignment}
\footnotesize
\setlength{\tabcolsep}{4.8pt}
\begin{tabular*}{\textwidth}{@{\extracolsep{\fill}}llccc@{}}
\toprule
Spectral Hypothesis & Target Subspace $\mathcal{U}_\dagger$ & Principal Angle $\theta_{1,n}$ & Statistic $T_{n,1}^U$ & PB $p$-value \\
\midrule
Uniform Standardized Direction & $\mathcal{U}_{\mathrm{unif}} = \operatorname{span}(15^{-1/2}\mathbf{1}_{15})$ & $88.96^\circ$ & $429.86$ & $<0.001$ \\
$\mathrm{C\text{--}H}$/$\mathrm{O\text{--}H}$ Overtone Band & $\mathcal{U}_{\mathrm{band}}$ ($934\text{--}1006\,\mathrm{nm}$) & $79.03^\circ$ & $414.42$ & $<0.001$ \\
Short-Wave Edge & $\mathcal{U}_{\mathrm{short}}$ ($850\text{--}892\,\mathrm{nm}$) & $63.29^\circ$ & $343.15$ & $<0.001$ \\
\bottomrule
\end{tabular*}
\end{table}

As summarized in Table~\ref{tab:nir-alignment}, the $95\%$ Grassmannian confidence region $\mathcal{C}_{n,1}^U(0.95)$ in Remark~\ref{rem:grassmann-confidence} attains a critical geodesic radius of $\theta_{0.95}^* = 7.72^\circ$ ($c_{n,1,0.95}^{*(U)} = 7.76$) around $\operatorname{span}(\widetilde{\bm{u}}_1)$. The uniform standardized direction $\mathcal{U}_{\mathrm{unif}}$ is nearly orthogonal to the estimated leading predictive subspace ($\theta_{1,n} = 88.96^\circ$, $T_{n,1}^U = 429.86$), and is decisively rejected by the PB alignment test ($p < 0.001$). This suggests that the dominant predictive direction is not characterized by a global, wavelength-independent spectral component, but instead involves wavelength-dependent contrasts. The two localized spectral hypotheses, $\mathcal{U}_{\mathrm{band}}$ ($\theta_{1,n} = 79.03^\circ$, $p < 0.001$) and $\mathcal{U}_{\mathrm{short}}$ ($\theta_{1,n} = 63.29^\circ$, $p < 0.001$), are likewise rejected. Thus, none of the three prespecified benchmark directions adequately represents the estimated leading predictive subspace. These findings illustrate the applicability of the proposed Grassmannian alignment procedure to testing scientifically interpretable subspace restrictions in real multivariate regression problems.

\section*{Declaration on the Use of Generative AI.}
During the preparation of this manuscript, the authors used Gemini Flash (Google) for language refinement, editorial assistance, debugging and packaging support for the accompanying \textsf{R} software (\texttt{NNPreg}), and identifying standard literature references on Malliavin calculus (cf. \citet{bouleau1986dirichlet,nualart2006malliavin}) consulted in establishing Lemma~\ref{lem:singular-value-regularity}, as well as Claude (Anthropic) to assist in scrutinizing the mathematical proofs. All mathematical arguments, proofs, theoretical derivations, software implementations, empirical analyses, and scientific interpretations were developed and independently verified by the authors. The authors reviewed and revised all AI-assisted outputs and take full responsibility for the contents of the manuscript.

\begin{appendix}
\section*{Appendix}\label{sec:proofchap4} 
In this section, we address Hadamard differentiability of matrix functionals, provide proofs of requisite lemmas and main results.
\end{appendix}

\begin{appendix}
\section{Requisite Lemmas}\label{sec:prooflemmachap4}
\begin{lemma}[Convexity of the nuclear norm]
\label{lem:nuclear-convex}
The function
\[
A \;\mapsto\; \|\sigma(A)\|_1 \;=\; \|A\|_*,\quad\text{is convex on }\;\;\mathbf{R}^{p\times T}.
\]
\end{lemma}

Proof of Lemma \ref{lem:nuclear-convex} The nuclear norm admits the variational representation (cf. \citet{watson1992subdifferential})
\[
\|A\|_* = \sup_{\|B\|\le 1}
\langle A,B\rangle
= \sup_{\|B\|\le 1} \operatorname{tr}(A^\top B),
\]
where $\|\cdot\|_{\mathrm{op}}$ denotes the operator norm.
Let $A_1,A_2\in\mathbf{R}^{p\times T}$ and $t\in[0,1]$. Then
\begin{align*}
\|tA_1+(1-t)A_2\|_*
&= \sup_{\|B\|\le 1}
\left\langle tA_1+(1-t)A_2,B \right\rangle \\
&\le t \sup_{\|B\|\le 1} \langle A_1,B\rangle
+ (1-t)\sup_{\|B\|\le 1} \langle A_2,B\rangle \\
&= t\|A_1\|_* + (1-t)\|A_2\|_*.
\end{align*}
Hence $\|\cdot\|_*$ is convex, and since $\|\sigma(A)\|_1=\|A\|_*$,
the result follows. \hfill $\blacksquare$

\begin{lemma}[Hoffman--Wielandt Inequality]\label{lem:weylineq}
Let $X,Y\in\mathbf{R}^{p\times T}$ and let 
$\sigma_1(X)\ge \cdots \ge \sigma_m(X)$ and 
$\sigma_1(Y)\ge \cdots \ge \sigma_m(Y)$ 
denote their ordered singular values, where $m=\min\{p,T\}$. Then
\[
\sum_{j=1}^m \big( \sigma_j(X) - \sigma_j(Y) \big)^2
\;\le\;
\|X-Y\|_F^2.
\]
\end{lemma}

Proof of Lemma \ref{lem:weylineq}
This lemma is proved as Corollary 7.3.5 in \citet{HornJohnson2013}.\hfill $\blacksquare$

\begin{lemma}[Convergence of matrix functionals]
\label{lem:traceconv}
Let $A\in\mathbf{R}^{p\times T}$ and let
$\{B_k:k\geq1\}$ be a sequence of $T\times p$ matrices such that
$B_k\to B$ as $k\to\infty$. Then
\[
\operatorname{tr}(A B_k)\to\operatorname{tr}(A B).
\]
\end{lemma}

Proof of Lemma \ref{lem:traceconv}:
Let the singular value decomposition of $A$ be 
\(
A = U \Sigma V^{\top},
\)
where $\Sigma$ is a diagonal matrix with positive singular values, and $U$ and $V$ have orthonormal columns. Then
\[
|\mathrm{tr}(A B_k - A B)| 
= |\mathrm{tr}(U \Sigma V^{\top} (B_k - B))|
= |\mathrm{tr}(\Sigma V^{\top} (B_k - B) U)|
= |\mathrm{tr}(\Sigma Q_k)|,
\]
where we define 
\(
Q_k := V^{\top}(B_k - B) U.
\) Now,
\[
\left| \mathrm{tr}(\Sigma Q_k) \right|
= \left| \sum_i \sigma_i (Q_k)_{ii} \right|
\le \sum_i |\sigma_i| \, |(Q_k)_{ii}|
\le \left( \max_i |(Q_k)_{ii}| \right) \sum_i \sigma_i.
\]

Clearly,
\(
|(Q_k)_{ii}| \le \|Q_k\|_2,
\)
where $\|\cdot\|_2$ denotes the spectral norm. Therefore,
\[
|\mathrm{tr}(\Sigma Q_k)| 
\le \|Q_k\|_2 \sum_i \sigma_i.
\]
Since $B_k \to B$ implies $\|B_k - B\|_2 \to 0$, we have
\[
\|Q_k\|_2
= \| V^{\top}(B_k - B) U \|_2
\le \|V^{\top}\|_2 \, \|B_k - B\|_2 \, \|U\|_2
= \|B_k - B\|_2 \to 0.
\]

Thus,
\(
|\mathrm{tr}(A B_k) - \mathrm{tr}(A B)| \to 0,
\)
which completes the proof. \hfill $\blacksquare$

\begin{lemma}[From pointwise to uniform]
\label{lem:matrixrockafellar}
Let $C \subset \mathbf{R}^{p\times T}$ be an open convex set, and let 
$\{f_n\}_{n\ge 1}$ be a sequence of convex functions
\(
f_n : C \to \mathbf{R}.
\)
Assume that for a dense subset $C_0 \subset C$, the pointwise limit
\(
f(A):=\lim_{n\to\infty} f_n(A)
\)
exists for every $A\in C_0$. Then the following conclusions hold:

\begin{enumerate}
\item[(i)] The sequence $\{f_n\}_{n\ge 1}$ converges pointwise on all of $C$;
that is, for every $A\in C$, the limit
\[
f(A) := \lim_{n\to\infty} f_n(A)
\]
exists (as a finite real number).

\item[(ii)] The limit function $f : C\to\mathbf{R}$ is convex.

\item[(iii)] The convergence is uniform on every compact subset 
$K\subset C$, i.e.
\[
\sup_{A\in K} \, | f_n(A) - f(A) | \;\longrightarrow\; 0,
\qquad \text{as } n\to\infty.
\]
\end{enumerate}
\end{lemma}

Proof of Lemma \ref{lem:matrixrockafellar}
 The proof follows from Theorem 10.8 of \citet{rockafellar1997convex}.\hfill $\blacksquare$

\begin{lemma}[Strong consistency of minimizers of convex maps]
\label{lem:asconsisminconvex}
Let $C \subset \mathbf{R}^{p\times T}$ be an open convex set, and let
$f_n:C\to\mathbf{R}$, $n\geq1$, be a sequence of random convex
functions. Suppose that $B_n\in C$ is a minimizer of $f_n$.
Assume that
\[
f_n(A)\to f(A)
\]
almost surely (respectively, in probability) for every $A\in C$,
where $f:C\to\mathbf{R}$ is a random convex function. Suppose further
that $f$ has a unique minimizer at $B\in C$ almost surely. Then
\[
\|B_n-B\|_F\to0
\]
almost surely (respectively, in probability).
\end{lemma}

Proof of Lemma \ref{lem:asconsisminconvex} We only prove the result for almost sure case. The probability convergence can be concluded in similar fashion. Fix any $\delta>0$ and define
\[
\Delta_n(\delta)
= \sup_{\|A-B\|_F \le \delta}
|f_n(A)-f(A)|,
\qquad 
h(\delta) = \inf_{\|A-B\|_F = \delta}
f(A)-f(B).
\]
  
Consider any $A = B + cU$, where $\|U\|_F = 1$ and $c > \delta$.  
So $A$ lies outside a $\delta$-ball centered at $B$.  
Now consider the following point (exactly at distance $\delta$ from $B$) 
on the line joining $A$ and $B$:
\[
\left(1 - \frac{\delta}{c} \right) B 
\;+\; \frac{\delta}{c} A
= 
\left(1 - \frac{\delta}{c} \right) B 
+ 
\frac{\delta}{c}(B + cU)
= B + \delta U.
\]

By convexity of $f_n$,
\[
f_n(B+\delta U)
= 
f_n\!\left(
\left( 1 - \frac{\delta}{c} \right) B 
+ \frac{\delta}{c} A
\right)
\le 
\left(1 - \frac{\delta}{c} \right) f_n(B)
+ 
\frac{\delta}{c} f_n(A),
\]
which implies
\[
f_n(B+\delta U)-f_n(B)
\;\le\;
\frac{\delta}{c} \bigl(f_n(A)-f_n(B) \bigr).
\]

Write $r_n(A) = f_n(A) - f(A)$.  
Then the above becomes
\[
f(B+\delta U)-f(B)
+
\bigl(r_n(B+\delta U)-r_n(B)\bigr)
\;\le\;
\frac{\delta}{c} \bigl(
f(A)-f(B)
+ r_n(A)-r_n(B)
\bigr).
\]

Consider the left-hand side.  
By definition of $h(\delta)$,
\[
h(\delta) 
\le 
f(B+\delta U)-f(B).
\]

Also,
\(
r_n(B) \le \sup_{\|A-B\|_F \le \delta} |r_n(A)| = \Delta_n(\delta),
\quad 
|r_n(B+\delta U)| \le \Delta_n(\delta).
\) Thus
\[
r_n(B)-r_n(B+\delta U) \le 2\Delta_n(\delta),
\quad\Rightarrow\quad
-2\Delta_n(\delta)
\le 
r_n(B+\delta U)-r_n(B).
\]
Combining with the earlier lower bound,
\[
h(\delta)-2\Delta_n(\delta)
\;\le\;
\frac{\delta}{c} \bigl(f_n(A)-f_n(B)\bigr),
\quad \text{for any }A \text{ with }\|A-B\|_F > \delta.
\]
Hence we have the implication of events:
\[
\bigl\{0 < h(\delta)-2\Delta_n(\delta)\bigr\}
\;\subseteq\;
\{ f_n(A) > f_n(B)\},\;\;\; \forall\; A\ \text{outside a $\delta$-ball around $B$} ,
\]
However, $f_n(B_n) \leq f_n(B)$, since $B_n$ is a minimizer of $f_n$. Thus,
\[
\limsup_{n\to\infty}\{\|B_n - B\|_F > \delta\}
\;\subseteq\;
\limsup_{n\to\infty}\{h(\delta)-2\Delta_n(\delta) \le 0\}
=
\limsup_{n\to\infty}\Big\{\Delta_n(\delta) \ge \frac{h(\delta)}{2}\Big\}.
\]
Therefore to prove our claim, it's enough to prove that, $$\mathbf{P}\Bigg[\limsup_{n\to\infty}\Big\{\Delta_n(\delta) \ge \frac{h(\delta)}{2}\Big\}\Bigg]=0.$$
Since \(C\) is open and \(B\in C\), there exists \(r>0\) such that the closure of the $r$-Frobenius ball, \(\overline{B_F(B,r)}\subset C.\) Therefore, for any \(0<\delta\le r\),
\[
\{A\in C:\|A-B\|_F\le \delta\}
=
\overline{B_F(B,\delta)},
\]
which is closed and bounded and hence is compact by the Heine--Borel theorem. Now since $f$ is the almost sure limit of $\{f_n\}_{n\ge 1}$, from  Lemma \ref{lem:matrixrockafellar} we get,
$$\mathbf{P}[\lim_{n\to\infty}\Delta_n(\delta)=0]=1.$$
Therefore for any $\varepsilon>0$, it's true that,
$$\mathbf{P}[\liminf_{n\to\infty}\{\Delta_n(\delta)<\varepsilon\}]=1.$$
Because $f$ is finite and convex on $C$, it is continuous.
Hence the function
$g(\cdot):=f(\cdot)-f(B)$
is continuous. Consider the Frobenius sphere
\[
S_\delta=\{A:\|A-B\|_F=\delta\}.
\]
Since $g$ is continuous and $S_\delta$ is compact,
$g$ attains its minimum on $S_\delta$. Hence
there exists $A_\delta\in S_\delta$ such that
\(
h(\delta)=g(A_\delta).
\) But $A_\delta\neq B$ since $S_\delta$ does not contain $B$. Due to $B$ being the unique minimizer of $f$, we have $g(A_\delta)>0$ or equivalently $h(\delta)>0,$ almost surely. This completes the proof. \hfill $\blacksquare$

\begin{lemma}[Concentration of $\bm{W}_n$]\label{lem:concenWn}
Let $\bm{W}_n = n^{-1/2} X^\top E \in \mathbf{R}^{p\times T}$. Assume (C.1)-(C.3) hold true . 
Then, 
\[
\|\bm{W}_n\|_F = o(\log n)\;\text{almost surely}.
\]
\end{lemma}

Proof of Lemma \ref{lem:concenWn} 
Fix a coordinate pair $(k,j)$ and define the scalar sequence
\[
Z_i := x_{i,k}\varepsilon_{i,j},\qquad i\ge 1.
\]
Since $\varepsilon_{i,j}$ are i.i.d.\ with finite variance $\sigma^2$. Now at this point we can directly follow the proof steps of Lemma 4.1 of \citet{chatterjee2010asymptotic} to conclude that, 
\[
n^{-1/2}\sum_{i=1}^n x_{i,k}\varepsilon_{i,j}
=
o(\log n)
\quad\text{almost surely}
\]
This proves the coordinate-wise concentration for each pair $(k,j)$. This implies that, there exists
$\Omega_{k,j}$ with $\mathbf{P}(\Omega_{k,j})=1$ such that for every
$\omega\in\Omega_{k,j}$, $$[\mathbf{W}_n]_{k,j}(\omega)=o(\log n).$$ Let
$\Omega_0=\bigcap_{k=1}^p\bigcap_{j=1}^T\Omega_{k,j}$ (a finite intersection),
so $\mathbf{P}(\Omega_0)=1$. For $\omega\in\Omega_0$, we have 
$\max_{k,j}|[\bm{W}_n]_{k,j}(\omega)|=o(\log n)$. Finally
\[
\|W_n\|_F=\Big(\sum_{k,j}[\bm{W}_n]_{k,j}^2\Big)^{1/2}\le\sqrt{pT}\,\max_{k,j}|[\bm{W}_n]_{k,j}|=o(\log n)\ \text{almost surely}
\]

which completes the proof. \hfill $\blacksquare$

\begin{lemma}[Directional Derivative of the Nuclear Norm]
\label{lem:direcdernuclear}
Let $A,R\in\mathbf{R}^{p\times T}$ with
$\operatorname{rank}(A)=r<\min\{p,T\}$.
Suppose that $A$ admits the singular value decomposition
\[
A
=
U_1\Sigma_1V_1^\top,
\]
where $\Sigma_1\in\mathbf{R}^{r\times r}$ contains the positive
singular values of $A$. Complete $U_1$ and $V_1$ to orthogonal bases
\(U=\bigl(U_1\;\;U_0\bigr),
\;
V=\bigl(V_1\;\;V_0\bigr),
\) so that
\[
A
=
U
\begin{pmatrix}
\Sigma_1 & 0\\
0 & 0
\end{pmatrix}
V^\top .
\]
Then the directional derivative of the nuclear norm exists and satisfies
\[
\lim_{\gamma\downarrow0}
\frac{
\|A+\gamma R\|_\ast-\|A\|_\ast
}{\gamma}
=
\operatorname{tr}(U_1^\top R\,V_1)
+
\bigl\|
U_0^\top R\,V_0
\bigr\|_\ast.
\]
Equivalently, if
\(U_1=(\bm u_1,\ldots,\bm u_{r}),
\;
V_1=(\bm v_1,\ldots,\bm v_{r})
\) are any paired orthonormal singular-vector bases associated with the
positive singular values of $A$, then
\[
\lim_{\gamma\downarrow0}
\frac{
\|A+\gamma R\|_\ast-\|A\|_\ast
}{\gamma}
=
\sum_{i=1}^{r}
\bm u_i^\top R\,\bm v_i
+
\bigl\|
U_0^\top R\,V_0
\bigr\|_\ast.
\]
\end{lemma}
Proof of Lemma \ref{lem:direcdernuclear}
The result follows from Theorem~1 of \citet{watson1992subdifferential}.
Indeed, Watson's characterization of the subdifferential of the nuclear
norm gives (see example 2):
\begin{align}\label{eqn:subh}
\partial\|A\|_\ast
=
\Bigl\{
U_1V_1^\top
+
U_0TV_0^\top
:
\|T\|_{\mathrm{op}}\le1
\Bigr\}.
\end{align}
By a standard result from convex analysis (see, e.g., Theorem 23.4 of \citet{rockafellar1997convex} for characterization of directional derivatives of convex
functions),
\[
f'(A;R)
=
\sup_{G\in\partial f(A)}
\langle G,R\rangle,
\]
whenever $f$ is convex. Applying this identity to the convex function
$f(A)=\|A\|_\ast$ and using the Frobenius inner product
$\langle G,R\rangle=\operatorname{tr}(G^\top R)$ yields
\[
\lim_{\gamma\downarrow0}
\frac{\|A+\gamma R\|_\ast-\|A\|_\ast}{\gamma}
=
\sup_{G\in\partial\|A\|_\ast}
\operatorname{tr}(G^\top R).
\]
Now using (\ref{eqn:subh}), this equals
\begin{align*}
\sup_{G\in\partial\|A\|_\ast}
\operatorname{tr}(G^\top R)
&=
\sup_{\|T\|_{\mathrm{op}}\le1}
\operatorname{tr}
\!\Big(
(U_1V_1^\top+U_0TV_0^\top)^\top R
\Big)\\
&=
\sup_{\|T\|_{\mathrm{op}}\le1}
\Big[
\operatorname{tr}(V_1U_1^\top R)
+
\operatorname{tr}(V_0T^\top U_0^\top R)
\Big]\\
&=
\sup_{\|T\|_{\mathrm{op}}\le1}
\Big[
\operatorname{tr}(U_1^\top R\,V_1)
+
\operatorname{tr}(T^\top U_0^\top R\,V_0)
\Big],
\end{align*}
where the last equality follows from the cyclic property of the trace.
Since the first term does not depend on $T$, it may be taken outside the
supremum, yielding
\[
\sup_{G\in\partial\|A\|_\ast}
\operatorname{tr}(G^\top R)
=
\operatorname{tr}(U_1^\top R\,V_1)
+
\sup_{\|T\|_{\mathrm{op}}\le1}
\operatorname{tr}
\!\bigl(
T^\top U_0^\top R\,V_0
\bigr).
\] Using the duality relation between the spectral and nuclear norms,
\(\sup_{\|T\|_{\mathrm{op}}\le1}
\operatorname{tr}(T^\top M)
=
\|M\|_\ast,
\) with $M=U_0^\top R\,V_0$, yields the stated formula. Now if
\[
U_1=(\bm u_1,\ldots,\bm u_{r}),
\quad
V_1=(\bm v_1,\ldots,\bm v_{r}),
\]
the $(i,j)$ entry of $U_1^\top R V_1$ is
\((U_1^\top R V_1)_{ij}
=
\bm u_i^\top R\,\bm v_j.\) Therefore,
\(\operatorname{tr}(U_1^\top R V_1)
=
\sum_{i=1}^{r}
\bm u_i^\top R\,\bm v_i.\) The proof is complete. \hfill $\blacksquare$

\begin{lemma}[Concentration of $\tilde{A}_n$]\label{lem:ascontildeAn}
Suppose (C.1)-(C.3) hold true. Then we have,
\[
\|\tilde A_n - A\|_F = o\Big(n^{-1/2}\log n\Big)\qquad\text{almost surely.}
\]
\end{lemma}

Proof of Lemma \ref{lem:ascontildeAn} Set the local parameter
\(U := (\log n)^{-1}n^{1/2}\,(\tilde A_n - A),\; \tilde A_n= A + n^{-1/2}(\log n)\; U,\) and write the rescaled objective for $U$:
\begin{align}\label{eqn:1c4}
H_n(U)
&=(\log n)^{-2}\Bigg[
\|Y - X(A + n^{-1/2}(\log n)\; U)\|_F^2 - \|Y-XA\|_F^2\Bigg]\nonumber\\
&\qquad+(\log n)^{-2}\Bigg[ \lambda_n\Big(\|A + n^{-1/2}(\log n)\; U\|_* - \|A\|_*\Big)\Bigg].  \end{align}

A direct expansion of the quadratic part gives
\begin{align}\label{eq:2}
H_n(U)
&= -\frac{2}{\log n}\,\mathrm{tr}(U^\top W_n) + \mathrm{tr}\!\big(U^\top C_n U\big)+ \frac{\lambda_n}{(\log n)^{2}}\Big(\|A + n^{-1/2}(\log n)U\|_* - \|A\|_*\Big). 
\end{align}
Due to Lemma \ref{lem:concenWn} and for fixed $U$ we have,
\(\frac{1}{\log n}\,\mathrm{tr}(U^\top W_n)
\le \frac{1}{\log n}\|U\|_F\|W_n\|_F = o(1)\) almost surely. Next for the penalty term $P_n(U)$:
\[
P_n(U)=(\log n)^{-1}\frac{\lambda_n}{n^{1/2}}\frac{\|\bm{\sigma}(A + n^{-1/2}(\log n)U)\|_1 - \|\bm{\sigma}(A)\|_1}{n^{-1/2}\log n}
\]
Now, due to Lemma \ref{lem:direcdernuclear}, we have
\begin{align*}
&\frac{\lambda_n}{\sqrt{n}}
\left(
\frac{
\|\bm{\sigma}(A+n^{-1/2}(\log n)U)\|_1
-
\|\bm{\sigma}(A)\|_1
}{
n^{-1/2}\log n
}
\right)\longrightarrow\;
\lambda_0
\left[
\sum_{\ell=1}^{s}
\operatorname{tr}
\left(
U_\ell^\top U V_\ell
\right)
+
\left\|
U_0^\top U V_0
\right\|_\ast
\right],
\end{align*}
where, for each $\ell=1,\ldots,s$,
$U_\ell\in\mathbf{R}^{p\times q_\ell}$ and
$V_\ell\in\mathbf{R}^{T\times q_\ell}$ are any paired orthonormal
singular-vector bases for the singular-value block corresponding to
$\mu_\ell$, and $U_0$ and $V_0$ contain orthonormal bases for the
orthogonal complements of the left and right singular subspaces,
respectively. Notice that the quantity
\(\operatorname{tr}(U_\ell^\top U V_\ell)
\) is invariant under a simultaneous orthogonal change of basis
$U_\ell\mapsto U_\ell Q_\ell$ and
$V_\ell\mapsto V_\ell Q_\ell$, where
$Q_\ell\in\mathbf{R}^{q_\ell\times q_\ell}$ is orthogonal. Thus, the
above expression is well-defined even when a positive singular value
has multiplicity greater than one. It remains to show that the limiting quantity is $O(1)$. Since the
columns of each $U_\ell$ and $V_\ell$ are orthonormal,
\[
\|U_\ell\|_{\mathrm{op}}
=
\|V_\ell\|_{\mathrm{op}}
=
1.
\]
Therefore,
\begin{align*}
\left|
\operatorname{tr}(U_\ell^\top U V_\ell)
\right|\le
q_\ell
\left\|
U_\ell^\top U V_\ell
\right\|_{\mathrm{op}}
\le
q_\ell
\|U_\ell^\top\|_{\mathrm{op}}
\|U\|_{\mathrm{op}}
\|V_\ell\|_{\mathrm{op}}=
q_\ell\|U\|_{\mathrm{op}}.
\end{align*}
Consequently,
\begin{align*}
\left|
\sum_{\ell=1}^{s}
\operatorname{tr}(U_\ell^\top U V_\ell)
\right|\le
\sum_{\ell=1}^{s}q_\ell\|U\|_{\mathrm{op}}=
r\|U\|_{\mathrm{op}}
=
O(1),
\end{align*}
since $r$ is fixed and $U$ is a fixed matrix. For the second term, using the standard inequality we obtain
\[
\|U_0^\top U V_0\|_F
\le
\|U_0^\top\|_{\mathrm{op}}
\|U\|_{\mathrm{op}}
\|V_0\|_F.
\]
Since $U_0$ and $V_0$ have orthonormal columns,
\[
\|U_0^\top\|_{\mathrm{op}}=1,
\qquad
\|V_0\|_{\mathrm{op}}=1,
\qquad
\|V_0\|_F=\sqrt{T-r}.
\]
As $p$, $T$, and $r$ are fixed,
$\|V_0\|_F=O(1)$. Hence,
\[
\|U_0^\top U V_0\|_F
=
O(\|U\|_{\mathrm{op}})
=
O(1).
\]
Since
\(\|M\|_\ast
\le
\sqrt{\operatorname{rank}(M)}\,\|M\|_F
\) and $\operatorname{rank}(U_0^\top U V_0)$ is bounded by a constant
depending only on $p$, $T$, and $r$, it follows that
\(\|U_0^\top U V_0\|_\ast=O(1).
\) Therefore, since $\lambda_0<\infty$,
\[
\lambda_0
\left[
\sum_{\ell=1}^{s}
\operatorname{tr}(U_\ell^\top U V_\ell)
+
\|U_0^\top U V_0\|_\ast
\right]
=
O(1).
\]
Therefore,
\begin{align}\label{eqn:3c4}
(\log n)^{-1}n^{1/2}\,(\tilde{A}_n - A)=\mbox{argmin}_{U\in\mathbf{R}^{p\times T}}\Big[tr(U^\top C_n U)+R_n(U)\Big],   
\end{align}
where $R_n(U)=o(1)$ almost surely. Now in the notation of Lemma \ref{lem:asconsisminconvex}, let $f_n(U):=tr(U^\top C_n U)$ and $f(U):=tr(U^\top C U)$. Clearly these are convex maps and $f_n(U)\to f(U)$ point wise as $n\to\infty$ due to Lemma \ref{lem:traceconv}. Also since $C$ is positive definite, we must have, 
\[
\mbox{argmin}_{U\in\mathbf{R}^{p\times T}}f(U)=\bm{0}_{p\times T},
\]
which is unique almost surely. Therefore the proof is complete due to Lemma \ref{lem:asconsisminconvex}. \hfill $\blacksquare$

\begin{lemma}[Concentration for the thresholded estimator]\label{lem:conthreshold}
 Let $\tilde A_n^{(\mathrm{thr})}$ be the thresholded estimator. Then
\[
\big\|\tilde A_n^{(\mathrm{thr})} - A\big\|_F
= o\!\big(n^{-1/2}\log n\big)\qquad\text{almost surely.}
\]
\end{lemma}

 Proof of Lemma \ref{lem:conthreshold} Write
\(\tilde A_n^{(\mathrm{thr})}-A
=
(\tilde A_n-A)
+
(\tilde A_n^{(\mathrm{thr})}-\tilde A_n)
=
E_n+R_n,\)
where
\[
E_n:=\tilde A_n-A,
\quad
R_n:=\tilde A_n^{(\mathrm{thr})}-\tilde A_n.
\]
Let
\(\tilde\sigma_j^{(n)}:=\sigma_j(\tilde A_n),
\quad
\mathcal J_n
:=
\{j:\tilde\sigma_j^{(n)}\le a_n\}.\)
Then
\(R_n
=
-\sum_{j\in\mathcal J_n}
\tilde\sigma_j^{(n)}
\tilde{\bm u}_j^{(n)}
(\tilde{\bm v}_j^{(n)})^\top .\) For \(j=1,\dots,m\), define $M_j
:=
\tilde{\bm u}_j^{(n)}
(\tilde{\bm v}_j^{(n)})^\top.$ Then
\(R_n
=
-\sum_{j\in\mathcal J_n}
\tilde\sigma_j^{(n)} M_j.\) We first show that the matrices \(\{M_j\}_{j=1}^m\) are orthonormal with
respect to the Frobenius inner product. Indeed, for any \(j,k\),
\begin{align*}
\langle M_j,M_k\rangle_F
&=
\operatorname{tr}\!\left(
\tilde{\bm v}_j^{(n)}
(\tilde{\bm u}_j^{(n)})^\top
\tilde{\bm u}_k^{(n)}
(\tilde{\bm v}_k^{(n)})^\top
\right)=
\bigl((\tilde{\bm u}_j^{(n)})^\top
\tilde{\bm u}_k^{(n)}\bigr)
\operatorname{tr}\!\left(
\tilde{\bm v}_j^{(n)}
(\tilde{\bm v}_k^{(n)})^\top
\right)=
\delta_{jk},
\end{align*}
since the left and right singular vectors form orthonormal systems. Consequently,
\begin{align*}
\|R_n\|_F^2
=
\left\langle
\sum_{j\in\mathcal J_n}
\tilde\sigma_j^{(n)}M_j,
\sum_{k\in\mathcal J_n}
\tilde\sigma_k^{(n)}M_k
\right\rangle_F=
\sum_{j,k\in\mathcal J_n}
\tilde\sigma_j^{(n)}
\tilde\sigma_k^{(n)}
\langle M_j,M_k\rangle_F=
\sum_{j\in\mathcal J_n}
\bigl(\tilde\sigma_j^{(n)}\bigr)^2.
\end{align*}
Hence $\|R_n\|_F
\le
\sqrt m\,
\max_{j\in\mathcal J_n}
\tilde\sigma_j^{(n)}.$ By Lemma~\ref{lem:ascontildeAn},
\[
\|E_n\|_F
=
o\!\bigl(n^{-1/2}\log n\bigr)
\quad\text{almost surely},
\]
and hence
\(\|E_n\|_{\mathrm{op}}
\le
\|E_n\|_F
=o(1)
\;\text{almost surely}.
\) Fix an outcome $\omega$ in the probability-one event on which
\(\|E_n(\omega)\|_{\mathrm{op}}\longrightarrow0.
\) Since $a_n\to0$  and
\(\sigma_{r}(A)=\mu_s>0,
\) there exists a deterministic $N_1$ such that
\[
a_n<\frac{\sigma_{r}(A)}{2},
\qquad n\ge N_1.
\]
For the fixed outcome $\omega$, there exists $N_2(\omega)$ such that
\[
\|E_n(\omega)\|_{\mathrm{op}}
<
\frac{\sigma_{r}(A)}{2},
\qquad n\ge N_2(\omega).
\]
Therefore, for all
$n\ge \max\{N_1,N_2(\omega)\}$ and every $j\le r$,
Weyl's inequality gives
\[
\tilde\sigma_j^{(n)}
=
\sigma_j(\tilde A_n)
\ge
\sigma_j(A)-\|E_n\|_{\mathrm{op}}
\ge
\sigma_{r}(A)-\|E_n\|_{\mathrm{op}}
>
\frac{\sigma_{r}(A)}{2}
>
a_n.
\]
Hence, eventually,
\(\mathcal J_n\subseteq\{r+1,\ldots,m\}.
\) Now let $j\in\mathcal J_n$. Since $j>r$,
\(\sigma_j(A)=0.
\) Another application of Weyl's inequality therefore yields
\[
\tilde\sigma_j^{(n)}
=
\sigma_j(\tilde A_n)
\le
\left|\sigma_j(\tilde A_n)-\sigma_j(A)\right|
\le
\|E_n\|_{\mathrm{op}}
\le
\|E_n\|_F.
\]
Consequently,
\[
\|R_n\|_F^2
=
\sum_{j\in\mathcal J_n}
\bigl(\tilde\sigma_j^{(n)}\bigr)^2
\le
|\mathcal J_n|\,\|E_n\|_F^2
\le
m\,\|E_n\|_F^2
\]
eventually. Thus,
\(\|R_n\|_F
\le
\sqrt{m}\,\|E_n\|_F
\;\text{eventually}.
\) Finally, by the triangle inequality,
\[
\|\tilde A_n^{(\mathrm{thr})}-A\|_F
\le
\|E_n\|_F+\|R_n\|_F
\le
(1+\sqrt m)\|E_n\|_F
\qquad\text{eventually}.
\]
Hence, by Lemma~\ref{lem:ascontildeAn},
\[
\|\tilde A_n^{(\mathrm{thr})}-A\|_F
=
o\!\bigl(n^{-1/2}\log n\bigr)
\quad\text{almost surely}.
\]
The proof is complete. \hfill $\blacksquare$

\begin{lemma}[Closeness between variances]\label{lem:closevariances}
Under the assumptions (C.1)-(C.3) we have,
\[
\Big\|\tilde{\bm{S}}_{n,G}^*-I_T\;\otimes\sigma^2 C\Big\|_F=o(1)\;\;\;\;\qquad\text{almost surely},
\]
Recall that,
\(\tilde{\bm{S}}_{n,G}^*=\operatorname{diag}(\tilde{\bm{S}}_{n,G,1}^*,\dots,\tilde{\bm{S}}_{n,G,T}^*)=
\sum_{t=1}^T \Psi_{tt}\otimes \tilde{\bm{S}}_{n,G,t}^*, \)
where, $\tilde{\bm{S}}_{n,G,t}^*=\mathbf{Var}_*(\bar{\bm{W}}_{n,G,t}^\ast)
=
\frac{1}{n}
\sum_{i=1}^n 
\tilde{E}_{it}^{(thr)2}\, \bm{X}_i^\top\bm{X}_i $, with $\tilde{E}_{it}^{(thr)}$ denote the $(i,t)$-th entry of $\tilde{E}^{(thr)}=Y-X\tilde{A}_n^{(thr)}$ and $\Psi_{tt}$ denote the $T\times T$ matrix with a $1$ in position $(t,t)$ and
$0$ elsewhere.
\end{lemma}

Proof of Lemma \ref{lem:closevariances} Note that
\[
\Big\|\tilde{\bm S}_{n,G}^*-I_T\otimes\sigma^2 C\Big\|_F^2
=\sum_{t=1}^T \big\|\tilde{\bm S}_{n,G,t}^*-\sigma^2 C\big\|_F^2.
\]
Since $T$ is fixed, it suffices to show,
\(\big\|\tilde{\bm S}_{n,G,t}^*-\sigma^2 C\big\|_F=o(1)\;\text{almost surely}\) for all $t=1,\dots,T$. Now writing,
\(
\big\|\tilde{\bm S}_{n,G,t}^*-\sigma^2 C\big\|_F\leq \big\|\tilde{\bm S}_{n,G,t}^*-\sigma^2 C_n\big\|_F+\sigma^2\big\|C_n- C\big\|_F
\) The second term is $o(1)$ due to assumption (C.3). Now that the first term is $o(1)$ almost surely, follows from Lemma A.1, A.9 of \citet{choudhury2026bootstrapping} and Lemma \ref{lem:ascontildeAn}. Hence the proof is complete. \hfill $\blacksquare$

\begin{lemma}[Convergence of leading term to Gaussian]\label{lem:gauss}
 Under the assumptions (C.1)-(C.3), we have $$\bm{W}_n\xrightarrow{d}\bm{W}\;\;\text{in}\; \mathbf{R}^{p\times T},$$  
 where $\bm{W}=[\bm{W}_1,....,\bm{W}_T]$ and $\bm{W}_j\sim N_p(\bm{0}_{p\times 1},\sigma^2C)$ independently for all $j=1,...,T.$ Equivalently we will say $\text{vec}\;(\bm{W}_n)\xrightarrow{d}\;\text{vec}\;(\bm{W})\in \mathbf{R}^{pT}$ with $\text{vec}\;(\bm{W})\sim N_{pT}(\bm{0}_{pT\times 1},\,I_T\otimes \sigma^2C)$. Alternatively we can conclude the matrix-normal representation as, 
 \[
\mathbf{W}\sim\mathcal{MN}_{p\times T}\big(\bm{0}_{p\times T},\,U=\sigma^2 C,\,V=I_T\big).
\]
\end{lemma}

Proof of Lemma \ref{lem:gauss} Write the columns of the $E$ matrix as $z_1,\dots,z_T$ (each of them is an $n$-dimensional 
vector), with 
\(
z_j = (\varepsilon_{1,j},\dots,\varepsilon_{n,j})^\top.
\)
Then,
\[
X^\top E 
=
\begin{pmatrix}
X^\top z_1 & \cdots & X^\top z_T
\end{pmatrix}_{p\times T},
\qquad
\text{and}\quad
X^\top z_j = \sum_{i=1}^n \bm{x}_i\,\varepsilon_{i,j},
\]
for all $j=1,\dots,T$, where $\bm{x}_i\in\mathbf{R}^p$ denotes the $i$-th row of $X$. Fix an index $j$. Then following the exact proof steps of Lemma A.11 of \citet{choudhury2026bootstrapping}, we can conclude that $\bm{W}_{n,j}=\frac{1}{\sqrt{n}}X^\top z_j\xrightarrow{d}\bm{W}_j \sim N_p(\bm{0},\sigma^2C)$. The columns of $\bm{W}$ are also independent which follows from the independence of the columns of $E$. Therefore it's safe to conclude that,
\[
\text{vec}\;(\bm{W}_n)\xrightarrow{d}\;\text{vec}\;(\bm{W})\sim  N_{pT}(\bm{0}_{pT\times 1},\,I_T\otimes \sigma^2C).
\]
The proof is complete. \hfill $\blacksquare$

\begin{lemma}[Convergence of PB-leading term to Gaussian]\label{lem:pbgauss}
Suppose $\mathcal{L}(\cdot)$ denote the law of the underlying random quantity and $\mathcal{E}$ denote the sigma algebra generated by $\{\varepsilon_{it}:1\le i\le n,\;\;1\le t\le T\}$. Then under assumptions (C.1)-(C.3) we have,
\[
\mathcal{L}(\bar{\bm{W}}_{n,G}^*\mid \mathcal{E})\xrightarrow{d_*}\mathcal{MN}_{p\times T}\big(\bm{0}_{p\times T},\,U=\sigma^2 C,\,V=I_T\big)\;\;\;\;\text{almost surely}
\]
\[
\text{Equivalently,}\;\mathcal{L}\Big(\text{vec}(\bar{\bm{W}}_{n,G}^*)\mid \mathcal{E}\Big)\xrightarrow{d_*}N_{pT\times 1}\big(\bm{0}_{pT\times 1},\,I_T\;\otimes\sigma^2 C\big)\;\;\;\;\text{almost surely}
\]
Here, $d_*$ denote convergence in distribution conditioned on the $\{\varepsilon_{it}:1\le i\le n,\;\;1\le t\le T\}$.
\end{lemma}

Proof of Lemma \ref{lem:pbgauss} The idea of the proof is similar to Lemma \ref{lem:gauss} with application of Lemma A.1, A.11 of \citet{choudhury2026bootstrapping}, Lemma  \ref{lem:concenWn}, \ref{lem:ascontildeAn} and  \ref{lem:closevariances}. Hence we skip the details. \hfill $\blacksquare$

\begin{lemma}\label{lem:argmin}
Suppose that $\{U_n(\cdot)\}_{n\geq1}$ and $U_\infty(\cdot)$ are
convex stochastic processes on $\mathbf{R}^{p\times T}$ such that
$U_\infty(\cdot)$ has an almost surely unique minimizer
$B_\infty$. Assume that:

\begin{enumerate}
\item[(a)] every finite-dimensional distribution of $U_n(\cdot)$
converges to that of $U_\infty(\cdot)$. That is, for every
$k\in\mathbb N$ and every
$\{B_1,\ldots,B_k\}\subset\mathbf{R}^{p\times T}$,
\[
\big(U_n(B_1),\ldots,U_n(B_k)\big)
\xrightarrow{d}
\big(U_\infty(B_1),\ldots,U_\infty(B_k)\big);
\]

\item[(b)] $\{U_n(\cdot)\}_{n\geq1}$ is equicontinuous on compact
sets in probability. That is, for every $\epsilon,\eta,M>0$,
there exists $\delta>0$ such that
\[
\limsup_{n\to\infty}
\mathbf P\left(
\sup_{\substack{
\|B_1-B_2\|_F<\delta\\
\max\{\|B_1\|_F,\|B_2\|_F\}<M}}
|U_n(B_1)-U_n(B_2)|>\eta
\right)
<\epsilon.
\]
\end{enumerate}

Then, if $B_n$ is a minimizer of $U_n$, we have
\[
B_n\xrightarrow{d}B_\infty.
\]
\end{lemma}

Proof of Lemma \ref{lem:argmin}
This result follows from Lemma A.14 of
\citet{choudhury2026bootstrapping}.
\hfill $\blacksquare$

\begin{lemma}[Generalized Wedin's $sin\Theta$ theorem]
\label{lem:genwedin}
Let $A,\widehat A\in\mathbf{R}^{p\times T}$, and respectively denote the ordered singular values of $A$ and $\widehat A$ by
\[
\sigma_1(A)\geq\cdots\geq\sigma_m(A)\;\text{and}\;
\sigma_1(\widehat A)\geq\cdots\geq\sigma_m(\widehat A),
\]
respectively. Fix integers
\(1\leq r\leq s\leq \operatorname{rank}(A)
\) and assume that
\[
\min\Big\{
\sigma_{r-1}^2(A)-\sigma_r^2(A),\,
\sigma_s^2(A)-\sigma_{s+1}^2(A)
\Big\}>0,
\]
where the conventions
\(\sigma_0^2(A):=\infty,\;\text{and}\;
\sigma_{\operatorname{rank}(A)+1}^2(A):=-\infty
\) are adopted. Let
\(d:=s-r+1,
\) and define,
\[
V=(\bm v_r,\bm v_{r+1},\ldots,\bm v_s)
\in\mathbf{R}^{T\times d},
\quad
\widehat V
=
(\widehat{\bm v}_r,\widehat{\bm v}_{r+1},\ldots,
\widehat{\bm v}_s)
\in\mathbf{R}^{T\times d}
\]
such that they have orthonormal columns satisfying
\[
A\bm v_j=\sigma_j(A)\bm u_j,
\qquad
\widehat A\widehat{\bm v}_j
=
\sigma_j(\widehat A)\widehat{\bm u}_j,
\qquad
j=r,\ldots,s.
\]
Then
\[
\|\sin\Theta(\widehat V,V)\|_F
\leq
\frac{
2\bigl(
2\sigma_1(A)+\|\widehat A-A\|_{\mathrm{op}}
\bigr)
\min\!\left\{
d^{1/2}\|\widehat A-A\|_{\mathrm{op}},
\|\widehat A-A\|_F
\right\}
}{
\min\!\left\{
\sigma_{r-1}^2(A)-\sigma_r^2(A),
\sigma_s^2(A)-\sigma_{s+1}^2(A)
\right\}
}.
\]
Moreover, there exists an orthogonal matrix
\(\widehat O\in\mathbf{R}^{d\times d}
\) such that
\[
\|\widehat V\widehat O-V\|_F
\leq
\frac{
2^{3/2}\bigl(
2\sigma_1(A)+\|\widehat A-A\|_{\mathrm{op}}
\bigr)
\min\!\left\{
d^{1/2}\|\widehat A-A\|_{\mathrm{op}},
\|\widehat A-A\|_F
\right\}
}{
\min\!\left\{
\sigma_{r-1}^2(A)-\sigma_r^2(A),
\sigma_s^2(A)-\sigma_{s+1}^2(A)
\right\}
}.
\]
\end{lemma}

Proof of Lemma \ref{lem:genwedin}
This result is stated as Theorem 4 of
\citet{YuWangSamworth2015}.
\hfill $\blacksquare$

\begin{remark}[Application to repeated singular-value blocks]
\label{rem:genwedin-block}
The above result is particularly useful when
the nonzero singular values of $A$ are allowed to have arbitrary
multiplicities. Specifically, for each $\ell=1,\ldots,s$, define the starting and ending indices of
the $\ell$th singular-value block by
\[
a_\ell
:=
1+\sum_{k=1}^{\ell-1}q_k,
\quad
b_\ell
:=
\sum_{k=1}^{\ell}q_k.
\]
Since the singular value $\mu_\ell$ has multiplicity $q_\ell$, the
ordered singular values of $A$ satisfy
\[
\sigma_{a_\ell}(A)
=
\sigma_{a_\ell+1}(A)
=
\cdots
=
\sigma_{b_\ell}(A)
=
\mu_\ell.
\]
Moreover,
\(b_\ell-a_\ell+1
=
\sum_{k=1}^{\ell}q_k
-
\left(1+\sum_{k=1}^{\ell-1}q_k\right)
+1
=
q_\ell.
\) Thus, the $\ell$th distinct positive singular-value block occupies
exactly the indices
\(a_\ell,\ldots,b_\ell,
\) and its dimension is $q_\ell$.
Applying Lemma~\ref{lem:genwedin} with
\(r=a_\ell,\; s=b_\ell,\; d=q_\ell,
\) gives a perturbation bound for the entire right singular subspace
corresponding to the repeated singular value $\mu_\ell$. The required
gap condition involves only the separation of this block from the
adjacent distinct singular-value blocks. In particular, for
$1<\ell<s$,
\[
\min\left\{
\sigma_{a_\ell-1}^2(A)-\sigma_{a_\ell}^2(A),
\,
\sigma_{b_\ell}^2(A)-\sigma_{b_\ell+1}^2(A)
\right\}
=
\min\left\{
\mu_{\ell-1}^2-\mu_\ell^2,
\,
\mu_\ell^2-\mu_{\ell+1}^2
\right\}>0.
\]
Analogous expressions hold for the first and last nonzero
singular-value blocks.\\

Consequently, the individual singular vectors within
such a block need not be uniquely identified; the relevant object is
the singular subspace, measured through
\(\|\sin\Theta(\widehat V_\ell,V_\ell)\|_F.
\) The corresponding orthogonal alignment result in Lemma
\ref{lem:genwedin} allows comparison of particular orthonormal bases
only up to an orthogonal transformation within the block. We will use this result to
control the perturbation of the left and right singular subspaces of
$\tilde A_n$ corresponding to each distinct positive singular value
$\mu_\ell$. In particular, since
\[
\|\tilde A_n-A\|_F
=
o\!\bigl(n^{-1/2}\log n\bigr)
\qquad\text{almost surely},
\]
the numerator in the bound is of order
$o(n^{-1/2}\log n)$, while the blockwise singular-value gaps are fixed
and strictly positive. Hence,
\[
\|\sin\Theta(\widetilde V_{\ell,n},V_\ell)\|_F
=
o\!\bigl(n^{-1/2}\log n\bigr)
\qquad\text{almost surely},
\]
and an analogous conclusion holds for the corresponding left singular
subspaces.
\end{remark}

\begin{lemma}[Small singular values determined by the bottom block]
\label{lem:smallsingblock}
Let $m=\min(p,T)$ and let
\[
M=
\begin{pmatrix}
B & C\\[1mm]
D & E
\end{pmatrix}
\in\mathbf{R}^{p\times T},
\]
where
\(B\in\mathbf{R}^{r\times r},
C\in\mathbf{R}^{r\times(T-r)},
D\in\mathbf{R}^{(p-r)\times r},
E\in\mathbf{R}^{(p-r)\times(T-r)}.
\) Assume that $B$ is invertible and
\(\sigma_{\min}(B)\longrightarrow\infty,
\) while $\|C\|_{\mathrm{op}}$, $\|D\|_{\mathrm{op}}$ and
$\|E\|_{\mathrm{op}}$ are uniformly bounded. Then, for
$k=1,\dots,m-r$,
\[
\sigma_{r+k}(M)
=
\sigma_k(E)+o(1).
\]
\end{lemma}
\noindent
\textit{Proof of Lemma \ref{lem:smallsingblock}:}
Define
\[
L:=
\begin{pmatrix}
I_r & 0\\
DB^{-1} & I_{p-r}
\end{pmatrix},
\qquad
\widetilde M:=
\begin{pmatrix}
B & C\\
0 & E-DB^{-1}C
\end{pmatrix}.
\]
Then $L\in\mathbf{R}^{p\times p}$, $\widetilde M\in\mathbf{R}^{p\times T}$,
and
\(L\widetilde M
=
\begin{pmatrix}
B & C\\
D & E
\end{pmatrix}
=M.
\) Put
\(S:=E-DB^{-1}C.
\) Since $B$ is invertible,
\[
\|S\|_{\mathrm{op}}
\le
\|E\|_{\mathrm{op}}
+
\|D\|_{\mathrm{op}}\|B^{-1}\|_{\mathrm{op}}\|C\|_{\mathrm{op}}
=
\|E\|_{\mathrm{op}}
+
\frac{\|D\|_{\mathrm{op}}\|C\|_{\mathrm{op}}}
{\sigma_{\min}(B)}.
\]
By assumption, $\|C\|_{\mathrm{op}}$, $\|D\|_{\mathrm{op}}$ and
$\|E\|_{\mathrm{op}}$ are uniformly bounded. Hence
\(\|S\|_{\mathrm{op}}=O(1).
\) Now write
\[
L=I_p+K,
\qquad
K=
\begin{pmatrix}
0 & 0\\
DB^{-1} & 0
\end{pmatrix}.
\]
Therefore
\(\|K\|_{\mathrm{op}}
\le
\frac{\|D\|_{\mathrm{op}}}{\sigma_{\min}(B)}
=o(1).
\) Consequently,
\(\|L\|_{\mathrm{op}}
\le
1+\frac{\|D\|_{\mathrm{op}}}{\sigma_{\min}(B)}
\) and
\[
\sigma_{\min}(L)
\ge 1-\|K\|_{op}\ge 
1-\frac{\|D\|_{\mathrm{op}}}{\sigma_{\min}(B)}.
\]
For sufficiently large $n$, the latter quantity is positive. Since
$M=L\widetilde M$, the singular-value inequalities
\[
\sigma_i(AX)\le \|A\|_{\mathrm{op}}\sigma_i(X),
\qquad
\sigma_i(AX)\ge
\sigma_{\min}(A)\sigma_i(X)
\]
give, for $i=1,\dots,m$,
\begin{align}
\left(
1-\frac{\|D\|_{\mathrm{op}}}{\sigma_{\min}(B)}
\right)
\sigma_i(\widetilde M)
&\le
\sigma_i(M)\le
\left(
1+\frac{\|D\|_{\mathrm{op}}}{\sigma_{\min}(B)}
\right)
\sigma_i(\widetilde M).
\label{eqn:rectangular_L_bound}
\end{align}
We next analyze the singular values of $\widetilde M$. Since
$\widetilde M\in\mathbf{R}^{p\times T}$,
the matrix $\widetilde M^\top\widetilde M$ is $T\times T$ and
\[
\widetilde M^\top\widetilde M
=
\begin{pmatrix}
B^\top B & B^\top C\\
C^\top B & C^\top C+S^\top S
\end{pmatrix}.
\]
Define
\[
H:=
\begin{pmatrix}
B^\top B & 0\\
0 & S^\top S
\end{pmatrix},
\qquad
J:=
\begin{pmatrix}
0 & B^\top C\\
C^\top B & C^\top C
\end{pmatrix}.
\]
Then
\(\widetilde M^\top\widetilde M=H+J.
\) Rather than treating $J$ as a small perturbation, we remove the
off-diagonal block by a congruence transformation. Define
\[
T^\prime:=
\begin{pmatrix}
I_r & 0\\
-C^\top B(B^\top B)^{-1} & I_{T-r}
\end{pmatrix}.
\]
Since $B$ is invertible, $T^\prime$ is invertible. Moreover,
\(B^\top B(B^\top B)^{-1}B^\top C=B^\top C.
\) A direct multiplication therefore gives
\[
\widetilde M^\top\widetilde M
=
T^{\prime-1}H(T^{\prime-1})^\top.
\]
To see that $T^{-1}$ is close to the identity, write
\[
T^\prime=I_T+K,
\qquad
K=
\begin{pmatrix}
0 & 0\\
-C^\top B(B^\top B)^{-1} & 0
\end{pmatrix}.
\]
Since $K^2=0$, we have 
\(T^{\prime-1}=I_T-K.
\)
Furthermore,
\[
\|K\|_{\mathrm{op}}
\le
\|C^\top B(B^\top B)^{-1}\|_{\mathrm{op}}
=
\|C^\top(B^{-1})^\top\|_{\mathrm{op}}
\le
\frac{\|C\|_{\mathrm{op}}}{\sigma_{\min}(B)}.
\]
Thus
\(\|T^{\prime-1}\|_{\mathrm{op}}
\le
1+
\frac{\|C\|_{\mathrm{op}}}{\sigma_{\min}(B)}
\)
and
\(\sigma_{\min}(T^{\prime-1})
\ge
1-
\frac{\|C\|_{\mathrm{op}}}{\sigma_{\min}(B)}.
\) Since $\widetilde M^\top\widetilde M
=
T^{\prime-1}H(T^{\prime-1})^\top$, the eigenvalue inequalities for congruence transformations imply
\[
\sigma_{\min}(T^{\prime-1})^2\lambda_i(H)
\le
\lambda_i(\widetilde M^\top\widetilde M)
\le
\|T^{\prime-1}\|_{\mathrm{op}}^2\lambda_i(H),
\]
for every $i=1,\dots,T$. Hence
\begin{align}
\left(
1-\frac{\|C\|_{\mathrm{op}}}{\sigma_{\min}(B)}
\right)^2
\lambda_i(H)
\le
\lambda_i(\widetilde M^\top\widetilde M)
\le
\left(
1+\frac{\|C\|_{\mathrm{op}}}{\sigma_{\min}(B)}
\right)^2
\lambda_i(H).
\label{eqn:rectangular_congruence}
\end{align}
We now identify the relevant eigenvalues of $H$. The eigenvalues of
$B^\top B$ are
\(\sigma_1(B)^2,\dots,\sigma_r(B)^2,
\) while those of $S^\top S$ are
\(\sigma_1(S)^2,\dots,\sigma_{T-r}(S)^2.
\) Since
\(\sigma_{\min}(B)\longrightarrow\infty
\) and $\|S\|_{\mathrm{op}}=O(1)$, we have
\[
\sigma_r(B)^2\longrightarrow\infty,
\qquad
\sigma_1(S)^2=O(1).
\]
Therefore, for sufficiently large $n$, all $r$ eigenvalues of
$B^\top B$ are strictly larger than all eigenvalues of $S^\top S$.
Consequently,
\[
\lambda_{r+k}(H)=\sigma_k(S)^2,
\qquad
k=1,\dots,T-r.
\]
Since $M\in\mathbf{R}^{p\times T}$ has only
$m=\min(p,T)$ singular values, the indices $r+k$ relevant to
$\sigma_{r+k}(M)$ must satisfy $r+k\leq m$. Hence
\(k=1,\dots,m-r.
\) Finally,
\(m-r=\min(p,T)-r=\min(p-r,T-r),
\) which is precisely the number of singular values of the rectangular
matrix $S\in\mathbf{R}^{(p-r)\times(T-r)}$.
For these values of $k$,
\(\lambda_{r+k}(H)=\sigma_k(S)^2.
\) Taking $i=r+k$ in \eqref{eqn:rectangular_congruence}, we obtain
\[
\left(
1-\frac{\|C\|_{\mathrm{op}}}{\sigma_{\min}(B)}
\right)^2
\sigma_k(S)^2
\le
\sigma_{r+k}(\widetilde M)^2
\le
\left(
1+\frac{\|C\|_{\mathrm{op}}}{\sigma_{\min}(B)}
\right)^2
\sigma_k(S)^2.
\]
Since $\|C\|_{\mathrm{op}}/\sigma_{\min}(B)\to0$, taking square roots gives
\[
\sigma_{r+k}(\widetilde M)
=
\sigma_k(S)
\left(
1+
O\left(
\frac{\|C\|_{\mathrm{op}}}{\sigma_{\min}(B)}
\right)
\right).
\]
Because $\sigma_k(S)\le\|S\|_{\mathrm{op}}=O(1)$, this implies
\[
\sigma_{r+k}(\widetilde M)
=
\sigma_k(S)
+
O\left(
\frac{\|C\|_{\mathrm{op}}}{\sigma_{\min}(B)}
\right).
\label{eqn:Stilde}
\]
It remains to replace $S$ by $E$. Since
\(S-E=-DB^{-1}C,
\) we have
\(\|S-E\|_{\mathrm{op}}
\le
\frac{\|D\|_{\mathrm{op}}\|C\|_{\mathrm{op}}}
{\sigma_{\min}(B)}.
\) By Weyl's inequality for singular values,
\[
|\sigma_k(S)-\sigma_k(E)|
\le
\|S-E\|_{\mathrm{op}},
\]
and therefore
\[
\sigma_k(S)
=
\sigma_k(E)
+
O\left(
\frac{\|D\|_{\mathrm{op}}\|C\|_{\mathrm{op}}}
{\sigma_{\min}(B)}
\right).
\]
Combining this with earlier expression gives:
\[
\sigma_{r+k}(\widetilde M)
=
\sigma_k(E)
+
O\left(
\frac{
\|C\|_{\mathrm{op}}
+
\|C\|_{\mathrm{op}}\|D\|_{\mathrm{op}}
}{
\sigma_{\min}(B)
}
\right).
\]
Since $\|C\|_{\mathrm{op}}$ and $\|D\|_{\mathrm{op}}$ are uniformly bounded,
\[
\sigma_{r+k}(\widetilde M)
=
\sigma_k(E)+o(1),
\qquad
k=1,\dots,m-r.
\]
Finally, using \eqref{eqn:rectangular_L_bound} with $\frac{\|D\|_{\mathrm{op}}}{\sigma_{\min}(B)}\longrightarrow0$ and $\sigma_{r+k}(\widetilde M)=O(1)$,
\[
\sigma_{r+k}(M)
=
\sigma_{r+k}(\widetilde M)
+
o(1),
\qquad
k=1,\dots,m-r,
\]
Hence
\[
\sigma_{r+k}(M)
=
\sigma_k(E)+o(1),
\qquad
k=1,\dots,m-r.
\]
This completes the proof.
\hfill $\blacksquare$

\begin{lemma}[Operator Characterization of Subspace Containment]
\label{lem:subspace-containment}
Let $\mathcal{U}$ and $\mathcal{K}$ be linear subspaces of $\mathbf{R}^p$, and let $P_{\mathcal{U}}$ and $P_{\mathcal{K}}$ denote the orthogonal projectors onto $\mathcal{U}$ and $\mathcal{K}$, respectively. Let $P_{\mathcal{K}^\perp} := I_p - P_{\mathcal{K}}$ be the orthogonal projector onto $\mathcal{K}^\perp$. Then,
\begin{equation}
\label{eq:containment-equiv}
\mathcal{U} \subseteq \mathcal{K} 
\iff 
P_{\mathcal{K}^\perp} P_{\mathcal{U}} = \mathbf{0}_{p \times p}.
\end{equation}
In particular, if $U \in \mathbf{R}^{p \times q}$ has orthonormal columns spanning $\mathcal{U}$ such that $P_{\mathcal{U}} = UU^\top$, then
\[
\operatorname{span}(U) \subseteq \mathcal{K} 
\iff 
P_{\mathcal{K}^\perp} P_{\mathcal{U}} = \mathbf{0}_{p \times p} 
\iff 
P_{\mathcal{K}^\perp} U = \mathbf{0}_{p \times q}.
\]
\end{lemma}

Proof of Lemma \ref{lem:subspace-containment}: We establish the equivalence in \eqref{eq:containment-equiv} by proving both implications.

$(\implies)$ Suppose that $\mathcal{U} \subseteq \mathcal{K}$. Let $\bm{x} \in \mathbf{R}^p$ be arbitrary, and define $\bm{y} := P_{\mathcal{U}} \bm{x}$. Since $P_{\mathcal{U}}$ is the orthogonal projector onto $\mathcal{U}$, we have $\bm{y} \in \operatorname{range}(P_{\mathcal{U}}) = \mathcal{U}$. The inclusion $\mathcal{U} \subseteq \mathcal{K}$ implies that $\bm{y} \in \mathcal{K}$. By the orthogonal direct sum decomposition $\mathbf{R}^p = \mathcal{K} \oplus \mathcal{K}^\perp$, the subspace $\mathcal{K}$ coincides with the null space of $P_{\mathcal{K}^\perp}$, so that
\[
P_{\mathcal{K}^\perp} \bm{y} = P_{\mathcal{K}^\perp} (P_{\mathcal{U}} \bm{x}) = (P_{\mathcal{K}^\perp} P_{\mathcal{U}}) \bm{x} = \bm{0}.
\]
Since this holds for every $\bm{x} \in \mathbf{R}^p$, it follows that $P_{\mathcal{K}^\perp} P_{\mathcal{U}} = \mathbf{0}_{p \times p}$.

$(\impliedby)$ Conversely, suppose that $P_{\mathcal{K}^\perp} P_{\mathcal{U}} = \mathbf{0}_{p \times p}$. Take an arbitrary vector $\bm{u} \in \mathcal{U}$. Because $P_{\mathcal{U}}$ acts as the identity operator on $\mathcal{U}$, we have $P_{\mathcal{U}} \bm{u} = \bm{u}$. Multiplying by $P_{\mathcal{K}^\perp}$ from the left yields
\[
P_{\mathcal{K}^\perp} \bm{u} = P_{\mathcal{K}^\perp} (P_{\mathcal{U}} \bm{u}) = (P_{\mathcal{K}^\perp} P_{\mathcal{U}}) \bm{u} = \mathbf{0}.
\]
Using $P_{\mathcal{K}^\perp} = I_p - P_{\mathcal{K}}$, this implies $\bm{u} - P_{\mathcal{K}}\bm{u} = \bm{0}$, or equivalently $P_{\mathcal{K}}\bm{u} = \bm{u}$. Hence, $\bm{u} \in \operatorname{range}(P_{\mathcal{K}}) = \mathcal{K}$. Because $\bm{u} \in \mathcal{U}$ was arbitrary, we conclude that $\mathcal{U} \subseteq \mathcal{K}$.

Finally, for the column-wise formulation with $P_{\mathcal{U}} = UU^\top$ and $U^\top U = I_q$, if $P_{\mathcal{K}^\perp} P_{\mathcal{U}} = \mathbf{0}_{p \times p}$, multiplying on the right by $U$ gives
\[
P_{\mathcal{K}^\perp} U = P_{\mathcal{K}^\perp} (U U^\top U) = (P_{\mathcal{K}^\perp} P_{\mathcal{U}}) U = \mathbf{0}_{p \times q}.
\]
Conversely, if $P_{\mathcal{K}^\perp} U = \mathbf{0}_{p \times q}$, multiplying on the right by $U^\top$ gives $P_{\mathcal{K}^\perp} P_{\mathcal{U}} = (P_{\mathcal{K}^\perp} U) U^\top = \mathbf{0}_{p \times p}$. The proof is complete. \hfill$\blacksquare$

\begin{lemma}[Subdifferential of the Projected Nuclear Norm at the Zero Block]
\label{lem:subdifferential-zero-block}
Let $U_0 \in \mathbf{R}^{p \times (p - r_0)}$ and $V_0 \in \mathbf{R}^{T \times (T - r_0)}$ be fixed matrices with orthonormal columns ($U_0^\top U_0 = I_{p - r_0}$ and $V_0^\top V_0 = I_{T - r_0}$). Consider the convex function $g: \mathbf{R}^{p \times T} \to \mathbf{R}$ defined by
\[
g(U) := \|U_0^\top U V_0\|_*.
\]
If $\bar{U} \in \mathbf{R}^{p \times T}$ satisfies the condition $U_0^\top \bar{U} V_0 = \mathbf{0}_{(p - r_0) \times (T - r_0)}$, then the subdifferential of $g$ evaluated at $\bar{U}$ with respect to the standard trace inner product $\langle A, B \rangle = \operatorname{tr}(A^\top B)$ is given by
\begin{equation}
\label{eq:subdiff-projected-result}
\partial g(\bar{U}) = \partial \|U_0^\top \bar{U} V_0\|_* = \left\{ U_0 \Omega V_0^\top : \Omega \in \mathbf{R}^{(p - r_0) \times (T - r_0)}, \; \|\Omega\|_{\mathrm{op}} \le 1 \right\}.
\end{equation}
\end{lemma}
Proof of Lemma \ref{lem:subdifferential-zero-block}: We decompose $g(U) = (f \circ \mathcal{A})(U)$, where:
\begin{enumerate}[label=(\roman*)]
    \item $\mathcal{A}: \mathbf{R}^{p \times T} \to \mathbf{R}^{(p - r_0) \times (T - r_0)}$ is the linear mapping defined by $\mathcal{A}(U) = U_0^\top U V_0$, and
    \item $f: \mathbf{R}^{(p - r_0) \times (T - r_0)} \to \mathbf{R}$ is the nuclear norm function $f(M) = \|M\|_*$.
\end{enumerate}

\medskip
\noindent
\textbf{Step 1: Subdifferential of the Nuclear Norm at the Zero Matrix.} \\
Let $\mathbf{0} := \mathbf{0}_{(p - r_0) \times (T - r_0)}$. By definition, a matrix $\Omega \in \mathbf{R}^{(p - r_0) \times (T - r_0)}$ belongs to $\partial f(\mathbf{0})$ if and only if it satisfies the subgradient inequality for all $M \in \mathbf{R}^{(p - r_0) \times (T - r_0)}$:
\[
f(M) \ge f(\mathbf{0}) + \langle \Omega, M - \mathbf{0} \rangle \iff \|M\|_* \ge \operatorname{tr}(\Omega^\top M).
\]
Taking the supremum over all $M \neq \mathbf{0}$ yields:
\(\sup_{M \neq \mathbf{0}} \frac{\operatorname{tr}(\Omega^\top M)}{\|M\|_*} \le 1.
\) By matrix norm duality, the dual norm of the nuclear norm $\|\cdot\|_*$ is the spectral/operator norm $\|\cdot\|_{\mathrm{op}}$:
\[
\|\Omega\|_{\mathrm{op}} = \sup_{\|M\|_* \le 1} \operatorname{tr}(\Omega^\top M).
\]
Consequently, the inequality holds for all $M$ if and only if $\|\Omega\|_{\mathrm{op}} \le 1$. That is,
\begin{equation}
\label{eq:subdiff-f-zero}
\partial f(\mathbf{0}) = \left\{ \Omega \in \mathbf{R}^{(p - r_0) \times (T - r_0)} : \|\Omega\|_{\mathrm{op}} \le 1 \right\}.
\end{equation}

\medskip
\noindent
\textbf{Step 2: Derivation of the Adjoint Operator $\mathcal{A}^*$.} \\
The adjoint operator $\mathcal{A}^*: \mathbf{R}^{(p - r_0) \times (T - r_0)} \to \mathbf{R}^{p \times T}$ is uniquely determined by the relation
\[
\langle \Omega, \mathcal{A}(U) \rangle = \langle \mathcal{A}^*(\Omega), U \rangle \quad \text{for all } \Omega \in \mathbf{R}^{(p - r_0) \times (T - r_0)}, \; U \in \mathbf{R}^{p \times T}.
\]
Using the cyclic permutation invariance of the trace:
\begin{align*}
\langle \Omega, \mathcal{A}(U) \rangle 
&= \operatorname{tr}\big(\Omega^\top \mathcal{A}(U)\big)= \operatorname{tr}\big(\Omega^\top (U_0^\top U V_0)\big)= \operatorname{tr}\big((V_0 \Omega^\top U_0^\top) U\big) \\
&= \operatorname{tr}\big((U_0 \Omega V_0^\top)^\top U\big)= \langle U_0 \Omega V_0^\top, U \rangle.
\end{align*}
Because this holds for all $U$, the adjoint operator is: $\mathcal{A}^*(\Omega) = U_0 \Omega V_0^\top.$

\medskip
\noindent
\textbf{Step 3: Application of the Subdifferential Chain Rule.} \\
To establish the chain rule, we verify the regularity conditions of Theorem~23.9 of \citet{rockafellar1997convex} in the finite-dimensional Euclidean space of matrices equipped with the trace inner product $\langle X, Y \rangle = \operatorname{tr}(X^\top Y)$. In the notation of Theorem~23.9, the domain space is $\mathbf{R}^n \equiv \mathbf{R}^{p \times T}$, the target space is $\mathbf{R}^m \equiv \mathbf{R}^{(p - r_0) \times (T - r_0)}$, the linear mapping is $A \equiv \mathcal{A}: U \mapsto U_0^\top U V_0$, and the convex function is $h \equiv f = \|\cdot\|_*$. 

First, the nuclear norm $f$ is convex, finite everywhere on $\mathbf{R}^{(p - r_0) \times (T - r_0)}$ and satisfies $f(M) \ge 0$, so its effective domain is the entire ambient space, $\operatorname{dom} f = \mathbf{R}^{(p - r_0) \times (T - r_0)}$. Consequently, its relative interior coincides with the full space, $\operatorname{ri}(\operatorname{dom} f) = \mathbf{R}^{(p - r_0) \times (T - r_0)}$. Because $\mathcal{A}$ is linear, $\mathcal{A}(\mathbf{0}) = \mathbf{0} \in \operatorname{range}(\mathcal{A})$, ensuring that $\operatorname{range}(\mathcal{A}) \cap \operatorname{ri}(\operatorname{dom} f) \ne \emptyset$ is satisfied. Therefore, the subdifferential chain rule holds with exact set equality everywhere on $\mathbf{R}^{p \times T}$:
\[
\partial g(U) = \partial (f \circ \mathcal{A})(U) = \mathcal{A}^*\big(\partial f(\mathcal{A}(U))\big) = \left\{ \mathcal{A}^*(\Omega) : \Omega \in \partial f(\mathcal{A}(U)) \right\}.
\]
Evaluating this at $U = \bar{U}$, we use the hypothesis that $\mathcal{A}(\bar{U}) = U_0^\top \bar{U} V_0 = \mathbf{0}$. Substituting \eqref{eq:subdiff-f-zero}  gives:
\begin{align*}
\partial g(\bar{U}) 
&= \mathcal{A}^*\big(\partial f(\mathbf{0})\big) \\
&= \left\{ \mathcal{A}^*(\Omega) : \Omega \in \mathbf{R}^{(p - r_0) \times (T - r_0)}, \; \|\Omega\|_{\mathrm{op}} \le 1 \right\} \\
&= \left\{ U_0 \Omega V_0^\top : \Omega \in \mathbf{R}^{(p - r_0) \times (T - r_0)}, \; \|\Omega\|_{\mathrm{op}} \le 1 \right\},
\end{align*}
which completes the proof. \hfill $\blacksquare$

\begin{lemma}[Point Mass of the Inactive Block at the Origin]
\label{lem:point-mass-inactive-block}
Let $C \succ 0$, $\lambda_0 > 0$, and let $W \in \mathbf{R}^{p \times T}$ have columns $W_j \overset{\mathrm{iid}}{\sim} \mathcal{N}_p(\bm{0}, \sigma^2 C)$. Let $U^*$ denote the almost surely unique minimizer of
\begin{equation}
\label{eq:obj-pointmass-lem}
H(U) = -2\,\operatorname{tr}(U^\top W) + \operatorname{tr}(U^\top C U) + \lambda_0 \sum_{k=1}^{r_0} \bm{u}_k^\top U \bm{v}_k + \lambda_0 \|U_0^\top U V_0\|_*,
\end{equation}
and define the inactive residual test statistic $T_{r_0} := \|U_0^\top U^* V_0\|_{\mathrm{F}}^2.$ Then, the distribution of $T_{r_0}$ exhibits a strictly positive point mass at the origin:
\[
\mathbf{P}(T_{r_0} = 0) > 0.
\]
In particular, the cumulative distribution function $F_{r_0}(t) = \mathbf{P}(T_{r_0} \le t)$ is discontinuous at $t = 0$ with an atom of size $F_{r_0}(0) > 0$.
\end{lemma}

Proof of Lemma \ref{lem:point-mass-inactive-block}: By definition, $T_{r_0} = 0$ if and only if $U_0^\top U^* V_0 = \mathbf{0}_{(p - r_0) \times (T - r_0)}$. Define the linear subspace of matrices whose projection onto the inactive block vanishes:
\[
\mathcal{M}_0 := \left\{ U \in \mathbf{R}^{p \times T} : U_0^\top U V_0 = \mathbf{0}_{(p - r_0) \times (T - r_0)} \right\}.
\]
For any $U \in \mathcal{M}_0$, the non-smooth term in \eqref{eq:obj-pointmass-lem} satisfies $\|U_0^\top U V_0\|_* = \|\mathbf{0}\|_* = 0$. Consequently, the restriction of the objective functional $H$ to $\mathcal{M}_0$ is strictly convex, smooth, and quadratic:
\[
H|_{\mathcal{M}_0}(U) = -2\,\operatorname{tr}(U^\top W) + \operatorname{tr}(U^\top C U) + \lambda_0 \operatorname{tr}(U_{\mathrm{act}}^\top U V_{\mathrm{act}}),
\]
where $U_{\mathrm{act}} = [\bm{u}_1, \dots, \bm{u}_{r_0}]$ and $V_{\mathrm{act}} = [\bm{v}_1, \dots, \bm{v}_{r_0}]$. Because $C \succ 0$, the restricted minimization problem
\(\min_{U \in \mathcal{M}_0} H|_{\mathcal{M}_0}(U)
\) admits a unique minimizer $\bar{U} \in \mathcal{M}_0$. Because the objective is quadratic and linear in $W$, $\bar{U} \equiv \bar{U}(W)$ is a deterministic linear mapping of the matrix Gaussian noise $W$. By standard convex analysis, the restricted minimizer $\bar{U} \in \mathcal{M}_0$ is the unconstrained global minimizer of $H$ over all of $\mathbf{R}^{p \times T}$ (which implies $U^* = \bar{U}$, and thus $U_0^\top U^* V_0 = \mathbf{0}$) if and only if the zero matrix belongs to the subdifferential of $H$ at $\bar{U}$:
\begin{equation}
\label{eq:global-foc}
\mathbf{0} \in \partial H(\bar{U}).
\end{equation}
Differentiating \eqref{eq:obj-pointmass-lem} at $\bar{U} \in \mathcal{M}_0$:
\[
\partial H(\bar{U}) = -2W + 2C\bar{U} + \lambda_0 U_{\mathrm{act}} V_{\mathrm{act}}^\top + \lambda_0 \, \partial \|U_0^\top \bar{U} V_0\|_*.
\]
Because $U_0^\top \bar{U} V_0 = \mathbf{0}$, the subdifferential of the nuclear norm at the zero matrix is the entire dual unit ball under the operator norm (see Lemma \ref{lem:subdifferential-zero-block}):
\[
\partial \|U_0^\top \bar{U} V_0\|_* = \left\{ U_0 \Omega V_0^\top : \Omega \in \mathbf{R}^{(p - r_0) \times (T - r_0)}, \; \|\Omega\|_{\mathrm{op}} \le 1 \right\}.
\]
Therefore, condition \eqref{eq:global-foc} holds if and only if there exists a matrix $\Omega \in \mathbf{R}^{(p - r_0) \times (T - r_0)}$ satisfying $\|\Omega\|_{\mathrm{op}} \le 1$ such that
\begin{equation}
\label{eq:subgrad-inclusion}
2W - 2C\bar{U} - \lambda_0 U_{\mathrm{act}} V_{\mathrm{act}}^\top = \lambda_0 U_0 \Omega V_0^\top.
\end{equation}
Multiplying \eqref{eq:subgrad-inclusion} from the left by $U_0^\top$ and from the right by $V_0$, we isolate the component on the inactive subspace. Using the orthogonality relations $U_0^\top U_{\mathrm{act}} = \mathbf{0}$ and $V_{\mathrm{act}}^\top V_0 = \mathbf{0}$, together with $U_0^\top U_0 = I_{p - r_0}$ and $V_0^\top V_0 = I_{T - r_0}$, the left-hand side reduces to:
\[
U_0^\top \left( 2W - 2C\bar{U} - \lambda_0 U_{\mathrm{act}} V_{\mathrm{act}}^\top \right) V_0 = 2 U_0^\top W V_0 - 2 U_0^\top C \bar{U} V_0,
\]
and the right-hand side becomes:
\(U_0^\top \left( \lambda_0 U_0 \Omega V_0^\top \right) V_0 = \lambda_0 \Omega.
\) Solving for the matrix $\Omega$ yields:
\[
\Omega = \frac{2}{\lambda_0} \left( U_0^\top W V_0 - U_0^\top C \bar{U} V_0 \right).
\]
Consequently, the required  $\Omega$ satisfying $\|\Omega\|_{\mathrm{op}} \le 1$ exists if and only if
\begin{equation}
\label{eq:operator-norm-condition}
\left\| U_0^\top W V_0 - U_0^\top C \bar{U}(W) V_0 \right\|_{\mathrm{op}} \le \frac{\lambda_0}{2}.
\end{equation}
Define the matrix-valued random variable
\begin{equation}
\label{eq:xi-definition}
\Xi(W) := U_0^\top W V_0 - U_0^\top C \bar{U}(W) V_0 \in \mathbf{R}^{(p - r_0) \times (T - r_0)}.
\end{equation}
Because the mapping $W \mapsto \bar{U}(W)$ is linear, the transformation $\mathcal{L}: \mathbf{R}^{p \times T} \to \mathbf{R}^{(p - r_0) \times (T - r_0)}$ given by 
\[
\mathcal{L}(W) := U_0^\top W V_0 - U_0^\top C \bar{U}(W) V_0
\]
is a linear operator between finite-dimensional Euclidean spaces. Since Gaussianity and mean-zero expectations are invariant under linear transformations, we thus have $\Xi(W)$ is a centered Gaussian random matrix. The event $\{T_{r_0} = 0\}$ is implied by  the event where the dual certificate condition \eqref{eq:operator-norm-condition} is satisfied:
\[
\left\{ T_{r_0} = 0 \right\} \supseteq \left\{ W : \|\Xi(W)\|_{\mathrm{op}} \le \frac{\lambda_0}{2} \right\}.
\]
Since $\lambda_0 > 0$, the set
\[
\mathcal{B} := \left\{ M \in \mathbf{R}^{(p - r_0) \times (T - r_0)} : \|M\|_{\mathrm{op}} \le \frac{\lambda_0}{2} \right\}
\]
is a non-empty, closed, convex, and symmetric neighborhood of the origin with non-empty interior in $\mathbf{R}^{(p - r_0) \times (T - r_0)}$. Under Gaussian measure on finite-dimensional Euclidean spaces, every open neighborhood of the origin carries strictly positive probability mass. Therefore:
\[
\mathbf{P}(T_{r_0} = 0) \ge \mathbf{P}\left( \|\Xi(W)\|_{\mathrm{op}} \le \frac{\lambda_0}{2} \right) > 0.
\]
The proof is complete. \hfill $\blacksquare$

\begin{lemma}[Properties of the Differential of Proximal Operator]
\label{lem:prox-differential-properties}
Let $\widetilde{g} : \mathbf{R}^{p \times T} \to \mathbf R$ be a proper, lower semicontinuous, convex function, and let $P := \operatorname{Prox}_{\frac{1}{2}\widetilde{g}} : \mathbf{R}^{p \times T} \to \mathbf{R}^{p \times T}$ denote its proximal operator. Equip $\mathbf{R}^{p \times T}$ with the Frobenius inner product $\langle A, B \rangle = \operatorname{tr}(A^\top B)$ and induced norm $\|A\|_{\mathrm{F}} = \sqrt{\langle A, A \rangle}$. If $P$ is Fr\'echet differentiable at a point $K \in \mathbf{R}^{p \times T}$, then its Fr\'echet derivative $DP(K) \in \mathcal{L}(\mathbf{R}^{p \times T}, \mathbf{R}^{p \times T})$ is positive semi-definite and contractive. In particular, it satisfies
\begin{equation}
\label{eq:firm-nonexpansive-differential2}
\big\langle \Delta, \, DP(K)[\Delta] \big\rangle \ge \|DP(K)[\Delta]\|_{\mathrm{F}}^2 \ge 0 \qquad \text{for all } \Delta \in \mathbf{R}^{p \times T},
\end{equation}
and consequently, $\|DP(K)\|_{\mathrm{op}} \le 1$.
\end{lemma}

Proof of Lemma \ref{lem:prox-differential-properties}: Because $\frac{1}{2}\widetilde{g}$ is proper, lower semicontinuous, and convex, its proximal mapping $P$ is firmly non-expansive on $\mathbf{R}^{p \times T}$. Therefore, for every pair of matrices $X, Y \in \mathbf{R}^{p \times T}$,
\begin{equation}
\label{eq:fne-global-base}
\langle P(X) - P(Y), \, X - Y \rangle \ge \|P(X) - P(Y)\|_{\mathrm{F}}^2.
\end{equation}
Fix $K \in \mathbf{R}^{p \times T}$ where $P$ is Fr\'echet differentiable. For any arbitrary direction $\Delta \in \mathbf{R}^{p \times T}$ and scalar step size $t > 0$, set $X = K + t\Delta$ and $Y = K$. Substituting these points into \eqref{eq:fne-global-base} yields
\[
\big\langle P(K + t\Delta) - P(K), \, t\Delta \big\rangle \ge \|P(K + t\Delta) - P(K)\|_{\mathrm{F}}^2.
\]
By linearity of the inner product in its second argument, we factor out $t > 0$:
\[
t \, \big\langle P(K + t\Delta) - P(K), \, \Delta \big\rangle \ge \|P(K + t\Delta) - P(K)\|_{\mathrm{F}}^2.
\]
Dividing both sides by $t^2 > 0$ and rearranging terms inside the inner product and norm, we obtain
\[
\left\langle \frac{P(K + t\Delta) - P(K)}{t}, \, \Delta \right\rangle \ge \left\| \frac{P(K + t\Delta) - P(K)}{t} \right\|_{\mathrm{F}}^2.
\]
Since $P$ is Fr\'echet differentiable at $K$, the difference quotient converges to the directional derivative:
\[
\lim_{t \to 0^+} \frac{P(K + t\Delta) - P(K)}{t} = DP(K)[\Delta].
\]
Taking the limit as $t \to 0^+$ on both sides, the continuity of the Frobenius inner product and norm implies
\[
\langle DP(K)[\Delta], \, \Delta \rangle \ge \|DP(K)[\Delta]\|_{\mathrm{F}}^2.
\]
By the symmetry of the real Frobenius inner product and the non-negativity of squared norms, this establishes \eqref{eq:firm-nonexpansive-differential}:
\[
\big\langle \Delta, \, DP(K)[\Delta] \big\rangle \ge \|DP(K)[\Delta]\|_{\mathrm{F}}^2 \ge 0 \qquad \text{for all } \Delta \in \mathbf{R}^{p \times T}.
\]
The non-negativity $\langle \Delta, DP(K)[\Delta] \rangle \ge 0$ demonstrates that $DP(K)$ is positive semi-definite. Furthermore, applying the Cauchy--Schwarz inequality to the left-hand side of \eqref{eq:firm-nonexpansive-differential} gives
\[
\|DP(K)[\Delta]\|_{\mathrm{F}}^2 \le \big\langle \Delta, \, DP(K)[\Delta] \big\rangle \le \|\Delta\|_{\mathrm{F}} \cdot \|DP(K)[\Delta]\|_{\mathrm{F}}.
\]
For any $\Delta$ such that $\|DP(K)[\Delta]\|_{\mathrm{F}} > 0$, dividing through by $\|DP(K)[\Delta]\|_{\mathrm{F}}$ yields $\|DP(K)[\Delta]\|_{\mathrm{F}} \le \|\Delta\|_{\mathrm{F}}$ (which also holds trivially when $\|DP(K)[\Delta]\|_{\mathrm{F}} = 0$). Hence,
\[
\|DP(K)\|_{\mathrm{op}} = \sup_{\Delta \ne \mathbf{0}} \frac{\|DP(K)[\Delta]\|_{\mathrm{F}}}{\|\Delta\|_{\mathrm{F}}} \le 1,
\]
confirming that $DP(K)$ is contractive. Therefore we are done. \hfill $\blacksquare$

\begin{lemma}[Subdifferential Representation of Proximal Operator]
\label{lem:subgradient-representation}
Let $C \in \mathbf{R}^{p \times p}$ be symmetric positive definite ($C \succ 0$). Let $\bm{u}_1, \dots, \bm{u}_r \in \mathbf{R}^p$ and $\bm{v}_1, \dots, \bm{v}_r \in \mathbf{R}^T$ be orthonormal systems, and let $U_0 \in \mathbf{R}^{p \times (p-r)}$ and $V_0 \in \mathbf{R}^{T \times (T-r)}$ satisfy $U_0^\top U_0 = I_{p-r}$, $V_0^\top V_0 = I_{T-r}$, $U_0^\top \bm{u}_k = \mathbf{0}$, and $V_0^\top \bm{v}_k = \mathbf{0}$ for all $k \in \{1, \dots, r\}$, where $r < \min(p, T)$. Define the convex function $g: \mathbf{R}^{p \times T} \to \mathbf{R}$ by
\[
g(U) := \lambda_0 \sum_{k=1}^r \bm{u}_k^\top U \bm{v}_k + \lambda_0 \|U_0^\top U V_0\|_*, \qquad \lambda_0 > 0,
\]
and define $\widetilde{g}: \mathbf{R}^{p \times T} \to \mathbf{R}$ by $\widetilde{g}(M) := g(C^{-1/2}M)$. Equip $\mathbf{R}^{p \times T}$ with the Frobenius trace inner product $\langle X, Y \rangle = \operatorname{tr}(X^\top Y)$. Then:
\begin{enumerate}
    \item Every subgradient $G \in \partial g(U)$ satisfies
    \[
    G = \lambda_0 \sum_{k=1}^r \bm{u}_k \bm{v}_k^\top + \lambda_0 U_0 \Omega V_0^\top,
    \;\text{where}\;\Omega \in \mathbf{R}^{(p-r) \times (T-r)}\;\text{satisfies}\;\|\Omega\|_{\mathrm{op}} \le 1.\]
    \item The subdifferential of $\widetilde{g}$ at any $M \in \mathbf{R}^{p \times T}$ satisfies the exact set identity
    \[
    \partial \widetilde{g}(M) = C^{-1/2} \, \partial g(C^{-1/2} M) := \left\{ C^{-1/2} G : G \in \partial g(C^{-1/2}M) \right\}.
    \]
\end{enumerate}
\end{lemma}

Proof of Lemma \ref{lem:subgradient-representation}: Decompose $g(U) = g_1(U) + g_2(U)$, where
\[
g_1(U) := \lambda_0 \sum_{k=1}^r \bm{u}_k^\top U \bm{v}_k, \qquad g_2(U) := \lambda_0 \|U_0^\top U V_0\|_*.
\]
First, rewrite the scalar term $\bm{u}_k^\top U \bm{v}_k$ using the cyclic property of the trace:
\[
\bm{u}_k^\top U \bm{v}_k = \operatorname{tr}\big(\bm{u}_k^\top U \bm{v}_k\big) = \operatorname{tr}\big(\bm{v}_k \bm{u}_k^\top U\big) = \operatorname{tr}\big((\bm{u}_k \bm{v}_k^\top)^\top U\big) = \langle \bm{u}_k \bm{v}_k^\top, \, U \rangle.
\]
Thus, $g_1(U) = \big\langle \lambda_0 \sum_{k=1}^r \bm{u}_k \bm{v}_k^\top, \, U \big\rangle$ is an affine (linear) function on $\mathbf{R}^{p \times T}$. Because $g_1$ is smooth and finite everywhere, its subdifferential is the singleton containing its continuous gradient:
\begin{equation}
\label{eq:grad-g1}
\partial g_1(U) = \left\{ \nabla g_1(U) \right\} = \left\{ \lambda_0 \sum_{k=1}^r \bm{u}_k \bm{v}_k^\top \right\}.
\end{equation}
Next, consider $g_2(U) = (f \circ \mathcal{A})(U)$, where $f: \mathbf{R}^{(p-r) \times (T-r)} \to \mathbf{R}$ is the scaled nuclear norm $f(Z) = \lambda_0 \|Z\|_*$, and $\mathcal{A}: \mathbf{R}^{p \times T} \to \mathbf{R}^{(p-r) \times (T-r)}$ is the linear mapping $\mathcal{A}(U) = U_0^\top U V_0$. To compute the adjoint operator $\mathcal{A}^* : \mathbf{R}^{(p-r) \times (T-r)} \to \mathbf{R}^{p \times T}$, let $U \in \mathbf{R}^{p \times T}$ and $\Omega \in \mathbf{R}^{(p-r) \times (T-r)}$ be arbitrary. By the definition of the adjoint under the trace inner product:
\begin{align*}
\langle \mathcal{A}(U), \, \Omega \rangle 
&= \operatorname{tr}\left( \big(\mathcal{A}(U)\big)^\top \Omega \right)= \operatorname{tr}\left( \big(U_0^\top U V_0\big)^\top \Omega \right)= \operatorname{tr}\left( V_0^\top U^\top U_0 \Omega \right) \\
&= \operatorname{tr}\left( U^\top \big(U_0 \Omega V_0^\top\big) \right) = \langle U, \, U_0 \Omega V_0^\top \rangle.
\end{align*}
Since this identity holds for all $U$, the adjoint operator is uniquely given by
\begin{equation}
\label{eq:adjoint-A}
\mathcal{A}^*(\Omega) = U_0 \Omega V_0^\top.
\end{equation}
Now verify the regularity conditions of Theorem~23.9 of \citet{rockafellar1997convex}:
\begin{enumerate}
    \item $f(Z) = \lambda_0 \|Z\|_*$ is a continuous convex function finite everywhere on $\mathbf{R}^{(p-r) \times (T-r)}$. Hence, its effective domain is the entire ambient space:
    \[
    \operatorname{dom}(f) = \mathbf{R}^{(p-r) \times (T-r)} \implies \operatorname{ri}(\operatorname{dom} f) = \mathbf{R}^{(p-r) \times (T-r)}.
    \]
    \item Since $\mathcal{A}$ is a linear mapping, $\mathcal{A}(\mathbf{0}) = \mathbf{0} \in \operatorname{range}(\mathcal{A})$, ensuring that
    \[
    \operatorname{range}(\mathcal{A}) \cap \operatorname{ri}(\operatorname{dom} f) = \operatorname{range}(\mathcal{A}) \cap \mathbf{R}^{(p-r) \times (T-r)} = \operatorname{range}(\mathcal{A}) \ne \emptyset.
    \]
\end{enumerate}
Therefore, Theorem~23.9 applies with exact set equality:
\[
\partial g_2(U) = \partial (f \circ \mathcal{A})(U) = \mathcal{A}^*\big(\partial f(\mathcal{A}(U))\big) = \left\{ U_0 \Psi V_0^\top : \Psi \in \partial(\lambda_0 \|\cdot\|_*)(U_0^\top U V_0) \right\}.
\]
By standard convex analysis for spectral norms, the subdifferential of the nuclear norm satisfies $\partial \|\cdot\|_*(Z) \subseteq \{ \Omega : \|\Omega\|_{\mathrm{op}} \le 1 \}$, where $\|\cdot\|_{\mathrm{op}}$ is the operator norm (the matrix dual norm to $\|\cdot\|_*$). Hence, every element $\Psi \in \partial(\lambda_0 \|\cdot\|_*)(U_0^\top U V_0)$ satisfies $\Psi = \lambda_0 \Omega$ with $\|\Omega\|_{\mathrm{op}} \le 1$, yielding
\begin{equation}
\label{eq:subdiff-g2}
\partial g_2(U) = \left\{ \lambda_0 U_0 \Omega V_0^\top : \Omega \in \partial \|\cdot\|_*(U_0^\top U V_0), \; \|\Omega\|_{\mathrm{op}} \le 1 \right\}.
\end{equation}

Since $\operatorname{dom}(g_1) = \mathbf{R}^{p \times T}$ and $\operatorname{dom}(g_2) = \mathbf{R}^{p \times T}$, their relative interiors intersect trivially: $\operatorname{ri}(\operatorname{dom} g_1) \cap \operatorname{ri}(\operatorname{dom} g_2) = \mathbf{R}^{p \times T} \ne \emptyset$. By the Moreau--Rockafellar sum rule (Theorem~23.8 of \citet{rockafellar1997convex}),
\[
\partial g(U) = \partial g_1(U) + \partial g_2(U) = \left\{ \lambda_0 \sum_{k=1}^r \bm{u}_k \bm{v}_k^\top + \lambda_0 U_0 \Omega V_0^\top : \|\Omega\|_{\mathrm{op}} \le 1 \right\},
\]
which proves the first claim. Now let $\mathcal{L} : \mathbf{R}^{p \times T} \to \mathbf{R}^{p \times T}$ be the linear mapping defined by left-multiplication:
\[
\mathcal{L}(M) := C^{-1/2} M,
\]
so that $\widetilde{g}(M) = (g \circ \mathcal{L})(M)$. We first determine the adjoint operator $\mathcal{L}^* : \mathbf{R}^{p \times T} \to \mathbf{R}^{p \times T}$. For any matrices $M, G \in \mathbf{R}^{p \times T}$:
\begin{align*}
\langle \mathcal{L}(M), \, G \rangle 
&= \operatorname{tr}\left( \big(\mathcal{L}(M)\big)^\top G \right) \\
&= \operatorname{tr}\left( \big(C^{-1/2} M\big)^\top G \right) \\
&= \operatorname{tr}\left( M^\top \big(C^{-1/2}\big)^\top G \right).
\end{align*}
Since $C$ is symmetric positive definite ($C \succ 0$), its matrix square root $C^{1/2}$ and inverse square root $C^{-1/2}$ are symmetric: $(C^{-1/2})^\top = C^{-1/2}$. Substituting this identity gives:
\[
\langle \mathcal{L}(M), \, G \rangle = \operatorname{tr}\left( M^\top \big(C^{-1/2} G\big) \right) = \langle M, \, C^{-1/2} G \rangle.
\]
By the uniqueness of the adjoint under the trace inner product, $\mathcal{L}^*(G) = C^{-1/2} G.$ Next, we verify the qualification hypotheses of Theorem~23.9 of \citet{rockafellar1997convex} for the composition $\widetilde{g} = g \circ \mathcal{L}$:
\begin{enumerate}
    \item From Step 1, $g$ is a finite-valued convex function on the whole space $\mathbf{R}^{p \times T}$. Consequently:
    \[
    \operatorname{dom}(g) = \mathbf{R}^{p \times T} \implies \operatorname{ri}(\operatorname{dom} g) = \mathbf{R}^{p \times T}.
    \]
    \item Because $C \succ 0$, $C^{-1/2}$ is full rank and invertible. Thus, $\mathcal{L}$ is a bijective linear automorphism on $\mathbf{R}^{p \times T}$, meaning its range is the entire space:
    \[
    \operatorname{range}(\mathcal{L}) = \mathbf{R}^{p \times T}.
    \]
    \item The intersection condition is immediately satisfied:
    \[
    \operatorname{range}(\mathcal{L}) \cap \operatorname{ri}(\operatorname{dom} g) = \mathbf{R}^{p \times T} \cap \mathbf{R}^{p \times T} = \mathbf{R}^{p \times T} \ne \emptyset.
    \]
\end{enumerate}
All hypotheses of Theorem~23.9 are fulfilled. Applying the theorem yields exact equality of sets for all $M \in \mathbf{R}^{p \times T}$:
\[
\partial \widetilde{g}(M) = \partial (g \circ \mathcal{L})(M) = \mathcal{L}^*\big(\partial g(\mathcal{L}(M))\big) = \left\{ \mathcal{L}^*(G) : G \in \partial g(C^{-1/2}M) \right\}.
\]
Substituting the explicit formula for the adjoint $\mathcal{L}^*(G) = C^{-1/2} G$  completes the proof:
\[
\partial \widetilde{g}(M) = \left\{ C^{-1/2} G : G \in \partial g(C^{-1/2} M) \right\} = C^{-1/2} \, \partial g(C^{-1/2}M).
\]
The proof is complete. \hfill$\blacksquare$

\begin{lemma}[Subgradient Invariance along the Direction $\widetilde{D}_\ell$]
\label{lem:subgrad-invariance}
Let $C \in \mathbf{R}^{p \times p}$ be symmetric positive definite ($C \succ 0$), and let $\widetilde{D}_\ell = C^{-1/2} \bm{u}_\ell \bm{v}_\ell^\top \in \mathbf{R}^{p \times T}$, where $\bm{u}_\ell \in \mathbf{R}^p$ and $\bm{v}_\ell \in \mathbf{R}^T$ are unit vectors satisfying $V_0^\top \bm{v}_\ell = \mathbf{0}$. For any $K \in \mathbf{R}^{p \times T}$ and any selection $\widetilde{G}(K) \in \partial\widetilde{g}\big(\operatorname{Prox}_{\frac{1}{2}\widetilde{g}}(K)\big)$, the Frobenius inner product satisfies
\[
\big\langle \widetilde{D}_\ell, \, \widetilde{G}(K) \big\rangle = \lambda_0 (\bm{u}_\ell^\top C^{-1} \bm{u}_\ell),
\]
which is deterministic and strictly invariant across all $K \in \mathbf{R}^{p \times T}$.
\end{lemma}

Proof of Lemma \ref{lem:subgrad-invariance}:
Equip the matrix space $\mathbf{R}^{p \times T}$ with the Frobenius trace inner product $\langle A, B \rangle = \operatorname{tr}(A^\top B)$. By Lemma~\ref{lem:subgradient-representation}, any subgradient $\widetilde{G}(K) \in \partial\widetilde{g}\big(\operatorname{Prox}_{\frac{1}{2}\widetilde{g}}(K)\big)$ takes the form $\widetilde{G}(K) = C^{-1/2} G(K)$ for some $G(K) \in \partial g\big(C^{-1/2}\operatorname{Prox}_{\frac{1}{2}\widetilde{g}}(K)\big)$. Substituting $\widetilde{D}_\ell = C^{-1/2} \bm{u}_\ell \bm{v}_\ell^\top$ yields:
\begin{align*}
\big\langle \widetilde{D}_\ell, \, \widetilde{G}(K) \big\rangle 
&= \big\langle C^{-1/2} \bm{u}_\ell \bm{v}_\ell^\top, \, C^{-1/2} G(K) \big\rangle = \operatorname{tr}\left( \big(C^{-1/2} \bm{u}_\ell \bm{v}_\ell^\top\big)^\top \big(C^{-1/2} G(K)\big) \right) \\
&= \operatorname{tr}\left( \bm{v}_\ell \bm{u}_\ell^\top (C^{-1/2})^\top C^{-1/2} G(K) \right)= \operatorname{tr}\left( \bm{v}_\ell \bm{u}_\ell^\top C^{-1} G(K) \right) \\
&= \operatorname{tr}\left( \big(C^{-1}\bm{u}_\ell \bm{v}_\ell^\top\big)^\top G(K) \right)= \big\langle C^{-1}\bm{u}_\ell \bm{v}_\ell^\top, \, G(K) \big\rangle.
\end{align*}
Every subgradient $G(K) \in \partial g(U)$ admits the structural decomposition
\[
G(K) = \lambda_0 \sum_{k=1}^r \bm{u}_k \bm{v}_k^\top + \lambda_0 U_0 \Omega(K) V_0^\top, \qquad \|\Omega(K)\|_{\mathrm{op}} \le 1.
\]
By linearity of the trace inner product, we evaluate the active and inactive components separately:
\[
\big\langle C^{-1}\bm{u}_\ell \bm{v}_\ell^\top, \, G(K) \big\rangle = \underbrace{\left\langle C^{-1}\bm{u}_\ell \bm{v}_\ell^\top, \, \lambda_0 \sum_{k=1}^r \bm{u}_k \bm{v}_k^\top \right\rangle}_{\text{Term (I)}} + \underbrace{\left\langle C^{-1}\bm{u}_\ell \bm{v}_\ell^\top, \, \lambda_0 U_0 \Omega(K) V_0^\top \right\rangle}_{\text{Term (II)}}.
\]
Applying the trace inner product and the cyclic property:
\begin{align*}
\text{Term (I)} 
&= \lambda_0 \sum_{k=1}^r \operatorname{tr}\left( \big(C^{-1}\bm{u}_\ell \bm{v}_\ell^\top\big)^\top (\bm{u}_k \bm{v}_k^\top) \right)= \lambda_0 \sum_{k=1}^r \operatorname{tr}\left( \bm{v}_\ell \bm{u}_\ell^\top C^{-1} \bm{u}_k \bm{v}_k^\top \right)\\
&= \lambda_0 \sum_{k=1}^r (\bm{u}_\ell^\top C^{-1} \bm{u}_k) \operatorname{tr}(\bm{v}_\ell \bm{v}_k^\top)= \lambda_0 \sum_{k=1}^r (\bm{u}_\ell^\top C^{-1} \bm{u}_k) (\bm{v}_k^\top \bm{v}_\ell).
\end{align*}
Because the right singular vectors $\{\bm{v}_k\}_{k=1}^r$ form an orthonormal system, $\bm{v}_k^\top \bm{v}_\ell = \delta_{k\ell}$ (where $\delta_{k\ell} = 1$ if $k = \ell$ and $0$ otherwise). Hence, the sum collapses to the single index $k = \ell$:
\[
\text{Term (I)} = \lambda_0 (\bm{u}_\ell^\top C^{-1} \bm{u}_\ell) (\bm{v}_\ell^\top \bm{v}_\ell) = \lambda_0 (\bm{u}_\ell^\top C^{-1} \bm{u}_\ell).
\]
Applying the trace inner product to the non-smooth term:
\begin{align*}
\text{Term (II)} 
&= \lambda_0 \operatorname{tr}\left( \big(C^{-1}\bm{u}_\ell \bm{v}_\ell^\top\big)^\top \big(U_0 \Omega(K) V_0^\top\big) \right)= \lambda_0 \operatorname{tr}\left( \bm{v}_\ell \bm{u}_\ell^\top C^{-1} U_0 \Omega(K) V_0^\top \right).
\end{align*}
Using the cyclic permutation property of the trace ($\operatorname{tr}(A B) = \operatorname{tr}(B A)$ with $A = \bm{v}_\ell$ and $B = \bm{u}_\ell^\top C^{-1} U_0 \Omega(K) V_0^\top$):
\begin{align*}
\text{Term (II)} 
&= \lambda_0 \operatorname{tr}\left( (\bm{u}_\ell^\top C^{-1} U_0) \, \Omega(K) \, (V_0^\top \bm{v}_\ell) \right).
\end{align*}
By assumption, the vector $\bm{v}_\ell$ belongs to the active subspace and is strictly orthogonal to the inactive factor space spanned by the columns of $V_0$. Therefore:
\(V_0^\top \bm{v}_\ell = \mathbf{0} \in \mathbf{R}^{T - r}.
\) Substituting this null vector into the trace evaluation:
\[
\text{Term (II)} = \lambda_0 \operatorname{tr}\left( (\bm{u}_\ell^\top C^{-1} U_0) \, \Omega(K) \, \mathbf{0} \right) = 0.
\]
Summing both components yields:
\[
\big\langle \widetilde{D}_\ell, \, \widetilde{G}(K) \big\rangle = \text{Term (I)} + \text{Term (II)} = \lambda_0 (\bm{u}_\ell^\top C^{-1} \bm{u}_\ell) + 0 = \lambda_0 (\bm{u}_\ell^\top C^{-1} \bm{u}_\ell).
\]
Because $\lambda_0$, $C$, and $\bm{u}_\ell$ are deterministic, this quantity is independent of $K$, establishing the invariance identity:
\[
\big\langle \widetilde{D}_\ell, \, \widetilde{G}(K) \big\rangle \equiv \text{constant} \qquad \text{for all } K \in \mathbf{R}^{p \times T}.
\]
The proof is complete. \hfill $\blacksquare$

\vspace{0.7em}

Next we will define the Sobolev-Watanabe Spaces $\mathbb{D}^{1,2}$ and $\mathbb{D}_{\mathrm{loc}}^{1,2}$. Let $(\Omega, \mathcal{F}, \mathbf{P})$ be a probability space equipped with an underlying isonormal Gaussian process $W = \{W(h) : h \in \mathfrak{H}\}$ over a real separable Hilbert space $\mathfrak{H}$ (see Definition 1.1.1 of  \citet{nualart2006malliavin}). In our finite-dimensional setting on $\mathbf{R}^{p \times T}$, $\mathfrak{H}$ is simply the Euclidean space $(\mathbf{R}^{p \times T}, \langle \cdot, \cdot \rangle_{\mathrm{F}})$. The underlying randomness is governed by the Gaussian random matrix $K \in \mathbf{R}^{p \times T}$ with independent entries $K_{ij} \sim \mathcal{N}(0, \sigma^2)$ (see Lemma \ref{lem:singular-value-regularity} later). To accommodate the variance $\sigma^2 > 0$, we equip the Hilbert space $\mathfrak{H} = \mathbf{R}^{p \times T}$ with the scaled Frobenius inner product
\[
\langle H_1, H_2 \rangle_{\mathfrak{H}} := \sigma^2 \langle H_1, H_2 \rangle_{\mathrm{F}} = \sigma^2 \operatorname{tr}(H_1^\top H_2).
\]
For each deterministic matrix $H \in \mathfrak{H}$, the process $W(H)$ is defined via the canonical pairing
\[
W(H) := \langle H, K \rangle_{\mathrm{F}} = \operatorname{tr}(H^\top K) = \sum_{i=1}^p \sum_{j=1}^T H_{ij} K_{ij}.
\]
This definition is canonical: by the Riesz representation theorem, every continuous linear functional $\Phi$ on the sample space $\mathbf{R}^{p \times T}$ is uniquely determined by $\Phi_H(\,\cdot\,) = \langle H, \,\cdot\, \rangle_{\mathrm{F}}$ for some deterministic $H \in \mathbf{R}^{p \times T}$. Evaluating this functional at the random matrix $K$ yields the scalar Gaussian variable $W(H):=\Phi_H(K)$. To verify that $\{W(H) : H \in \mathfrak{H}\}$ satisfies the defining properties of an isonormal Gaussian process:
\begin{enumerate}
    \item \textbf{Linearity and Gaussianity:} By linearity of the Frobenius inner product, the map $H \mapsto W(H)$ is strictly linear. Moreover, since each $K_{ij}$ is a centered Gaussian variable and $H$ is deterministic, $W(H)$ is a linear combination of independent Gaussians, hence $W(H) \sim \mathcal{N}(0, \operatorname{Var}(W(H)))$.
    \item \textbf{Isometry (Isonormal Covariance):} Using the independence of the matrix entries with $\mathbf{E}[K_{ij} K_{kl}] = \sigma^2 \delta_{ik} \delta_{jl}$, the covariance between two elements $W(H_1)$ and $W(H_2)$ evaluates to
    \begin{align*}
    \mathbf{E}\big[ W(H_1) W(H_2) \big] 
    &= \mathbf{E}\left[ \left( \sum_{i=1}^p \sum_{j=1}^T (H_1)_{ij} K_{ij} \right) \left( \sum_{k=1}^p \sum_{l=1}^T (H_2)_{kl} K_{kl} \right) \right] \\
    &= \sum_{i=1}^p \sum_{j=1}^T \sum_{k=1}^p \sum_{l=1}^T (H_1)_{ij} (H_2)_{kl} \, \mathbf{E}[K_{ij} K_{kl}] \\
    &= \sigma^2 \sum_{i=1}^p \sum_{j=1}^T (H_1)_{ij} (H_2)_{ij} = \sigma^2 \langle H_1, H_2 \rangle_{\mathrm{F}}= \langle H_1, H_2 \rangle_{\mathfrak{H}}.
    \end{align*}
\end{enumerate}
Thus, the mapping $H \mapsto W(H)$ defines an isometry from $\mathfrak{H}$ into $L^2(\Omega)$, confirming that $W$ is a genuine isonormal Gaussian process on $\mathfrak{H}$.

\begin{definition}[Global Space $\mathbb{D}^{1,2}$, \citealp{nualart2006malliavin}, Section~1.2]
Let $\mathcal{S}$ denote the dense class of smooth cylindrical random variables of the form
\[
F = f(W(h_1), \dots, W(h_d)),
\]
where $f \in C_c^\infty(\mathbf{R}^d)$ and $h_1, \dots, h_d \in \mathfrak{H}$. The Malliavin derivative operator $D: \mathcal{S} \subset L^2(\Omega) \to L^2(\Omega; \mathfrak{H})$ is defined by
\[
D F = \sum_{j=1}^d \frac{\partial f}{\partial x_j}(W(h_1), \dots, W(h_d)) \, h_j.
\]
The operator $D$ is closable from $L^2(\Omega)$ into $L^2(\Omega; \mathfrak{H})$. The space $\mathbb{D}^{1,2}$ is defined as the domain of the closure of $D$ in $L^2(\Omega)$, endowed with the Sobolev norm
\[
\|F\|_{1,2} := \left( \mathbf{E}\big[|F|^2\big] + \mathbf{E}\big[\|DF\|_{\mathfrak{H}}^2\big] \right)^{1/2}.
\]
Equivalently, a random variable $F \in L^2(\Omega)$ belongs to $\mathbb{D}^{1,2}$ if and only if there exists a sequence $\{F_n\}_{n=1}^\infty \subset \mathcal{S}$ such that $F_n \to F$ in $L^2(\Omega)$ and $\sup_n \mathbf{E}\big[\|D F_n\|_{\mathfrak{H}}^2\big] < \infty$.
\end{definition}

\begin{definition}[Localized Space $\mathbb{D}_{\mathrm{loc}}^{1,2}$, \citealp{nualart2006malliavin}, Section~1.3.5]
A random variable $F$ (not necessarily in $L^2(\Omega)$) belongs to the localized space $\mathbb{D}_{\mathrm{loc}}^{1,2}$ if there exists a sequence of measurable events $\{\Omega_n\}_{n=1}^\infty \subset \mathcal{F}$ and a sequence of global variables $\{F_n\}_{n=1}^\infty \subset \mathbb{D}^{1,2}$ such that:
\begin{enumerate}
    \item The sequence $\{\Omega_n\}_{n=1}^\infty$ is non-decreasing and exhausts $\Omega$, that is,
    \[
    \Omega_n \subseteq \Omega_{n+1} \quad \text{for all } n \ge 1, \qquad \text{and} \qquad \bigcup_{n=1}^\infty \Omega_n = \Omega \quad \text{a.s.}
    \]
    \item For each $n \ge 1$, $F$ coincides with $F_n$ on $\Omega_n$:
    \[
    F = F_n \quad \text{almost surely on } \Omega_n.
    \]
\end{enumerate}
The Malliavin derivative of $F \in \mathbb{D}_{\mathrm{loc}}^{1,2}$ is uniquely defined by $DF = DF_n$ on each $\Omega_n$, independent of the chosen localizing sequence.
\end{definition}

\begin{remark}[The Inclusion $\mathbb{D}^{1,2} \subseteq \mathbb{D}_{\mathrm{loc}}^{1,2}$]\label{rem:loc}
The inclusion $\mathbb{D}^{1,2} \subseteq \mathbb{D}_{\mathrm{loc}}^{1,2}$ follows immediately by taking the stationary, global sequence. Specifically, let $F \in \mathbb{D}^{1,2}$. Define
\[
\Omega_n := \Omega \quad \text{and} \quad F_n := F \qquad \text{for all } n \ge 1.
\]
Then:
\begin{enumerate}
    \item $\{\Omega_n\}_{n=1}^\infty$ trivially satisfies $\Omega_n \uparrow \Omega$ (since $\bigcup_{n=1}^\infty \Omega_n = \Omega$).
    \item Each $F_n = F$ belongs to $\mathbb{D}^{1,2}$ by assumption.
    \item $F = F_n$ holds on $\Omega_n = \Omega$ identically for all $n \ge 1$.
\end{enumerate}
Hence, every element of $\mathbb{D}^{1,2}$ satisfies the localization criteria without modification, establishing that
\[
\mathbb{D}^{1,2} \subseteq \mathbb{D}_{\mathrm{loc}}^{1,2}.
\]
\end{remark}

\begin{lemma}[Absolute Continuity and Non-Degeneracy of Singular Value Limit]
\label{lem:singular-value-regularity}
Let $C \in \mathbf{R}^{p \times p}$ be symmetric and positive definite ($C \succ 0$), and let the random score matrix $W = [W_1, \dots, W_T] \in \mathbf{R}^{p \times T}$ have columns $W_j \overset{\mathrm{iid}}{\sim} \mathcal{N}_p(\bm{0}, \sigma^2 C)$. Suppose that $\mu_\ell > 0$ is a simple singular value of $A$ ($q_\ell = 1$) with corresponding left and right singular vectors $\bm{u}_\ell \in \mathbf{R}^p$ and $\bm{v}_\ell \in \mathbf{R}^T$. Let $U^* \in \mathbf{R}^{p \times T}$ be the unique minimizer of
\begin{equation}
\label{eq:hadamard-limit-obj}
H(U) = -2\operatorname{tr}(U^\top W) + \operatorname{tr}(U^\top C U) + \lambda_0 \sum_{k=1}^r \bm{u}_k^\top U \bm{v}_k + \lambda_0 \|U_0^\top U V_0\|_*.
\end{equation}
Then, the limiting random variable
\(Z_\ell := \bm{u}_\ell^\top U^* \bm{v}_\ell
\) admits an absolutely continuous distribution with respect to the Lebesgue measure on $\mathbf{R}$. In particular, its cumulative distribution function $F_\ell(t) := \mathbf{P}(Z_\ell \le t)$ is everywhere continuous and strictly increasing on its support, and the local right-crossing condition
\[
F_\ell(q_{\ell, p} + \varepsilon) > p
\]
holds for all $p \in (0, 1)$ and all $\varepsilon > 0$.
\end{lemma}

Proof of Lemma \ref{lem:singular-value-regularity}: We establish the result in four steps: (i) formulating the problem via proximal operators, (ii) establishing differentiability and applying the Bouleau--Hirsch criterion, (iii) proving strict directional monotonicity, and (iv) concluding absolute continuity and quantile regularity.

\medskip
\noindent
\textbf{Step 1: Proximal Representation in Matrix Space.}
Equip the matrix space $\mathbf{R}^{p \times T}$ with the standard Frobenius inner product 
$\langle A, B \rangle := \operatorname{tr}(A^\top B)$ and induced norm $\|A\|_{\mathrm{F}}^2 = \operatorname{tr}(A^\top A)$. 
The random perturbation matrix $W \in \mathbf{R}^{p \times T}$ has independent columns $W_j \sim \mathcal{N}_p(\bm{0}, \sigma^2 C)$, 
meaning $W$ is a matrix-variate normal variable with right covariance $I_T$ and left covariance $\sigma^2 C$. Define the convex, globally Lipschitz penalty function $g : \mathbf{R}^{p \times T} \to \mathbf{R}$ by
\[
g(U) := \lambda_0 \sum_{k=1}^r \bm{u}_k^\top U \bm{v}_k + \lambda_0 \|U_0^\top U V_0\|_*
= \lambda_0 \sum_{k=1}^r \langle \bm{u}_k \bm{v}_k^\top, U \rangle + \lambda_0 \|U_0^\top U V_0\|_*.
\]
The limit optimization problem \eqref{eq:hadamard-limit-obj} is given in matrix notation by
\[
U^*(W) = \arg\min_{U \in \mathbf{R}^{p \times T}} \left\{ \operatorname{tr}(U^\top C U) - 2\operatorname{tr}(W^\top U) + g(U) \right\}.
\]
Since $C \succ 0$, it admits a unique symmetric positive definite square root $C^{1/2}$. 
Applying the matrix change of variables
\[
M := C^{1/2} U \qquad \text{and} \qquad K := C^{-1/2} W,
\]
the quadratic term satisfies
\[
\operatorname{tr}(U^\top C U) = \operatorname{tr}\big((C^{1/2} U)^\top (C^{1/2} U)\big) = \|M\|_{\mathrm{F}}^2,
\]
and the linear score term satisfies
\[
2\operatorname{tr}(W^\top U) = 2\operatorname{tr}\big((C^{-1/2} W)^\top (C^{1/2} U)\big) = 2\langle K, M \rangle.
\]
Under this transformation, the matrix $K = C^{-1/2} W \in \mathbf{R}^{p \times T}$ has independent columns
\[
K_j = C^{-1/2} W_j \sim \mathcal{N}_p(\bm{0}, \sigma^2 I_p),
\]
so all $p \times T$ entries of $K$ are independent and identically distributed $\mathcal{N}(0, \sigma^2)$ random variables. Completing the square in the objective via $\|M - K\|_{\mathrm{F}}^2 = \|M\|_{\mathrm{F}}^2 - 2\langle K, M \rangle + \|K\|_{\mathrm{F}}^2$, and dropping the term $\|K\|_{\mathrm{F}}^2$ that does not depend on $M$, the minimization problem becomes
\[
M^*(K) = \arg\min_{M \in \mathbf{R}^{p \times T}} \left\{ \|M - K\|_{\mathrm{F}}^2 + \widetilde{g}(M) \right\}
= \arg\min_{M \in \mathbf{R}^{p \times T}} \left\{ \frac{1}{2}\|M - K\|_{\mathrm{F}}^2 + \frac{1}{2}\widetilde{g}(M) \right\},
\]
where $\widetilde{g}(M) := g(C^{-1/2} M)$ is convex and globally Lipschitz. This shows that $M^*(K)$ is precisely the matrix proximal operator (or proximation) of the scaled convex function $\frac{1}{2}\widetilde{g}$ (see section 31 of \citet{rockafellar1997convex}):
\[
M^*(K) = \operatorname{Prox}_{\frac{1}{2}\widetilde{g}}(K).
\]
Inverting the coordinate transformation recovers the original minimizer:
\[
U^*(W) = C^{-1/2} \operatorname{Prox}_{\frac{1}{2}\widetilde{g}}(C^{-1/2} W).
\]

Now consider the scalar coordinate of interest, $Z_\ell(W) := \bm{u}_\ell^\top U^*(W) \bm{v}_\ell$. 
Expressing this as an inner product with the rank-one directional matrix $D_\ell := \bm{u}_\ell \bm{v}_\ell^\top \in \mathbf{R}^{p \times T}$ (with $\|D_\ell\|_{\mathrm{F}} = \|\bm{u}_\ell\|_2 \|\bm{v}_\ell\|_2 = 1$):
\[
Z_\ell(W) = \langle D_\ell, U^*(W) \rangle = \langle D_\ell, C^{-1/2} \operatorname{Prox}_{\frac{1}{2}\widetilde{g}}(K) \rangle = \langle \widetilde{D}_\ell, \operatorname{Prox}_{\frac{1}{2}\widetilde{g}}(K) \rangle,
\]
where $\widetilde{D}_\ell := C^{-1/2} D_\ell = (C^{-1/2}\bm{u}_\ell) \bm{v}_\ell^\top$. 
The Frobenius norm of the directional matrix $\widetilde{D}_\ell$ satisfies
\[
\|\widetilde{D}_\ell\|_{\mathrm{F}}^2 = \operatorname{tr}(\widetilde{D}_\ell^\top \widetilde{D}_\ell) 
= \operatorname{tr}\big(\bm{v}_\ell \bm{u}_\ell^\top C^{-1} \bm{u}_\ell \bm{v}_\ell^\top\big) 
= (\bm{v}_\ell^\top \bm{v}_\ell)(\bm{u}_\ell^\top C^{-1} \bm{u}_\ell) 
= \bm{u}_\ell^\top C^{-1}\bm{u}_\ell > 0.
\]

\medskip
\noindent
\textbf{Step 2: Regularity and the Bouleau--Hirsch Criterion.}
Equip $\mathbf{R}^{p \times T}$ with the Frobenius inner product $\langle \cdot, \cdot \rangle$ and associated norm $\|\cdot\|_{\mathrm{F}}$. 
Since $\widetilde{g}$ is proper, lower semicontinuous, and convex on $\mathbf{R}^{p \times T}$, the proximal operator $\operatorname{Prox}_{\frac{1}{2}\widetilde{g}}$ is the resolvent 
$(I + \frac{1}{2}\partial\widetilde{g})^{-1}$ of the maximal monotone subdifferential 
operator $\frac{1}{2}\partial\widetilde{g}$ and consequently is firmly non-expansive, hence globally $1$-Lipschitz continuous (cf. \citet{rockafellar1970maximal,rockafellar1976monotone,bauschke2017convex}). 
\[
\big\|\operatorname{Prox}_{\frac{1}{2}\widetilde{g}}(K_1) - \operatorname{Prox}_{\frac{1}{2}\widetilde{g}}(K_2)\big\|_{\mathrm{F}} \le \|K_1 - K_2\|_{\mathrm{F}} \quad \text{for all } K_1, K_2 \in \mathbf{R}^{p \times T}.
\]
By Rademacher's theorem (cf. Theorem 3.2 of \citet{evans2015measure}), $\operatorname{Prox}_{\frac{1}{2}\widetilde{g}}$ is Fr\'echet (and hence Hadamard) differentiable almost everywhere with respect to the Lebesgue measure on $\mathbf{R}^{p \times T}$. Because the matrix $K = C^{-1/2} W$ has independent entries $(K)_{ij} \overset{\text{i.i.d.}}{\sim} \mathcal{N}(0, \sigma^2)$ with $\sigma^2 > 0$, its induced probability measure $\mathbf{P}_K$ is equivalent (mutually absolutely continuous) to the Lebesgue measure on $\mathbf{R}^{p \times T}$. Hence the proximal mapping $\operatorname{Prox}_{\frac{1}{2}\widetilde{g}}$ is Fréchet differentiable $\mathbf{P}_K$-almost everywhere. Let $\Psi: \mathbf{R}^{p \times T} \to \mathbf{R}$ be the linear functional defined by $\Psi(M) = \langle \widetilde{D}_\ell, M \rangle$. Since $\Psi$ is linear and bounded on a finite-dimensional space, it is Fréchet differentiable everywhere with derivative $D\Psi(M)[H] = \langle \widetilde{D}_\ell, H \rangle$. Because $\operatorname{Prox}_{\frac{1}{2}\widetilde{g}}$ is Fr\'echet differentiable at $\mathbf{P}_K$-almost every $K \in \mathbf{R}^{p \times T}$, there exists a bounded linear operator $D\operatorname{Prox}_{\frac{1}{2}\widetilde{g}}(K): \mathbf{R}^{p \times T} \to \mathbf{R}^{p \times T}$ such that for any perturbation $\Delta \in \mathbf{R}^{p \times T}$,
\[
\operatorname{Prox}_{\frac{1}{2}\widetilde{g}}(K + \Delta) - \operatorname{Prox}_{\frac{1}{2}\widetilde{g}}(K) = D\operatorname{Prox}_{\frac{1}{2}\widetilde{g}}(K)[\Delta] + R_P(\Delta), \; \text{with} \; \lim_{\|\Delta\|_{\mathrm{F}} \to 0} \frac{\|R_P(\Delta)\|_{\mathrm{F}}}{\|\Delta\|_{\mathrm{F}}} = 0.
\]
Evaluating the increment of the composite functional $Z_\ell = \Psi \circ \operatorname{Prox}_{\frac{1}{2}\widetilde{g}}$ at $K$ along $\Delta$ and applying the linearity of $\Psi$, we obtain
\begin{align*}
Z_\ell(K + \Delta) - Z_\ell(K) 
&= \Psi\Big(\operatorname{Prox}_{\frac{1}{2}\widetilde{g}}(K + \Delta) - \operatorname{Prox}_{\frac{1}{2}\widetilde{g}}(K)\Big) \\
&= \Psi\Big(D\operatorname{Prox}_{\frac{1}{2}\widetilde{g}}(K)[\Delta] + R_P(\Delta)\Big) \\
&= \big\langle \widetilde{D}_\ell, \, D\operatorname{Prox}_{\frac{1}{2}\widetilde{g}}(K)[\Delta] \big\rangle + \langle \widetilde{D}_\ell, R_P(\Delta) \rangle.
\end{align*}
The candidate derivative operator $\Delta \mapsto \langle \widetilde{D}_\ell, D\operatorname{Prox}_{\frac{1}{2}\widetilde{g}}(K)[\Delta] \rangle$ is linear and bounded. Applying the Cauchy--Schwarz inequality to the remainder term yields
\[
\frac{\big| \langle \widetilde{D}_\ell, R_P(\Delta) \rangle \big|}{\|\Delta\|_{\mathrm{F}}} \le \|\widetilde{D}_\ell\|_{\mathrm{F}} \frac{\|R_P(\Delta)\|_{\mathrm{F}}}{\|\Delta\|_{\mathrm{F}}} \xrightarrow[\|\Delta\|_{\mathrm{F}} \to 0]{} 0.
\]
Hence, by the definition of the Fr\'echet derivative, the composite map $Z_\ell = \Psi \circ \operatorname{Prox}_{\frac{1}{2}\widetilde{g}}$ is Fr\'echet differentiable $\mathbf{P}_K$-almost everywhere with derivative action
\[
DZ_\ell(K)[\Delta] = \big\langle \widetilde{D}_\ell, \, D\operatorname{Prox}_{\frac{1}{2}\widetilde{g}}(K)[\Delta] \big\rangle.
\]

Consider the functional $F: \mathbf{R}^{p \times T} \to \mathbf{R}$. If $F$ is globally Lipschitz continuous, then Proposition~1.2.4 of \citet{nualart2006malliavin} ensures that $F \in \mathbb{D}^{1,2}(\mathbf{R}^{p \times T})$ and hence $F \in \mathbb{D}_{\mathrm{loc}}^{1,2}(\mathbf{R}^{p \times T})$ (see Remark \ref{rem:loc}). In general Malliavin calculus, for an $\mathbf{R}^m$-valued random vector $\bm{F} = (F_1, \dots, F_m)^\top \in (\mathbb{D}_{\mathrm{loc}}^{1,2})^m$, the Malliavin covariance $\gamma_{\bm{F}}$ is an $m \times m$ random Gram matrix whose $(k, \ell)$-th entry is given by
\begin{equation}
[\gamma_{\bm{F}}]_{k, \ell} := \langle D F_k, \, D F_\ell \rangle_{\mathcal{H}}, \quad \text{for } k, \ell \in \{1, \dots, m\}.
\end{equation}
Here, the functional $F(K) \in \mathbf{R}$ is strictly scalar-valued ($m = 1$). Consequently, the matrix collapses to a single scalar entry:
\begin{equation}
\label{eq:scalar-gamma}
\gamma_F(K) = \langle DF(K), \, DF(K) \rangle_{\mathcal{H}} = \|DF(K)\|_{\mathcal{H}}^2.
\end{equation}
Under this scalar collapse, the non-degeneracy condition $\det(\gamma_{\bm{F}}) > 0$ reduces simply to $\gamma_F(K) > 0$. Because the underlying Hilbert space is the matrix space $\mathbf{R}^{p \times T}$ equipped with the covariance-matched inner product $\langle A, B \rangle_{\mathcal{H}} := \sigma^2 \langle A, B \rangle_{\mathrm{F}}$, the Malliavin derivative identifies as $DF(K) \equiv \nabla F(K)$ $\mathbf{P}_K$-a.e., where $\nabla F(K) = \sum_{i,j} \frac{\partial F(K)}{\partial K_{ij}} E_{ij}$ is the Euclidean gradient. Consequently, the Malliavin covariance reduces directly to
\begin{equation}
\label{eq:scalar-gamma-explicit}
\gamma_F(K) = \|DF(K)\|_{\mathcal{H}}^2 = \sigma^2 \|\nabla F(K)\|_{\mathrm{F}}^2
\end{equation}
(see Chapter~II, Theorem~4.3.2 and Exercise~4.2 of \citet{bouleau1991dirichlet}; Equation~(1.29) of \citet{nualart2006malliavin}). By the Bouleau--Hirsch criterion (cf. \citet{bouleau1986dirichlet}, Theorem 2.1.2 of \citet{nualart2006malliavin}), whenever $ \|\nabla F(K)\|_{\mathrm{F}}^2 > 0$ holds (as $\sigma^2>0$) $\mathbf{P}_K$-almost surely, the pushforward law of $F(K)$ is absolutely continuous with respect to the Lebesgue measure on $\mathbf{R}$.

To verify this non-singularity  condition  for $F = Z_\ell(K)$ (which is globally 1-Lipschitz), we project the gradient onto the non-zero direction matrix $\widetilde{D}_\ell = C^{-1/2} \bm{u}_\ell \bm{v}_\ell^\top$. Recall that by the classical Riesz representation theorem, for any continuous (bounded) linear functional $\Phi$ on a real Hilbert space $(\mathcal{H}, \langle \cdot, \cdot \rangle)$, there exists a unique element $g \in \mathcal{H}$ such that
\[
\Phi(x) = \langle g, x \rangle \quad \text{for all } x \in \mathcal{H},
\]
satisfying $\|\Phi\|_{\mathrm{op}} = \|g\|_{\mathcal{H}}$. In finite dimensions, every linear functional is automatically bounded. When $\Phi$ is the Fr\'echet derivative $DF(x)$ of a differentiable functional, this theorem guarantees the existence of a unique vector (or matrix) that represents the directional action through the inner product, which defines the canonical Euclidean gradient $\nabla F(x)$. In our setting, the underlying Hilbert space is the matrix space $\mathcal{H} = (\mathbf{R}^{p \times T}, \langle \cdot, \cdot \rangle_{\mathrm{F}})$ equipped with the trace (Frobenius) inner product $\langle A, B \rangle_{\mathrm{F}} = \operatorname{tr}(A^\top B)$. At any $K \in \mathbf{R}^{p \times T}$ where $\operatorname{Prox}_{\frac{1}{2}\widetilde{g}}$ is Fr\'echet differentiable, the derivative of the scalar functional $Z_\ell(K) = \langle \widetilde{D}_\ell, \operatorname{Prox}_{\frac{1}{2}\widetilde{g}}(K) \rangle_{\mathrm{F}}$ acts as a linear functional $\Phi: \Delta \mapsto DZ_\ell(K)[\Delta]$. By the chain rule, this action is given by
\[
\Phi(\Delta) = DZ_\ell(K)[\Delta] = \big\langle \widetilde{D}_\ell, \, D\operatorname{Prox}_{\frac{1}{2}\widetilde{g}}(K)[\Delta] \big\rangle_{\mathrm{F}}.
\]
By the Riesz representation theorem, there exists a unique matrix in $\mathbf{R}^{p \times T}$, denoted by $\nabla Z_\ell(K)$, such that
\[
DZ_\ell(K)[\Delta] = \langle \nabla Z_\ell(K), \, \Delta \rangle_{\mathrm{F}} \quad \text{for all } \Delta \in \mathbf{R}^{p \times T}.
\]
To explicitly identify this representative, we transfer the linear operator $D\operatorname{Prox}_{\frac{1}{2}\widetilde{g}}(K)$ across the Frobenius inner product to its Hilbert-adjoint:
\[
DZ_\ell(K)[\Delta] = \big\langle \widetilde{D}_\ell, \, D\operatorname{Prox}_{\frac{1}{2}\widetilde{g}}(K)[\Delta] \big\rangle_{\mathrm{F}} = \big\langle \big(D\operatorname{Prox}_{\frac{1}{2}\widetilde{g}}(K)\big)^* [\widetilde{D}_\ell], \, \Delta \big\rangle_{\mathrm{F}}.
\]
Hence, for every perturbation $\Delta \in \mathbf{R}^{p \times T}$,
\[
\big\langle \nabla Z_\ell(K) - \big(D\operatorname{Prox}_{\frac{1}{2}\widetilde{g}}(K)\big)^* [\widetilde{D}_\ell], \, \Delta \big\rangle_{\mathrm{F}} = 0.
\]
By the strict uniqueness of the Riesz representative (or equivalently, testing along $\Delta = \nabla Z_\ell(K) - (D\operatorname{Prox}_{\frac{1}{2}\widetilde{g}}(K))^* [\widetilde{D}_\ell]$), the Euclidean gradient coincides exactly with the adjoint evaluation:
\begin{equation}
\label{eq:gradient-prox-adjoint}
\nabla Z_\ell(K) = \big(D\operatorname{Prox}_{\frac{1}{2}\widetilde{g}}(K)\big)^* [\widetilde{D}_\ell].
\end{equation}
Furthermore, the theorem guarantees that the operator norm of the functional directly corresponds to the Frobenius norm of this gradient matrix:
\[
\|DZ_\ell(K)\|_{\mathrm{op}} = \|\nabla Z_\ell(K)\|_{\mathrm{F}} = \big\| \big(D\operatorname{Prox}_{\frac{1}{2}\widetilde{g}}(K)\big)^* [\widetilde{D}_\ell] \big\|_{\mathrm{F}}.
\]
Denote, $DZ_\ell(K)[\Delta]$ at $\Delta=\tilde D_{\ell}$ by $D_{\widetilde{D}_\ell} Z_\ell(K)$. Applying the Cauchy--Schwarz inequality to the Frobenius inner product yields
\[
\big| D_{\widetilde{D}_\ell} Z_\ell(K) \big| = \big|\langle \nabla Z_\ell(K), \widetilde{D}_\ell \rangle\big| \le \|\nabla Z_\ell(K)\|_{\mathrm{F}} \|\widetilde{D}_\ell\|_{\mathrm{F}},
\]
which rearranges to the explicit lower bound
\begin{equation}
\label{eq:gradient-bound}
\|\nabla Z_\ell(K)\|_{\mathrm{F}} \ge \frac{1}{\|\widetilde{D}_\ell\|_{\mathrm{F}}} D_{\widetilde{D}_\ell} Z_\ell(K).
\end{equation}
The lower bound \eqref{eq:gradient-bound} immediately implies that
\[
D_{\widetilde{D}_\ell} Z_\ell(K) > 0 \quad \mathbf{P}_K\text{-a.e.} \implies \|\nabla Z_\ell(K)\|_{\mathrm{F}} > 0 \quad \mathbf{P}_K\text{-a.e.}
\]
Consequently, to satisfy the non-singularity condition  and establish that the distribution of $Z_\ell(K)$ (and therefore of $Z_\ell(W)$) admits a density with respect to the Lebesgue measure on $\mathbf{R}$, it suffices to show that the directional derivative along the active signal component $\widetilde{D}_\ell$ is strictly positive $\mathbf{P}_K$-almost everywhere.

\medskip
\noindent
\textbf{Step 3: Strict Directional Positivity.}
For any realization $K \in \mathbf{R}^{p \times T}$, consider the perturbation along the active signal direction $\widetilde{D}_\ell = C^{-1/2} \bm{u}_\ell \bm{v}_\ell^\top$. Recall from Step~2 that $\operatorname{Prox}_{\frac{1}{2}\widetilde{g}}$ is the resolvent of the maximal monotone operator $\frac{1}{2}\partial\widetilde{g}$ and is therefore firmly non-expansive (cf. \citet{bauschke2017convex}). Consequently, at every point $K$ where $\operatorname{Prox}_{\frac{1}{2}\widetilde{g}}$ is Fr\'echet differentiable, its derivative operator $D\operatorname{Prox}_{\frac{1}{2}\widetilde{g}}(K)$ is positive semi-definite and contractive, satisfying (see Lemma \ref{lem:prox-differential-properties}):
\begin{equation}
\label{eq:firm-nonexpansive-differential}
\big\langle \Delta, \, D\operatorname{Prox}_{\frac{1}{2}\widetilde{g}}(K)[\Delta] \big\rangle \ge \big\| D\operatorname{Prox}_{\frac{1}{2}\widetilde{g}}(K)[\Delta] \big\|_{\mathrm{F}}^2 \ge 0 \qquad \text{for all } \Delta \in \mathbf{R}^{p \times T}.
\end{equation}
Evaluating \eqref{eq:firm-nonexpansive-differential} along the direction $\Delta = \widetilde{D}_\ell$ immediately yields
\begin{equation}
\label{eq:directional-psd}
D_{\widetilde{D}_\ell} Z_\ell(K) = \big\langle \widetilde{D}_\ell, \, D\operatorname{Prox}_{\frac{1}{2}\widetilde{g}}(K)[\widetilde{D}_\ell] \big\rangle \ge \big\| D\operatorname{Prox}_{\frac{1}{2}\widetilde{g}}(K)[\widetilde{D}_\ell] \big\|_{\mathrm{F}}^2 \ge 0 \quad \mathbf{P}_K\text{-a.e.}
\end{equation}
To establish that this directional derivative is strictly positive, it suffices to show that $D_{\widetilde{D}_\ell} Z_\ell(K) \ne 0$. Suppose for contradiction that $D_{\widetilde{D}_\ell} Z_\ell(K) = 0$. By inequality \eqref{eq:directional-psd}, this forces
\begin{equation}
\label{eq:zero-differential-prox}
D\operatorname{Prox}_{\frac{1}{2}\widetilde{g}}(K)[\widetilde{D}_\ell] = \mathbf{0}.
\end{equation}
Next, consider the resolvent identity characterizing the proximal map:
\[
K - \operatorname{Prox}_{\frac{1}{2}\widetilde{g}}(K) \in \frac{1}{2}\partial\widetilde{g}\big(\operatorname{Prox}_{\frac{1}{2}\widetilde{g}}(K)\big).
\]
By the chain rule $\widetilde{g}(M) = g(C^{-1/2}M)$, any subgradient $\widetilde{G} \in \partial\widetilde{g}(M)$ takes the form $\widetilde{G} = C^{-1/2} G$ for some $G \in \partial g(C^{-1/2}M)$, where every subgradient $G \in \partial g(U)$ satisfies (see Lemma \ref{lem:subgradient-representation}):
\[
G = \lambda_0 \sum_{k=1}^r \bm{u}_k \bm{v}_k^\top + \lambda_0 U_0 \Omega V_0^\top, \qquad \|\Omega\|_{\mathrm{op}} \le 1.
\]
Because the active singular vectors $\bm{u}_\ell$ and $\bm{v}_\ell$ are strictly orthogonal to the inactive factor spaces ($U_0^\top \bm{u}_\ell = \bm{0}$ and $V_0^\top \bm{v}_\ell = \bm{0}$), every element $G \in \partial g(U)$ satisfies
\[
\big\langle \bm{u}_\ell \bm{v}_\ell^\top, \, G \big\rangle = \lambda_0 \sum_{k=1}^r (\bm{u}_\ell^\top \bm{u}_k)(\bm{v}_\ell^\top \bm{v}_k) + \lambda_0 \operatorname{tr}\big( (\bm{u}_\ell^\top U_0)\Omega(V_0^\top \bm{v}_\ell) \big) = \lambda_0.
\]
In particular, for any selection $\widetilde{G}(K) \in \partial\widetilde{g}\big(\operatorname{Prox}_{\frac{1}{2}\widetilde{g}}(K)\big)$, the inner product $\langle \widetilde{D}_\ell, \widetilde{G}(K) \rangle$ is constant across all $K$ (see Lemma \ref{lem:subgrad-invariance}):
\begin{equation}
\label{eq:subgrad-invariance}
\big\langle \widetilde{D}_\ell, \, \widetilde{G}(K) \big\rangle = \big\langle C^{-1/2}\bm{u}_\ell \bm{v}_\ell^\top, \, C^{-1/2} G \big\rangle = \big\langle C^{-1}\bm{u}_\ell \bm{v}_\ell^\top, \, G \big\rangle \equiv \text{constant}.
\end{equation}
Recall that by the first-order optimality condition of the proximal mapping, the subgradient selection 
$\widetilde{G}(K) := 2\big(K - \operatorname{Prox}_{\frac{1}{2}\widetilde{g}}(K)\big) \in \partial \widetilde{g}\big(\operatorname{Prox}_{\frac{1}{2}\widetilde{g}}(K)\big)$ 
satisfies the identity
\begin{equation}
\label{eq:resolvent-identity-explicit}
K = \operatorname{Prox}_{\frac{1}{2}\widetilde{g}}(K) + \frac{1}{2}\widetilde{G}(K)
\end{equation}
identically for all $K \in \mathbf{R}^{p \times T}$. To differentiate \eqref{eq:resolvent-identity-explicit} along the direction $\widetilde{D}_\ell$, consider a perturbation $K + t\widetilde{D}_\ell$ for a scalar step size $t \neq 0$. Evaluating \eqref{eq:resolvent-identity-explicit} at $K + t\widetilde{D}_\ell$ and subtracting the evaluation at $K$ yields
\[
t\widetilde{D}_\ell = \Big(\operatorname{Prox}_{\frac{1}{2}\widetilde{g}}(K + t\widetilde{D}_\ell) - \operatorname{Prox}_{\frac{1}{2}\widetilde{g}}(K)\Big) + \frac{1}{2}\Big(\widetilde{G}(K + t\widetilde{D}_\ell) - \widetilde{G}(K)\Big).
\]
Dividing both sides by $t \neq 0$:
\[
\widetilde{D}_\ell = \frac{\operatorname{Prox}_{\frac{1}{2}\widetilde{g}}(K + t\widetilde{D}_\ell) - \operatorname{Prox}_{\frac{1}{2}\widetilde{g}}(K)}{t} + \frac{1}{2}\cdot\frac{\widetilde{G}(K + t\widetilde{D}_\ell) - \widetilde{G}(K)}{t}.
\]
Because $K$ is a point of Fréchet differentiability for $\operatorname{Prox}_{\frac{1}{2}\widetilde{g}}$, the first difference quotient on the right-hand side converges to the directional derivative $D\operatorname{Prox}_{\frac{1}{2}\widetilde{g}}(K)[\widetilde{D}_\ell]$ as $t \to 0$. Since the left-hand side is constant and the first term converges, the difference quotient for $\widetilde{G}$ must also converge to a well-defined directional limit, denoted by $D\widetilde{G}(K)[\widetilde{D}_\ell]$. Taking the limit $t \to 0$ on both sides therefore gives
\[
\widetilde{D}_\ell = D\operatorname{Prox}_{\frac{1}{2}\widetilde{g}}(K)[\widetilde{D}_\ell] + \frac{1}{2} D\widetilde{G}(K)[\widetilde{D}_\ell].
\]
Finally, substituting the contradiction hypothesis \eqref{eq:zero-differential-prox}, which asserts that $D\operatorname{Prox}_{\frac{1}{2}\widetilde{g}}(K)[\widetilde{D}_\ell] = \mathbf{0}$, collapses the proximal term:
\[
\widetilde{D}_\ell = \mathbf{0} + \frac{1}{2} D\widetilde{G}(K)[\widetilde{D}_\ell] = \frac{1}{2} D\widetilde{G}(K)[\widetilde{D}_\ell].
\]
Taking the Frobenius inner product of both sides of the identity
\(\widetilde{D}_\ell = \frac{1}{2} D\widetilde{G}(K)[\widetilde{D}_\ell]
\) with $\widetilde{D}_\ell$ yields
\[
\langle \widetilde{D}_\ell, \, \widetilde{D}_\ell \rangle_{\mathrm{F}} 
= \left\langle \widetilde{D}_\ell, \, \frac{1}{2} D\widetilde{G}(K)[\widetilde{D}_\ell] \right\rangle_{\mathrm{F}}.
\]
The left-hand side is precisely the squared Frobenius norm $\|\widetilde{D}_\ell\|_{\mathrm{F}}^2$. For the right-hand side, since the inner product is bilinear and the matrix $\widetilde{D}_\ell$ is fixed and deterministic, we can pull the scalar $\frac{1}{2}$ outside and interchange the limit defining the directional derivative with the inner product:
\begin{align*}
\left\langle \widetilde{D}_\ell, \, \frac{1}{2} D\widetilde{G}(K)[\widetilde{D}_\ell] \right\rangle_{\mathrm{F}}
&= \frac{1}{2} \left\langle \widetilde{D}_\ell, \, \lim_{t \to 0} \frac{\widetilde{G}(K + t\widetilde{D}_\ell) - \widetilde{G}(K)}{t} \right\rangle_{\mathrm{F}} \\
&= \frac{1}{2} \lim_{t \to 0} \left\langle \widetilde{D}_\ell, \, \frac{\widetilde{G}(K + t\widetilde{D}_\ell) - \widetilde{G}(K)}{t} \right\rangle_{\mathrm{F}} \\
&= \frac{1}{2} \lim_{t \to 0} \frac{\langle \widetilde{D}_\ell, \, \widetilde{G}(K + t\widetilde{D}_\ell) \rangle_{\mathrm{F}} - \langle \widetilde{D}_\ell, \, \widetilde{G}(K) \rangle_{\mathrm{F}}}{t} \\
&= \frac{1}{2} D_{\widetilde{D}_\ell} \langle \widetilde{D}_\ell, \, \widetilde{G}(K) \rangle_{\mathrm{F}}.
\end{align*}
By the subgradient invariance established in \eqref{eq:subgrad-invariance}, the scalar functional $K \mapsto \langle \widetilde{D}_\ell, \widetilde{G}(K) \rangle_{\mathrm{F}} \equiv \lambda_0(\bm{u}_\ell^\top C^{-1}\bm{u}_\ell)$ is strictly constant across all $K \in \mathbf{R}^{p \times T}$. Consequently, for every step size $t \neq 0$, the numerator inside the difference quotient vanishes identically:
\[
\langle \widetilde{D}_\ell, \, \widetilde{G}(K + t\widetilde{D}_\ell) \rangle_{\mathrm{F}} - \langle \widetilde{D}_\ell, \, \widetilde{G}(K) \rangle_{\mathrm{F}} = \lambda_0(\bm{u}_\ell^\top C^{-1}\bm{u}_\ell) - \lambda_0(\bm{u}_\ell^\top C^{-1}\bm{u}_\ell) = 0.
\]
Taking the limit as $t \to 0$ gives $D_{\widetilde{D}_\ell} \langle \widetilde{D}_\ell, \, \widetilde{G}(K) \rangle_{\mathrm{F}} = 0$. Combining these equalities produces
\[
\|\widetilde{D}_\ell\|_{\mathrm{F}}^2 = \frac{1}{2} D_{\widetilde{D}_\ell} \langle \widetilde{D}_\ell, \, \widetilde{G}(K) \rangle_{\mathrm{F}} = 0,
\]
which contradicts the fact that $\|\widetilde{D}_\ell\|_{\mathrm{F}}^2 = \bm{u}_\ell^\top C^{-1}\bm{u}_\ell > 0$. Therefore, $D_{\widetilde{D}_\ell} Z_\ell(K) > 0$ $\mathbf{P}_K$-almost everywhere. In conjunction with the lower bound \eqref{eq:gradient-bound}, this guarantees that
\[
\|\nabla Z_\ell(K)\|_{\mathrm{F}} \ge \frac{1}{\|\widetilde{D}_\ell\|_{\mathrm{F}}} D_{\widetilde{D}_\ell} Z_\ell(K) > 0 \quad \mathbf{P}_K\text{-a.e.}
\]
The Bouleau--Hirsch criterion is thus satisfied, completing the proof that the distribution of $Z_\ell(K)$ (and hence of $Z_\ell(W)$) is absolutely continuous with respect to the Lebesgue measure on $\mathbf{R}$.

\medskip
\noindent
\textbf{Step 4: Conclusion.}
Now along with absolute continuity of the law, establishing directional monotonicity along a single deterministic direction $\widetilde{D}_\ell$ guarantees that the function cannot have flat spot, ensuring that nudging the threshold by any $\varepsilon > 0$ captures strictly positive probability. The matrix space $\mathbf{R}^{p \times T}$ equipped with the trace inner product $\langle X, Y \rangle_{\mathrm{F}} = \operatorname{tr}(X^\top Y)$ behaves analogously to the one-dimensional real line through directional slicing:
\begin{enumerate}[label=(\alph*)]
    \item \textbf{ Real Line:} A scalar curve $x \mapsto z(x)$ with strictly positive derivative $z'(x) > 0$ strictly climbs without plateauing. If $z(x_0) = q$, stepping to $x^* = x_0 + \Delta x$ with small $\Delta x > 0$ yields $q < z(x^*) < q + \varepsilon$. Continuity then provides an open interval $(x^* - \delta, x^* + \delta)$ mapping entirely into $(q, q + \varepsilon)$.
    \item \textbf{Matrix Space $\mathbf{R}^{p \times T}$:} The role of the 1D positive axis is played by the 1D affine ray $t \mapsto K + t\widetilde{D}_\ell$ parameterized by $t \ge 0$. The directional derivative $D_{\widetilde{D}_\ell} Z_\ell(K) > 0$ ensures strict growth along this ray. Combined with the global Lipschitz continuity of $Z_\ell$, this scalar climb inflates into a solid Frobenius ball in $\mathbf{R}^{p \times T}$ whose image is trapped strictly inside $(q_{\ell, \alpha}, q_{\ell, \alpha} + \varepsilon)$.
\end{enumerate}
By Steps 1--3, the distribution of $Z_\ell(K)$ is absolutely
continuous with respect to Lebesgue measure. In particular, its
distribution function $F_\ell$ is continuous. We next establish that $F_\ell$ is strictly increasing on the
interior of its support. Since the proximal mapping is continuous,
the map $K\mapsto Z_\ell(K)$ is continuous. The domain
$\mathbf R^{p\times T}$ is connected; hence its image
\[
\mathcal I_\ell
:=
\{Z_\ell(K):K\in\mathbf R^{p\times T}\}
\]
is an interval. Moreover, since the Gaussian distribution of $K$
has a strictly positive density everywhere on $\mathbf R^{p\times T}$,
the support of the distribution of $Z_\ell(K)$ is
$\overline{\mathcal I_\ell}$. Now let $x<y$ belong to the interior of this support. Since
$\mathcal I_\ell$ is an interval, there exists $K_0\in\mathbf R^{p\times T}$
such that
\[
x<Z_\ell(K_0)<y.
\]
By continuity of $Z_\ell$, there exists an open neighbourhood
$\mathcal N$ of $K_0$ such that
\[
x<Z_\ell(K)<y,\qquad K\in\mathcal N.
\]
The strictly positive Gaussian density of $K$ implies
$\mathbf P(K\in\mathcal N)>0$. Consequently,
\[
F_\ell(y)-F_\ell(x)
=
\mathbf P(x<Z_\ell(K)\leq y)>0.
\]
Thus $F_\ell$ is strictly increasing on the interior of its support. Finally, for every $\alpha\in(0,1)$ and every $\varepsilon>0$,
the quantile $q_{\ell,\alpha}$ belongs to the support of
$Z_\ell(K)$. The interval
$(q_{\ell,\alpha},q_{\ell,\alpha}+\varepsilon)$ intersects
the interior of the support in a nonempty open interval.
Therefore,
\[
F_\ell(q_{\ell,\alpha}+\varepsilon)>\alpha,
\]
which establishes the local right-crossing condition. The proof is complete.\hfill $\blacksquare$

\begin{remark}[Absolute Continuity of the Block Limit via Bouleau--Hirsch]
\label{rem:block-absolute-continuity}

We establish the absolute continuity of the block fluctuation norm
$R_\ell=\|\boldsymbol{\gamma}_\ell(U^*)\|_2$ and the validity of the
local right-crossing condition in Proposition~3.3. The argument
extends the subdifferential invariance mechanism developed in
Lemmas~1.20--1.22 to the entire active block.

\medskip
\noindent
\textbf{(a) Matrix Representation of the Block Fluctuation Norm:}
Define
\[
\mathsf G_\ell(U^*)
=
\frac12\left(
U_\ell^\top U^*V_\ell+
V_\ell^\top U^{*\top}U_\ell
\right)\in\mathbb S^{q_\ell}.
\]
Let $\gamma_{\ell,1}(U^*),\ldots,\gamma_{\ell,q_\ell}(U^*)$
denote its eigenvalues. Since $\mathsf G_\ell(U^*)$ is symmetric,
we have
\[
\begin{aligned}
R_\ell
&=
\left\{
\sum_{k=1}^{q_\ell}
\gamma_{\ell,k}(U^*)^2
\right\}^{1/2}=
\|\mathsf G_\ell(U^*)\|_F.
\end{aligned}
\tag{1.34}
\]
This representation allows us to work directly with the matrix
$\mathsf G_\ell(U^*)$, without requiring simplicity or
differentiability of its individual eigenvalues. As in the proof of Lemma~1.22, let
\[
K=C^{-1/2}W,\qquad
P(K)=\operatorname{Prox}_{\frac12\widetilde g}(K),
\qquad
U^*(K)=C^{-1/2}P(K),
\]
where $\widetilde g(M)=g(C^{-1/2}M)$. Define
\(\widetilde G(K)=2\{K-P(K)\}
\in\partial\widetilde g(P(K)).
\) The proximal mapping $P$ is firmly non-expansive and hence
globally Lipschitz. Consequently, both
$\mathsf G_\ell(U^*(K))$ and $R_\ell(K)$ are globally Lipschitz
functions of $K$.

\medskip
\noindent
\textbf{(b) Non-Degeneracy at the Origin:}
We first establish that
\[
\mathbf P(R_\ell=0)=0.
\tag{1.35}
\]
Fix any deterministic unit vector
$w\in\mathbb R^{q_\ell}$ and define
\(u_w=U_\ell w,\;
v_w=V_\ell w,\;
D_w=u_wv_w^\top.
\) Consider the scalar functional
\[
Z_w(K)
=
u_w^\top U^*(K)v_w
=
\langle D_w,U^*(K)\rangle_F
=
\langle \widetilde D_w,P(K)\rangle_F,
\]
where
\(\widetilde D_w=C^{-1/2}D_w.
\) By the subgradient representation, every
$G(K)\in\partial g(U^*(K))$ admits the representation
\[
G(K)
=
\lambda_0\sum_{m=1}^s U_mV_m^\top
+\lambda_0U_0\Gamma(K)V_0^\top,
\qquad
\|\Gamma(K)\|_{\mathrm{op}}\leq1.
\]
Using Lemma~1.20, we have
$\widetilde G(K)=C^{-1/2}G(K)$. The orthogonality of the
active and inactive right singular subspaces therefore gives
\[
\begin{aligned}
\langle\widetilde D_w,\widetilde G(K)\rangle_F
&=
\langle D_w,C^{-1}G(K)\rangle_F=
\lambda_0 u_w^\top C^{-1}u_w.
\end{aligned}
\tag{1.36}
\]
In particular, this quantity is strictly positive and independent
of $K$ and of the subgradient selection. Since $P$ is differentiable almost everywhere, we may differentiate
the resolvent identity
\(K=P(K)+\frac12\widetilde G(K)
\) at almost every $K$ along the fixed direction $\widetilde D_w$.
Taking the Frobenius inner product with $\widetilde D_w$ and
using the invariance in (1.36), we obtain
\[
\begin{aligned}
\|\widetilde D_w\|_F^2
&=
\left\langle
\widetilde D_w,
DP(K)[\widetilde D_w]
\right\rangle_F
+\frac12
D_{\widetilde D_w}
\langle\widetilde D_w,\widetilde G(K)\rangle_F=
\left\langle
\widetilde D_w,
DP(K)[\widetilde D_w]
\right\rangle_F.
\end{aligned}
\tag{1.37}
\]
Consequently,
\(D_{\widetilde D_w}Z_w(K)
=
\left\langle
\widetilde D_w,
DP(K)[\widetilde D_w]
\right\rangle_F
=
\|\widetilde D_w\|_F^2>0
\) almost everywhere. Since $Z_w$ is globally Lipschitz, it
belongs to the Gaussian Sobolev space $\mathbb D^{1,2}$.
The Bouleau--Hirsch criterion therefore implies that the
distribution of $Z_w$ is absolutely continuous with respect
to Lebesgue measure. In particular,
\(\mathbf P(Z_w=0)=0.
\) Since $R_\ell=0$ implies
$\mathsf G_\ell(U^*)=0$, and hence $Z_w=0$, we conclude that
\[
\mathbf P(R_\ell=0)=0.
\]

\medskip
\noindent
\textbf{(c) Non-Vanishing Malliavin Derivative of the Block Norm:}
We next establish that
\[
\|DR_\ell(K)\|_F>0
\qquad\text{almost surely}.
\tag{1.38}
\]
By Rademacher's theorem, the proximal mapping $P$ is
differentiable almost everywhere. Fix a point $K$ at which
$P$ is differentiable and $R_\ell(K)>0$. Define
\[
\mathsf H_\ell(K)
=
\frac{\mathsf G_\ell(U^*(K))}{R_\ell(K)}
\in\mathbb S^{q_\ell},
\qquad
\|\mathsf H_\ell(K)\|_F=1.
\]
At this fixed point, put
\[
D_\ell(K)
=
U_\ell\mathsf H_\ell(K)V_\ell^\top,
\qquad
\widetilde D_\ell(K)
=
C^{-1/2}D_\ell(K).
\tag{1.39}
\]
Notice that $\widetilde D_\ell(K)\neq0$. In the directional
derivatives below, the direction
$\widetilde D_\ell(K)$ is held fixed at its value at $K$. Since the Frobenius norm is continuously differentiable away
from the origin, the chain rule gives
\[
\begin{aligned}
D_{\widetilde D_\ell(K)}R_\ell(K)
&=
\left\langle
\mathsf H_\ell(K),
D_{\widetilde D_\ell(K)}
\mathsf G_\ell(U^*(K))
\right\rangle_F\\
&=
\left\langle
D_\ell(K),
C^{-1/2}DP(K)[\widetilde D_\ell(K)]
\right\rangle_F\\
&=
\left\langle
\widetilde D_\ell(K),
DP(K)[\widetilde D_\ell(K)]
\right\rangle_F.
\end{aligned}
\tag{1.40}
\]
We now establish that the last expression is strictly positive.
For any fixed $H\in\mathbb S^{q_\ell}$, let
\(D=U_\ell H V_\ell^\top,
\;
\widetilde D=C^{-1/2}D.
\) By Lemmas~1.20--1.21 and the orthogonality of the active and
inactive right singular subspaces, every subgradient
$G(K)\in\partial g(U^*(K))$ satisfies
\[
\begin{aligned}
\langle\widetilde D,\widetilde G(K)\rangle_F
&=
\langle D,C^{-1}G(K)\rangle_F=
\lambda_0\operatorname{tr}
\left(H^\top U_\ell^\top C^{-1}U_\ell\right).
\end{aligned}
\tag{1.41}
\]
Thus, for any fixed $H$, the above pairing is constant in $K$. We apply this identity with
$H=\mathsf H_\ell(K)$, holding its value at the fixed point
$K$ constant while differentiating in the direction
$\widetilde D_\ell(K)$. It follows that
\[
D_{\widetilde D_\ell(K)}
\langle\widetilde D_\ell(K),\widetilde G(K)\rangle_F=0.
\]
Differentiating the resolvent identity
\(K=P(K)+\frac12\widetilde G(K)
\) in the same direction and taking the Frobenius inner product
with $\widetilde D_\ell(K)$, we obtain
\[
\begin{aligned}
\|\widetilde D_\ell(K)\|_F^2
&=
\left\langle
\widetilde D_\ell(K),
DP(K)[\widetilde D_\ell(K)]
\right\rangle_F+
\frac12
D_{\widetilde D_\ell(K)}
\langle\widetilde D_\ell(K),\widetilde G(K)\rangle_F\\
&=
\left\langle
\widetilde D_\ell(K),
DP(K)[\widetilde D_\ell(K)]
\right\rangle_F.
\end{aligned}
\tag{1.42}
\]
Combining (1.40) and (1.42), we arrive at
\(D_{\widetilde D_\ell(K)}R_\ell(K)
=
\|\widetilde D_\ell(K)\|_F^2>0.
\) Hence the gradient of $R_\ell$ cannot vanish at any point
where $P$ is differentiable and $R_\ell(K)>0$. Together with
(1.35), this establishes
\[
\|DR_\ell(K)\|_F>0
\qquad\text{almost surely}.
\]

\medskip
\noindent
\textbf{(d) Absolute Continuity and Local Right-Crossing:}
Since $R_\ell$ is globally Lipschitz and has at most linear
growth, it belongs to $\mathbb D^{1,2}$. By (1.38), its
Malliavin covariance is strictly positive almost surely.
The Bouleau--Hirsch criterion therefore implies that the
distribution of $R_\ell$ is absolutely continuous with
respect to Lebesgue measure. In particular, its distribution
function
\[
F_{R_\ell}(t)=\mathbf P(R_\ell\leq t)
\]
is continuous and has no atoms. It remains to establish the local right-crossing condition.
Since $R_\ell(K)$ is continuous and the domain
$\mathbf R^{p\times T}$ is connected, its image
\[
\mathcal I_\ell
=
\{R_\ell(K):K\in\mathbf R^{p\times T}\}
\]
is an interval. Moreover, since the Gaussian distribution
of $K$ has a strictly positive density everywhere, the support
of the distribution of $R_\ell$ is precisely
\[
\operatorname{supp}(R_\ell)
=
\overline{\mathcal I_\ell}.
\tag{1.43}
\]
Indeed, every open neighborhood of a point in $\mathcal I_\ell$
has a non-empty open preimage under the continuous mapping
$R_\ell$, and therefore has strictly positive Gaussian
probability. It follows that $F_{R_\ell}$ is strictly increasing on the
interior of its support. To see this, let $x<y$ belong to
the interior of the support. Since the support is the closure
of the interval $\mathcal I_\ell$, there exists
$K_0\in\mathbf R^{p\times T}$ such that
\[
x<R_\ell(K_0)<y.
\]
By continuity, there exists an open neighborhood of $K_0$
whose image under $R_\ell$ is contained in $(x,y)$.
The strict positivity of the Gaussian density consequently
implies
\(\mathbf P(x<R_\ell<y)>0,
\) and hence
\(F_{R_\ell}(y)>F_{R_\ell}(x).
\) Finally, define the $(1-\alpha)$-quantile by
\[
c_{\ell,1-\alpha}
=
\inf\{t\in\mathbf R:
F_{R_\ell}(t)\geq1-\alpha\},
\qquad \alpha\in(0,1).
\]
By the continuity of $F_{R_\ell}$,
\(F_{R_\ell}(c_{\ell,1-\alpha})=1-\alpha.
\) Furthermore, since $R_\ell\geq0$ and
$\mathbf P(R_\ell=0)=0$, we have
$c_{\ell,1-\alpha}>0$. Since $1-\alpha<1$, this quantile
lies strictly below the upper endpoint of the support.
Consequently, for every $\epsilon>0$, the interval
\((c_{\ell,1-\alpha},
c_{\ell,1-\alpha}+\epsilon)
\) intersects the interior of the support in a non-empty open
interval. By strict increase of $F_{R_\ell}$ on the interior
of its support, we obtain
\[
F_{R_\ell}(c_{\ell,1-\alpha}+\epsilon)
>
1-\alpha,
\qquad\forall\,\epsilon>0.
\]
This establishes the required local right-crossing condition
and completes the proof.

\end{remark}

\section{Hadamard Differentiability and Related Lemmas}\label{chap:app3}
\begin{definition}[Hadamard differentiability, \citet{van1996weak}]\label{def:hadamard}
A map $\Phi:\mathbb{D}\mapsto\mathbb{E}$ is said to be Hadamard differentiable at $\theta$ if there is a continuous linear map $\Phi^\prime(\theta):\mathbb{D}\mapsto\mathbb{E}$ such that,
$$\frac{\Phi(\theta+t_nh_n)-\Phi(\theta)}{t_n}\rightarrow\Phi^\prime(\theta;h),$$
for every sequence of real numbers $t_n\to 0$ and every sequence $h_n\to h$ as $n\to\infty$.
\end{definition}

\begin{definition}[Hadamard directional differentiability, {\citet{fang2019inference}}]\label{def:09}
Let $\mathbb D$ and $\mathbb E$ be Banach spaces and let
$\Phi:\mathbb D_\Phi \subseteq \mathbb D \to \mathbb E$.
The map $\Phi$ is said to be Hadamard directionally differentiable
at $\theta\in \mathbb D_\Phi$ tangentially to a set
$\mathbb D_0\subseteq \mathbb D$ if there exists a
continuous map $\Phi'(\theta):\mathbb D_0 \to \mathbb E$
such that
\[
\left\|
\frac{\Phi(\theta+t_n h_n)-\Phi(\theta)}{t_n}
-
\Phi'(\theta;h)
\right\|_{\mathbb E}
\;\longrightarrow\; 0,
\]
for every sequence $\{h_n\}\subset\mathbb D$ and $\{t_n\}\subset\mathbf R_+$
satisfying $t_n \downarrow 0$, $h_n \to h\in \mathbb D_0$, and
$\theta+t_n h_n \in \mathbb D_\Phi$ for all $n$. Here $\|\cdot\|_{\mathbb E}$ denote the appropriate norm of the underlying metric space $\mathbb E$.
\end{definition}

\begin{remark}\label{rem:hddiff}
Hadamard differentiability requires the existence of a continuous linear derivative
$\Phi'_\theta$, and allows perturbations approaching zero from both signs.
Hadamard directional differentiability relaxes this requirement in two ways:
(i) the derivative $\Phi'_\theta$ need not be linear, and
(ii) convergence is restricted to one-sided sequences $t_n \downarrow 0$ and tangential directions $h_n \to h$.

Consequently, every Hadamard differentiable map is Hadamard directionally differentiable,
but the converse fails in general. Many functionals arising in modern statistics,
such as maxima, minima, norms, and spectral operators, are not classically differentiable
but admit well-defined directional derivatives. This weaker notion is therefore essential
for non-smooth functionals. As shown in \citet{fang2019inference}, Hadamard directional differentiability is sufficient to establish a generalized functional delta method and, when paired with a consistent estimator of the directional derivative (such as singular-value thresholding), yields valid Bootstrap inference for non-smooth maps where the standard Bootstrap fails.
\end{remark}

Now consider $\mathbb{D}=\mathbf{R}^{p\times T}$, $\mathbb{E}=\mathbf{R}$ or $\mathbf{R}^m$ as needed and $\theta=A^*$. We will consider $H_n\to H$ in appropriate norm of the underlying space. We now provide the following results.

\begin{lemma}[Hadamard differentiability of entry functionals]\label{lem:entry}
Define
\[
\Phi_1(A)=A_{1,1},
\qquad
\Phi_2(A)=A_{p,T}.
\]
Then $\Phi_1$ and $\Phi_2$ are Hadamard differentiable at every
$A^\ast\in\mathbf{R}^{p\times T}$ with derivatives
\[
\Phi_1'(A^\ast;H)=H_{1,1},
\qquad
\Phi_2'(A^\ast;H)=H_{p,T}.
\]
\end{lemma}

Proof of Lemma \ref{lem:entry}: We prove the result for $\Phi_1(A)=A_{1,1}$. The proof for $\Phi_2$ is identical. Let $t_n\to 0$ be any real sequence and let $H_n\to H$ in $\mathbf{R}^{p\times T}$ in Frobenius norm.
Consider
\[
\frac{\Phi_1(A+t_n H_n)-\Phi_1(A)}{t_n}
=
\frac{(A_{1,1}+t_n H_{n,1,1})-A_{1,1}}{t_n}
=
H_{n,1,1}.
\]
Since $H_n\to H$, we have $H_{n,1,1}\to H_{1,1}$. Hence
$\frac{\Phi_1(A^\ast+t_n H_n)-\Phi_1(A^\ast)}{t_n}
\longrightarrow
H_{1,1}.$ Thus
\[
\Phi_1'(A^\ast;H)=H_{1,1}.
\]
The map $H\mapsto H_{1,1}$ is linear. Now if $H_n\to H$, then
\[
|\Phi_1'(A^\ast;H_n)-\Phi_1'(A^\ast;H)|
=
|H_{n,1,1}-H_{1,1}|
\to 0.
\]
Hence the derivative map is continuous. Therefore, by Definition \ref{def:hadamard}, $\Phi_1$ is Hadamard differentiable at $A^\ast$. The same argument with indices $(p,T)$ proves the result for $\Phi_2$. \hfill $\blacksquare$

\begin{lemma}[Directional differentiability of columnwise $\ell_1$-sum max/min functionals]\label{lem:l1maxmin}
Define
\[
\Phi_3(A)=\max_{1\le j\le T}\sum_{i=1}^p |A_{ij}|,
\qquad
\Phi_4(A)=\min_{1\le j\le T}\sum_{i=1}^p |A_{ij}|.
\]
For a fixed $A^\ast\in\mathbb R^{p\times T}$, let
\[
S_j(A)=\sum_{i=1}^p |A_{ij}|,\;
\mathcal J_{\max}=\{j:\, S_j(A^\ast)=\Phi_3(A^\ast)\},\;
\mathcal J_{\min}=\{j:\, S_j(A^\ast)=\Phi_4(A^\ast)\}.
\]
Then $\Phi_3$ and $\Phi_4$ are Hadamard directionally differentiable
at $A^\ast$ with derivatives
\[
\Phi_3'(A^\ast;H)
=
\max_{j\in\mathcal J_{\max}} D_j(H),
\qquad
\Phi_4'(A^\ast;H)
=
\min_{j\in\mathcal J_{\min}} D_j(H),
\]
where for each column $j$: 
\(D_j(H)
=
\sum_{i:\,A^\ast_{ij}\neq 0}
\operatorname{sgn}(A^\ast_{ij})\,H_{ij}
\;+\;
\sum_{i:\,A^\ast_{ij}=0}
|H_{ij}|.\)
If, additionally, every entry in the maximizing (respectively minimizing)
column is nonzero and $\mathcal{J}_{max}$ (or $\mathcal{J}_{min}$) is a singleton set, then
$\Phi_3$ (or  $\Phi_4$) is fully Hadamard differentiable.
\end{lemma}

Proof of Lemma \ref{lem:l1maxmin}: We prove the result for $\Phi_3$. The proof for $\Phi_4$ is analogous. Fix sequences $t_n\downarrow 0$ and $H_n\to H$.
For each entry $(i,j)$, the absolute value satisfies
\[
|A^\ast_{ij}+t_n H_{n,ij}|
=
|A^\ast_{ij}|
+
t_n\,\psi_{ij}(H_{n,ij})
+
o(t_n),
\]
where
\[
\psi_{ij}(h)=
\begin{cases}
\operatorname{sgn}(A^\ast_{ij})\,h, & A^\ast_{ij}\neq 0,\\[6pt]
|h|, & A^\ast_{ij}=0.
\end{cases}
\]
Summing over $i$ gives for each column $j$,
\[
S_j(A^\ast+t_n H_n)
=
S_j(A^\ast)
+
t_n D_j(H_n)
+
o(t_n).
\]
Since $H_n\to H$, we have $D_j(H_n)\to D_j(H)$ by continuity. Now consider $\Phi_3$. By definition,
\[
\Phi_3(A^\ast+t_n H_n)
=
\max_{1\le j\le T} S_j(A^\ast+t_n H_n).
\]
Substituting the expansion,
\[
\Phi_3(A^\ast+t_n H_n)
=
\max_{1\le j\le T}
\Big\{
S_j(A^\ast)+t_n D_j(H_n)+o(t_n)
\Big\}.
\]
For every $j\notin\mathcal J_{\max}$ we have the strict inequality $S_j(A^\ast)<\Phi_3(A^\ast).$ Since the number of columns $T$ is finite, we may define
\[
\delta_j
:=
\Phi_3(A^\ast)
-
\max_{j\notin\mathcal J_{\max}} S_j(A^\ast)
>0,\;\; \delta:=\min_{j\notin\mathcal J_{\max}} \delta_j.
\]
Fix $j\notin\mathcal J_{\max}$ and $k\in\mathcal J_{\max}$. Then using the earlier expansion we can write;
\begin{align*}
S_k(A^\ast+t_n H_n)
&=
\Phi_3(A^\ast)
+
t_n D_k(H_n)
+
o(t_n), \\
S_j(A^\ast+t_n H_n)
&=
S_j(A^\ast)
+
t_n D_j(H_n)
+
o(t_n).
\end{align*}
Subtracting,
\begin{align}\label{eqn:vcvc}
S_k(A^\ast+t_n H_n)
-
S_j(A^\ast+t_n H_n)
&=
\underbrace{\Phi_3(A^\ast)-S_j(A^\ast)}_{\ge \delta}
+
t_n\big(D_k(H_n)-D_j(H_n)\big)
+
o(t_n).
\end{align}
Recall
\(D_j(H_n)
=
\sum_{i:\,A^\ast_{ij}\neq 0}
\operatorname{sgn}(A^\ast_{ij})\,H_{n,ij}
\;+\;
\sum_{i:\,A^\ast_{ij}=0}
|H_{n,ij}|.\) This will imply that, \[
|D_j(H_n)|
\le
\sum_{i=1}^p |H_{n,ij}|
\le
\sqrt{p}\,\|H_{n,\cdot j}\|_2
\le
\sqrt{p}\,\|H_n\|_F.
\]
Since $H_n \to H$, the sequence $\{\|H_n\|_F\}$ is bounded. Hence for large enough $n$,
$$t_n\,|D_k(H_n)-D_j(H_n)|
\le
2\sqrt{p}\|H_n\|_F\, t_n
\longrightarrow 0.$$
Therefore from (\ref{eqn:vcvc}) for large enough $n$ we have,
\[
S_k(A^\ast+t_n H_n)
>
S_j(A^\ast+t_n H_n)+\delta/2.
\]
Hence the maximum is attained over $\mathcal J_{\max}$:
\[
\Phi_3(A^\ast+t_n H_n)
=
\Phi_3(A^\ast)
+
t_n\max_{j\in\mathcal J_{\max}} D_j(H_n)
+
o(t_n).
\]
Dividing by $t_n$ and letting $n\to\infty$ yields
\[
\frac{\Phi_3(A^\ast+t_n H_n)-\Phi_3(A^\ast)}{t_n}
\longrightarrow
\max_{j\in\mathcal J_{\max}} D_j(H),
\]
which is the Hadamard directional derivative and continuous map in $H$. The proof for $\Phi_4$ is identical with $\min$ in place of $\max$. \hfill $\blacksquare$

\paragraph{Two key identities used in the proof.}
Let $J$ be a finite index set.\\
\textbf{(I) Pulling out constants from a maximum.}
For any constant $c \in \mathbf{R}$ and any collection $\{x_j\}_{j\in J}$,
\(
\max_{j\in J}(c + x_j) = c + \max_{j\in J} x_j.\)

\textit{Proof.}
Since $c$ does not depend on $j$, for any $j_1,j_2 \in J$,
\(
c + x_{j_1} \ge c + x_{j_2} \quad \Longleftrightarrow \quad x_{j_1} \ge x_{j_2}.
\)
Thus the maximizer of $c + x_j$ coincides with that of $x_j$, hence
\(
\max_{j\in J}(c + x_j) = c + \max_{j\in J} x_j.
\)
\hfill $\blacksquare$\\
\textbf{(II) Stability of the maximum under $o(t_n)$ perturbations.}

Let $t_n \downarrow 0$, $J$ be finite, and assume $r_{j,n}=o(t_n)$ uniformly in $j\in J$. Then
\[
\max_{j\in J}\big(t_n D_j(H_n) + r_{j,n}\big)
=
t_n \max_{j\in J} D_j(H_n) + o(t_n).
\]

\textit{Proof.}
Write $r_{j,n} = t_n \epsilon_{j,n}$ where $\epsilon_{j,n}\to 0$ uniformly in $j$. Then
\[
t_n D_j(H_n) + r_{j,n}
=
t_n \big(D_j(H_n) + \epsilon_{j,n}\big),
\]
so $\max_{j\in J}\big(t_n D_j(H_n) + r_{j,n}\big)
=
t_n \max_{j\in J}\big(D_j(H_n) + \epsilon_{j,n}\big).$ Let $M_n := \max_{j\in J} D_j(H_n)$. Then
\[
D_j(H_n) + \epsilon_{j,n}
\le
M_n + \max_{k\in J} |\epsilon_{k,n}|,
\]
implying
\(\max_{j\in J}\big(D_j(H_n) + \epsilon_{j,n}\big)
\le
M_n + \max_{k\in J} |\epsilon_{k,n}|.\) Let $j_n \in \arg\max_{j\in J} D_j(H_n)$. Then
\[
\max_{j\in J}\big(D_j(H_n) + \epsilon_{j,n}\big)\ge D_{j_n}(H_n)+\varepsilon_{j_n,n}=
M_n + \epsilon_{j_n,n}
\ge
M_n - \max_{k\in J} |\epsilon_{k,n}|.
\]

Thus, $\left|
\max_{j\in J}\big(D_j(H_n) + \epsilon_{j,n}\big)
-
M_n
\right|
\le
\max_{k\in J} |\epsilon_{k,n}|
\to 0,$
so
\[
\max_{j\in J}\big(D_j(H_n) + \epsilon_{j,n}\big)
=
\max_{j\in J} D_j(H_n) + o(1).
\]

Multiplying by $t_n$ yields
\(
\max_{j\in J}\big(t_n D_j(H_n) + r_{j,n}\big)
=
t_n \max_{j\in J} D_j(H_n) + o(t_n).
\)
\hfill $\blacksquare$

\begin{lemma}[Directional differentiability of  $\ell_2$-norm max/min functionals]
\label{lem:l2maxmin}
Define
\[
\Phi_5(A)=\max_{1\le j\le T}\|A_{\cdot j}\|_2,
\qquad
\Phi_6(A)=\min_{1\le j\le T}\|A_{\cdot j}\|_2.
\]
For a fixed $A^\ast\in\mathbb R^{p\times T}$, let
\[
R_j(A)=\|A_{\cdot j}\|_2,\;
\mathcal J_{\max}=\{j:\, R_j(A^\ast)=\Phi_5(A^\ast)\},\;
\mathcal J_{\min}=\{j:\, R_j(A^\ast)=\Phi_6(A^\ast)\}.
\]
Then $\Phi_5$ and $\Phi_6$ are Hadamard directionally differentiable
at $A^\ast$ with derivatives
\[
\Phi_5'(A^\ast;H)
=
\max_{j\in\mathcal J_{\max}} E_j(H),
\qquad
\Phi_6'(A^\ast;H)
=
\min_{j\in\mathcal J_{\min}} E_j(H),
\]
where for each column $j$,
\[
E_j(H)
=
\begin{cases}
\dfrac{\langle A^\ast_{\cdot j},\, H_{\cdot j}\rangle}
{\|A^\ast_{\cdot j}\|_2},
& \text{if } A^\ast_{\cdot j}\neq 0,\\[1.2em]
\|H_{\cdot j}\|_2,
& \text{if } A^\ast_{\cdot j}=0.
\end{cases}
\]
If, additionally, every entry in the maximizing (respectively minimizing)
column is nonzero and $\mathcal{J}_{max}$ (or $\mathcal{J}_{min}$) is a singleton set, then
$\Phi_5$ (or  $\Phi_6$) is fully Hadamard differentiable.
\end{lemma}

Proof of Lemma \ref{lem:l2maxmin}: We prove the result for $\Phi_5$. The proof for $\Phi_6$ is analogous
with $\max$ replaced by $\min$. Fix a column $j$ and define $R_j(A)=\|A_{\cdot j}\|_2.$ Consider sequences $t_n\downarrow 0$ and $H_n\to H$ in Frobenius norm.
We study
\(
R_j(A^\ast+t_n H_n).
\)
\paragraph{Case 1: $A^\ast_{\cdot j}\neq 0$.} Write $a=A^\ast_{\cdot j}$ and $h_n=H_{n,\cdot j}$.
Then
\[
\|a+t_n h_n\|_2^2
=
\|a\|_2^2
+
\underbrace{2t_n\langle a,h_n\rangle
+
t_n^2\|h_n\|_2^2}_{:=u(t_n)}.
\]
Note that, $u(t_n)=O(t_n)$ and $t_n^2\|h_n\|_2^2=o(t_n)$ for large enough $n$. Now taking square roots and using a Taylor expansion of
$x\mapsto \sqrt{x}$ at $x=\|a\|_2^2$ gives
\begin{align}\label{eqn:cvcvcv}
\|a+t_n h_n\|_2
&=
\|a\|_2
+\frac{1}{2\|a\|_2}\Big[2t_n\langle a,h_n\rangle
+
t_n^2\|h_n\|_2^2\Big]
+
o(u(t_n))\nonumber\\
&=
\|a\|_2
+
t_n\,\frac{\langle a,h_n\rangle}{\|a\|_2}
+
o(t_n).
\end{align}
Since $h_n\to h$, we obtain
\[
R_j(A^\ast+t_n H_n)
=
R_j(A^\ast)
+
t_n\,\frac{\langle A^\ast_{\cdot j},H_{\cdot j}\rangle}
{\|A^\ast_{\cdot j}\|_2}
+
o(t_n).
\]

\paragraph{Case 2: $A^\ast_{\cdot j}=0$.} Then we have,
\[
R_j(A^\ast+t_n H_n)
=
\|t_n H_{n,\cdot j}\|_2
=
t_n\|H_{n,\cdot j}\|_2
=
t_n\|H_{\cdot j}\|_2
+
o(t_n).
\]
Thus for every $j$,
\[
R_j(A^\ast+t_n H_n)
=
R_j(A^\ast)
+
t_n E_j(H)
+
o(t_n),
\]
with $E_j(H)$ defined in the statement. 
Let $\mathcal J_{\max}
=
\{j:\,R_j(A^\ast)=\Phi_5(A^\ast)\}.$ For any $k\notin\mathcal J_{\max}$,
there exists $\delta>0$ such that $R_k(A^\ast)\le \Phi_5(A^\ast)-\delta.$ Hence
\begin{align*}
R_k(A^\ast+t_n H_n)
&=
R_k(A^\ast)
+
t_n E_k(H)
+
o(t_n)\\
&\le
\Phi_5(A^\ast)-\delta
+
t_n E_k(H)
+
o(t_n).
\end{align*}
Since $t_n\to 0$, for sufficiently large $n$ this is strictly
smaller than
\(
\Phi_5(A^\ast)
+
t_n E_j(H)
+
o(t_n)
\)
for any $j\in\mathcal J_{\max}$.
Thus, for large $n$, the maximum is attained over
$\mathcal J_{\max}$. Therefore,
\begin{align*}
\Phi_5(A^\ast+t_n H_n)
&=
\max_{j\in\mathcal J_{\max}}
R_j(A^\ast+t_n H_n)\\
&=
\Phi_5(A^\ast)
+
t_n\max_{j\in\mathcal J_{\max}} E_j(H)
+
o(t_n).
\end{align*}
Dividing by $t_n$ and letting $n\to\infty$ yields
\[
\frac{\Phi_5(A^\ast+t_n H_n)-\Phi_5(A^\ast)}{t_n}
\longrightarrow
\max_{j\in\mathcal J_{\max}} E_j(H).
\]
Each map $H\mapsto E_j(H)$ is continuous on
$\mathbf R^{p\times T}$.
The maximum of finitely many continuous functions is continuous.
Hence the directional derivative is continuous in $H$.

\begin{lemma}[Hadamard directional differentiability of the singular value map]
\label{lem:svddirectional}
Let $m=\min(p,T)$ and define
\(\Phi:\mathbf{R}^{p\times T}\to\mathbf{R}^m,
\;
\Phi(A)
=
(\sigma_1(A),\dots,\sigma_m(A))^\top,
\) where the distinct nonzero singular values of $A^*$ are
\(\mu_1>\mu_2>\cdots>\mu_s>0
\) with multiplicities $q_1,\dots,q_s$, respectively. Let
\(a_\ell:=1+\sum_{k<\ell}q_k,
\;
b_\ell:=\sum_{k\leq\ell}q_k,
\; \ell=1,\dots,s,
\) so that for $\ell$-th block with repeated non-zero singular values,
\[
\sigma_{a_\ell}(A^*)
=
\cdots
=
\sigma_{b_\ell}(A^*)
=
\mu_\ell,
\qquad
b_\ell-a_\ell+1=q_\ell.
\]
For each $\ell=1,\dots,s$, let
$U_\ell\in\mathbf{R}^{p\times q_\ell}$ and
$V_\ell\in\mathbf{R}^{T\times q_\ell}$ contain orthonormal bases for the left and right singular subspaces corresponding to $\mu_\ell$. Let
\(U_0\in\mathbf{R}^{p\times(p-r)},
\;
V_0\in\mathbf{R}^{T\times(T-r)}
\) denote orthonormal bases for the left and right null singular subspaces, respectively. For each $\ell=1,\dots,s$, define
\[
G_\ell(H)
:=
\frac{1}{2}
\left(
U_\ell^\top H V_\ell
+
V_\ell^\top H^\top U_\ell
\right)
\in\mathbf{R}^{q_\ell\times q_\ell},
\]
and let
\(\lambda_1\big(G_\ell(H)\big)
\geq
\cdots
\geq
\lambda_{q_\ell}\big(G_\ell(H)\big)
\) denote its ordered eigenvalues. Then $\Phi$ is Hadamard directionally differentiable at $A^*$, with derivative
\[
\Phi_{A^*}'(H)
=
\begin{pmatrix}
\lambda_1(G_1(H))\\
\vdots\\
\lambda_{q_1}(G_1(H))\\
\lambda_1(G_2(H))\\
\vdots\\
\lambda_{q_2}(G_2(H))\\
\vdots\\
\lambda_1(G_s(H))\\
\vdots\\
\lambda_{q_s}(G_s(H))\\
\sigma_1(U_0^\top H V_0)\\
\vdots\\
\sigma_{m-r}(U_0^\top H V_0)
\end{pmatrix}.
\]
Here the final block is omitted when $r=m$.
\end{lemma}

\noindent
\textit{Proof of Lemma \ref{lem:svddirectional}:}
Fix sequences $t_n\downarrow0$ and $H_n\to H$ in
$\mathbf{R}^{p\times T}$ and define
\(A_n=A^*+t_nH_n.
\) We show that
\[
\frac{\Phi(A_n)-\Phi(A^*)}{t_n}
\longrightarrow
\Phi_{A^*}'(H).
\]
Consider first a nonzero singular-value block corresponding to
$\mu_\ell$ and having multiplicity $q_\ell$. Since $\mu_\ell$ is
separated from the other distinct singular values, For the $\ell$th singular-value block, recall that
\[
\sigma_{a_\ell}(A^*)
=
\cdots
=
\sigma_{b_\ell}(A^*)
=
\mu_\ell,
\qquad
b_\ell-a_\ell+1=q_\ell.
\]
Since $\mu_\ell$ is separated from all the other distinct singular
values by (C.4), the first-order perturbation expansion for a multiple
singular value (see \citet{nakatsukasa2011}, Section 9.7, equation
(9.47)) implies that, for $j=1,\dots,q_\ell$,
\[
\sigma_{a_\ell+j-1}(A^*+t_nH_n)
=
\sigma_j\left(
\mu_\ell I_{q_\ell}
+
t_n U_\ell^\top H_nV_\ell
\right)
+
O\left(t_n^2\|H_n\|_{\mathrm{op}}^2\right).
\]
Since $H_n\to H$, the sequence $\{\|H_n\|_{\mathrm{op}}\}$ is bounded.
Hence
\(O\left(t_n^2\|H_n\|_{\mathrm{op}}^2\right)
=
o(t_n).
\) It remains to simplify the singular values of
\(\mu_\ell I_{q_\ell}
+
t_n U_\ell^\top H_nV_\ell.
\) Put
\[
B_{\ell,n}:=U_\ell^\top H_nV_\ell,
\quad
G_{\ell,n}:=
\frac{B_{\ell,n}+B_{\ell,n}^\top}{2}.
\]
Then
\[
\begin{aligned}
\left(\mu_\ell I_{q_\ell}+t_nB_{\ell,n}\right)^\top
\left(\mu_\ell I_{q_\ell}+t_nB_{\ell,n}\right)
&=
\mu_\ell^2I_{q_\ell}
+2t_n\mu_\ell G_{\ell,n}
+t_n^2B_{\ell,n}^\top B_{\ell,n}.
\end{aligned}
\]
Since $H_n\to H$, the sequence $\{B_{\ell,n}\}$ is bounded and hence
\(\left\|t_n^2B_{\ell,n}^\top B_{\ell,n}\right\|_{\mathrm{op}}
=O(t_n^2)=o(t_n).
\) Define
\(K_{\ell,n}:=
\mu_\ell^2I_{q_\ell}+2t_n\mu_\ell G_{\ell,n}.
\) If $\lambda_j(G_{\ell,n})$ denotes the $j$-th largest eigenvalue of
$G_{\ell,n}$, then
\[
\lambda_j(K_{\ell,n})
=
\mu_\ell^2+
2t_n\mu_\ell\lambda_j(G_{\ell,n}),
\qquad j=1,\dots,q_\ell.
\]
Indeed, $K_{\ell,n}$ and $G_{\ell,n}$ have the same eigenvectors. By Weyl's eigenvalue inequality,
\[
\left|
\lambda_j\left(
\left(\mu_\ell I_{q_\ell}+t_nB_{\ell,n}\right)^\top
\left(\mu_\ell I_{q_\ell}+t_nB_{\ell,n}\right)
\right)
-
\lambda_j(K_{\ell,n})
\right|
\leq
t_n^2\|B_{\ell,n}\|_{\mathrm{op}}^2.
\]
Consequently,
\[
\Big[\sigma_j\left(
\mu_\ell I_{q_\ell}+t_nB_{\ell,n}
\right)\Big]^2
=
\mu_\ell^2+
2t_n\mu_\ell\lambda_j(G_{\ell,n})
+
o(t_n).
\]
Since $H_n\to H$, the sequence $\{B_{\ell,n}\}_{n\geq 1}$ is bounded in
operator norm. Hence the sequence
$\{G_{\ell,n}\}_{n\geq 1}$ is also bounded, and therefore
\(\lambda_j(G_{\ell,n})=O(1),
\; j=1,\dots,q_\ell.
\) Define
\[
a_{j,n}
:=
2t_n\mu_\ell\lambda_j(G_{\ell,n})+o(t_n).
\]
Then $a_{j,n}=O(t_n)$ and
\[
\Big[\sigma_j\left(
\mu_\ell I_{q_\ell}+t_nB_{\ell,n}
\right)\Big]^2
=
\mu_\ell^2+a_{j,n}.
\]
Since $\mu_\ell>0$ and $a_{j,n}\to0$, we can apply the first-order
Taylor expansion of the function $f(x)=\sqrt{x}$ around
$x=\mu_\ell^2$ with $\mu_\ell>0$:
\[
\sqrt{\mu_\ell^2+a_{j,n}}
=
\mu_\ell
+
\frac{a_{j,n}}{2\mu_\ell}
+
o(a_{j,n}).
\]
Moreover, since $a_{j,n}=O(t_n)$, we have
$o(a_{j,n})=o(t_n)$. Therefore,
\[
\begin{aligned}
\sigma_j\left(
\mu_\ell I_{q_\ell}+t_nB_{\ell,n}
\right)
&=
\mu_\ell
+
\frac{
2t_n\mu_\ell\lambda_j(G_{\ell,n})
+
o(t_n)
}{2\mu_\ell}
+
o(t_n)=
\mu_\ell
+
t_n\lambda_j(G_{\ell,n})
+
o(t_n).
\end{aligned}
\]
Recalling that
\(G_{\ell,n}
=
\frac{B_{\ell,n}+B_{\ell,n}^\top}{2},
\) we conclude that
\[
\sigma_j\left(
\mu_\ell I_{q_\ell}+t_nB_{\ell,n}
\right)
=
\mu_\ell
+
t_n\lambda_j\left(
\frac{B_{\ell,n}+B_{\ell,n}^\top}{2}
\right)
+
o(t_n),
\qquad j=1,\dots,q_\ell.
\]
Since
\[
\frac{B_{\ell,n}+B_{\ell,n}^\top}{2}
=
\frac{1}{2}
\left(
U_\ell^\top H_nV_\ell
+
V_\ell^\top H_n^\top U_\ell
\right)
=:G_\ell(H_n),
\]
we obtain
\[
\sigma_{a_\ell+j-1}(A^*+t_nH_n)
=
\mu_\ell
+
t_n\lambda_j\big(G_\ell(H_n)\big)
+
o(t_n),
\qquad j=1,\dots,q_\ell.
\] Consequently,
\[
\frac{1}{t_n}
\begin{pmatrix}
\sigma_{a_\ell}(A_n)-\mu_\ell\\
\vdots\\
\sigma_{b_\ell}(A_n)-\mu_\ell
\end{pmatrix}
=
\begin{pmatrix}
\lambda_1(G_\ell(H_n))\\
\vdots\\
\lambda_{q_\ell}(G_\ell(H_n))
\end{pmatrix}
+
o(1).
\]
Since $H_n\to H$ and the eigenvalues of a symmetric matrix depend
continuously on its entries,
\[
\lambda_j(G_\ell(H_n))
\longrightarrow
\lambda_j(G_\ell(H)),
\qquad
j=1,\dots,q_\ell.
\]
Therefore,
\[
\frac{1}{t_n}
\begin{pmatrix}
\sigma_{a_\ell}(A_n)-\mu_\ell\\
\vdots\\
\sigma_{b_\ell}(A_n)-\mu_\ell
\end{pmatrix}
\longrightarrow
\begin{pmatrix}
\lambda_1(G_\ell(H))\\
\vdots\\
\lambda_{q_\ell}(G_\ell(H))
\end{pmatrix}.
\]
Thus, the Hadamard directional derivative of the singular-value
block corresponding to the repeated singular value $\mu_\ell$ is
\[
\begin{pmatrix}
\lambda_1(G_\ell(H))\\
\vdots\\
\lambda_{q_\ell}(G_\ell(H))
\end{pmatrix},
\]
where
\(G_\ell(H)
=
\frac{1}{2}
\left(
U_\ell^\top HV_\ell
+
V_\ell^\top H^\top U_\ell
\right).
\) We next consider the zero singular-value block. Since
\(\sigma_{r+1}(A^*)
=
\cdots
=
\sigma_m(A^*)
=
0,
\) the zero singular values form one repeated block. Let
\[
A^*
=
U
\begin{pmatrix}
\Sigma_{r} & 0\\
0 & 0
\end{pmatrix}
V^\top,
\]
where
\(\Sigma_{r}
=
\operatorname{diag}
\big(
\sigma_1(A^*),\dots,\sigma_{r}(A^*)
\big),
\) and partition
\(U=[U_1\;U_0],
\;
V=[V_1\;V_0],
\) with
\(U_1\in\mathbf R^{p\times r},
\;
U_0\in\mathbf R^{p\times(p-r)},
\) and
\(V_1\in\mathbf R^{T\times r},
\;
V_0\in\mathbb R^{T\times(T-r)}.
\) Here \(U_0\) and \(V_0\) span the left and right null singular
subspaces of \(A^*\). Since multiplication by orthogonal matrices does not change singular
values,
\[
\sigma_j(A_n)
=
\sigma_j\left(U^\top A_nV\right),
\qquad
A_n=A^*+t_nH_n.
\]
 Moreover,
\[
U^\top A_nV
=
\begin{pmatrix}
\Sigma_{r} & 0\\
0 & 0
\end{pmatrix}
+
t_n
\begin{pmatrix}
U_1^\top H_nV_1 & U_1^\top H_nV_0\\
U_0^\top H_nV_1 & U_0^\top H_nV_0
\end{pmatrix}.
\]
Since \(t_n>0\), consider the scaled matrix
\[
\frac{1}{t_n}U^\top A_nV
=
\begin{pmatrix}
t_n^{-1}\Sigma_{r}+U_1^\top H_nV_1
&
U_1^\top H_nV_0
\\
U_0^\top H_nV_1
&
U_0^\top H_nV_0
\end{pmatrix}.
\]
Put
\[
B_n
=
t_n^{-1}\Sigma_{r}+U_1^\top H_nV_1,
\qquad
C_n=U_1^\top H_nV_0,
\]
\[
D_n=U_0^\top H_nV_1,
\qquad
E_n=U_0^\top H_nV_0.
\]
Then
\(\frac{1}{t_n}U^\top A_nV
=
\begin{pmatrix}
B_n&C_n\\
D_n&E_n
\end{pmatrix}.
\) Since
\(H_n\longrightarrow H
\) in Frobenius norm, the sequence \(\{H_n\}\) is bounded. Consequently,
\(\|U_1^\top H_nV_1\|=O(1),
\;
\|C_n\|=O(1),
\;
\|D_n\|=O(1),
\;
\|E_n\|=O(1).
\) On the other hand,
\[
\sigma_{\min}(B_n)
\ge
t_n^{-1}\sigma_{r}(A^*)
-
\|U_1^\top H_nV_1\|.
\]
Since \(\sigma_{r}(A^*)>0\), \(t_n^{-1}\to\infty\), and
\(\|U_1^\top H_nV_1\|=O(1)\), it follows that
\(\sigma_{\min}(B_n)\longrightarrow\infty.
\) Thus all the assumptions of Lemma \ref{lem:smallsingblock} are
satisfied for the scaled matrix
\(\frac{1}{t_n}U^\top A_nV.
\) Therefore, for
\(k=1,\dots,m-r,
\) Lemma \ref{lem:smallsingblock} gives
\[
\sigma_{r+k}
\left(
\frac{1}{t_n}U^\top A_nV
\right)
=
\sigma_k(E_n)+o(1).
\]
Since singular values are homogeneous and \(t_n>0\),
\[
\sigma_{r+k}
\left(
\frac{1}{t_n}U^\top A_nV
\right)
=
\frac{1}{t_n}\sigma_{r+k}(U^\top A_nV)
=
\frac{1}{t_n}\sigma_{r+k}(A_n).
\]
Hence
\[
\frac{1}{t_n}\sigma_{r+k}(A_n)
=
\sigma_k(E_n)+o(1).
\]
Recalling that
\(E_n=U_0^\top H_nV_0,
\) we obtain
\[
\frac{1}{t_n}\sigma_{r+k}(A_n)
=
\sigma_k(U_0^\top H_nV_0)+o(1),
\qquad
k=1,\dots,m-r.
\]
Equivalently,
\[
\frac{1}{t_n}
\begin{pmatrix}
\sigma_{r+1}(A_n)\\
\vdots\\
\sigma_m(A_n)
\end{pmatrix}
=
\begin{pmatrix}
\sigma_1(U_0^\top H_nV_0)\\
\vdots\\
\sigma_{m-r}(U_0^\top H_nV_0)
\end{pmatrix}
+
o(1).
\]
Finally, since \(H_n\to H\) in Frobenius norm,
\(U_0^\top H_nV_0
\longrightarrow
U_0^\top HV_0
\) in operator norm. By continuity of singular values,
\[
\sigma_k(U_0^\top H_nV_0)
\longrightarrow
\sigma_k(U_0^\top HV_0),
\qquad
k=1,\dots,m-r.
\]
Hence,
\[
\frac{1}{t_n}
\begin{pmatrix}
\sigma_{r+1}(A_n)\\
\vdots\\
\sigma_m(A_n)
\end{pmatrix}
\longrightarrow
\begin{pmatrix}
\sigma_1(U_0^\top HV_0)\\
\vdots\\
\sigma_{m-r}(U_0^\top HV_0)
\end{pmatrix}.
\]
Combining the expansions over all nonzero singular-value blocks and
the zero singular-value block gives
\[
\frac{\Phi(A^*+t_nH_n)-\Phi(A^*)}{t_n}
\longrightarrow
\Phi_{A^*}'(H).
\]
Finally, the map
\(H\mapsto G_\ell(H)
\) is continuous and the ordered eigenvalues of a symmetric matrix are
continuous functions of its entries. Similarly, the singular values of
$U_0^\top HV_0$ are continuous in $H$. Hence
$H\mapsto\Phi_{A^*}'(H)$ is continuous. Therefore $\Phi$ is Hadamard
directionally differentiable at $A^*$.
\hfill $\blacksquare$

\begin{remark}\label{rem:svdsimple}
Suppose that
\(q_\ell=1,\; \ell=1,\dots,s,
\) so that all distinct nonzero singular values of $A^*$ are simple. In this
case, \(U_\ell=u_\ell^*\) and \(V_\ell=v_\ell^*\) are vectors, and
\[
G_\ell(H)
=
\frac{1}{2}
\left(
(u_\ell^*)^\top H v_\ell^*
+
(v_\ell^*)^\top H^\top u_\ell^*
\right).
\]
Since both terms are equal scalars,
\(G_\ell(H)
=
(u_\ell^*)^\top H v_\ell^*.
\) Moreover, because \(G_\ell(H)\) is a \(1\times1\) matrix, its only
eigenvalue is
\(\lambda_1(G_\ell(H))
=
(u_\ell^*)^\top H v_\ell^*.
\) Consequently, the derivative in Lemma \ref{lem:svddirectional}
reduces, for the nonzero singular values, to
\[
\Phi_{A^*}'(H)
=
\begin{pmatrix}
(u_1^*)^\top H v_1^*\\
\vdots\\
(u_s^*)^\top H v_s^*\\
\sigma_1(U_0^\top H V_0)\\
\vdots\\
\sigma_{m-r}(U_0^\top H V_0)
\end{pmatrix},
\]
where the final block is omitted when \(r=m\). This agrees with the
classical first-order perturbation formula for a simple singular value
(see \citet{stewart1990svd}).
\end{remark}

\begin{lemma}[Hadamard differentiability of singular subspace projectors]
\label{lem:singularsubspace}
Suppose that the distinct positive singular values of $A^*$ are
\(\mu_1>\mu_2>\cdots>\mu_s>0
\) with multiplicities $q_1,\dots,q_s$, respectively. For each
$\ell=1,\dots,s$, let
\(U_\ell\in\mathbf{R}^{p\times q_\ell},
\;
V_\ell\in\mathbf{R}^{T\times q_\ell}
\) contain orthonormal bases for the left and right singular subspaces
corresponding to $\mu_\ell$, and define
\[
P_\ell^U:=U_\ell U_\ell^\top,
\qquad
P_\ell^V:=V_\ell V_\ell^\top.
\]
Hence, the corresponding spectral
projectors $P_\ell^U$ and $P_\ell^V$ are Hadamard directionally differentiable at
$A^*$. In particular, for
$t_n\downarrow0$ and $H_n\to H$,
\[
\frac{P_\ell^U(A^*+t_nH_n)-P_\ell^U}{t_n}
\longrightarrow
DP_\ell^U(A^*)[H],
\]
and
\[
\frac{P_\ell^V(A^*+t_nH_n)-P_\ell^V}{t_n}
\longrightarrow
DP_\ell^V(A^*)[H].
\]
Writing
\(K_U(H):=HA^{*\top}+A^*H^\top,
\;
K_V(H):=A^{*\top}H+H^\top A^*,
\) the derivatives are given by
\[
DP_\ell^U(A^*)[H]
=
\sum_{k\ne\ell}
\frac{
P_k^U K_U(H)P_\ell^U
+
P_\ell^U K_U(H)P_k^U
}{
\mu_\ell^2-\mu_k^2
}
+
\frac{
P_0^U K_U(H)P_\ell^U
+
P_\ell^U K_U(H)P_0^U
}{
\mu_\ell^2
},
\]
and
\[
DP_\ell^V(A^*)[H]
=
\sum_{k\ne\ell}
\frac{
P_k^V K_V(H)P_\ell^V
+
P_\ell^V K_V(H)P_k^V
}{
\mu_\ell^2-\mu_k^2
}
+
\frac{
P_0^V K_V(H)P_\ell^V
+
P_\ell^V K_V(H)P_0^V
}{
\mu_\ell^2},
\]
where
\(P_0^U:=I_p-\sum_{\ell=1}^sP_\ell^U,
\;
P_0^V:=I_T-\sum_{\ell=1}^sP_\ell^V
\) are the projectors onto the corresponding null spaces. 
\end{lemma}

Proof of Lemma \ref{lem:singularsubspace}: We first prove the result for the left singular subspace projector. Fix $\ell\in\{1,\dots,s\}$ and define
\[
M^\ast:=A^\ast{A^\ast}^\top.
\]
Recall that the columns of $U_\ell$ form an orthonormal basis for the
left singular subspace corresponding to the singular value $\mu_\ell$.
In particular, if
\[
U_\ell=
\begin{bmatrix}
u_{\ell,1} & \cdots & u_{\ell,q_\ell}
\end{bmatrix},
\qquad
V_\ell=
\begin{bmatrix}
v_{\ell,1} & \cdots & v_{\ell,q_\ell}
\end{bmatrix},
\]
then for each $j=1,\dots,q_\ell$,
\[
A^\ast v_{\ell,j}
=
\mu_\ell u_{\ell,j},
\qquad
{A^\ast}^\top u_{\ell,j}
=
\mu_\ell v_{\ell,j}.
\]
Consequently,
\[
M^\ast u_{\ell,j}
=
A^\ast{A^\ast}^\top u_{\ell,j}
=
A^\ast(\mu_\ell v_{\ell,j})
=
\mu_\ell A^\ast v_{\ell,j}
=
\mu_\ell^2u_{\ell,j}.
\]
Thus, every column of $U_\ell$ is an eigenvector of $M^\ast$ corresponding
to the eigenvalue $\mu_\ell^2$. Since the columns of $U_\ell$ are
orthonormal and there are $q_\ell$ of them, the eigenspace corresponding
to $\mu_\ell^2$ is
\(\mathcal{E}_{\mu_\ell^2}(M^\ast)
=
\operatorname{span}(U_\ell).
\) Equivalently,
\[
\mathcal{E}_{\mu_\ell^2}(M^\ast)
=
\left\{
U_\ell a:a\in\mathbf{R}^{q_\ell}
\right\}.
\]
Since $U_\ell$ has orthonormal columns, the orthogonal projector onto
this eigenspace is
\(P_\ell^U:=U_\ell U_\ell^\top.
\) For that we need to show that, (i) $P_\ell^{U}$ is symmetric and idempotent; (ii) $\text{Range}(P_\ell^U)=\text{span}(U_\ell)$. Note that (i) is true here. For (ii) indeed, for any $x\in\mathbf{R}^p$,
\[
P_\ell^U x
=
U_\ell U_\ell^\top x
\in\operatorname{span}(U_\ell),
\]
and if $x=U_\ell a\in\operatorname{span}(U_\ell)$, then
\[
P_\ell^U x
=
U_\ell U_\ell^\top U_\ell a
=
U_\ell a
=
x.
\]
Hence $P_\ell^U$ is precisely the orthogonal projector onto the left
singular subspace associated with $\mu_\ell$. Notice that although the choice of the basis $U_\ell$ is not unique when
$q_\ell>1$, the projector $P_\ell^U$ is uniquely defined. Indeed, if
$\widetilde U_\ell=U_\ell Q$ for some orthogonal matrix
$Q\in\mathbf{R}^{q_\ell\times q_\ell}$, then
\[
\widetilde U_\ell\widetilde U_\ell^\top
=
U_\ell QQ^\top U_\ell^\top
=
U_\ell U_\ell^\top
=
P_\ell^U.
\]
Thus, the projector depends only on the singular subspace and not on the
particular orthonormal basis chosen for that subspace. Let
\[
A_n=A^\ast+t_nH_n,
\qquad
t_n\downarrow0,
\qquad
H_n\to H,
\]
and define
\(M_n:=A_nA_n^\top.
\) Then
\begin{align*}
M_n
&=(A^\ast+t_nH_n)(A^\ast+t_nH_n)^\top=A^\ast{A^\ast}^\top
+t_n\left(H_n{A^\ast}^\top+A^\ast H_n^\top\right)
+t_n^2H_nH_n^\top.
\end{align*}
Therefore,
\[
\frac{M_n-M^\ast}{t_n}
=
H_n{A^\ast}^\top+A^\ast H_n^\top
+t_nH_nH_n^\top
\longrightarrow
K_U(H),
\]
since $H_n\to H$ in appropriate norm and hence bounded. \(M^\ast=A^\ast{A^\ast}^\top
\) has eigenvalues
\[
\underbrace{\mu_1^2,\ldots,\mu_1^2}_{q_1},
\underbrace{\mu_2^2,\ldots,\mu_2^2}_{q_2},
\ldots,
\underbrace{\mu_s^2,\ldots,\mu_s^2}_{q_s},
0,\ldots,0.
\]
Let
\(m_\ell:=1+\sum_{k<\ell}q_k,
\;
a_\ell:=\sum_{k\leq\ell}q_k.
\) Then
\(\lambda_{m_\ell}(M^\ast)
=\cdots=
\lambda_{a_\ell}(M^\ast)
=\mu_\ell^2.
\) Choose $\varepsilon_\ell>0$ sufficiently small such that
\(\varepsilon_\ell
<
\frac12
\min_{k\ne\ell}|\mu_\ell^2-\mu_k^2|.
\) Weyl's inequality gives
\[
\max_{1\leq j\leq p}
|\lambda_j(M_n)-\lambda_j(M^\ast)|
\leq
\|M_n-M^\ast\|_{\mathrm{op}}
\longrightarrow0.
\]
Hence, for all sufficiently large $n$,
\[
|\lambda_j(M_n)-\lambda_j(M^\ast)|
<\varepsilon_\ell,
\qquad j=1,\dots,p.
\]
For $m_\ell\leq j\leq a_\ell$,
\[
|\lambda_j(M_n)-\mu_\ell^2|
=
|\lambda_j(M_n)-\lambda_j(M^\ast)|
<\varepsilon_\ell.
\]
On the other hand, if $j<m_\ell$ or $j>a_\ell$, then
\(|\lambda_j(M^\ast)-\mu_\ell^2|
\geq
2\varepsilon_\ell,
\) and therefore
\[
|\lambda_j(M_n)-\mu_\ell^2|
\geq
|\lambda_j(M^\ast)-\mu_\ell^2|
-
|\lambda_j(M_n)-\lambda_j(M^\ast)|
>
\varepsilon_\ell.
\]
Consequently,
\[
\#\left\{
j:
|\lambda_j(M_n)-\mu_\ell^2|<\varepsilon_\ell
\right\}
=
a_\ell-m_\ell+1
=
q_\ell
\]
for all sufficiently large $n$. We have
\(\|A_n-A^\ast\|_{\mathrm{op}}=O(t_n),
\;
\|A_n-A^\ast\|_F=O(t_n).
\) Fix $\ell\in\{1,\dots,s\}$ and let
$a_\ell,\dots,b_\ell$ denote the indices corresponding to the
$q_\ell$ singular values of $A^\ast$ equal to $\mu_\ell$. Then
\(b_\ell-a_\ell+1=q_\ell,
\) and, by the distinctness of the positive singular values,
\[
\delta_\ell
:=
\min\left\{
\mu_{\ell-1}^2-\mu_\ell^2,
\,
\mu_\ell^2-\mu_{\ell+1}^2
\right\}>0.
\]
Applying Lemma~\ref{lem:genwedin} to $A^\ast$ and $A_n$ gives
\[
\|\sin\Theta(\widehat U_{\ell,n},U_\ell)\|_F
=O(t_n),
\]
where $\widehat U_{\ell,n}$ contains the left singular vectors of
$A_n$ corresponding to the $q_\ell$ singular values converging to
$\mu_\ell$. Since $\theta_q$ denotes the largest principal angle between
$\operatorname{span}(\widehat U_{\ell,n})$ and $\operatorname{span}(U_\ell)$,
we have
\[
\|\sin\Theta(\widehat U_{\ell,n},U_\ell)\|_{\mathrm{op}}
=
\sin\theta_q.
\] Since $P_{\ell,n}^U$ and $P_\ell^U$ are the orthogonal projectors
onto two subspaces of the same dimension $q_\ell$, the standard
principal-angle identity gives (see (1.5) of \citet{knyazev2002principal})
\[
\|P_{\ell,n}^U-P_\ell^U\|_{\mathrm{op}}
=
\|\sin\Theta(\widehat U_{\ell,n},U_\ell)\|_{\mathrm{op}}
\leq
\|\sin\Theta(\widehat U_{\ell,n},U_\ell)\|_F=O(t_n).
\]
This essentially implies that $\frac{P_{\ell,n}^U-P_\ell^U}{t_n}$ is bounded for large enough $n$. Suppose that the above difference quotient does not converge. Then there
exist at least two subsequences $n_{k_s}$, $s=1,2$, and two matrices
$D_{\ell,1}^U$ and $D_{\ell,2}^U$ such that
\[
\frac{P_{\ell,n_{k_s}}^U-P_\ell^U}{t_{n_{k_s}}}
\longrightarrow
D_{\ell,s}^U,
\qquad s=1,2.
\]
We show that these two limits must be identical. Now $P_{\ell,n}^U$ is the orthogonal projector onto the eigenspace of
$M_n$ corresponding to its $q_\ell$ eigenvalues converging to
$\mu_\ell^2$. Since the columns of $\widehat U_{\ell,n}$ are eigenvectors of $M_n$,
there exists a diagonal matrix
\[
\widehat\Lambda_{\ell,n}
=
\operatorname{diag}
\left(
\widehat\mu_{\ell,1,n}^2,\ldots,
\widehat\mu_{\ell,q_\ell,n}^2
\right)
\]
such that
\[
M_n\widehat U_{\ell,n}
=
\widehat U_{\ell,n}\widehat\Lambda_{\ell,n}.
\]
Since $M_n=M_n^\top$ and $\widehat\Lambda_{\ell,n}$ is diagonal, we
have, by taking the transpose, we have that 
\(\widehat U_{\ell,n}^{\top}M_n
=
\widehat\Lambda_{\ell,n}\widehat U_{\ell,n}^{\top}.
\) Therefore,
\[
\begin{aligned}
M_nP_{\ell,n}^U
&=
M_n\widehat U_{\ell,n}\widehat U_{\ell,n}^{\top}=
\widehat U_{\ell,n}\widehat\Lambda_{\ell,n}
\widehat U_{\ell,n}^{\top},
\end{aligned}
\]
while $P_{\ell,n}^UM_n
=
\widehat U_{\ell,n}\widehat U_{\ell,n}^{\top}M_n=
\widehat U_{\ell,n}\widehat\Lambda_{\ell,n}
\widehat U_{\ell,n}^{\top}.$ Hence,
\(M_nP_{\ell,n}^U
=
P_{\ell,n}^UM_n.
\) Similarly, one can conclude that 
\(M^\ast P_\ell^U=P_\ell^UM^\ast.
\) Subtracting these two identities gives
\begin{align}
&M^\ast(P_{\ell,n}^U-P_\ell^U)
-(P_{\ell,n}^U-P_\ell^U)M^\ast
=
-(M_n-M^\ast)P_{\ell,n}^U
+
P_{\ell,n}^U(M_n-M^\ast).
\label{eq:projectorcomm}
\end{align}
Dividing by $t_n$ gives
\begin{align}
&M^\ast\frac{P_{\ell,n}^U-P_\ell^U}{t_n}
-\frac{P_{\ell,n}^U-P_\ell^U}{t_n}M^\ast
=
-\frac{M_n-M^\ast}{t_n}P_{\ell,n}^U
+
P_{\ell,n}^U\frac{M_n-M^\ast}{t_n}.
\label{eq:projectorcommquot}
\end{align}
Passing to the limit along the subsequence $n_{k_s}$ and using
\[
P_{\ell,n_{k_s}}^U\to P_\ell^U,
\qquad
\frac{M_{n_{k_s}}-M^\ast}{t_{n_{k_s}}}
\to K_U(H),
\]
we obtain
\begin{equation}\label{eq:projectorlimit}
M^\ast D_{\ell,s}^U-D_{\ell,s}^UM^\ast
=
-K_U(H)P_\ell^U
+
P_\ell^UK_U(H),
\qquad s=1,2.
\end{equation}
We also use the identity
\((P_{\ell,n}^U)^2=P_{\ell,n}^U,
\;
(P_\ell^U)^2=P_\ell^U.
\) Subtracting these identities gives
\[
(P_{\ell,n}^U-P_\ell^U)P_{\ell,n}^U
+
P_\ell^U(P_{\ell,n}^U-P_\ell^U)
=
P_{\ell,n}^U-P_\ell^U.
\]
Dividing by $t_n$ and passing to the limit along $n_{k_s}$ yields
\begin{equation}\label{eq:projectorid}
D_{\ell,s}^UP_\ell^U
+
P_\ell^UD_{\ell,s}^U
=
D_{\ell,s}^U,
\qquad s=1,2.
\end{equation}
Since $P_{\ell,n}^U$ is an orthogonal projector, we have \((P_{\ell,n}^U)^2=P_{\ell,n}^U.
\) Multiplying \eqref{eq:projectorid} from the left and right by $P_\ell^U$ gives
\[
2P_\ell^UD_{\ell,s}^UP_\ell^U
=
P_\ell^UD_{\ell,s}^UP_\ell^U\implies P_\ell^UD_{\ell,s}^UP_\ell^U=0.
\]
Similarly, since $I_p-P_{\ell,n}^U$ is also an orthogonal projector, i.e 
\((I_p-P_{\ell,n}^U)^2=I_p-P_{\ell,n}^U.
\) Using the same expansion gives
\[
(I_p-P_\ell^U)D_{\ell,s}^U(I_p-P_\ell^U)=0.
\]
Recall that
\(P_0^U:=I_p-\sum_{k=1}^sP_k^U.
\) Since $P_k^U$ and $P_\ell^U$ are orthogonal projectors onto the
eigenspaces corresponding to the distinct eigenvalues
$\mu_k^2$ and $\mu_\ell^2$, respectively, we have
\(P_k^UP_\ell^U=0,
\; k\neq\ell.
\) Therefore,
\[
\begin{aligned}
P_0^UP_\ell^U
&=
\left(I_p-\sum_{k=1}^sP_k^U\right)P_\ell^U=
P_\ell^U-\sum_{k=1}^sP_k^UP_\ell^U=
P_\ell^U-P_\ell^UP_\ell^U=0,
\end{aligned}
\]
where we used $(P_\ell^U)^2=P_\ell^U$. Similarly,
\[
\begin{aligned}
P_\ell^UP_0^U
&=
P_\ell^U\left(I_p-\sum_{k=1}^sP_k^U\right)=
P_\ell^U-\sum_{k=1}^sP_\ell^UP_k^U=
P_\ell^U-P_\ell^UP_\ell^U=0.
\end{aligned}
\]
Consequently,
\(P_0^U=P_0^U(I_p-P_\ell^U)
=(I_p-P_\ell^U)P_0^U,
\) and therefore
\[
\begin{aligned}
P_0^UD_{\ell,s}^UP_0^U
&=
P_0^U(I_p-P_\ell^U)D_{\ell,s}^U
(I_p-P_\ell^U)P_0^U=0.
\end{aligned}
\]
Now define
\[
\Delta D_\ell^U
:=
D_{\ell,1}^U-D_{\ell,2}^U.
\]
Subtracting \eqref{eq:projectorlimit} for $s=1$ and $s=2$ gives
\[
M^\ast\Delta D_\ell^U-\Delta D_\ell^UM^\ast=0.
\]
Similarly, subtracting \eqref{eq:projectorid} gives
\[
\Delta D_\ell^UP_\ell^U
+
P_\ell^U\Delta D_\ell^U
=
\Delta D_\ell^U.
\]
For $k\neq\ell$, multiplying the first equation by $P_k^U$ on the left
and $P_\ell^U$ on the right gives
\[
P_k^U M^\ast\Delta D_\ell^UP_\ell^U
-
P_k^U\Delta D_\ell^UM^\ast P_\ell^U
=0.
\]
Since the columns of $U_k$ form an orthonormal basis for the eigenspace
of $M^\ast$ corresponding to $\mu_k^2$, we have
\[
M^\ast U_k=\mu_k^2U_k.
\]
Hence, using $P_k^U=U_kU_k^\top$,
\[
\begin{aligned}
M^\ast P_k^U
&=M^\ast U_kU_k^\top=\mu_k^2U_kU_k^\top=\mu_k^2P_k^U.
\end{aligned}
\]
Since $M^\ast$ is symmetric,
\(U_k^\top M^\ast=\mu_k^2U_k^\top,
\) and therefore
\[
\begin{aligned}
P_k^UM^\ast
&=U_kU_k^\top M^\ast=\mu_k^2U_kU_k^\top=\mu_k^2P_k^U.
\end{aligned}
\]
Thus,
\(
M^\ast P_k^U=P_k^UM^\ast=\mu_k^2P_k^U.
\) Consequently,
\[
\begin{aligned}
0
&=
\mu_k^2P_k^U\Delta D_\ell^UP_\ell^U
-
\mu_\ell^2P_k^U\Delta D_\ell^UP_\ell^U=
(\mu_k^2-\mu_\ell^2)
P_k^U\Delta D_\ell^UP_\ell^U.
\end{aligned}
\]
Since $\mu_k^2\neq\mu_\ell^2$ for $k\neq\ell$, it follows that
\(P_k^U\Delta D_\ell^UP_\ell^U=0.
\) Similarly,
\(P_\ell^U\Delta D_\ell^UP_k^U=0.
\) For the null space, multiplying
\[
M^\ast\Delta D_\ell^U-\Delta D_\ell^UM^\ast=0
\]
by $P_0^U$ on the left and $P_\ell^U$ on the right gives
\[
P_0^UM^\ast\Delta D_\ell^UP_\ell^U
-
P_0^U\Delta D_\ell^UM^\ast P_\ell^U
=0.
\]
Since $P_0^U$ is the orthogonal projector onto the null space of
$M^\ast=A^\ast A^{\ast\top}$, we have
\(P_0^UM^\ast=0.
\) Moreover, since $P_\ell^U$ is the spectral projector corresponding to
the eigenvalue $\mu_\ell^2$,
\(M^\ast P_\ell^U=\mu_\ell^2P_\ell^U.
\) Consequently,
\[
\begin{aligned}
0
&=
0\cdot\Delta D_\ell^UP_\ell^U
-
P_0^U\Delta D_\ell^U
\left(\mu_\ell^2P_\ell^U\right)=
-\mu_\ell^2P_0^U\Delta D_\ell^UP_\ell^U.
\end{aligned}
\]
Since $\mu_\ell>0$, it follows that
\[
P_0^U\Delta D_\ell^UP_\ell^U=0.
\]
Similarly, multiplying
\(M^\ast\Delta D_\ell^U-\Delta D_\ell^UM^\ast=0
\) by $P_\ell^U$ on the left and $P_0^U$ on the right gives
\[
P_\ell^U\Delta D_\ell^UP_0^U=0.
\]
Together with \eqref{eq:projectorid}, these relations imply
\(\Delta D_\ell^U=0.
\) Indeed, from the preceding calculations we have
\[
P_k^U\Delta D_\ell^UP_\ell^U=0,
\qquad
P_\ell^U\Delta D_\ell^UP_k^U=0,
\qquad k=0,\ldots,s.
\]
Since
\(I_p=\sum_{k=0}^sP_k^U,
\) it follows that
\[
\begin{aligned}
\Delta D_\ell^UP_\ell^U
&=
\left(\sum_{k=0}^sP_k^U\right)
\Delta D_\ell^UP_\ell^U=
\sum_{k=0}^sP_k^U\Delta D_\ell^UP_\ell^U
=0,
\end{aligned}
\]
and similarly,
\[
\begin{aligned}
P_\ell^U\Delta D_\ell^U
&=
P_\ell^U\Delta D_\ell^U
\left(\sum_{k=0}^sP_k^U\right)=
\sum_{k=0}^sP_\ell^U\Delta D_\ell^UP_k^U
=0.
\end{aligned}
\]
Hence, by \eqref{eq:projectorid},
\[
\Delta D_\ell^U
=
\Delta D_\ell^UP_\ell^U
+
P_\ell^U\Delta D_\ell^U
=0.
\]
Therefore,
\(D_{\ell,1}^U=D_{\ell,2}^U.
\) Hence all subsequential limits of
\(\frac{P_{\ell,n}^U-P_\ell^U}{t_n}
\) must coincide. Consequently,
\[
\frac{P_{\ell,n}^U-P_\ell^U}{t_n}
\longrightarrow
DP_\ell^U(A^\ast)[H].
\]
It remains to identify the limiting matrix. For this purpose, let
\[
D_\ell^U:=DP_\ell^U(A^\ast)[H].
\]
From \eqref{eq:projectorlimit},
\[
M^\ast D_\ell^U-D_\ell^UM^\ast
=
-K_U(H)P_\ell^U+P_\ell^UK_U(H).
\]
For $k\neq\ell$, multiply this equation by
$P_k^U$ on the left and $P_\ell^U$ on the right. Then
\[
\begin{aligned}
P_k^UM^\ast D_\ell^UP_\ell^U
-
P_k^UD_\ell^UM^\ast P_\ell^U
&=
-P_k^UK_U(H)P_\ell^UP_\ell^U
+
P_k^UP_\ell^UK_U(H)P_\ell^U\\
&=
-P_k^UK_U(H)P_\ell^U,
\end{aligned}
\]
where we used
\((P_\ell^U)^2=P_\ell^U,
\;
P_k^UP_\ell^U=0,
\; k\neq\ell.
\) Moreover,
\(P_k^UM^\ast=\mu_k^2P_k^U,
\;
M^\ast P_\ell^U=\mu_\ell^2P_\ell^U.
\) Therefore,
\[
\begin{aligned}
(\mu_k^2-\mu_\ell^2)
P_k^UD_\ell^UP_\ell^U
&=
-P_k^UK_U(H)P_\ell^U\implies P_k^UD_\ell^UP_\ell^U
=
\frac{
P_k^UK_U(H)P_\ell^U
}{
\mu_\ell^2-\mu_k^2
}.
\end{aligned}
\]
Similarly, multiplying \eqref{eq:projectorlimit} by $P_\ell^U$ on the
left and $P_k^U$ on the right gives
\[
\begin{aligned}
P_\ell^UM^\ast D_\ell^UP_k^U
-
P_\ell^UD_\ell^UM^\ast P_k^U
&=
-P_\ell^UK_U(H)P_\ell^UP_k^U
+
P_\ell^UP_\ell^UK_U(H)P_k^U\\
&=
P_\ell^UK_U(H)P_k^U,
\end{aligned}
\]
where we obtain
\[
P_\ell^UD_\ell^UP_k^U
=
\frac{
P_\ell^UK_U(H)P_k^U
}{
\mu_\ell^2-\mu_k^2
}.
\]
For the null space, multiply \eqref{eq:projectorlimit} by
$P_0^U$ on the left and $P_\ell^U$ on the right. Then
\[
\begin{aligned}
P_0^UM^\ast D_\ell^UP_\ell^U
-
P_0^UD_\ell^UM^\ast P_\ell^U
&=
-P_0^UK_U(H)P_\ell^UP_\ell^U
+
P_0^UP_\ell^UK_U(H)P_\ell^U\\
&=
-P_0^UK_U(H)P_\ell^U,
\end{aligned}
\]
where we used
\((P_\ell^U)^2=P_\ell^U,
\;
P_0^UP_\ell^U=0,\;
P_0^UM^\ast=0,
\;
M^\ast P_\ell^U=\mu_\ell^2P_\ell^U.
\) It follows that
\[
P_0^UD_\ell^UP_\ell^U
=
\frac{
P_0^UK_U(H)P_\ell^U
}{
\mu_\ell^2
}.
\]
Similarly, multiplying \eqref{eq:projectorlimit} by $P_\ell^U$ on the
left and $P_0^U$ on the right gives
\[
\begin{aligned}
P_\ell^UM^\ast D_\ell^UP_0^U
-
P_\ell^UD_\ell^UM^\ast P_0^U
&=
-P_\ell^UK_U(H)P_\ell^UP_0^U
+
P_\ell^UP_\ell^UK_U(H)P_0^U\\
&=
P_\ell^UK_U(H)P_0^U,
\end{aligned}
\]
where we used
\(P_\ell^UP_0^U=0,
\;
(P_\ell^U)^2=P_\ell^U.
\;P_\ell^UM^\ast=\mu_\ell^2P_\ell^U,
\;
M^\ast P_0^U=0.
\) Thus we obtain
\[
P_\ell^UD_\ell^UP_0^U
=
\frac{
P_\ell^UK_U(H)P_0^U
}{
\mu_\ell^2
}.
\]
Finally, since
\(I_p=\sum_{k=0}^sP_k^U,
\) we can write
\[
D_\ell^U
=
\left(\sum_{k=0}^sP_k^U\right)
D_\ell^U
\left(\sum_{j=0}^sP_j^U\right).
\]
The projector identity \eqref{eq:projectorid} gives
\(P_\ell^UD_\ell^UP_\ell^U=0,
\) and, as shown above,
\(P_0^UD_\ell^UP_0^U=0.
\) Moreover, for $k\neq\ell$,
\[
P_k^UD_\ell^UP_\ell^U
=
\frac{
P_k^UK_U(H)P_\ell^U
}{
\mu_\ell^2-\mu_k^2},
\;\text{and}\;
P_\ell^UD_\ell^UP_k^U
=
\frac{
P_\ell^UK_U(H)P_k^U
}{
\mu_\ell^2-\mu_k^2}.
\]
Therefore, in the double sum
\(\sum_{k=0}^s\sum_{j=0}^s
P_k^U D_\ell^U P_j^U,
\) the terms with $k\neq\ell$ and $j\neq\ell$ vanish by
\eqref{eq:projectorid} and the orthogonality of the spectral projectors. Consequently, the only possibly nonzero terms are the cross-blocks
\[
P_k^U D_\ell^U P_\ell^U,
\qquad
P_\ell^U D_\ell^U P_k^U,
\qquad k=0,\ldots,s,\ k\neq\ell.
\]
Thus,
\[
\begin{aligned}
D_\ell^U&=
\sum_{\substack{k=0\\k\neq\ell}}^s
\left(
P_k^U D_\ell^U P_\ell^U
+
P_\ell^U D_\ell^U P_k^U
\right)\\
&=
\sum_{\substack{k=1\\k\neq\ell}}^s
P_k^U D_\ell^U P_\ell^U
+
\sum_{\substack{k=1\\k\neq\ell}}^s
P_\ell^U D_\ell^U P_k^U+
P_0^U D_\ell^U P_\ell^U
+
P_\ell^U D_\ell^U P_0^U\\
&=
\sum_{k\neq\ell}
\left(
P_k^UD_\ell^UP_\ell^U
+
P_\ell^UD_\ell^UP_k^U
\right)
+
P_0^UD_\ell^UP_\ell^U
+
P_\ell^UD_\ell^UP_0^U\\
&=
\sum_{k\neq\ell}
\frac{
P_k^UK_U(H)P_\ell^U
+
P_\ell^UK_U(H)P_k^U
}{
\mu_\ell^2-\mu_k^2
}
+
\frac{
P_0^UK_U(H)P_\ell^U
+
P_\ell^UK_U(H)P_0^U
}{
\mu_\ell^2}.
\end{aligned}
\]
Therefore,
\[
DP_\ell^U(A^\ast)[H]
=
\sum_{k\ne\ell}
\frac{
P_k^UK_U(H)P_\ell^U
+
P_\ell^UK_U(H)P_k^U
}{
\mu_\ell^2-\mu_k^2
}
+
\frac{
P_0^UK_U(H)P_\ell^U
+
P_\ell^UK_U(H)P_0^U
}{
\mu_\ell^2}.
\]
Moreover, the map $H\mapsto K_U(H)$ is linear, since
\[
K_U(H)
=
HA^{\ast\top}+A^\ast H^\top.
\]
Therefore, the expression
\(DP_\ell^U(A^\ast)[H]
\) is linear in $H$. Since the projectors $P_k^U$, $P_\ell^U$, $P_0^U$
and the quantities $\mu_\ell^2-\mu_k^2$ and $\mu_\ell^2$ are fixed,
and all denominators are nonzero, this linear map is continuous in
$H$. In particular, there exists a constant $C_\ell<\infty$ such that
\[
\left\|DP_\ell^U(A^\ast)[H]\right\|_{\mathrm{op}}
\leq C_\ell\|H\|_{\mathrm{op}}.
\]
Thus $DP_\ell^U(A^\ast)$ is a continuous linear map, and hence
$P_\ell^U$ is Hadamard directionally differentiable at $A^\ast$ with derivative
given above. The proof for the right singular subspace projector is analogous. This completes the proof.
\hfill $\blacksquare$

\section{Proof of Main Results}\label{sec:proofthmchap4}

\subsection{Proof of Theorem \ref{thm:consistency}}\label{sec:nb}

Define the map
\(
Z_n(B)
=
\frac{1}{n}\,\|Y - XB\|_F^2
\;+\;
\frac{\lambda_n}{n}\,\|\sigma(B)\|_1.\)
It is clear that $\tilde{A}_n$ is the minimizer of $Z_n(\cdot)$.

\medskip
\noindent\textbf{Convexity.}
The map $B \mapsto Z_n(B)$ is convex.  
Indeed, write $g_1:[0,\infty)\to[0,\infty)$ as $g_1(x)=x^2$, and write
$g_2(B)=\|Y-XB\|_F$.
Then $g_1$ is convex and non-decreasing on $[0,\infty)$, and $g_2$ is a norm and therefore
convex. Hence the composition $g_1\circ g_2$ is convex (see Section~3.2.4 of
\citet{BoydVandenberghe2004}).  
Moreover,it's easy to verify that $B\mapsto \|\sigma(B)\|_1$ is a norm and therefore
convex.  Hence $Z_n$ is a sum of convex maps (multiplied by nonnegative constants),
and is therefore convex.

\medskip
\noindent\textbf{Pointwise convergence of $Z_n(B)$.}
We write
\begin{align}\label{eqn:7}
&\frac{1}{n}\,\|Y-XB\|_F^2\nonumber\\
&=
\operatorname{tr}\!\left( (B - A)^\top \frac{X^\top X}{n} (B - A) \right)
\;-\;
2\,\operatorname{tr}\!\left( (B - A)^\top \frac{X^\top E}{n} \right)
\;+\;
\operatorname{tr}\!\left( \frac{E^\top E}{n} \right).   
\end{align}

Assumption (C.3) and Lemma \ref{lem:traceconv} imply that, for every fixed matrix $B$,
\[
\operatorname{tr}\!\left( (B-A)^\top \frac{X^\top X}{n}(B-A)\right)
\;\xrightarrow{P}\;
\operatorname{tr}\!\left( (B-A)^\top C (B-A) \right),
\]
and Lemma \ref{lem:gauss} will imply that
\[
\operatorname{tr}\!\left( (B-A)^\top \frac{X^\top E}{n} \right)
\;\xrightarrow{P}\; 0.
\]
Also, by the WLLN,
\(
\operatorname{tr}\!\left( \frac{E^\top E}{n} \right)
\;\xrightarrow{P}\; T\sigma^2.
\) Using $n^{-1}\lambda_n \to \lambda_0$, we obtain for each fixed $B$,
\[
Z_n(B) \xrightarrow{P} Z(B)+T\sigma^2.
\]

\medskip
\noindent\textbf{Limit objective is strictly convex.}
Assumption (C.3) implies that
\[
B\mapsto
\operatorname{tr}\!\left( (B-A)^\top C (B-A) \right)
\]
is strictly convex, since $C$ is positive definite.  
Note that $B\mapsto\lambda_0\|\sigma(B)\|_1$ is convex due to Lemma \ref{lem:nuclear-convex}.
Hence $B\mapsto Z(B)$ is strictly convex and since $\arg\min_{B\in\mathbf{R}^{p\times T}} [Z(B)+T\sigma^2]=\arg\min_{B\in\mathbf{R}^{p\times T}} Z(B)$, therefore the limiting minimizer is unique. We now apply Lemma \ref{lem:asconsisminconvex}, which guarantees convergence of the minimizers of
$Z_n$ to the minimizer of $Z$, under convexity and pointwise convergence on a dense
set.  Therefore,
\[
\tilde{A}_n \xrightarrow{P} \arg\min_{B} Z(B).
\]
The proof is complete. \hfill $\blacksquare$

\subsection{Proof of Theorem \ref{thm:asympdistnnuclearnorm}}\label{sec:asynnorm}

Recall that, \(
\sqrt{n}\,(\tilde{A}_n-A)
=
\arg\min_{U\in\mathbf{R}^{p\times T}}
H_n(U),
\)
where,
\begin{align}\label{eqn:9}
H_n(U)
=
-2\,\mathrm{tr}(U^\top W_n)
+ \mathrm{tr}(U^\top C_n U)
+ \frac{\lambda_n}{\sqrt{n}}
\left(
\frac{
\|\sigma(A+n^{-1/2}U)\|_1 - \|\sigma(A)\|_1
}{n^{-1/2}}
\right).
\end{align}
The minimizer of $H(U)$ will be unique since
$U \mapsto \bigl( 2 \operatorname{tr}(U^\top W) + \operatorname{tr}(U^\top C U) \bigr)$
will be strictly convex due to assumption (C.3). The third term of $H(U)$ is linear in $U$
and the last term of $H(U)$ is convex. It must be noted that
$U \mapsto \Bigg{\|}\bm{\sigma}\Big(U_0^\top UV_0\Big)\Bigg{\|}_1$ may not be a linear map in $U$. Again due to Lemma \ref{lem:gauss}, we have that \(\bm{W}_n\xrightarrow{d}\bm{W}\;\;\text{in}\; \mathbf{R}^{p\times T},\) where $W$ is defined there. As a result, using the continuous mapping theorem and Slutsky’s theorem
it follows that
\[
-2 \operatorname{tr}\!\left( U^\top \bm{W}_n \right)
\;+\;
\operatorname{tr}\!\left( U^\top C_n U \right)
\;\xrightarrow{d}\;
-2 \operatorname{tr}(U^\top \bm W) + \operatorname{tr}(U^\top C U),
\]
for any fixed matrix $U$. Using similar arguments, one can show that for any fixed
integer $k \ge 1$ and fixed matrices $U_1,\ldots,U_k \in \mathbf{R}^{p\times T}$,
the above distributional convergence holds jointly. Consider the last term of $H_n(U)$, which involves $\lambda_n$. Now, due to Assumption (C.4) and Lemma \ref{lem:direcdernuclear}, we have
\begin{align*}
&\frac{\lambda_n}{\sqrt{n}}
\left(
\frac{
\|\bm{\sigma}(A+n^{-1/2}(\log n)U)\|_1
-
\|\bm{\sigma}(A)\|_1
}{
n^{-1/2}\log n
}
\right)\longrightarrow\;
\lambda_0
\left[
\sum_{\ell=1}^{s}
\operatorname{tr}
\left(
U_\ell^\top U V_\ell
\right)
+
\left\|
U_0^\top U V_0
\right\|_\ast
\right].
\end{align*} This implies that
$H_n(U) \xrightarrow{d} H(U)$ for each fixed $U$, and also for finitely many choices of
$U_1,\ldots,U_k$, for any $k\ge 1$. In order to complete the proof we need to verify stochastic equicontinuity of $\{H_n(U)\}_{n\ge 1}$ on compact sets. That is, for every $\varepsilon,\eta,M>0$, there exists a $\delta(\varepsilon,\eta,M)>0$ such that for large enough $n$,
\begin{align}\label{eqn:10}
\mathbf{P}\!\left(
\sup_{\substack{\|\bm{U}^\prime-\bm{U}\|_F<\delta\\ \max\{\|\bm{U}^\prime\|_F,\|\bm{U}\|_F \}< M}}
\big| H_n(\bm{U}^\prime)-H_n(\bm{U}) \big| > \eta
\right)
< \varepsilon.    
\end{align}

Now we see that,
\begin{align}\label{eqn:11}
&H_n(\bm{U}^\prime)-H_n(\bm{U})\nonumber\\
&=-2\,\mathrm{tr}\Big[(\bm{U}^\prime-\bm{U})^\top W_n\Big]+\Big[\mathrm{tr}\Big\{(\bm{U}^\prime-\bm{U})^\top C_n (\bm{U}^\prime-\bm{U})\Big\}+2\mathrm{tr}\Big\{(\bm{U}^\prime-\bm{U})^\top C_n \bm{U}\Big\}\Big]\nonumber\\
&\qquad\qquad\qquad+\frac{\lambda_n}{\sqrt{n}}
\left(
\frac{
\|\sigma(A+n^{-1/2}\bm{U}^\prime)\|_1 - \|\sigma(A+n^{-1/2}\bm{U})\|_1
}{n^{-1/2}}
\right)
\end{align}

Now for any $X,Y\in\mathbf{R}^{p\times T}$, applying Lemma \ref{lem:weylineq} and Cauchy-Schwarz inequality, 
\(\big| \|X\|_{*} - \|Y\|_{*} \big|
\;\le\;
\sum_{j=1}^m |\sigma_j(X)-\sigma_j(Y)|
\;\le\;
\sqrt{m}\,\|X-Y\|_F,\)
where $m=\min\{p,T\}$. Now set $X = A + n^{-1/2}\bm{U}^\prime$ and $Y = A + n^{-1/2}\bm{U}$. Then
\begin{align}\label{eqn:12}
&\Bigg|\Big\|
\bm{\sigma}\!\left(A + n^{-1/2}\bm{U}^\prime\right)
\Big\|_{1}
-
\Big\|
\bm{\sigma}\!\left(A + n^{-1/2}\bm{U}\right)
\Big\|_{1}
\Bigg|
\;\le\;
n^{-1/2}\sqrt{m}\,
\|\bm{U}^\prime - \bm{U}\|_{F}.
\end{align}

Now denote $\gamma_1$ as the largest eigen value of the matrix $C$. Then due to assumption (C.3) and basic operator norm bound, we have;
\begin{align}\label{eqn:13}
&\Bigg|\mathrm{tr}\Big\{(\bm{U}^\prime-\bm{U})^\top C_n (\bm{U}^\prime-\bm{U})\Big\}\Bigg|\le 2\gamma_1 \|\bm{U}^\prime - \bm{U}\|_{F}^2,\\
&\; \Bigg|\mathrm{tr}\Big\{(\bm{U}^\prime-\bm{U})^\top C_n \bm{U}\Big\}\Bigg|\le 2\gamma_1 \|\bm{U}^\prime - \bm{U}\|_{F} \| \bm{U}\|_{F}   
\end{align}
Lastly, $\bigl| \mathrm{tr}\big[(\bm{U}^\prime - \bm{U})^\top W_n\big] \bigr|
= \bigl| \langle \bm{U}^\prime - \bm{U},\, W_n \rangle_F \bigr|
\le \|\bm{U}^\prime - \bm{U} \|_F \, \| W_n \|_F$. Now due to Lemma \ref{lem:gauss}, for every $\varepsilon>0$, there exists $0<B^\prime:=B^\prime(\varepsilon)<\infty$ such that, 
\begin{align}\label{eqn:stcontwrtuc4}
 \mathbf{P}\big(\|\bm{W}_n\|_F>B^\prime(\varepsilon)\big)<\varepsilon.   
\end{align}
Hence combining (\ref{eqn:12}), (\ref{eqn:13}) we write,
\begin{align}\label{eqn:15}
&\sup_{\substack{\|\bm{U}^\prime-\bm{U}\|_F<\delta\\ \max\{\|\bm{U}^\prime\|_F,\|\bm{U}\|_F \}< M}}
\big| H_n(\bm{U}^\prime)-H_n(\bm{U}) \big|\le 2\delta  \| W_n \|_F+2\gamma_1\delta^2+2\gamma_1\delta M+2\lambda_0\delta m^{1/2}
\end{align}
Now considering $\delta=\frac{1}{2}\min\Bigg\{\sqrt{\frac{\eta}{8\gamma_1}},\frac{\eta}{8[M\gamma_1+\lambda_0\sqrt{m}]},\frac{\eta}{4B^\prime(\varepsilon)}\Bigg\}$, and from (\ref{eqn:stcontwrtuc4}) we can conclude that for large enough $n$,
(\ref{eqn:10}) is true. Since every matrix valued map can be equivalently expressed in terms of vectorization operator, we can apply Lemma \ref{lem:argmin}  for $vec(\bm{U}^{p\times T})\in \mathbf{R}^{pT}$ and the proof is complete. \hfill $\blacksquare$

\begin{remark}[Measurability and Continuity of the Limiting Minimizer $U^*$]
\label{rem:measurability_Ustar}
Recall that the limiting objective function is given by
\[
H(W, U) := \operatorname{tr}(U^\top C U) - 2\operatorname{tr}(U^\top W) + \lambda_0\,\rho(A, U),
\]
where $C$ is positive definite, $\lambda_0 \ge 0$, and $\rho(A, U)$ denotes the convex directional derivative of the nuclear norm penalty at $A$. 

\medskip
\noindent
\textbf{1. Measurability via Normal Integrands:} 
Equip the parameter spaces $\mathbf{R}^{p \times T}$ and $\mathbf{R}^{p \times T}$ with their respective Borel $\sigma$-algebras $\mathcal{B}(\mathbf{R}^{p \times T})$. Consider the bivariate mapping $H : \mathbf{R}^{p \times T} \times \mathbf{R}^{p \times T} \longrightarrow \mathbf{R}$:
\begin{enumerate}[label=(\roman*)]
    \item For every fixed matrix $U \in \mathbf{R}^{p \times T}$, the evaluation map $W \longmapsto H(W, U)$ is affine in $W$, hence continuous and Borel measurable.
    \item For every fixed driving matrix $W \in \mathbf{R}^{p \times T}$, the map $U \longmapsto H(W, U)$ is continuous on $\mathbf{R}^{p \times T}$, being the sum of a strictly convex quadratic form, a linear term, and the continuous convex penalty $\lambda_0\,\rho(A, U)$.
\end{enumerate}
Therefore, $H$ is a Carath\'eodory integrand. By Example~14.29 of \citet{rockafellar2009variational}, $H$ is a proper normal integrand on $\mathbf{R}^{p \times T} \times \mathbf{R}^{p \times T}$. Furthermore, since $C$ is positive definite with minimal eigenvalue $\lambda_{\min}(C) > 0$, the mapping $U \longmapsto H(W, U)$ is $2\lambda_{\min}(C)$-strongly convex and coercive for every $W$. Hence, the infimum is attained at a unique point for every $W \in \mathbf{R}^{p \times T}$. Defining the argmin correspondence
\[
P(W) := \operatorname*{arg\,min}_{U \in \mathbf{R}^{p \times T}} H(W, U),
\]
Theorem~14.37 of \citet{rockafellar2009variational} (or equivalently Theorem~18.19 of \citet{aliprantis2006infinite}) asserts that $P : \mathbf{R}^{p \times T} \rightrightarrows \mathbf{R}^{p \times T}$ is a measurable correspondence. Since $P(W)$ is a singleton for each $W$, $P$ is identified with a single-valued Borel measurable function
\[
\Psi : \mathbf{R}^{p \times T} \longrightarrow \mathbf{R}^{p \times T}, \qquad W \longmapsto \Psi(W) = U^*.
\]
Consequently, the limiting minimizer $U^* = \Psi(W)$ is  $\sigma(W)$-measurable.

\medskip
\noindent
\textbf{2. Global Lipschitz Continuity:} 
In addition to Borel measurability, the map $\Psi$ is globally Lipschitz continuous. Indeed, for any two driving matrices $W_1, W_2 \in \mathbf{R}^{p \times T}$, let $U_1^* = \Psi(W_1)$ and $U_2^* = \Psi(W_2)$. By the uniform strong convexity of $H(W, \cdot)$ with modulus $2\lambda_{\min}(C)$,
\[
H(W_1, U_2^*) - H(W_1, U_1^*) \ge \lambda_{\min}(C)\,\|U_2^* - U_1^*\|_{\mathrm{F}}^2,
\]
and
\[
H(W_2, U_1^*) - H(W_2, U_2^*) \ge \lambda_{\min}(C)\,\|U_1^* - U_2^*\|_{\mathrm{F}}^2.
\]
Summing both inequalities and observing that the quadratic and penalty terms cancel out identically, we obtain
\[
2\operatorname{tr}\!\left((U_1^* - U_2^*)^\top (W_1 - W_2)\right) \ge 2\lambda_{\min}(C)\,\|U_1^* - U_2^*\|_{\mathrm{F}}^2.
\]
Applying the Cauchy--Schwarz inequality $\operatorname{tr}(A^\top B) \le \|A\|_{\mathrm{F}}\|B\|_{\mathrm{F}}$ gives
\[
\| \Psi(W_1) - \Psi(W_2) \|_{\mathrm{F}} \le \frac{1}{\lambda_{\min}(C)}\,\| W_1 - W_2 \|_{\mathrm{F}}, \qquad \forall\, W_1, W_2 \in \mathbf{R}^{p \times T}.
\]
This Lipschitz continuity guarantees that $\Psi$ is continuous everywhere on $\mathbf{R}^{p \times T}$, validating the application of the Continuous Mapping Theorem.
\end{remark}

\subsection{Proof of Proposition \ref{prop:rsc}}\label{sec:rsce}
Define the event
\(
\Omega_0
:=
\left\{
\|\tilde A_n - A\|_F
=
o\!\left(n^{-1/2}\log n\right)
\right\}
\). Note that $\mathbf{P}(\Omega_0)=1$ due to Lemma \ref{lem:ascontildeAn}. Fix $\omega\in\Omega_0$ throughout the argument.
All limits below are therefore deterministic limits along this fixed sample path. By Weyl’s inequality for singular values,
\[
|\sigma_j(\tilde A_n)(\omega) - \sigma_j(A)|
\le
\|\tilde A_n(\omega) - A\|_{op}
\le
\|\tilde A_n(\omega) - A\|_F.
\]
Hence,
\(
\max_{1\le j\le m}
|\sigma_j(\tilde A_n)(\omega) - \sigma_j(A)|
=
o\!\left(n^{-1/2}\log n\right).
\) Since $\dfrac{n^{-1/2}\log n}{a_n}\to 0$, it follows that
\begin{align}\label{eqn:tag1c4}
\max_{1\le j\le m}
|\sigma_j(\tilde A_n)(\omega) - \sigma_j(A)|
=
o(a_n).
\end{align}
Since $\sigma_{r}(A)=\mu_s>0$ and $a_n\to 0$, there exists $N_1(\omega)$ such that
\(
a_n < \frac{\mu_s}{2}
\) for all $n\ge N_1(\omega)$. 
From (\ref{eqn:tag1c4}), there exists $N_2(\omega)$ such that for all $n\ge N_2(\omega)$,
\[\max_{1\le j\le r}
|\sigma_j(\tilde A_n)(\omega) - \sigma_j(A)|
<
\frac{\mu_s}{2}.\] Let $N_{12}(\omega):=\max\{N_1(\omega),N_2(\omega)\}$.
Then for all $n\ge N_{12}(\omega)$ and $1\le j\le r$,
\(\sigma_j(\tilde A_n)(\omega)
\ge
\sigma_j(A) - \frac{\mu_s}{2}
\ge
\frac{\mu_s}{2}
>
a_n.\) Hence,
\(
\sigma_j(\tilde A_n)(\omega)>a_n
\quad
\forall j\le r,
\quad
\forall n\ge N_{12}(\omega).
\) Thus no non-zero singular value of $\tilde{A}_n(\omega)$ is removed by thresholding for sufficiently large $n$. On the other hand, For $j>r$, $\sigma_j(A)=0$. From (\ref{eqn:tag1c4}), there exists $N_3(\omega)$ such that for all $n\ge N_3(\omega)$,
\(\max_{j>r}
|\sigma_j(\tilde A_n)(\omega)|
<
\frac{a_n}{2}.
\) Hence, for all $n\ge N_3(\omega)$ and all $j>r$,
\(
\sigma_j(\tilde A_n)(\omega)
<
a_n.
\) Thus no spurious singular value of $\tilde{A}_n(\omega)$ exceeds the threshold eventually. Let
\(
N(\omega):=\max\{N_{12}(\omega),N_3(\omega)\}.
\)
Then for all $n\ge N(\omega)$,
\[
\sigma_j(\tilde A_n)(\omega)>a_n
\quad \text{for } j\le r,
\; \text{and}\;
\sigma_j(\tilde A_n)(\omega)\le a_n
\quad \text{for } j>r.
\]
Therefore,
\(
\operatorname{rank}\big(\tilde A_n^{(\mathrm{thr})}(\omega)\big)
=
r
\;
\forall n\ge N(\omega).
\)
Hence for every $\omega\in\Omega_0$,
\[
\operatorname{rank}(\tilde A_n^{(\mathrm{thr})}(\omega))
\neq r
\quad
\text{only finitely many times}.
\]
 Since $\mathbf P(\Omega_0)=1$, we conclude
\[
\mathbf P\!\big(
\operatorname{rank}(\tilde A_n^{(\mathrm{thr})})\neq r
\ \text{infinitely often}
\big)=0.
\]
The proof is complete. \hfill $\blacksquare$

\subsection{Proof of Theorem \ref{thm:pb-fixed-centre}}\label{sec:mnjk}
First we define the set,
\[
\begin{aligned}
\mathbf{B}
=&\;\Big\{\,\,\|\tilde{\bm A}_n - \bm A\|_F
= o\!\big(n^{-1/2}\log n\big)
\,\Big\}\cap\;
\Big\{\bigcap_{j=r+1}^m
\{\sigma_j(\widetilde{A}_n^{(thr)})=0\}\Big\}\; \\
&\;\cap\;
\Big\{\,
\mathcal{L}(\bar{\bm W}_{n,G}^\ast \mid \mathcal{E})
\xrightarrow{d^\ast}
\mathcal{MN}_{p\times T}\!\big(
\bm 0_{p\times T},\;
U=\sigma^2\bm C,\;
V=\bm I_T
\big)
\,\Big\}.
\end{aligned}
\]

Note that $\mathbf{P}(\mathbf{B})=1$ due to Lemma \ref{lem:ascontildeAn}, \ref{lem:pbgauss} and definition of $\tilde{A}_n^{(thr)}$. Therefore it's enough to show for every $\omega\in \mathbf{B}$,
\begin{align}\label{eqn:18req}
 \hat F_n^{(\mathrm{thr})}(\omega,\cdot) \ \xrightarrow{\mathrm{d_*}}\ F_\infty(\omega,\cdot).   
\end{align}

 Fix an arbitrary $\omega\in\mathbf B$ and suppress the dependence
on $\omega$ in the notation. Recall that,
\[
\sqrt{n}\,(\tilde{A}_n^{\ast(mod)} - \tilde A_n^{(\mathrm{thr})})
=
\arg\min_{V\in\mathbf{R}^{p\times T}}
\check{H}_n^\ast(V,\cdot),
\]
where
\begin{align}\label{eqn:checkHn*Vagain}
\check{H}_n^\ast(V,\cdot)
&=\Bigg[-2\,\mathrm{tr}\!\left(V^\top \bar{\bm{W}}_{n,G}^\ast(\omega,\cdot)\right)+
\mathrm{tr}\!\left(V^\top C_{n} V\right)\nonumber\\
&\qquad\qquad\qquad+
\frac{\lambda_n}{\sqrt{n}}
\left(
\frac{
\|\sigma(\tilde{A}_n^{(thr)} + n^{-1/2}V)\|_1 - \|\sigma(\tilde{A}_n^{(thr)})\|_1
}{n^{-1/2}}
\right)\Bigg]
\end{align}
For that every $\omega \in \mathbf B$, we will first show that;
\begin{align}\label{eqn:49}
\mathcal{L}\Big(\check{H}_n^\ast(\omega,V,\cdot)\mid \mathcal{E}\Big)\xrightarrow{d} \mathcal{L}\Big(F_\infty(\omega,V)\Big)
\end{align}
and consequently the argmin laws converge. \\

\emph{\bf{Step 1: Convergence of the smooth part}.} Consider the smooth portion of $\check H_n^\ast$,
\[
S_n(V)
:=
-2\operatorname{tr}\!\left(V^\top \bar{\bm W}_{n,G}^\ast\right)
+
\operatorname{tr}\!\left(V^\top C_nV\right).
\]
Fix $\omega\in\mathbf B$. By the definition of $\mathbf B$ and
Lemma~\ref{lem:pbgauss},
\(
\bar{\bm W}_{n,G}^\ast(\omega,\cdot)
\xrightarrow{d_*}
\bm W.
\) Hence, for every fixed $V\in\mathbf R^{p\times T}$,
\[
-2\operatorname{tr}\!\left(
V^\top\bar{\bm W}_{n,G}^\ast(\omega,\cdot)
\right)
\xrightarrow{d_*}
-2\operatorname{tr}(V^\top\bm W).
\]
Moreover, on $\mathbf B$,
\(C_n=\frac{X^\top X}{n}\longrightarrow C
\) in Frobenius norm. Therefore, for every fixed $V$,
\(\operatorname{tr}(V^\top C_nV)
\longrightarrow
\operatorname{tr}(V^\top CV).
\) Consequently,
\[
S_n(V,\omega,\cdot)
\xrightarrow{d_*}
S_\infty(V):=
-2\operatorname{tr}(V^\top\bm W)
+
\operatorname{tr}(V^\top CV).
\]
The same argument applies jointly to any finite collection
$V_1,\ldots,V_k\in\mathbf R^{p\times T}$ using Cramer-Wold's theorem.\\
\emph{\bf{Step 2: Convergence of the positive singular-value blocks}.}

Fix $\omega\in\mathbf B$. For $\ell=1,\ldots,s$, let
\(\tilde U_{\ell,n}\in\mathbf R^{p\times q_\ell},
\;
\tilde V_{\ell,n}\in\mathbf R^{T\times q_\ell}
\) denote orthonormal bases for the left and right singular subspaces of
$\tilde A_n^{(\mathrm{thr})}(\omega)$ corresponding to the $\ell$th
positive singular-value block. Recall that, \(U_\ell\in\mathbf R^{p\times q_\ell},
\;
V_\ell\in\mathbf R^{T\times q_\ell}
\) denote the corresponding singular subspaces of $A$. By Proposition~4.1, for all sufficiently large $n$,
$\tilde A_n^{(\mathrm{thr})}$ has rank $r$. Moreover, by
Lemma~\ref{lem:conthreshold},
\[
\|\tilde A_n^{(\mathrm{thr})}-A\|_{\mathrm{op}}=o(1)
\qquad\text{on }\mathbf B.
\]
Since the positive singular values of $A$ are separated into the
distinct blocks $\mu_1,\ldots,\mu_s$, Lemma
\ref{lem:genwedin} applied to each block yields orthogonal matrices
\(O_{\ell,n}^U,O_{\ell,n}^V\in\mathbf R^{q_\ell\times q_\ell}
\) such that
\[
\|\tilde U_{\ell,n}O_{\ell,n}^U-U_\ell\|_F
=
o(1),
\qquad
\|\tilde V_{\ell,n}O_{\ell,n}^V-V_\ell\|_F
=
o(1).
\]
In particular, the corresponding singular subspaces converge, although
the individual singular vectors within a repeated block need not
converge. For any fixed $V\in\mathbf R^{p\times T}$, the trace
\(\operatorname{tr}\!\left(
\tilde U_{\ell,n}^{\top}V\tilde V_{\ell,n}
\right)
\) is invariant under a simultaneous orthogonal rotation of the bases.
Thus, choosing an orthogonal alignment $O_{\ell,n}$ consistently within
the block, we have
\[
\begin{aligned}
&\left|
\operatorname{tr}\!\left(
\tilde U_{\ell,n}^{\top}V\tilde V_{\ell,n}
\right)
-
\operatorname{tr}\!\left(
U_\ell^\top V V_\ell
\right)
\right|\leq
\left|
\operatorname{tr}\!\left(
(\tilde U_{\ell,n}O_{\ell,n}-U_\ell)^\top
V\tilde V_{\ell,n}O_{\ell,n}
\right)
\right|\\
&\qquad\qquad\qquad\qquad\qquad\qquad\qquad\qquad+
\left|
\operatorname{tr}\!\left(
U_\ell^\top V
(\tilde V_{\ell,n}O_{\ell,n}-V_\ell)
\right)
\right|
\\
&\qquad\leq
\sqrt{q_\ell}\|V\|_{\mathrm{op}}
\left(
\|\tilde U_{\ell,n}O_{\ell,n}-U_\ell\|_F
+
\|\tilde V_{\ell,n}O_{\ell,n}-V_\ell\|_F
\right),
\end{aligned}
\]
which converges to zero. Hence,
\[
\operatorname{tr}\!\left(
\tilde U_{\ell,n}^{\top}V\tilde V_{\ell,n}
\right)
\longrightarrow
\operatorname{tr}\!\left(
U_\ell^\top V V_\ell
\right),
\qquad \ell=1,\ldots,s.
\]\\
\emph{\bf{Step 3: Convergence of the lower \(m-r\) associated singular subspaces}.}
Define
\(U_0\in\mathbf R^{p\times (p-r)},
\;
V_0\in\mathbf R^{T\times (T-r)}
\) to be orthonormal bases of the left and right null singular subspaces
of \(A\). Thus
\[
U_1=(U_1,\ldots,U_s),\;\;
V_1=(V_1,\ldots,V_s),
\]
and
\(P_1=U_1U_1^\top,\;
P_0=U_0U_0^\top=I_p-P_1,
\) with the analogous definitions
\(Q_1=V_1V_1^\top,\;
Q_0=V_0V_0^\top=I_T-Q_1.
\) Likewise, let
\(\widetilde U_{0,n}\in\mathbf R^{p\times(p-r)},
\;
\widetilde V_{0,n}\in\mathbf R^{T\times(T-r)}
\) be orthonormal bases of the left and right singular subspaces
corresponding to the zero singular values of
\(\tilde A_n^{(\mathrm{thr})}\). Define
\[
\widetilde P_{0,n}
=
\widetilde U_{0,n}\widetilde U_{0,n}^{\top},
\;\;
\widetilde Q_{0,n}
=
\widetilde V_{0,n}\widetilde V_{0,n}^{\top}.
\]
We first control the perturbation of these null singular subspaces.
Since
\(P_0=I_p-P_1,
\;
\widetilde P_{0,n}=I_p-\widetilde P_{1,n},
\) we have
\[
\|\widetilde P_{0,n}-P_0\|_F
=
\|\widetilde P_{1,n}-P_1\|_F.
\]
For each positive singular-value block \(\ell=1,\ldots,s\), Lemma
\ref{lem:genwedin} and Remark \ref{rem:genwedin-block} give
\[
\|\sin\Theta(\widetilde U_{\ell,n},U_\ell)\|_F
=
O(\|E_n\|_{\mathrm{op}}).
\]
Since both \(U_\ell\) and \(\widetilde U_{\ell,n}\) have \(q_\ell\)
orthonormal columns, the matrices
\(P_{\ell}:=U_\ell U_\ell^\top,
\;
\widetilde P_{\ell,n}
:=
\widetilde U_{\ell,n}\widetilde U_{\ell,n}^\top
\) are orthogonal projectors of rank \(q_\ell\). Therefore,
\[
\begin{aligned}
\|\widetilde P_{\ell,n}-P_{\ell}\|_F^2
&=
\operatorname{tr}
\left[
(\widetilde P_{\ell,n}-P_{\ell})^\top
(\widetilde P_{\ell,n}-P_{\ell})
\right]\\
&=
\operatorname{tr}(\widetilde P_{\ell,n}^2)
+
\operatorname{tr}(P_{\ell}^2)
-
2\operatorname{tr}
(\widetilde P_{\ell,n}P_{\ell}).
\end{aligned}
\]
Since \(\widetilde P_{\ell,n}\) and \(P_{\ell}\) are orthogonal
projectors,
\(\widetilde P_{\ell,n}^2=\widetilde P_{\ell,n},
\;
P_{\ell}^2=P_{\ell},
\) and hence
\(\operatorname{tr}(\widetilde P_{\ell,n}^2)
=
\operatorname{tr}(\widetilde P_{\ell,n})
=
q_\ell,
\;
\operatorname{tr}(P_{\ell}^2)
=
\operatorname{tr}(P_{\ell})
=
q_\ell.
\) Moreover,
\[
\begin{aligned}
\operatorname{tr}
(\widetilde P_{\ell,n}P_{\ell})
&=
\operatorname{tr}
\left(
\widetilde U_{\ell,n}\widetilde U_{\ell,n}^\top
U_\ell U_\ell^\top
\right)=
\operatorname{tr}
\left(
\widetilde U_{\ell,n}^\top
U_\ell U_\ell^\top
\widetilde U_{\ell,n}
\right)\\
&=
\operatorname{tr}
\left[
\left(
\widetilde U_{\ell,n}^\top U_\ell
\right)
\left(
\widetilde U_{\ell,n}^\top U_\ell
\right)^\top
\right]=
\|\widetilde U_{\ell,n}^\top U_\ell\|_F^2.
\end{aligned}
\]
Let
\(\theta_{\ell,1}^{(n)},\ldots,
\theta_{\ell,q_\ell}^{(n)}
\) denote the principal angles between
\(\operatorname{col}(\widetilde U_{\ell,n})\) and
\(\operatorname{col}(U_\ell)\). By the definition of the principal
angles (cf. \citet{stewart1990svd}),
\[
\sigma_j\!\left(
\widetilde U_{\ell,n}^\top U_\ell
\right)
=
\cos\theta_{\ell,j}^{(n)},
\qquad
j=1,\ldots,q_\ell.
\]
Consequently,
\[
\begin{aligned}
\|\widetilde U_{\ell,n}^\top U_\ell\|_F^2
&=
\sum_{j=1}^{q_\ell}
\sigma_j^2
\left(
\widetilde U_{\ell,n}^\top U_\ell
\right)=
\sum_{j=1}^{q_\ell}
\cos^2\theta_{\ell,j}^{(n)}.
\end{aligned}
\]
Combining the above identities, we obtain
\[
\begin{aligned}
\|\widetilde P_{\ell,n}-P_{\ell}\|_F^2
&=
2q_\ell
-
2\sum_{j=1}^{q_\ell}
\cos^2\theta_{\ell,j}^{(n)}=
2\sum_{j=1}^{q_\ell}
\left\{
1-\cos^2\theta_{\ell,j}^{(n)}
\right\}\\
&=
2\sum_{j=1}^{q_\ell}
\sin^2\theta_{\ell,j}^{(n)}=
2\|\sin\Theta(\widetilde U_{\ell,n},U_\ell)\|_F^2.
\end{aligned}
\]
Therefore,
\[
\begin{aligned}
\|\widetilde U_{\ell,n}\widetilde U_{\ell,n}^{\top}
-
U_\ell U_\ell^\top\|_F
&=
\sqrt{2}\,
\|\sin\Theta(\widetilde U_{\ell,n},U_\ell)\|_F=
O(\|E_n\|_{\mathrm{op}}).
\end{aligned}
\]
Since the positive singular-value subspaces are mutually orthogonal,
\[
P_1
=
\sum_{\ell=1}^{s}U_\ell U_\ell^\top,
\;
\widetilde P_{1,n}
=
\sum_{\ell=1}^{s}
\widetilde U_{\ell,n}\widetilde U_{\ell,n}^\top,
\]
and hence
\[
\begin{aligned}
\|\widetilde P_{1,n}-P_1\|_F
&\leq
\sum_{\ell=1}^{s}
\|\widetilde U_{\ell,n}\widetilde U_{\ell,n}^{\top}
-
U_\ell U_\ell^{\top}\|_F=
O(\|E_n\|_{\mathrm{op}}).
\end{aligned}
\]
Therefore,
\(\|\widetilde P_{0,n}-P_0\|_F
=
O(\|E_n\|_{\mathrm{op}}).
\) Exactly the same argument applied to the right singular subspaces gives
\(\|\widetilde Q_{0,n}-Q_0\|_F
=
O(\|E_n\|_{\mathrm{op}}).
\) We now obtain orthogonal alignments of the null singular subspaces. Let $M_{U,n}
=
U_0^\top\widetilde U_{0,n}
\in\mathbf{R}^{p-r\times p-r}$ and 
\[
M_{U,n}
=
L_{U,n}\Sigma_{U,n}K_{U,n}^\top
\]
be a singular value decomposition of \(M_{U,n}\), where
\(L_{U,n},K_{U,n}\in\mathbf{R}^{k_U\times k_U}
\;\text{are orthogonal matrices},
\) with $k_U:=p-r$ and
\(\Sigma_{U,n}
=
\operatorname{diag}
\bigl(
\sigma_1(M_{U,n}),\ldots,\sigma_{k_U}(M_{U,n})
\bigr)
\) contains the singular values of \(M_{U,n}\). Define
\[
O_{U,n}
=
L_{U,n}K_{U,n}^\top
\in\mathbf{R}^{k_U\times k_U}.
\]
Then \(O_{U,n}\) is orthogonal, since
\[
O_{U,n}^\top O_{U,n}
=
K_{U,n}L_{U,n}^\top L_{U,n}K_{U,n}^\top
=
I_{k_U}.
\] Since both \(U_0\) and
\(\widetilde U_{0,n}\) have orthonormal columns,
\[
\begin{aligned}
\|\widetilde U_{0,n}-U_0O_{U,n}\|_F^2
&=
\operatorname{tr}\left[
(\widetilde U_{0,n}-U_0O_{U,n})^\top
(\widetilde U_{0,n}-U_0O_{U,n})
\right]\\
&=
2k_U
-
2\operatorname{tr}
\left(
O_{U,n}^\top U_0^\top\widetilde U_{0,n}
\right)\\
&=
2k_U-2\operatorname{tr}(\Sigma_{U,n})=
2\operatorname{tr}(I_{k_U}-\Sigma_{U,n}).
\end{aligned}
\]
On the other hand,
\[
\begin{aligned}
\|P_0-\widetilde P_{0,n}\|_F^2
&=
\operatorname{tr}(P_0^2)
+
\operatorname{tr}(\widetilde P_{0,n}^2)
-
2\operatorname{tr}(P_0\widetilde P_{0,n})\\
&=
2k_U
-
2\operatorname{tr}
\left(
U_0U_0^\top
\widetilde U_{0,n}\widetilde U_{0,n}^\top
\right)\\
&=
2k_U
-
2\operatorname{tr}
\left(
M_{U,n}M_{U,n}^\top
\right)=
2\sum_{j=1}^{k_U}
\left\{1-\sigma_j(M_{U,n})^2\right\}.
\end{aligned}
\]
Since
\(\|M_{U,n}\|_{\mathrm{op}}
=
\|U_0^\top\widetilde U_{0,n}\|_{\mathrm{op}}
\leq 1,
\) we have \(0\leq\sigma_j(M_{U,n})\leq1\), and therefore
\[
1-\sigma_j(M_{U,n})
=
\frac{1-\sigma_j(M_{U,n})^2}
{1+\sigma_j(M_{U,n})}
\leq
1-\sigma_j(M_{U,n})^2.
\]
It follows that
\[
\operatorname{tr}(I_{k_U}-\Sigma_{U,n})
\leq
\frac12
\|P_0-\widetilde P_{0,n}\|_F^2.
\]
Consequently,
\[
\|\widetilde U_{0,n}-U_0O_{U,n}\|_F
\leq
\|P_0-\widetilde P_{0,n}\|_F
=
O(\|E_n\|_{\mathrm{op}}).
\]
Similarly, there exists an orthogonal matrix
\(O_{V,n}\in\mathbf R^{k_V\times k_V}\) with $k_V:=T-r$, such that
\[
\|\widetilde V_{0,n}-V_0O_{V,n}\|_F
=
O(\|E_n\|_{\mathrm{op}}).
\]
Write
\(\widetilde U_{0,n}
=
U_0O_{U,n}+Z_n,
\;
\widetilde V_{0,n}
=
V_0O_{V,n}+J_n,
\) where
\(\|Z_n\|_F,\;\|J_n\|_F
=
O(\|E_n\|_{\mathrm{op}}).
\) For any fixed \(V\in\mathbf R^{p\times T}\),
\[
\begin{aligned}
\widetilde U_{0,n}^\top V\widetilde V_{0,n}
&=
O_{U,n}^\top U_0^\top V V_0O_{V,n}
+
O_{U,n}^\top U_0^\top VJ_n+
Z_n^\top VV_0O_{V,n}
+
Z_n^\top VJ_n.
\end{aligned}
\]
Define
\(\Delta_n
:=
O_{U,n}^\top U_0^\top VJ_n
+
Z_n^\top VV_0O_{V,n}
+
Z_n^\top VJ_n.
\) Using
\(\|ABC\|_F
\leq
\|A\|_{\mathrm{op}}\|B\|_F\|C\|_{\mathrm{op}},
\) together with
\(\|O_{U,n}\|_{\mathrm{op}}
=
\|O_{V,n}\|_{\mathrm{op}}
=
\|U_0\|_{\mathrm{op}}
=
\|V_0\|_{\mathrm{op}}
=
1,
\) we obtain
\[
\begin{aligned}
\|\Delta_n\|_F
&\leq
\|V\|_F\|J_n\|_F
+
\|V\|_F\|Z_n\|_F
+
\|V\|_F\|Z_n\|_F\|J_n\|_F\\
&=
O\!\left(
\|V\|_F\|E_n\|_{\mathrm{op}}
+
\|V\|_F\|E_n\|_{\mathrm{op}}^2
\right).
\end{aligned}
\]
Since the nuclear norm is invariant under left and right orthogonal
transformations, the reverse triangle inequality gives
\[
\begin{aligned}
\left|
\|\widetilde U_{0,n}^\top V\widetilde V_{0,n}\|_*
-
\|U_0^\top VV_0\|_*
\right|&=
\left|
\|
O_{U,n}^\top U_0^\top VV_0O_{V,n}
+\Delta_n
\|_*
-
\|
O_{U,n}^\top U_0^\top VV_0O_{V,n}
\|_*
\right|\\
&\leq
\|\Delta_n\|_*\leq
\sqrt{m}\|\Delta_n\|_F\\
&\quad=
O\!\left(
\|V\|_F\|E_n\|_{\mathrm{op}}
+
\|V\|_F\|E_n\|_{\mathrm{op}}^2
\right).
\end{aligned}
\]
Since \(\|E_n\|_{\mathrm{op}}=o(1)\) almost surely by Lemma
\ref{lem:conthreshold}, for every fixed \(V\),
\begin{equation}
\label{eq:nuclearlowerlimit}
\|\widetilde U_{0,n}^\top V\widetilde V_{0,n}\|_*
=
\|U_0^\top VV_0\|_*+o(1)
\qquad\text{on }\mathbf B.
\end{equation}
\emph{\bf{Step 4: Matching the original limit}.} Recall the penalty term in (\ref{eqn:checkHn*Vagain}). By Proposition 4.1, for every fixed $\omega\in\mathbf B$, the thresholded estimator $\tilde A_n^{(\mathrm{thr})}(\omega)$ has rank $r$ for all sufficiently large $n$. Hence, applying Lemma~\ref{lem:direcdernuclear} with $\gamma=n^{-1/2}\downarrow0$, we obtain
\begin{align}\label{eqn:61}
\lim_{\gamma\downarrow0}
\frac{
\|\sigma(\tilde A_n^{(\mathrm{thr})}+\gamma V)\|_1
-
\|\sigma(\tilde A_n^{(\mathrm{thr})})\|_1
}{\gamma}
&=
\sum_{\ell=1}^{s}
\operatorname{tr}\!\left(
\tilde U_{\ell,n}^{\top}V\tilde V_{\ell,n}
\right)
+
\left\|
\tilde U_{0,n}^{\top}V\tilde V_{0,n}
\right\|_* .
\end{align}
By Step 2, for every fixed $V\in\mathbf R^{p\times T}$,
\[
\operatorname{tr}\!\left(
\tilde U_{\ell,n}^{\top}V\tilde V_{\ell,n}
\right)
=
\operatorname{tr}\!\left(
U_\ell^\top V V_\ell
\right)
+o(1),
\quad
\ell=1,\ldots,s,
\]
while Step 3 gives
\[
\left\|
\tilde U_{0,n}^{\top}V\tilde V_{0,n}
\right\|_*
=
\left\|
U_0^\top V V_0
\right\|_*+o(1).
\]
Consequently,
\begin{align}\label{eqn:62}
&\Bigg|
\sum_{\ell=1}^{s}
\operatorname{tr}\!\left(
\tilde U_{\ell,n}^{\top}V\tilde V_{\ell,n}
\right)
+
\left\|
\tilde U_{0,n}^{\top}V\tilde V_{0,n}
\right\|_*
-
\sum_{\ell=1}^{s}
\operatorname{tr}\!\left(
U_\ell^\top V V_\ell
\right)
-
\left\|
U_0^\top V V_0
\right\|_*
\Bigg|
\nonumber\\
&=
O\!\left(
\|V\|_F\|E_n\|_{\mathrm{op}}
+
\|V\|_F\|E_n\|_{\mathrm{op}}^2
\right)
=o(1),
\end{align}
on the set $\mathbf B$, where
\(E_n=\tilde A_n^{(\mathrm{thr})}-A.
\) Thus the directional derivative of the penalty term for the thresholded estimator converges to the same directional derivative that appears in the limiting criterion $H(V)$. Combining step 1-4, this completes the proof for \eqref{eqn:49}. The argmin convergence follows similarly as the steps of Theorem 3.2 and Lemma \ref{lem:argmin}. Therefore the proof is complete. \hfill$\blacksquare$

\subsection{Proof of Theorem \ref{thm:6.1}}\label{sec:6.1} \noindent\textbf{(a)} We first consider the null hypothesis
\(H_{0,r_0}:\operatorname{rank}(A)=r_0.
\) Under $H_{0,r_0}$, the matrix $A$ has exactly $r_0$ positive singular
values. Hence, writing $U_0$ and $V_0$ for the left and right
singular-vector matrices corresponding to the null spaces of $A$,
respectively, the singular-value limit in Theorem~3.3 gives
\[
\begin{aligned}
&\left(
\sqrt n\,\sigma_{r_0+1}(\widetilde A_n),
\ldots,
\sqrt n\,\sigma_m(\widetilde A_n)
\right)\overset{d}{\longrightarrow}
\left(
\sigma_1(U_0^\top U^*V_0),
\ldots,
\sigma_{m-r_0}(U_0^\top U^*V_0)
\right).
\end{aligned}
\]
Since the map
$(x_1,\ldots,x_{m-r_0})\mapsto\sum_{j=1}^{m-r_0}x_j^2$
is continuous, the continuous mapping theorem yields
\begin{equation}
T_{n,r_0}
\overset{d}{\longrightarrow}
T_{r_0},
\qquad
T_{r_0}
:=
\sum_{j=1}^{m-r_0}
\sigma_j^2(U_0^\top U^*V_0)
=
\|U_0^\top U^*V_0\|_F^2.
\label{eq:rank-stat-limit2}
\end{equation}

Next, under $H_{0,r_0}$, Proposition~4.1 implies that
$\operatorname{rank}(\widetilde A_n^{(\mathrm{thr})})=r_0$
eventually almost surely. Consequently, the rank-restricted centre
$\widetilde A_{n,[r_0]}^{(\mathrm{thr})}$ coincides with
$\widetilde A_n^{(\mathrm{thr})}$ eventually almost surely.
Since the hybrid and original modified PB
constructions use the same thresholded residual matrix, their
pseudo-responses therefore coincide eventually almost surely.
Moreover, under (C.3), the Bootstrap objective has a unique minimizer
eventually almost surely. Thus, the hybrid Bootstrap estimator
coincides with the original modified PB estimator
eventually almost surely.\\

It follows from Corollary~4.1 that, conditionally on the data,
almost surely,
\[
\begin{aligned}
&\left(
\sqrt n\,\sigma_{r_0+1}
(\widetilde A_{n,[r_0]}^*),
\ldots,
\sqrt n\,\sigma_m
(\widetilde A_{n,[r_0]}^*)
\right)\overset{d^*}{\longrightarrow}
\left(
\sigma_1(U_0^\top U^*V_0),
\ldots,
\sigma_{m-r_0}(U_0^\top U^*V_0)
\right).
\end{aligned}
\]
Therefore, by the conditional continuous mapping theorem,
\begin{equation}
T_{n,r_0}^*
\overset{d^*}{\longrightarrow}
T_{r_0}
\qquad\text{almost surely}.
\label{eq:bootstrap-rank-stat-limit}
\end{equation}
Let
$F_{r_0}(t):=\mathbf P(T_{r_0}\leq t)$.
It follows from \eqref{eq:bootstrap-rank-stat-limit} that, at every
continuity point $t$ of $F_{r_0}$,
\begin{equation}
F_n^*(t)
=
\mathbf P_*(T_{n,r_0}^*\leq t)
\longrightarrow
F_{r_0}(t)
\qquad\text{almost surely}.
\label{eq:bootstrap-cdf-convergence}
\end{equation}
Recall the definitions of $q_{1-\alpha}$ and $q_{n,1-\alpha}^*$,
where
\(q_{1-\alpha}
=
\inf\{t:F_{r_0}(t)\geq 1-\alpha\},
\;
q_{n,1-\alpha}^*
=
\inf\{t:F_n^*(t)\geq 1-\alpha\}.
\) Fix $\varepsilon>0$. By the definition of $q_{1-\alpha}$, we have
\[
F_{r_0}(t)<1-\alpha
\qquad\text{for every }t<q_{1-\alpha}.
\]
Choose a continuity point $t_\varepsilon$ of $F_{r_0}$ such that
$q_{1-\alpha}-\varepsilon<t_\varepsilon<q_{1-\alpha}$.
Then $F_{r_0}(t_\varepsilon)<1-\alpha$. By
\eqref{eq:bootstrap-cdf-convergence}, almost surely, for all
sufficiently large $n$,
$F_n^*(t_\varepsilon)<1-\alpha$.
Hence, by the definition of $q_{n,1-\alpha}^*$,
\[
q_{n,1-\alpha}^*>t_\varepsilon
>q_{1-\alpha}-\varepsilon.
\]
Since $\varepsilon>0$ is arbitrary, we obtain
\[
\liminf_{n\to\infty}q_{n,1-\alpha}^*
\geq q_{1-\alpha}
\qquad\text{almost surely}.
\]
Now let $\{t_k\}_{k\geq1}$ be a sequence of continuity points of
$F_{r_0}$ such that
\(t_k<q_{1-\alpha},
\;
t_k\uparrow q_{1-\alpha}.
\) We have
\[
\begin{aligned}
\mathbbm{1}\left\{
T_{n,r_0}>q_{n,1-\alpha}^*
\right\}
\leq{}&
\mathbbm{1}\left\{
T_{n,r_0}>t_k
\right\}+
\mathbbm{1}\left\{
q_{n,1-\alpha}^*\leq t_k
\right\}.
\end{aligned}
\]
Taking expectations under $H_{0,r_0}$, we obtain
\[
\begin{aligned}
\mathbf P_{H_{0,r_0}}
\left(
T_{n,r_0}>q_{n,1-\alpha}^*
\right)
\leq{}&
\mathbf P_{H_{0,r_0}}
\left(T_{n,r_0}>t_k\right)+
\mathbf P_{H_{0,r_0}}
\left(q_{n,1-\alpha}^*\leq t_k\right).
\end{aligned}
\]
Since $t_k<q_{1-\alpha}$ and
$\liminf_{n\to\infty}q_{n,1-\alpha}^*
\geq q_{1-\alpha}$ almost surely, we have
$q_{n,1-\alpha}^*>t_k$ eventually almost surely.
Thus, by dominated convergence,
\[
\mathbf P_{H_{0,r_0}}
\left(q_{n,1-\alpha}^*\leq t_k\right)
\longrightarrow0.
\]
Consequently,
\[
\begin{aligned}
\limsup_{n\to\infty}
\mathbf P_{H_{0,r_0}}
\left(T_{n,r_0}>q_{n,1-\alpha}^*\right)
&\leq
\limsup_{n\to\infty}
\mathbf P_{H_{0,r_0}}
\left(T_{n,r_0}>t_k\right)=
1-F_{r_0}(t_k),
\end{aligned}
\]
since $t_k$ is a continuity point of $F_{r_0}$ and
$T_{n,r_0}\overset{d}{\longrightarrow}T_{r_0}$.
Letting $k\to\infty$ and using the left limit of the distribution
function gives
\[
\limsup_{n\to\infty}
\mathbf P_{H_{0,r_0}}
\left(T_{n,r_0}>q_{n,1-\alpha}^*\right)
\leq
1-F_{r_0}(q_{1-\alpha}-).
\]
By the assumed continuity of $F_{r_0}$ at $q_{1-\alpha}$,
\(F_{r_0}(q_{1-\alpha}-)
=
F_{r_0}(q_{1-\alpha}).
\) Moreover, the definition of $q_{1-\alpha}$, together with
continuity at $q_{1-\alpha}$, implies
$F_{r_0}(q_{1-\alpha})=1-\alpha$.
Hence
\begin{equation}
\limsup_{n\to\infty}
\mathbf P_{H_{0,r_0}}
\left(T_{n,r_0}>q_{n,1-\alpha}^*\right)
\leq\alpha.
\label{eqn:po}
\end{equation}
It remains to establish the corresponding lower bound. By the
assumed local right-crossing condition on $F_{r_0}$, for every
sufficiently small $\varepsilon>0$, we can choose a continuity
point $s_\varepsilon>q_{1-\alpha}$, sufficiently close to
$q_{1-\alpha}$, such that
\(F_{r_0}(s_\varepsilon)>1-\alpha.\) By \eqref{eq:bootstrap-cdf-convergence},
\[
F_n^*(s_\varepsilon)
\longrightarrow
F_{r_0}(s_\varepsilon)>1-\alpha
\qquad\text{almost surely}.
\]
Consequently,
$q_{n,1-\alpha}^*\leq s_\varepsilon$
eventually almost surely. Thus, by dominated convergence,
\[
\begin{aligned}
\liminf_{n\to\infty}
\mathbf P_{H_{0,r_0}}
\left(T_{n,r_0}>q_{n,1-\alpha}^*\right)
&\geq
\liminf_{n\to\infty}
\mathbf P_{H_{0,r_0}}
\left(T_{n,r_0}>s_\varepsilon\right)=
1-F_{r_0}(s_\varepsilon).
\end{aligned}
\]
Letting $s_\varepsilon\downarrow q_{1-\alpha}$ and using
continuity of $F_{r_0}$ at $q_{1-\alpha}$, we obtain
\begin{equation}
\liminf_{n\to\infty}
\mathbf P_{H_{0,r_0}}
\left(T_{n,r_0}>q_{n,1-\alpha}^*\right)
\geq
1-F_{r_0}(q_{1-\alpha})
=
\alpha.
\label{eqn:jn}
\end{equation}

Combining \eqref{eqn:po} and \eqref{eqn:jn}, we conclude that
\[
\lim_{n\to\infty}
\mathbf P_{H_{0,r_0}}
\left(T_{n,r_0}>q_{n,1-\alpha}^*\right)
=
\alpha.
\]
Finally, since
\(\psi_{n,\alpha,r_0}
=
\mathbbm{1}\left\{
T_{n,r_0}>q_{n,1-\alpha}^*
\right\},
\) we obtain
\[
\lim_{n\to\infty}
\mathbf E_{H_{0,r_0}}
\left(\psi_{n,\alpha,r_0}\right)
=
\alpha.
\]

We now prove consistency under the alternative
$H_{1,r_0}:\operatorname{rank}(A)>r_0$.
Let $r:=\operatorname{rank}(A)>r_0$.
Since the assumptions of Theorem~3.3 hold, we have
$\lambda_n=o(n)$, and Theorem~3.1 consequently yields
\(\widetilde A_n\xrightarrow{P}A.
\) By Weyl's inequality,
\[
\max_{1\leq j\leq m}
\left|
\sigma_j(\widetilde A_n)-\sigma_j(A)
\right|
\leq
\|\widetilde A_n-A\|_{\mathrm{op}}
\xrightarrow{P}0.
\]
It follows that
\(\sum_{j=r_0+1}^{m}
\sigma_j^2(\widetilde A_n)
\xrightarrow{P}
\sum_{j=r_0+1}^{m}
\sigma_j^2(A).
\) Since $\operatorname{rank}(A)=r>r_0$, the limiting
quantity is strictly positive. Writing
\(\Delta_A^2
:=
\sum_{j=r_0+1}^{m}\sigma_j^2(A)>0,
\) we obtain
\begin{equation}
\frac{T_{n,r_0}}{n}
\xrightarrow{P}\Delta_A^2>0.
\label{eq:alternative-statistic}
\end{equation}
In particular, $T_{n,r_0}\xrightarrow{P}\infty.$ It remains to establish that the Bootstrap critical value
$q_{n,1-\alpha}^*$ is bounded in probability under
$H_{1,r_0}$. To this end, recall the rank-$r_0$ bootstrap
center \(B_n:=\widetilde A_{n,[r_0]}^{(\mathrm{thr})},\) which satisfies
\(\operatorname{rank}(B_n)\leq r_0
\) by construction. The corresponding Bootstrap pseudo-response
is
\[
Z_{n,[r_0]}^*
=
XB_n+\bar D_{G^*}\widetilde E_n^{(\mathrm{thr})},
\qquad
\widetilde E_n^{(\mathrm{thr})}
=
Y-X\widetilde A_n^{(\mathrm{thr})},
\]
and its associated PB estimator is
$\widetilde A_{n,[r_0]}^*$. Define
\(U_n:=\sqrt n\left(
\widetilde A_{n,[r_0]}^*-B_n
\right).
\) Since $\widetilde A_{n,[r_0]}^*$ minimizes the Bootstrap
objective, comparison with $B_n$ gives
\[
\begin{aligned}
0\geq {}&
-2\operatorname{tr}
\left(U_n^\top\bar W_{n,G^*}\right)
+\operatorname{tr}(U_n^\top C_nU_n)+
\lambda_n^*
\left\{
\left\|B_n+n^{-1/2}U_n\right\|_*
-\|B_n\|_*
\right\},
\end{aligned}
\]
where
\(\bar W_{n,G^*}
=
n^{-1/2}X^\top\bar D_{G^*}
\widetilde E_n^{(\mathrm{thr})},
\;
C_n=n^{-1}X^\top X.
\) Using the Lipschitz property of the nuclear norm,
\[
\left|
\left\|B_n+n^{-1/2}U_n\right\|_*
-\|B_n\|_*
\right|
\leq
n^{-1/2}\|U_n\|_*
\leq
n^{-1/2}\sqrt m\,\|U_n\|_F,
\]
we obtain
\(\lambda_{\min}(C_n)\|U_n\|_F^2
\leq
2\|U_n\|_F\|\bar W_{n,G^*}\|_F
+
\frac{\sqrt m\,\lambda_n^*}{\sqrt n}
\|U_n\|_F.
\) Consequently,
\begin{equation}
\|U_n\|_F
\leq
\frac{
2\|\bar W_{n,G^*}\|_F
+\sqrt m\,\lambda_n^*/\sqrt n
}{
\lambda_{\min}(C_n)
},
\label{eq:bootstrap-estimator-tightness}
\end{equation}
with the inequality being trivial when $U_n=0$. By Lemma~\ref{lem:pbgauss}, the conditional distribution of
$\bar W_{n,G^*}$ converges almost surely to a finite
Gaussian distribution. In particular,
\[
\|\bar W_{n,G^*}\|_F=O_{P_*}(1)
\qquad\text{almost surely}.
\]
Moreover, $C_n\to C\succ0$ and the penalty sequence satisfies
$\lambda_n^*/\sqrt n=O(1)$. It follows from
\eqref{eq:bootstrap-estimator-tightness} that
\begin{equation}
\|U_n\|_F=O_{P_*}(1)
\qquad\text{almost surely}.
\label{eq:bootstrap-estimator-tightness-result}
\end{equation}
Now, since $\operatorname{rank}(B_n)\leq r_0$, we have
$\sigma_j(B_n)=0$ for every $j>r_0$. Applying Weyl's
inequality once again gives, for $j=r_0+1,\ldots,m$,
\[
\sqrt n\,\sigma_j(\widetilde A_{n,[r_0]}^*)
\leq
\sqrt n\,
\|\widetilde A_{n,[r_0]}^*-B_n\|_{\mathrm{op}}
\leq
\|U_n\|_F.
\]
Therefore,
\[
\begin{aligned}
T_{n,r_0}^*
&=
n\sum_{j=r_0+1}^{m}
\sigma_j^2(\widetilde A_{n,[r_0]}^*)\leq
(m-r_0)\|U_n\|_F^2
=
O_{P_*}(1)
\qquad\text{almost surely}.
\end{aligned}
\]
Thus, the conditional distributions of the Bootstrap
statistics are tight under the alternative. In particular,
for the fixed $\alpha\in(0,1)$, their
$(1-\alpha)$-quantiles satisfy $q_{n,1-\alpha}^*=O_P(1).$ Finally, we obtain
\[
\begin{aligned}
\mathbf P_{H_{1,r_0}}
\left(
T_{n,r_0}>q_{n,1-\alpha}^*
\right)
&\geq
\mathbf P_{H_{1,r_0}}
\left(
T_{n,r_0}>M,\;
q_{n,1-\alpha}^*\leq M
\right)\\
&\geq
1-
\mathbf P_{H_{1,r_0}}(T_{n,r_0}\leq M)
-
\mathbf P_{H_{1,r_0}}(q_{n,1-\alpha}^*>M)
\end{aligned}
\]
for any fixed $M>0$. The two
probabilities on the right-hand side converge to zero
as $n\to\infty$ (for the second one, choose $M$ sufficiently
large). Hence,
\[
\lim_{n\to\infty}
\mathbf P_{H_{1,r_0}}
\left(
T_{n,r_0}>q_{n,1-\alpha}^*
\right)=1.
\]
Equivalently,
\(\lim_{n\to\infty}
\mathbf E_{H_{1,r_0}}
\left(\psi_{n,\alpha,r_0}\right)=1.
\) This establishes part (b), and completes the proof.
\hfill $\blacksquare$

\subsection{Proof of Corollary \ref{cor:sequential-rank}}\label{sec:cor6.1}
Fix $A$ with $\operatorname{rank}(A)=r^*$, where
$r^*\in\{0,\ldots,g\}$. For any $r<r^*$, we have
\(\operatorname{rank}(A)>r.
\) Therefore, $H_{1,r}$ holds, and part (b) of
Theorem~6.1 gives
\(\mathbf P(\psi_{n,\alpha,r}=1)\longrightarrow 1.
\) Since there are only finitely many values
$r=0,\ldots,r^*-1$, it follows that
\[
\begin{aligned}
\mathbf P(\widehat r_n<r^*)
&\leq
\mathbf P\left(
\bigcup_{r=0}^{r^*-1}
\{\psi_{n,\alpha,r}=0\}
\right)\leq
\sum_{r=0}^{r^*-1}
\mathbf P(\psi_{n,\alpha,r}=0)
\longrightarrow 0.
\end{aligned}
\]
For $r^*=0$, the union above is understood to be empty. Next, suppose that $r^*<g$. At $r=r^*$, the null hypothesis
\[
H_{0,r^*}:\operatorname{rank}(A)=r^*
\]
holds. Hence, by part (a) of Theorem~6.1,
\(\limsup_{n\to\infty}
\mathbf P(\psi_{n,\alpha,r^*}=1)
\leq\alpha.
\) If $\widehat r_n>r^*$, then the procedure must reject the null
hypothesis at $r=r^*$. Therefore,
\[
\{\widehat r_n>r^*\}
\subseteq
\{\psi_{n,\alpha,r^*}=1\},
\]
and consequently
\[
\limsup_{n\to\infty}
\mathbf P(\widehat r_n>r^*)
\leq
\limsup_{n\to\infty}
\mathbf P(\psi_{n,\alpha,r^*}=1)
\leq\alpha.
\]
If $r^*=g$, then $\widehat r_n\leq g=r^*$ by construction, so
\(\mathbf P(\widehat r_n>r^*)=0.
\) Thus, in either case,
\[
\limsup_{n\to\infty}
\mathbf P(\widehat r_n>r^*)\leq\alpha.
\]
Finally, since
\(\{\widehat r_n\neq r^*\}
=
\{\widehat r_n<r^*\}
\cup
\{\widehat r_n>r^*\},
\) we obtain
\[
\begin{aligned}
\limsup_{n\to\infty}
\mathbf P(\widehat r_n\neq r^*)
&\leq
\limsup_{n\to\infty}
\mathbf P(\widehat r_n<r^*)+
\limsup_{n\to\infty}
\mathbf P(\widehat r_n>r^*)\leq\alpha.
\end{aligned}
\]
Equivalently,
\(\liminf_{n\to\infty}
\mathbf P(\widehat r_n=r^*)\geq1-\alpha.
\) This completes the proof.
\hfill$\blacksquare$

\subsection{Proof of Theorem \ref{thm:joint-signal-noise-limit}}\label{sec:jsnl} The proof proceeds in four steps.

\medskip
\noindent
\textbf{Step 1: Linearization of the residual Gram matrix.}
Recall that $\widetilde{E} = Y - X\widetilde{A}_n^{(\mathrm{thr})} = E - X(\widetilde{A}_n^{(\mathrm{thr})} - A)$. The sample Gram matrix of the residuals can be decomposed as
\begin{align*}
\frac{1}{n}\widetilde{E}^\top \widetilde{E} 
&= 
\frac{1}{n}E^\top E 
- \frac{1}{n}E^\top X\big(\widetilde{A}_n^{(\mathrm{thr})} - A\big) 
- \frac{1}{n}\big(\widetilde{A}_n^{(\mathrm{thr})} - A\big)^\top X^\top E\\ 
&\qquad\qquad\qquad+ \big(\widetilde{A}_n^{(\mathrm{thr})} - A\big)^\top C_n \big(\widetilde{A}_n^{(\mathrm{thr})} - A\big).
\end{align*}
From Theorem~3.2 and Proposition~4.1, on the event where $\operatorname{rank}(\widetilde{A}_n^{(\mathrm{thr})}) = r$ (which occurs eventually almost surely), we have $\sqrt{n}(\widetilde{A}_n^{(\mathrm{thr})} - A) = O_p(1)$. Moreover, by definition, $W_n = \frac{1}{\sqrt{n}}X^\top E = O_p(1)$. Hence,
\[
\frac{1}{n}E^\top X\big(\widetilde{A}_n^{(\mathrm{thr})} - A\big) 
= \frac{1}{n} W_n^\top \left[\sqrt{n}\big(\widetilde{A}_n^{(\mathrm{thr})} - A\big)\right] = O_p(n^{-1}).
\]
Similarly, the quadratic term satisfies
\[
\big(\widetilde{A}_n^{(\mathrm{thr})} - A\big)^\top C_n \big(\widetilde{A}_n^{(\mathrm{thr})} - A\big) 
= \frac{1}{n}\left[\sqrt{n}\big(\widetilde{A}_n^{(\mathrm{thr})} - A\big)\right]^\top C_n \left[\sqrt{n}\big(\widetilde{A}_n^{(\mathrm{thr})} - A\big)\right] = O_p(n^{-1}).
\]
It follows that
\[
\frac{1}{n}\widetilde{E}^\top \widetilde{E} = \frac{1}{n}E^\top E + O_p(n^{-1}).
\]
Multiplying through by $\sqrt{n}$, we obtain
\begin{equation}
\label{eq:res-gram-linearization}
\sqrt{n}\left(\frac{1}{n}\widetilde{E}^\top \widetilde{E} - \sigma^2 I_T\right) 
= 
\sqrt{n}\left(S_n - \sigma^2 I_T\right) + o_p(1),
\end{equation}
where $S_n = \frac{1}{n}E^\top E = \frac{1}{n}\sum_{i=1}^n \bm{E}_i^\top \bm{E}_i$ with $\bm{E}_i = (\varepsilon_{i,1},\dots,\varepsilon_{i,T}) \in \mathbf{R}^{1 \times T}$.

\medskip
\noindent
\textbf{Step 2: Joint CLT for the driving empirical quantities.}
Recall that we use matrices and their vectorizations interchangeably. To establish the joint asymptotic distribution, we vectorize the two blocks. For each $i = 1, \dots, n$, consider the triangular array of random vectors in $\mathbf{R}^{pT + T^2}$:
\[
\bm{\zeta}_{n,i} 
:= 
\frac{1}{\sqrt{n}}
\begin{pmatrix}
\operatorname{vec}\left(\bm{X}_i^\top \bm{E}_i\right) \\
\operatorname{vec}\left(\bm{E}_i^\top \bm{E}_i - \sigma^2 I_T\right)
\end{pmatrix},
\qquad i = 1, \dots, n,
\]
so that the normalized joint driving terms satisfy
\[
\begin{pmatrix}
\operatorname{vec}(W_n) \\
\operatorname{vec}\!\left(\sqrt{n}(S_n - \sigma^2 I_T)\right)
\end{pmatrix}
=
\sum_{i=1}^n \bm{\zeta}_{n,i}.
\]
Notice that $\operatorname{vec}(\bm{X}_i^\top \bm{E}_i) = \bm{E}_i^\top \otimes \bm{X}_i^\top$. By Assumption~(C.1$^\dagger$), the error vectors $\bm{E}_i$ are independent across $i \ge 1$ with $\mathbf{E}(\bm{E}_i) = \bm{0}_{1 \times T}$ and $\mathbf{E}(\bm{E}_i^\top \bm{E}_i) = \sigma^2 I_T$. Hence, $\mathbf{E}(\bm{\zeta}_{n,i}) = \bm{0}$ for every $i \ge 1$.  We now examine the asymptotic covariance matrix of $\sum_{i=1}^n \bm{\zeta}_{n,i}$. First, for the linear block, by Assumption~(C.3),
\[
\sum_{i=1}^n \operatorname{Var}\left(\frac{1}{\sqrt{n}}\operatorname{vec}\left(\bm{X}_i^\top \bm{E}_i\right)\right)
=
I_T \otimes \left(\frac{1}{n}\sum_{i=1}^n \bm{X}_i^\top \bm{X}_i \sigma^2\right)
\longrightarrow
I_T \otimes \left(\sigma^2 C\right),
\]
which coincides with the covariance of $\operatorname{vec}(W)$ for $W \sim \mathcal{MN}_{p \times T}(\bm{0}_{p \times T}, \sigma^2 C, I_T)$. Second, for the quadratic block, $\bm{E}_i = (\varepsilon_{i,1}, \dots, \varepsilon_{i,T}) \in \mathbf{R}^{1 \times T}$ denote the $i$-th row of the error matrix $E$, for $i = 1, \dots, n$. By Assumption~(C.1$^\dagger$), the entries $\{\varepsilon_{i,j}\}$ are i.i.d.\ with
\[
\mathbf{E}(\varepsilon_{i,j}) = 0, \qquad \mathbf{E}(\varepsilon_{i,j}^2) = \sigma^2, \qquad \mathbf{E}(\varepsilon_{i,j}^4) = \kappa \sigma^4 < \infty.
\] Define the centered $T \times T$ random matrix for the $i$-th observation by
\[
M_i := \bm{E}_i^\top \bm{E}_i - \sigma^2 I_T \in \mathbf{R}^{T \times T}.
\]
The $(j,k)$-th entry of $M_i$ is given by
\[
(M_i)_{j,k} = \varepsilon_{i,j} \varepsilon_{i,k} - \sigma^2 \delta_{jk}, \qquad 1 \le j, k \le T,
\]
where $\delta_{jk} = \mathbf{1}\{j = k\}$ is the Kronecker delta. Since the rows $\{\bm{E}_i\}_{i=1}^n$ are i.i.d., the sequence $\{M_i\}_{i=1}^n$ is an i.i.d.\ sequence of centered random symmetric matrices, with $\mathbf{E}(M_i) = \bm{0}_{T \times T}$ for all $i \ge 1$.

\medskip
\noindent
The normalized quadratic block is given by
\[
\sqrt{n}\left(S_n - \sigma^2 I_T\right) = \frac{1}{\sqrt{n}} \sum_{i=1}^n \left(\bm{E}_i^\top \bm{E}_i - \sigma^2 I_T\right) = \frac{1}{\sqrt{n}} \sum_{i=1}^n M_i.
\]
By independence across $i = 1, \dots, n$, the covariance between any two entries of the normalized sum satisfies
\begin{align*}
\operatorname{Cov}\!\left( \left[\frac{1}{\sqrt{n}} \sum_{i=1}^n M_i\right]_{j,k}, \; \left[\frac{1}{\sqrt{n}} \sum_{r=1}^n M_r\right]_{a,b} \right)
&= \frac{1}{n} \sum_{i=1}^n \sum_{r=1}^n \operatorname{Cov}\big((M_i)_{j,k}, (M_r)_{a,b}\big) \\
&= \frac{1}{n} \sum_{i=1}^n \operatorname{Cov}\big((M_i)_{j,k}, (M_i)_{a,b}\big) \\
&= \operatorname{Cov}\big((M_1)_{j,k}, (M_1)_{a,b}\big).
\end{align*}
Hence, the covariance structure of the sum is invariant to $n$ and is completely determined by a single summand $M_1$. Since $\mathbf{E}[(M_1)_{j,k}] = 0$, the covariance between entries $(j,k)$ and $(a,b)$ of $M_1$ is
\begin{align}
\label{eq:cov-expansion}
\operatorname{Cov}\big((M_1)_{j,k}, (M_1)_{a,b}\big)
&= \mathbf{E}\left[ (M_1)_{j,k} (M_1)_{a,b} \right] \nonumber\\
&= \mathbf{E}\left[ (\varepsilon_{1,j}\varepsilon_{1,k} - \sigma^2 \delta_{jk}) (\varepsilon_{1,a}\varepsilon_{1,b} - \sigma^2 \delta_{ab}) \right] \nonumber\\
&= \mathbf{E}[\varepsilon_{1,j}\varepsilon_{1,k}\varepsilon_{1,a}\varepsilon_{1,b}] - \sigma^2 \delta_{ab} \mathbf{E}[\varepsilon_{1,j}\varepsilon_{1,k}] - \sigma^2 \delta_{jk} \mathbf{E}[\varepsilon_{1,a}\varepsilon_{1,b}] + \sigma^4 \delta_{jk}\delta_{ab}.
\end{align}
Using the fact that $\mathbf{E}[\varepsilon_{1,j}\varepsilon_{1,k}] = \sigma^2 \delta_{jk}$ and $\mathbf{E}[\varepsilon_{1,a}\varepsilon_{1,b}] = \sigma^2 \delta_{ab}$, the second and third terms simplify to $-\sigma^4 \delta_{jk}\delta_{ab}$. Thus, \eqref{eq:cov-expansion} reduces to
\begin{equation}
\label{eq:cov-simplified}
\operatorname{Cov}\big((M_1)_{j,k}, (M_1)_{a,b}\big) = \mathbf{E}[\varepsilon_{1,j}\varepsilon_{1,k}\varepsilon_{1,a}\varepsilon_{1,b}] - \sigma^4 \delta_{jk}\delta_{ab}.
\end{equation}

\noindent
We evaluate the four-point product expectation $\mathbf{E}[\varepsilon_{1,j}\varepsilon_{1,k}\varepsilon_{1,a}\varepsilon_{1,b}]$ by enumerating all possible index configurations:

\begin{enumerate}[label=\textbf{Case \arabic*:}]
    \item \textbf{Same diagonal entry ($j = k = a = b$):}
    Here $\delta_{jk} = \delta_{ab} = 1$, and
    \(    \mathbf{E}[\varepsilon_{1,j}^4] = \kappa \sigma^4.
    \) Substituting into \eqref{eq:cov-simplified}:
    \[
    \operatorname{Var}\big((M_1)_{j,j}\big) = \kappa \sigma^4 - \sigma^4 = \sigma^4(\kappa - 1).
    \]

    \item \textbf{Distinct diagonal entries ($j = k$ and $a = b$, with $j \neq a$):}
    Here $\delta_{jk} = \delta_{ab} = 1$. Since $j \ne a$, by independence across columns:
    \[
    \mathbf{E}[\varepsilon_{1,j}^2 \varepsilon_{1,a}^2] = \mathbf{E}[\varepsilon_{1,j}^2] \mathbf{E}[\varepsilon_{1,a}^2] = \sigma^2 \cdot \sigma^2 = \sigma^4.
    \]
    Substituting into \eqref{eq:cov-simplified}:
    \[
    \operatorname{Cov}\big((M_1)_{j,j}, (M_1)_{a,a}\big) = \sigma^4 - \sigma^4 = 0.
    \]

    \item \textbf{Same off-diagonal entry ($j \neq k$ and $\{j, k\} = \{a, b\}$):}
    Here $\delta_{jk} = \delta_{ab} = 0$. If $j = a$ and $k = b$:
    \[
    \mathbf{E}[\varepsilon_{1,j}^2 \varepsilon_{1,k}^2] = \mathbf{E}[\varepsilon_{1,j}^2] \mathbf{E}[\varepsilon_{1,k}^2] = \sigma^2 \cdot \sigma^2 = \sigma^4.
    \]
    Substituting into \eqref{eq:cov-simplified}:
    \[
    \operatorname{Var}\big((M_1)_{j,k}\big) = \sigma^4 - 0 = \sigma^4.
    \]
    By symmetry of $M_1$, $(M_1)_{k,j} = (M_1)_{j,k}$, which yields identical variance.

    \item \textbf{All other index combinations:}
    If $\{j, k\} \neq \{a, b\}$ and at least one index is not matched by another (i.e., appears an odd number of times in the product $\varepsilon_{1,j}\varepsilon_{1,k}\varepsilon_{1,a}\varepsilon_{1,b}$), independence and the zero-mean property imply
    \(    \mathbf{E}[\varepsilon_{1,j}\varepsilon_{1,k}\varepsilon_{1,a}\varepsilon_{1,b}] = 0.
    \)  Moreover, in this setting $\delta_{jk}\delta_{ab} = 0$, so
    \[
    \operatorname{Cov}\big((M_1)_{j,k}, (M_1)_{a,b}\big) = 0.
    \]
\end{enumerate}

\medskip
\noindent
Combining Cases 1--4, the entry-wise covariance for $1 \le j \le k \le T$ and $1 \le a \le b \le T$ is
\[
\operatorname{Cov}\big((M_1)_{j,k}, (M_1)_{a,b}\big) = 
\begin{cases}
\sigma^4(\kappa - 1), & \text{if } j = k = a = b, \\
\sigma^4, & \text{if } j = a < k = b, \\
0, & \text{otherwise,}
\end{cases}
\]
which matches the covariance matrix of $\operatorname{vec}(\mathcal{S})$. Since the vectors $\{\operatorname{vec}(M_i)\}_{i=1}^n$ are i.i.d.\ with mean zero and finite covariance matrix $\Sigma = \operatorname{Var}(\operatorname{vec}(M_1))$, the classical multivariate Lindeberg--Lévy Central Limit Theorem implies that
\[
\frac{1}{\sqrt{n}} \sum_{i=1}^n \operatorname{vec}(M_i) \xrightarrow{d} \mathcal{N}_{T^2}(\bm{0}, \Sigma).
\]
By construction, the random symmetric matrix $\mathcal{S} \in \mathbf{R}^{T \times T}$ has jointly Gaussian entries with the exact same mean zero and covariance matrix $\Sigma$. Hence, $\operatorname{vec}(\mathcal{S}) \sim \mathcal{N}_{T^2}(\bm{0}, \Sigma)$, which yields
\[
\operatorname{vec}\!\left(\sqrt{n}(S_n - \sigma^2 I_T)\right) \xrightarrow{d} \operatorname{vec}(\mathcal{S}).
\]Recall the definitions of the linear driving term and the normalized quadratic error term:
\[
W_n = \frac{1}{\sqrt{n}} X^\top E \in \mathbf{R}^{p \times T}, \qquad 
\sqrt{n}\left(S_n - \sigma^2 I_T\right) = \frac{1}{\sqrt{n}} \sum_{r=1}^n \left(\bm{E}_r^\top \bm{E}_r - \sigma^2 I_T\right) \in \mathbf{R}^{T \times T}.
\]
For each entry $(k, j)$ of $W_n$ with $1 \le k \le p$ and $1 \le j \le T$, and each entry $(a, b)$ of the quadratic block with $1 \le a, b \le T$, we have
\[
(W_n)_{k, j} = \frac{1}{\sqrt{n}} \sum_{i=1}^n X_{i, k} \varepsilon_{i, j}, \qquad
\left[\sqrt{n}\left(S_n - \sigma^2 I_T\right)\right]_{a, b} = \frac{1}{\sqrt{n}} \sum_{r=1}^n \left(\varepsilon_{r, a} \varepsilon_{r, b} - \sigma^2 \delta_{ab}\right).
\]
By the bilinearity of covariance, the cross-covariance is given by
\begin{align*}
\operatorname{Cov}\!\left((W_n)_{k, j}, \; \left[\sqrt{n}\left(S_n - \sigma^2 I_T\right)\right]_{a, b}\right) 
&= \frac{1}{n} \sum_{i=1}^n \sum_{r=1}^n \operatorname{Cov}\!\left(X_{i, k} \varepsilon_{i, j}, \; \varepsilon_{r, a} \varepsilon_{r, b} - \sigma^2 \delta_{ab}\right).
\end{align*}
Since the rows $\{\bm{E}_i\}_{i=1}^n$ are mutually independent, the terms with $i \neq r$ vanish because $\mathbf{E}(\varepsilon_{i, j}) = 0$ and $\mathbf{E}(\varepsilon_{r, a} \varepsilon_{r, b} - \sigma^2 \delta_{ab}) = 0$. Using the fact that the design entries $X_{i, k}$ are non-random, the double sum reduces to
\begin{equation}
\label{eq:cross-cov-sum}
\operatorname{Cov}\!\left((W_n)_{k, j}, \; \left[\sqrt{n}\left(S_n - \sigma^2 I_T\right)\right]_{a, b}\right) 
= \frac{1}{n} \sum_{i=1}^n X_{i, k} \, \mathbf{E}\big[\varepsilon_{i, j} (\varepsilon_{i, a} \varepsilon_{i, b} - \sigma^2 \delta_{ab})\big].
\end{equation}

\medskip
\noindent
We now evaluate the expectation inside the sum. Expanding the product yields
\[
\mathbf{E}\big[\varepsilon_{i, j} (\varepsilon_{i, a} \varepsilon_{i, b} - \sigma^2 \delta_{ab})\big] 
= \mathbf{E}[\varepsilon_{i, j} \varepsilon_{i, a} \varepsilon_{i, b}] - \sigma^2 \delta_{ab} \mathbf{E}[\varepsilon_{i, j}]= \mathbf{E}[\varepsilon_{i, j} \varepsilon_{i, a} \varepsilon_{i, b}],
\]
since $\mathbf{E}(\varepsilon_{i, j}) = 0$. Under Assumption~(C.1$^\dagger$), the components $\{\varepsilon_{i, 1}, \dots, \varepsilon_{i, T}\}$ within each row are independent with mean zero, variance $\sigma^2$, and standardized skewness $\gamma_3 = \mathbf{E}(\varepsilon_{1, 1}^3)/\sigma^3$. We consider all possible index configurations among $(j, a, b)$:
\begin{enumerate}[label=(\roman*)]
    \item \textbf{All three indices coincide ($j = a = b$):}
    \[
    \mathbf{E}[\varepsilon_{i, j} \varepsilon_{i, a} \varepsilon_{i, b}] = \mathbf{E}(\varepsilon_{i, j}^3) = \sigma^3 \gamma_3.
    \]
    \item \textbf{Two indices coincide and the third differs (e.g., $a = b \neq j$):} By independence across distinct columns,
    \[
    \mathbf{E}[\varepsilon_{i, j} \varepsilon_{i, a}^2] = \mathbf{E}(\varepsilon_{i, j}) \mathbf{E}(\varepsilon_{i, a}^2) = 0 \cdot \sigma^2 = 0.
    \]
    \item \textbf{All three indices differ ($j \neq a \neq b$):} By mutual independence,
    \[
    \mathbf{E}[\varepsilon_{i, j} \varepsilon_{i, a} \varepsilon_{i, b}] = \mathbf{E}(\varepsilon_{i, j}) \mathbf{E}(\varepsilon_{i, a}) \mathbf{E}(\varepsilon_{i, b}) = 0 \cdot 0 \cdot 0 = 0.
    \]
\end{enumerate}
Therefore, the expectation is non-zero only when $j = a = b$, in which case it evaluates to $\mathbf{E}(\varepsilon_{i, j}^3) = \sigma^3 \gamma_3$. Under the symmetry condition in Assumption~(C.1$^\dagger$), the standardized skewness satisfies $\gamma_3 = 0$, which yields
\begin{equation}
\label{eq:cross-expectation-evaluated}
\mathbf{E}\big[\varepsilon_{i, j} (\varepsilon_{i, a} \varepsilon_{i, b} - \sigma^2 \delta_{ab})\big] = 0, \qquad \text{for all } 1 \le j, a, b \le T.
\end{equation}
Substituting \eqref{eq:cross-expectation-evaluated} into \eqref{eq:cross-cov-sum}, we find that for every sample size $n \ge 1$,
\begin{equation}
\label{eq:cross-cov-finite-n}
\operatorname{Cov}\!\left((W_n)_{k, j}, \; \left[\sqrt{n}\left(S_n - \sigma^2 I_T\right)\right]_{a, b}\right) = 0,
\end{equation}
for all $1 \le k \le p$ and $1 \le j, a, b \le T$. Consequently, the off-diagonal covariance blocks between $\operatorname{vec}(W_n)$ and $\operatorname{vec}\!\left(\sqrt{n}(S_n - \sigma^2 I_T)\right)$ vanish identically. To establish the joint asymptotic normality via the multivariate Lindeberg--Feller Central Limit Theorem and the Cr\'amer--Wold device, it suffices to verify the Lindeberg condition for any linear combination. Let $\bm{a} = (\bm{a}_1^\top, \bm{a}_2^\top)^\top \in \mathbf{R}^{pT + T^2}$ be an arbitrary unit vector with $\|\bm{a}\|_2 = 1$, where $\bm{a}_1 \in \mathbf{R}^{pT}$ and $\bm{a}_2 \in \mathbf{R}^{T^2}$. Define the scalar projection
\[
\xi_{n,i} := \bm{a}^\top \bm{\zeta}_{n,i} = \frac{1}{\sqrt{n}}\left( \bm{a}_1^\top \operatorname{vec}(\bm{X}_i^\top \bm{E}_i) + \bm{a}_2^\top \operatorname{vec}(\bm{E}_i^\top \bm{E}_i - \sigma^2 I_T) \right) =: \frac{1}{\sqrt{n}}\big(\xi_{1,n,i} + \xi_{2,n,i}\big).
\]
For any fixed $\epsilon > 0$, the elementary inequality $(u+v)^2 \mathbf{1}_{\{|u+v|>\epsilon\}} \le 4 u^2 \mathbf{1}_{\{|u|>\epsilon/2\}} + 4 v^2 \mathbf{1}_{\{|v|>\epsilon/2\}}$ yields
\[
\sum_{i=1}^n \mathbf{E}\left[ \xi_{n,i}^2 \, \mathbf{1}_{\{|\xi_{n,i}| > \epsilon\}} \right]
\le 
\frac{4}{n}\sum_{i=1}^n \mathbf{E}\left[ \xi_{1,n,i}^2 \, \mathbf{1}_{\{|\xi_{1,n,i}| > \frac{\epsilon\sqrt{n}}{2}\}} \right]
+
\frac{4}{n}\sum_{i=1}^n \mathbf{E}\left[ \xi_{2,n,i}^2 \, \mathbf{1}_{\{|\xi_{2,n,i}| > \frac{\epsilon\sqrt{n}}{2}\}} \right].
\]
For the quadratic block, since the summands $\xi_{2,n,i}$ are i.i.d.\ with finite variance $\mathbf{E}(\xi_{2,n,1}^2) \le \mathbf{E}\|\bm{E}_1^\top \bm{E}_1 - \sigma^2 I_T\|_{\mathrm{F}}^2 < \infty$ under the fourth moment condition $\mathbf{E}(\varepsilon_{1,1}^4) < \infty$, the second term simplifies to
\[
4\,\mathbf{E}\left[ \xi_{2,n,1}^2 \, \mathbf{1}_{\{|\xi_{2,n,1}| > \frac{\epsilon\sqrt{n}}{2}\}} \right] \longrightarrow 0 \quad \text{as } n \to \infty,
\]
by the Dominated Convergence Theorem. For the linear block, noting that $|\xi_{1,n,i}| \le \|\bm{X}_i\|_2 \|\bm{E}_i\|_2$, we have
\[
\frac{4}{n}\sum_{i=1}^n \mathbf{E}\left[ \xi_{1,n,i}^2 \, \mathbf{1}_{\{|\xi_{1,n,i}| > \frac{\epsilon\sqrt{n}}{2}\}} \right]
\le 
\frac{8}{\epsilon n^{3/2}} \sum_{i=1}^n \|\bm{X}_i\|_2^3 \, \mathbf{E}\|\bm{E}_i\|_2^3
=
\frac{8\,\mathbf{E}\|\bm{E}_1\|_2^3}{\epsilon \sqrt{n}} \left( \frac{1}{n}\sum_{i=1}^n \|\bm{X}_i\|_2^3 \right).
\]
Because $\mathbf{E}\|\bm{E}_1\|_2^3 \le (\mathbf{E}\|\bm{E}_1\|_2^4)^{3/4} < \infty$ and $\frac{1}{n}\sum_{i=1}^n \|\bm{X}_i\|_2^3 = O(1)$ by Assumption~(C.2), this bound is $O(n^{-1/2}) \to 0$. Hence, the Lindeberg condition is satisfied. By the multivariate Lindeberg--Feller Central Limit Theorem,
\begin{equation}
\label{eq:joint-driving-clt}
\begin{pmatrix} 
\operatorname{vec}(W_n) \\ 
\operatorname{vec}\!\left(\sqrt{n}(S_n - \sigma^2 I_T)\right) 
\end{pmatrix} 
\xrightarrow{d} 
\begin{pmatrix} 
\operatorname{vec}(W) \\ 
\operatorname{vec}(\mathcal{S}) 
\end{pmatrix}
\sim \mathcal{N}_{pT + T^2}\!\left(
\bm{0}, \;
\begin{pmatrix}
I_T \otimes (\sigma^2 C) & \bm{0} \\
\bm{0} & \operatorname{Var}(\operatorname{vec}(\mathcal{S}))
\end{pmatrix}
\right),
\end{equation}
or equivalently in matrix form,
\[
\begin{pmatrix} 
W_n \\ 
\sqrt{n}(S_n - \sigma^2 I_T) 
\end{pmatrix} 
\xrightarrow{d} 
\begin{pmatrix} 
W \\ 
\mathcal{S} 
\end{pmatrix},
\]
where $W \sim \mathcal{MN}_{p \times T}(\bm{0}_{p \times T}, \sigma^2 C, I_T)$ and $\mathcal{S} \in \mathbf{R}^{T \times T}$ is the random symmetric matrix defined in the notations, with $W$ and $\mathcal{S}$ being statistically independent. 

\medskip
\noindent
\textbf{Step 3: Fluctuation of the noise operator norm.}
Consider the eigenvalue function $\lambda_1 : \operatorname{Sym}(T) \to \mathbf{R}$. The target unperturbed matrix is $\sigma^2 I_T$, whose eigenvalues are all identically equal to $\sigma^2$ with multiplicity $T$. The mapping $\lambda_1(\cdot)$ is Hadamard directionally  differentiable at $\sigma^2 I_T$. In particular, for any perturbation matrix $\Delta \in \operatorname{Sym}(T)$,
\[
\lambda_1(\sigma^2 I_T + t \Delta) = \sigma^2 + t \lambda_1(\Delta) + o(t), \qquad \text{as } t \downarrow 0.
\]
Combining \eqref{eq:res-gram-linearization} with \eqref{eq:joint-driving-clt} and applying the directional Delta method (e.g., \citet[Theorem~2.1]{shapiro1991asymptotic}) yields
\[
\sqrt{n}\left(\lambda_1\!\left(\frac{1}{n}\widetilde{E}^\top \widetilde{E}\right) - \sigma^2\right) \xrightarrow{d} \lambda_1(\mathcal{S}).
\]
Next, let $Y_n := \lambda_1\!\left(\frac{1}{n}\widetilde{E}^\top \widetilde{E}\right)$. Since $\sigma_1(\widetilde{E}) = \sqrt{\lambda_1(\widetilde{E}^\top \widetilde{E})}$, we have $\frac{1}{\sqrt{n}}\sigma_1(\widetilde{E}) = \sqrt{Y_n}$. From the convergence of the largest eigenvalue,
\[
\sqrt{n}\left(Y_n - \sigma^2\right) \xrightarrow{d} \lambda_1(\mathcal{S}),
\]
which implies that $Y_n - \sigma^2 = O_p(n^{-1/2})$. Rationalizing the difference (or applying a first-order Taylor expansion of $g(x) = \sqrt{x}$ at $x = \sigma^2$),
\[
\sqrt{n}\left(\frac{1}{\sqrt{n}}\sigma_1(\widetilde{E}) - \sigma\right) 
= \sqrt{n}\left(\sqrt{Y_n} - \sigma\right)
= \frac{1}{\sqrt{Y_n} + \sigma}\sqrt{n}\left(Y_n - \sigma^2\right).
\]
Since $Y_n \xrightarrow{p} \sigma^2$, the continuous mapping theorem yields $(\sqrt{Y_n} + \sigma)^{-1} \xrightarrow{p} \frac{1}{2\sigma}$. Applying Slutsky's theorem, we conclude that
\begin{align}
\label{eq:noise-spectral-limit}
\sqrt{n}\left(\frac{1}{\sqrt{n}}\sigma_1(\widetilde{E}) - \sigma\right) 
&= \frac{1}{2\sigma}\sqrt{n}\left(\lambda_1\!\left(\frac{1}{n}\widetilde{E}^\top \widetilde{E}\right) - \sigma^2\right) + o_p(1)\xrightarrow{d} \frac{1}{2\sigma}\lambda_1(\mathcal{S}).
\end{align}
\medskip
\noindent
\textbf{Step 4: Joint limit via continuous mapping.}
Recall from Theorem~3.2 that the centered and scaled NNP estimator satisfies 
\[
\sqrt{n}(\widetilde{A}_n - A) = \arg\min_{U \in \mathbf{R}^{p \times T}} H_n(U) \xrightarrow{d} U^* := \arg\min_{U \in \mathbf{R}^{p \times T}} H(U).
\]
For the empirical signal matrix $C_n^{1/2}\widetilde{A}_n$, we center directly around the deterministic sample-design signal matrix $C_n^{1/2}A$:
\[
\sqrt{n}\left(C_n^{1/2}\widetilde{A}_n - C_n^{1/2}A\right) = C_n^{1/2} \left[\sqrt{n}(\widetilde{A}_n - A)\right].
\]
By Assumption~(C.3), $C_n \to C$ as $n \to \infty$. Because the matrix square root mapping is continuous on the cone of positive definite matrices, $C_n^{1/2} \to C^{1/2}$. Applying Slutsky's theorem, we immediately obtain
\begin{equation}
\label{eq:signal-matrix-weak-limit}
\sqrt{n}\left(C_n^{1/2}\widetilde{A}_n - C_n^{1/2}A\right) \xrightarrow{d} C^{1/2} U^*.
\end{equation}
Let $B_n := C_n^{1/2}A \in \mathbf{R}^{p \times T}$ and $B := C^{1/2}A \in \mathbf{R}^{p \times T}$. Because $B_n \to B$ and the $r$ non-zero singular values of $B$ are distinct and positive with associated orthonormal left and right singular vectors $(\bm{a}_j, \bm{b}_j) \in \mathbf{R}^p \times \mathbf{R}^T$ for $j = 1, \dots, r$, the corresponding orthonormal singular vector pairs $(\bm{a}_{j, n}, \bm{b}_{j, n})$ of $B_n$ satisfy $\bm{a}_{j, n} \to \bm{a}_j$ and $\bm{b}_{j, n} \to \bm{b}_j$ as $n \to \infty$ after fixing the sign convention as in Proposition 3.1. By Theorem~3.3, applying a first-order Taylor expansion around $B_n$ yields
\begin{align}
\label{eq:signal-sv-taylor}
\sqrt{n}\left(\sigma_j\!\left(C_n^{1/2}\widetilde{A}_n\right) - \sigma_j\!\left(C_n^{1/2}A\right)\right) 
&= \bm{a}_{j, n}^\top \left( C_n^{1/2} \left[\sqrt{n}(\widetilde{A}_n - A)\right] \right) \bm{b}_{j, n} + o_p(1) \nonumber\\
&\xrightarrow{d} \bm{a}_j^\top C^{1/2} U^* \bm{b}_j,
\end{align}
jointly for all $j = 1, \dots, r$. Recall from \eqref{eq:joint-driving-clt} that the joint driving pair satisfies
\[
\begin{pmatrix}
W_n \\
\sqrt{n}(S_n - \sigma^2 I_T)
\end{pmatrix}
\xrightarrow{d}
\begin{pmatrix}
W \\
\mathcal{S}
\end{pmatrix},
\]
where $W \sim \mathcal{MN}_{p \times T}(\bm{0}_{p \times T}, \sigma^2 C, I_T)$ and $\mathcal{S} \in \operatorname{Sym}(T)$ are mutually independent under the symmetry condition in Assumption~(C.1$^\dagger$). By Remark~\ref{rem:measurability_Ustar}, the limiting minimizer $U^*$ admits the representation $U^* = \Psi(W)$, where $\Psi : \mathbf{R}^{p \times T} \to \mathbf{R}^{p \times T}$ is a single-valued, Borel measurable, and globally Lipschitz continuous. Together with the linear approximation of the noise operator norm deviation from \eqref{eq:noise-spectral-limit}, we define the joint functional $\Phi : \mathbf{R}^{p \times T} \times \operatorname{Sym}(T) \to \mathbf{R}^{r+1}$ by
\[
\Phi(W, \mathcal{S}) :=
\begin{pmatrix}
\bm{a}_1^\top C^{1/2} \Psi(W) \bm{b}_1 \\
\vdots \\
\bm{a}_r^\top C^{1/2} \Psi(W) \bm{b}_r \\
\frac{1}{2\sigma}\lambda_1(\mathcal{S})
\end{pmatrix}.
\]
Because $\Psi$ is globally Lipschitz and the extremal eigenvalue map $\lambda_1(\cdot)$ is $1$-Lipschitz on $\operatorname{Sym}(T)$ by Weyl's inequality, the joint map $\Phi$ is continuous everywhere on its domain. Applying the Continuous Mapping Theorem to this joint weak convergence along with the linearizations in \eqref{eq:signal-sv-taylor} and \eqref{eq:noise-spectral-limit}, we obtain
\begin{equation}
\label{eq:final-joint-clt}
\sqrt{n}
\begin{pmatrix}
\sigma_1\!\left(C_n^{1/2}\widetilde{A}_n\right) - \sigma_1\!\left(C_n^{1/2}A\right) \\
\vdots \\
\sigma_r\!\left(C_n^{1/2}\widetilde{A}_n\right) - \sigma_r\!\left(C_n^{1/2}A\right) \\
\frac{1}{\sqrt{n}}\sigma_1(\widetilde{E}) - \sigma
\end{pmatrix}
\xrightarrow{d}
\begin{pmatrix}
\bm{a}_1^\top C^{1/2} U^* \bm{b}_1 \\
\vdots \\
\bm{a}_r^\top C^{1/2} U^* \bm{b}_r \\
\frac{1}{2\sigma}\lambda_1(\mathcal{S})
\end{pmatrix}.
\end{equation}
Finally, because $W$ and $\mathcal{S}$ are independent and the signal limit depends solely on $W$ via $U^* = \Psi(W)$, the signal singular value fluctuation vector $\big(\bm{a}_1^\top C^{1/2} U^* \bm{b}_1, \dots, \bm{a}_r^\top C^{1/2} U^* \bm{b}_r\big)^\top$ and the scalar noise fluctuation $\frac{1}{2\sigma}\lambda_1(\mathcal{S})$ are statistically independent. This completes the proof. \hfill $\blacksquare$

\subsection{Proof of Theorem \ref{thm:pb-joint-signal-noise-limit}}\label{sec:pbjsnl}
The proof is structured into four steps. We establish conditional weak
convergence in distribution almost surely along sample paths of the data
sequence. Let $\Omega_0$ be the intersection of the probability-one events on which
the conclusions of Proposition~4.1, Theorem~4.1, Corollary~4.1,
Lemma~\ref{lem:concenWn}, and the strong law of large numbers under
Assumptions~(C.1$^\dagger$) and~(C.2)--(C.3) hold. In particular, on
$\Omega_0$, we have simultaneously:
\begin{enumerate}[label=(\roman*)]
\item
\(\operatorname{rank}(\widetilde A_n^{(\mathrm{thr})})=r\) for all sufficiently large $n$, and 
$\|\Delta_n\|_{\mathrm F}=o(n^{-1/2}\log n),$ where
\(\Delta_n:=\widetilde A_n^{(\mathrm{thr})}-A;
\)

\item
By the assumed i.i.d.\ structure of the error vectors
$\{E_i\}_{i\geq 1}$ and the finite fourth-moment condition
$\mathbf E\|E_1\|_2^4<\infty$, the strong law of large
numbers applies to the empirical second and fourth moments.
In particular, for every $a,b\in\{1,\ldots,T\}$,
\[
\frac{1}{n}\sum_{i=1}^n E_{ia}E_{ib}
\xrightarrow{\mathrm{a.s.}}
\mathbf E[E_{1a}E_{1b}]
=\sigma^2\mathbf 1\{a=b\},
\]
where the required integrability follows from
\[
\mathbf E|E_{1a}E_{1b}|
\leq
\big(\mathbf E E_{1a}^2\big)^{1/2}
\big(\mathbf E E_{1b}^2\big)^{1/2}<\infty.
\]
Since $T$ is fixed, the above coordinate wise convergence
implies
\(\frac{1}{n}E^\top E
\xrightarrow{\mathrm{a.s.}}\sigma^2I_T.
\) Similarly, for every
$a,b,c,d\in\{1,\ldots,T\}$, Hölder's inequality gives
\[
\mathbf E|E_{1a}E_{1b}E_{1c}E_{1d}|
\leq
\prod_{j\in\{a,b,c,d\}}
\big(\mathbf E|E_{1j}|^4\big)^{1/4}
<\infty.
\]
Consequently, another application of the strong law yields
\[
\frac{1}{n}\sum_{i=1}^n
E_{ia}E_{ib}E_{ic}E_{id}
\xrightarrow{\mathrm{a.s.}}
\mathbf E[E_{1a}E_{1b}E_{1c}E_{1d}].
\]
Finally, since $\mathbf E\|E_1\|_2^4<\infty$, applying
the strong law directly to the i.i.d.\ sequence
$\{\|E_i\|_2^4\}_{i\geq1}$ gives
\[
\frac{1}{n}\sum_{i=1}^n\|E_i\|_2^4
\xrightarrow{\mathrm{a.s.}}
\mathbf E\|E_1\|_2^4<\infty.
\]
As $T$ is fixed, all the above convergences hold
simultaneously on a common probability-one event.
\item
conditionally on the data,
\[
\sqrt n\big(
\widetilde A_n^{*(\mathrm{mod})}
-\widetilde A_n^{(\mathrm{thr})}
\big)
\xrightarrow{d_*}
U^*:=\arg\min_{U\in\mathbf R^{p\times T}}H(U),
\]
and the joint singular-value fluctuation vector in Corollary~4.1
converges conditionally in distribution.
\end{enumerate}
Throughout the proof, we fix an arbitrary sample path
$\omega\in\Omega_0$ and suppress $\omega$ in the notation.

\paragraph{Step 1: Consistency of sample residual moments and
trace-standardization.}

Recall that the thresholded residual rows are given by
\[
\widetilde E_i^{(\mathrm{thr})}
=
Y_i-X_i\widetilde A_n^{(\mathrm{thr})}
=
E_i-X_i\Delta_n
\in\mathbf R^{1\times T},
\qquad i=1,\ldots,n.
\]
Define the empirical residual Gram matrix
\[
S_n^{(\mathrm{thr})}
:=
\frac1n
(\widetilde E^{(\mathrm{thr})})^\top
\widetilde E^{(\mathrm{thr})}
=
\frac1n\sum_{i=1}^n
(\widetilde E_i^{(\mathrm{thr})})^\top
\widetilde E_i^{(\mathrm{thr})},
\]
and let
\(\widehat\sigma_n^2
:=
\frac1T\operatorname{tr}(S_n^{(\mathrm{thr})})
=
\frac1{nT}
\|\widetilde E^{(\mathrm{thr})}\|_{\mathrm F}^2.
\) Expanding $\widetilde E^{(\mathrm{thr})}=E-X\Delta_n$, we obtain
\begin{align*}
S_n^{(\mathrm{thr})}-\sigma^2I_T
={}&
\left(\frac1nE^\top E-\sigma^2I_T\right)
-\Delta_n^\top\frac1nX^\top E
-\frac1nE^\top X\Delta_n
+\Delta_n^\top C_n\Delta_n.
\end{align*}
By the strong law of large numbers,
\(\left\|\frac1nE^\top E-\sigma^2I_T\right\|_{\mathrm{op}}
\longrightarrow0.
\) Moreover, Lemma~\ref{lem:concenWn} gives
\(\left\|\frac1nX^\top E\right\|_{\mathrm{op}}
=o(n^{-1/2}\log n).
\) Since
\(\|\Delta_n\|_{\mathrm F}
=o(n^{-1/2}\log n)=o(1)
\) and
\(\|C_n\|_{\mathrm{op}}=O(1),
\) the triangle inequality and sub-multiplicativity of the operator norm
yield
\begin{align*}
\big\|S_n^{(\mathrm{thr})}-\sigma^2I_T\big\|_{\mathrm{op}}
\le{}&
\left\|\frac1nE^\top E-\sigma^2I_T\right\|_{\mathrm{op}}+
2\|\Delta_n\|_{\mathrm{op}}
\left\|\frac1nX^\top E\right\|_{\mathrm{op}}
+
\|C_n\|_{\mathrm{op}}\|\Delta_n\|_{\mathrm{op}}^2\\
=&o(1).
\end{align*}
Consequently,
\(S_n^{(\mathrm{thr})}\longrightarrow\sigma^2I_T.
\) Since $\sigma^2>0$, the matrix $S_n^{(\mathrm{thr})}$ is strictly
positive definite for all sufficiently large $n$. By continuity of
the trace and inverse square-root mappings on the positive definite
cone,
\[
\widehat\sigma_n^2
=\frac1T\operatorname{tr}(S_n^{(\mathrm{thr})})
\longrightarrow\sigma^2,
\qquad
\widehat\sigma_n\longrightarrow\sigma.
\]
Writing
\(\Gamma_n
:=
\widehat\sigma_n
(S_n^{(\mathrm{thr})})^{-1/2},
\) we also have
\(\Gamma_n\longrightarrow
\sigma(\sigma^2I_T)^{-1/2}=I_T.
\)\\

We next establish convergence of the empirical fourth moments of the
thresholded residuals. This will be needed to identify the limiting
conditional covariance matrix in Step~2. For $i=1,\ldots,n$ and $k=1,\ldots,T$, write
\[
\delta_{n,ik}:=(X_i\Delta_n)_k.
\]
Thus,
\(\widetilde E_{ik}^{(\mathrm{thr})}
=E_{ik}-\delta_{n,ik}.
\) For every $k\in\{1,\ldots,T\}$, we have
\begin{align}
\frac1n\sum_{i=1}^n\delta_{n,ik}^2
&=
(\Delta_n)_{\bullet k}^\top
C_n(\Delta_n)_{\bullet k}\le
\|C_n\|_{\mathrm{op}}\|\Delta_n\|_{\mathrm F}^2
=o(n^{-1}\log^2 n).
\label{eq:thm63-delta-l2}
\end{align}
Furthermore, Assumption~(C.2) implies
\(\frac1n\sum_{i=1}^n\|X_i\|_2^3=O(1).
\) It follows that
\begin{align}
\max_{1\le i\le n}\|X_i\|_2
&\le
\left(\sum_{i=1}^n\|X_i\|_2^3\right)^{1/3}
=O(n^{1/3}).
\label{eq:thm63-max-X}
\end{align}
Combining this with the rate of $\Delta_n$, we obtain
\begin{align}
\max_{1\le i\le n}\|X_i\Delta_n\|_2
&\le
\max_{1\le i\le n}\|X_i\|_2\,
\|\Delta_n\|_{\mathrm F}=
O(n^{1/3})\,o(n^{-1/2}\log n)
=o(n^{-1/6}\log n)
=o(1).
\label{eq:thm63-unif-delta}
\end{align}
Fix arbitrary $a,b,c,d\in\{1,\ldots,T\}$, and write
\(k_1=a,k_2=b,k_3=c,k_4=d.\) We use this position-based notation so that the argument also applies
when some of the indices $a,b,c,d$ coincide. For each $i$, expanding the product gives
\[
\prod_{q=1}^4(E_{ik_q}-\delta_{n,ik_q})
-
\prod_{q=1}^4E_{ik_q}
=
\sum_{\varnothing\ne J\subseteq\{1,2,3,4\}}
(-1)^{|J|}
\left(\prod_{q\in J}\delta_{n,ik_q}\right)
\left(\prod_{q\notin J}E_{ik_q}\right).
\]
We show that the empirical average of each term on the right-hand
side converges to zero. Fix a nonempty subset
$J\subseteq\{1,2,3,4\}$, and choose one position
$q_0\in J$. Put $m=|J|$. First, suppose that $m=1$. In this case, $J=\{q_0\}$, and hence
\begin{align*}
&\left|
\frac1n\sum_{i=1}^n
\delta_{n,ik_{q_0}}
\prod_{q\ne q_0}E_{ik_q}
\right|\le
\frac1n\sum_{i=1}^n
|\delta_{n,ik_{q_0}}|\|E_i\|_2^3\le
\left(\frac1n\sum_{i=1}^n
\delta_{n,ik_{q_0}}^2\right)^{1/2}
\left(\frac1n\sum_{i=1}^n
\|E_i\|_2^6\right)^{1/2}.
\end{align*}
Now, we have
\(\max_{1\le i\le n}\|E_i\|_2=o(n^{1/4})
\) almost surely. Consequently,
\begin{align*}
\frac1n\sum_{i=1}^n\|E_i\|_2^6
&\le
\left(\max_{1\le i\le n}\|E_i\|_2^2\right)
\left(\frac1n\sum_{i=1}^n\|E_i\|_2^4\right)=o(n^{1/2})\,O(1)=o(n^{1/2}).
\end{align*}
It follows that
\(\left(\frac1n\sum_{i=1}^n
\|E_i\|_2^6\right)^{1/2}
=o(n^{1/4}).
\) Together with \eqref{eq:thm63-delta-l2}, this gives
\[
\left(\frac1n\sum_{i=1}^n
\delta_{n,ik_{q_0}}^2\right)^{1/2}
\left(\frac1n\sum_{i=1}^n
\|E_i\|_2^6\right)^{1/2}
=
o(n^{-1/2}\log n)o(n^{1/4})
=o(1).
\]
Thus the required empirical average converges to zero when $m=1$. Next suppose that $m\in\{2,3,4\}$. By
\eqref{eq:thm63-unif-delta}, we have
\begin{align*}
&\left|
\frac1n\sum_{i=1}^n
\left(\prod_{q\in J}\delta_{n,ik_q}\right)
\left(\prod_{q\notin J}E_{ik_q}\right)
\right|\\
&\quad\le
\left(\max_{1\le i\le n}
\|X_i\Delta_n\|_2\right)^{m-1}
\frac1n\sum_{i=1}^n
|\delta_{n,ik_{q_0}}|\|E_i\|_2^{4-m}\\
&\quad\le
\left(\max_{1\le i\le n}
\|X_i\Delta_n\|_2\right)^{m-1}
\left(\frac1n\sum_{i=1}^n
\delta_{n,ik_{q_0}}^2\right)^{1/2}
\left(\frac1n\sum_{i=1}^n
\|E_i\|_2^{2(4-m)}\right)^{1/2}.
\end{align*}
For $m\in\{2,3,4\}$, the exponent $2(4-m)$ is at most $4$.
Therefore, by the fourth-moment strong law,
\(\frac1n\sum_{i=1}^n
\|E_i\|_2^{2(4-m)}=O(1).
\) The other two factors converge to zero by
\eqref{eq:thm63-unif-delta} and \eqref{eq:thm63-delta-l2}.
Hence the preceding empirical average also converges to zero.\\

Since there are only finitely many nonempty subsets
$J\subseteq\{1,2,3,4\}$, and we have shown that the empirical
average corresponding to each such subset converges to zero
almost surely, their finite sum also converges to zero.
Recalling that
$\widetilde E_{ik}^{(\mathrm{thr})}=E_{ik}-\delta_{n,ik}$,
we therefore obtain
\[
\frac1n\sum_{i=1}^n
\left[
\prod_{q=1}^4\widetilde E_{ik_q}^{(\mathrm{thr})}
-
\prod_{q=1}^4 E_{ik_q}
\right]
\xrightarrow{\mathrm{a.s.}}0.
\]
On the other hand, by the strong law of large numbers and
the assumed finite fourth moment of $E_1$,
\[
\frac1n\sum_{i=1}^n
E_{ia}E_{ib}E_{ic}E_{id}
\xrightarrow{\mathrm{a.s.}}
\mathbf E[E_{1a}E_{1b}E_{1c}E_{1d}].
\]
Combining these two convergences, we conclude that
\begin{equation}
\frac1n\sum_{i=1}^n
\widetilde E_{ia}^{(\mathrm{thr})}
\widetilde E_{ib}^{(\mathrm{thr})}
\widetilde E_{ic}^{(\mathrm{thr})}
\widetilde E_{id}^{(\mathrm{thr})}
\xrightarrow{\mathrm{a.s.}}
\mathbf E[E_{1a}E_{1b}E_{1c}E_{1d}].
\label{eq:thm63-fourth-moment}
\end{equation}
This completes Step~1.

\paragraph{Step 2: Conditional central limit theorem for the
resampled noise Gram matrix.}

Define
\(N_{n,i}
:=
(\widetilde E_i^{(\mathrm{thr})})^\top
\widetilde E_i^{(\mathrm{thr})}
\in\operatorname{Sym}(T),
\) and
\(\check M_{n,i}
:=
(\check E_i^{(\mathrm{thr})})^\top
\check E_i^{(\mathrm{thr})}
=
\Gamma_nN_{n,i}\Gamma_n,\; i=1,\ldots,n,
\) where \(\check E^{(\mathrm{thr})}
=
\widetilde E^{(\mathrm{thr})}\Gamma_n.\) By the definition of $\Gamma_n$, we have the exact identity
\begin{align}
\frac1n\sum_{i=1}^n\check M_{n,i}
&=
\frac1n(\check E^{(\mathrm{thr})})^\top
\check E^{(\mathrm{thr})}=
\Gamma_nS_n^{(\mathrm{thr})}\Gamma_n=
\widehat\sigma_n^2
(S_n^{(\mathrm{thr})})^{-1/2}
S_n^{(\mathrm{thr})}
(S_n^{(\mathrm{thr})})^{-1/2}=
\widehat\sigma_n^2I_T.
\label{eq:thm63-exact-id}
\end{align}
Conditionally on the observed data, let
\[
I_1^*,\ldots,I_n^*
\stackrel{\mathrm{i.i.d.}}{\sim}
\operatorname{Unif}\{1,\ldots,n\},
\]
and define the Bootstrap residual rows and their corresponding
outer-product matrices by
\[
\check E_i^*:=\check E_{I_i^*}^{(\mathrm{thr})},
\qquad
\check M_{n,I_i^*}
:=(\check E_i^*)^\top\check E_i^*.
\]
Thus, the Bootstrap sample is obtained by independently
resampling, with replacement, from the $n$ rows of
$\check E^{(\mathrm{thr})}$. Since the resampling indices
are conditionally independent and identically distributed,
the matrices
$\check M_{n,I_1^*},\ldots,\check M_{n,I_n^*}$
are also conditionally independent and identically
distributed. Moreover, by the uniform resampling scheme,
\[
\begin{aligned}
\mathbf E_*[\check M_{n,I_i^*}]
&=\sum_{j=1}^n
\mathbf P_*(I_i^*=j)\check M_{n,j}=\frac1n\sum_{j=1}^n\check M_{n,j}=\frac1n(\check E^{(\mathrm{thr})})^\top
\check E^{(\mathrm{thr})}=\widehat\sigma_n^2I_T,
\end{aligned}
\]
where the last equality follows from the trace-standardization
of the thresholded residual matrix. Consequently, defining
\[
S_n^*:=\frac1n(\check E^*)^\top\check E^*
=\frac1n\sum_{i=1}^n\check M_{n,I_i^*},
\]
we have the exact conditional centering identity
\(\mathbf E_*[S_n^*]=\widehat\sigma_n^2I_T.
\) Accordingly, define the centered Bootstrap Gram fluctuation
\[
\mathcal S_n^*
:=
\sqrt n(S_n^*-\widehat\sigma_n^2I_T)
=
\frac1{\sqrt n}\sum_{i=1}^n
\big(\check M_{n,I_i^*}-\widehat\sigma_n^2I_T\big).
\]
Clearly,
\(\mathbf E_*[\mathcal S_n^*]=0.
\) We first establish convergence of the conditional covariance matrix.
Using conditional independence and the identity
\(\operatorname{vec}(\Gamma_nN_{n,i}\Gamma_n)
=
(\Gamma_n\otimes\Gamma_n)\operatorname{vec}(N_{n,i}),
\) together with \eqref{eq:thm63-exact-id}, we obtain
\begin{align}
&\operatorname{Var}_*
\big(\operatorname{vec}(\mathcal S_n^*)\big)
\nonumber\\
&=
\frac1n\sum_{i=1}^n
\mathbf E_*\left[
\operatorname{vec}
(\check M_{n,I_i^*}-\widehat\sigma_n^2I_T)
\operatorname{vec}
(\check M_{n,I_i^*}-\widehat\sigma_n^2I_T)^\top
\right]
\nonumber\\
&=
\frac1n\sum_{j=1}^n
\operatorname{vec}(\check M_{n,j})
\operatorname{vec}(\check M_{n,j})^\top
-
\widehat\sigma_n^4
\operatorname{vec}(I_T)\operatorname{vec}(I_T)^\top
\nonumber\\
&=
(\Gamma_n\otimes\Gamma_n)
\left[
\frac1n\sum_{i=1}^n
\operatorname{vec}(N_{n,i})
\operatorname{vec}(N_{n,i})^\top
-
\operatorname{vec}(S_n^{(\mathrm{thr})})
\operatorname{vec}(S_n^{(\mathrm{thr})})^\top
\right]
(\Gamma_n\otimes\Gamma_n)^\top.
\label{eq:thm63-cov-exact}
\end{align}
Here we used
\(\frac1n\sum_{i=1}^nN_{n,i}=S_n^{(\mathrm{thr})}\) and $(\Gamma_n\otimes\Gamma_n)
\operatorname{vec}(S_n^{(\mathrm{thr})})=\operatorname{vec}\left(
\Gamma_nS_n^{(\mathrm{thr})}\Gamma_n
\right)
=\widehat\sigma_n^2\operatorname{vec}(I_T).$ For any $a,b,c,d\in\{1,\ldots,T\}$, the
$((a,b),(c,d))$ entry of
\(\frac1n\sum_{i=1}^n
\operatorname{vec}(N_{n,i})
\operatorname{vec}(N_{n,i})^\top
\) is precisely
\(\frac1n\sum_{i=1}^n
\widetilde E_{ia}^{(\mathrm{thr})}
\widetilde E_{ib}^{(\mathrm{thr})}
\widetilde E_{ic}^{(\mathrm{thr})}
\widetilde E_{id}^{(\mathrm{thr})}.
\) It follows from \eqref{eq:thm63-fourth-moment} that
\[
\frac1n\sum_{i=1}^n
\operatorname{vec}(N_{n,i})
\operatorname{vec}(N_{n,i})^\top
\longrightarrow
\mathbf E\left[
\operatorname{vec}(E_1^\top E_1)
\operatorname{vec}(E_1^\top E_1)^\top
\right].
\]
Since
\(S_n^{(\mathrm{thr})}\longrightarrow\sigma^2I_T,\;
\Gamma_n\longrightarrow I_T,
\;
\widehat\sigma_n^2\longrightarrow\sigma^2,
\) passing to the limit in \eqref{eq:thm63-cov-exact} gives
\begin{align*}
\operatorname{Var}_*
\big(\operatorname{vec}(\mathcal S_n^*)\big)
\longrightarrow{}&
\mathbf E\left[
\operatorname{vec}(E_1^\top E_1)
\operatorname{vec}(E_1^\top E_1)^\top
\right]-
\sigma^4\operatorname{vec}(I_T)
\operatorname{vec}(I_T)^\top\\
={}&
\operatorname{Var}\big(
\operatorname{vec}(E_1^\top E_1)
\big)=
\operatorname{Var}\big(
\operatorname{vec}(E_1^\top E_1-\sigma^2I_T)
\big)=
\operatorname{Var}\big(\operatorname{vec}(\mathcal S)\big),
\end{align*}
where the last equality follows from the covariance calculation in
Step~2 of the proof of Theorem~6.2.\\

We next verify the conditional Lindeberg condition. Since
$\operatorname{Sym}(T)$ is a finite-dimensional vector space, it
suffices to apply the Cram\'er--Wold device. Fix an arbitrary
deterministic matrix $\Theta\in\operatorname{Sym}(T)$ and define
\[
\xi_{n,i}^*
:=
\frac1{\sqrt n}
\operatorname{tr}\left[
\Theta\big(
\check M_{n,I_i^*}-\widehat\sigma_n^2I_T
\big)
\right],
\qquad i=1,\ldots,n.
\]
Conditionally on the data, these random variables are independent
and identically distributed, with
\(\mathbf E_*[\xi_{n,i}^*]=0.
\) Moreover,
\begin{align*}
\sum_{i=1}^n\operatorname{Var}_*(\xi_{n,i}^*)
&=
\operatorname{Var}_*\left(
\operatorname{tr}(\Theta\mathcal S_n^*)
\right)=
\operatorname{vec}(\Theta)^\top
\operatorname{Var}_*\big(
\operatorname{vec}(\mathcal S_n^*)
\big)
\operatorname{vec}(\Theta)\longrightarrow
\operatorname{Var}\big(
\operatorname{tr}(\Theta\mathcal S)
\big).
\end{align*}

On the other hand, the fourth-moment strong law implies
\(\max_{1\le i\le n}\|E_i\|_2=o(n^{1/4}).
\) Combining this with \eqref{eq:thm63-unif-delta} and
$\|\Gamma_n\|_{\mathrm{op}}\longrightarrow1$, we obtain
\begin{align*}
\max_{1\le i\le n}
\|\check E_i^{(\mathrm{thr})}\|_2
&\le
\|\Gamma_n\|_{\mathrm{op}}
\max_{1\le i\le n}
\|\widetilde E_i^{(\mathrm{thr})}\|_2\\
&\le
\|\Gamma_n\|_{\mathrm{op}}
\left(
\max_{1\le i\le n}\|E_i\|_2
+
\max_{1\le i\le n}\|X_i\Delta_n\|_2
\right)\\
&=o(n^{1/4}).
\end{align*}
Since $\check M_{n,i}$ is a rank-one matrix,
\(\|\check M_{n,i}\|_{\mathrm F}
=
\|\check E_i^{(\mathrm{thr})}\|_2^2.
\) Consequently,
\begin{align*}
\max_{1\le i\le n}
\|\check M_{n,i}-\widehat\sigma_n^2I_T\|_{\mathrm F}
&\le
\max_{1\le i\le n}\|\check M_{n,i}\|_{\mathrm F}
+
\sqrt T\,\widehat\sigma_n^2=
o(n^{1/2})+O(1)
=o(n^{1/2}).
\end{align*}
It follows from the Cauchy--Schwarz inequality that
\begin{align*}
\max_{1\le i\le n}|\xi_{n,i}^*|
&\le
\frac{\|\Theta\|_{\mathrm F}}{\sqrt n}
\max_{1\le i\le n}
\|\check M_{n,i}-\widehat\sigma_n^2I_T\|_{\mathrm F}=o(1).
\end{align*}
Thus, for every $\varepsilon>0$, along the fixed sample path,
\(\mathbbm 1\{|\xi_{n,i}^*|>\varepsilon\}=0\) for all $i=1,\ldots,n$ once $n$ is sufficiently large. In particular,
\[
\sum_{i=1}^n
\mathbf E_*\left[
(\xi_{n,i}^*)^2
\mathbbm 1\{|\xi_{n,i}^*|>\varepsilon\}
\right]=0
\]
eventually. This establishes the conditional Lindeberg condition. The conditional Lindeberg--Feller central limit theorem, together
with the Cram\'er--Wold device on $\operatorname{Sym}(T)$, now yields
\begin{equation}
\mathcal S_n^*
=
\sqrt n(S_n^*-\widehat\sigma_n^2I_T)
\xrightarrow{d_*}
\mathcal S
\qquad\text{along }\Omega_0.
\label{eq:thm63-S-conv}
\end{equation}

\paragraph{Step 3: Linearization of the Bootstrap noise spectral norm.}

Recall that
\(\frac1{\sqrt n}\sigma_1(\check E^*)
=
\sqrt{\lambda_1(S_n^*)}.\) Rationalizing the difference gives,
\begin{align}
&\sqrt n\left(
\frac1{\sqrt n}\sigma_1(\check E^*)
-\widehat\sigma_n
\right)=
\frac{
\sqrt n\big(\lambda_1(S_n^*)-\widehat\sigma_n^2\big)
}{
\sqrt{\lambda_1(S_n^*)}+\widehat\sigma_n
}.
\label{eq:thm63-conj}
\end{align}
Since adding a scalar multiple of the identity shifts every
eigenvalue by that scalar, we have the exact identity
\begin{align*}
\sqrt n\big(\lambda_1(S_n^*)-\widehat\sigma_n^2\big)
&=
\sqrt n\,
\lambda_1(S_n^*-\widehat\sigma_n^2I_T)=
\lambda_1\big(
\sqrt n(S_n^*-\widehat\sigma_n^2I_T)
\big)=
\lambda_1(\mathcal S_n^*).
\end{align*}
Moreover, by \eqref{eq:thm63-S-conv},
\(\mathcal S_n^*=O_{P_*}(1)
\) conditionally along $\Omega_0$. Weyl's eigenvalue perturbation
inequality therefore gives
\begin{align*}
\left|
\lambda_1(S_n^*)-\widehat\sigma_n^2
\right|
&=
\left|
\lambda_1(S_n^*)-
\lambda_1(\widehat\sigma_n^2I_T)
\right|\le
\|S_n^*-\widehat\sigma_n^2I_T\|_{\mathrm{op}}=
\frac1{\sqrt n}\|\mathcal S_n^*\|_{\mathrm{op}}
=
O_{P_*}(n^{-1/2}).
\end{align*}
It follows that
\[
\lambda_1(S_n^*)\xrightarrow{P_*}\sigma^2,
\qquad
\sqrt{\lambda_1(S_n^*)}+\widehat\sigma_n
\xrightarrow{P_*}2\sigma>0.
\]
Since the map $\lambda_1:\operatorname{Sym}(T)\to\mathbf R$
is continuous, the conditional continuous mapping theorem applied
to \eqref{eq:thm63-S-conv}, followed by conditional Slutsky's
theorem, yields
\begin{equation}
\sqrt n\left(
\frac1{\sqrt n}\sigma_1(\check E^*)
-\widehat\sigma_n
\right)
=
\frac{\lambda_1(\mathcal S_n^*)}
{\sqrt{\lambda_1(S_n^*)}+\widehat\sigma_n}
\xrightarrow{d_*}
\frac1{2\sigma}\lambda_1(\mathcal S)
\qquad\text{along }\Omega_0.
\label{eq:thm63-noise-conv}
\end{equation}

\paragraph{Step 4: Joint weak convergence via conditional independence.}

Let \(B_n^{(\mathrm{thr})}
:=
C_n^{1/2}\widetilde A_n^{(\mathrm{thr})},
\;
B:=C^{1/2}A.
\) Along $\Omega_0$,
\(B_n^{(\mathrm{thr})}\longrightarrow B
\) in Frobenius norm. By the assumptions of Theorem~6.2, the nonzero
singular values of $B$ are distinct and positive:
\[
\sigma_1(B)>\cdots>\sigma_r(B)>0.
\]
Consequently, the corresponding sign-aligned left and right
singular vector pairs
$(a_{j,n}^{(\mathrm{thr})},b_{j,n}^{(\mathrm{thr})})$
of $B_n^{(\mathrm{thr})}$ converge to $(a_j,b_j)$ for
$j=1,\ldots,r$. Applying the first-order singular-value perturbation expansion
of Corollary~4.1 conditionally on the data, we obtain
\begin{align*}
&\sqrt n
\left\{
\sigma_j(C_n^{1/2}\widetilde A_n^{*(\mathrm{mod})})
-
\sigma_j(C_n^{1/2}\widetilde A_n^{(\mathrm{thr})})
\right\}=
(a_{j,n}^{(\mathrm{thr})})^\top C_n^{1/2}
\left[
\sqrt n\big(
\widetilde A_n^{*(\mathrm{mod})}
-\widetilde A_n^{(\mathrm{thr})}
\big)
\right]
b_{j,n}^{(\mathrm{thr})}
+o_{P_*}(1).
\end{align*}
Combining this expansion for $j=1,\ldots,r$ with
Theorem~4.1, Corollary~4.1, and $C_n^{1/2}\to C^{1/2}$, we conclude
that
\begin{align}
V_{n,\mathrm{sig}}^*
&:=
\sqrt n
\begin{pmatrix}
\sigma_1(C_n^{1/2}\widetilde A_n^{*(\mathrm{mod})})
-\sigma_1(C_n^{1/2}\widetilde A_n^{(\mathrm{thr})})\\
\vdots\\
\sigma_r(C_n^{1/2}\widetilde A_n^{*(\mathrm{mod})})
-\sigma_r(C_n^{1/2}\widetilde A_n^{(\mathrm{thr})})
\end{pmatrix}\xrightarrow{d_*}
\begin{pmatrix}
a_1^\top C^{1/2}U^*b_1\\
\vdots\\
a_r^\top C^{1/2}U^*b_r
\end{pmatrix}
\qquad\text{along }\Omega_0.
\label{eq:thm63-sig-conv}
\end{align}
Finally, conditionally on the data, the vector
$V_{n,\mathrm{sig}}^*$ is a Borel-measurable function solely of
the Perturbation Bootstrap multipliers
$\{G_i^*\}_{i=1}^n$, whereas the scalar
\[
Z_{n,\mathrm{noise}}^*
:=
\sqrt n\left(
\frac1{\sqrt n}\sigma_1(\check E^*)
-\widehat\sigma_n
\right)
\]
is a Borel-measurable function solely of the resampling indices
$\{I_i^*\}_{i=1}^n$. By construction, the two collections
$\{G_i^*\}_{i=1}^n$ and $\{I_i^*\}_{i=1}^n$ are mutually independent
conditionally on the data. Therefore,
$V_{n,\mathrm{sig}}^*$ and $Z_{n,\mathrm{noise}}^*$ are
conditionally independent for every $n$. In particular, for every
$t_1\in\mathbf R^r$ and $t_2\in\mathbf R$,
\begin{align*}
&\mathbf E_*\left[
\exp\left\{
\mathrm i t_1^\top V_{n,\mathrm{sig}}^*
+\mathrm i t_2Z_{n,\mathrm{noise}}^*
\right\}
\right]\\
&\quad=
\mathbf E_*\left[
\exp\{\mathrm i t_1^\top V_{n,\mathrm{sig}}^*\}
\right]
\mathbf E_*\left[
\exp\{\mathrm i t_2Z_{n,\mathrm{noise}}^*\}
\right].
\end{align*}
By \eqref{eq:thm63-sig-conv} and
\eqref{eq:thm63-noise-conv}, the right-hand side converges to
\begin{align*}
&\mathbf E\left[
\exp\left\{
\mathrm i\sum_{j=1}^r
t_{1,j}a_j^\top C^{1/2}U^*b_j
\right\}
\right]\mathbf E\left[
\exp\left\{
\mathrm i t_2\frac1{2\sigma}\lambda_1(\mathcal S)
\right\}
\right].
\end{align*}
Since $U^*$ and $\mathcal S$ are independent in Theorem~6.2,
this product is the joint characteristic function of
\[
\begin{pmatrix}
a_1^\top C^{1/2}U^*b_1\\
\vdots\\
a_r^\top C^{1/2}U^*b_r\\
(2\sigma)^{-1}\lambda_1(\mathcal S)
\end{pmatrix}.
\]
The continuity theorem for characteristic functions therefore
establishes the desired joint conditional weak convergence
almost surely $[\mathbf P]$, completing the proof.
\hfill$\blacksquare$

\subsection{Proof of Theorem \ref{thm:snr-test-validity}}
\label{sec:snr-test-validity}

We analyze the asymptotic properties of the test statistic and its
Bootstrap calibration under each of the three cases. Throughout,
write
\[
s_{k,n}:=\sigma_k(C_n^{1/2}A),\qquad
\widetilde{s}_{k,n}:=
\sigma_k(C_n^{1/2}\widetilde{A}_n),
\qquad
d_n:=\frac{1}{\sqrt n}\sigma_1(\widetilde E).
\]
Thus, $\mathrm{SNR}_{k,n}=s_{k,n}/\sigma$ and
$\widehat{\mathrm{SNR}}_{k,n}=\widetilde{s}_{k,n}/d_n$.
Also, put
\[
A_k:=\bm a_k^\top C^{1/2}U^*\bm b_k,
\qquad
B:=\lambda_1(\mathcal S).
\]

\medskip
\noindent
\textbf{Part (i): Asymptotic Size on the Boundary
$\mathrm{SNR}_{k,n}=1$.} Under the boundary condition $\mathrm{SNR}_{k,n}=1$, we have
$s_{k,n}=\sigma$ for every $n$. Consequently,
\[
\begin{aligned}
\sqrt n\big(\widehat{\mathrm{SNR}}_{k,n}-1\big)
&=
\frac{
\sqrt n(\widetilde{s}_{k,n}-s_{k,n})
-
\sqrt n(d_n-\sigma)
}{d_n}.
\end{aligned}
\]
By Theorem~6.2, the joint convergence of the signal singular-value
and noise spectral-norm fluctuations gives
\[
\begin{pmatrix}
\sqrt n(\widetilde{s}_{k,n}-s_{k,n})\\[2pt]
\sqrt n(d_n-\sigma)
\end{pmatrix}
\xrightarrow{d}
\begin{pmatrix}
A_k\\[2pt]
\displaystyle\frac{1}{2\sigma}B
\end{pmatrix}.
\]
Moreover, under Assumption~(C.1$^\dagger$),
$d_n\xrightarrow{p}\sigma$. Therefore, by the continuous mapping
theorem and Slutsky's theorem,
\begin{equation}
\label{eq:sample-snr-limit}
\sqrt n\big(\widehat{\mathrm{SNR}}_{k,n}-1\big)
\xrightarrow{d}
\frac{1}{\sigma}
\left(
A_k-\frac{1}{2\sigma}B
\right)
=:\mathcal L_k.
\end{equation}
We next establish the corresponding conditional Bootstrap limit.
Let
\[
s_{k,n}^{(\mathrm{thr})}
:=
\sigma_k\big(C_n^{1/2}\widetilde A_n^{(\mathrm{thr})}\big),
\qquad
d_n^*
:=
\frac{1}{\sqrt n}\sigma_1(\check E^*),
\]
and define the threshold-centered Bootstrap statistic by
\[
\mathcal Z_{n,k}^*
=
\sqrt n\left(
\frac{
\sigma_k(C_n^{1/2}\widetilde A_n^{*(\mathrm{mod})})
}{d_n^*}
-
\frac{s_{k,n}^{(\mathrm{thr})}}{\widehat\sigma_n}
\right).
\]
Recall from Theorem~6.3 that
\[
V_{n,\mathrm{sig}}^*
:=
\sqrt n\left\{
\sigma_k(C_n^{1/2}\widetilde A_n^{*(\mathrm{mod})})
-
s_{k,n}^{(\mathrm{thr})}
\right\}
\]
is the $k$-th coordinate of the Bootstrap signal fluctuation vector,
and that
\(Z_{n,\mathrm{noise}}^*
:=
\sqrt n(d_n^*-\widehat\sigma_n).
\) An exact algebraic decomposition gives
\begin{equation}
\label{eq:snr-bootstrap-decomposition}
\mathcal Z_{n,k}^*
=
\frac{V_{n,\mathrm{sig}}^*}{d_n^*}
-
\frac{s_{k,n}^{(\mathrm{thr})}}{\widehat\sigma_n}
\frac{Z_{n,\mathrm{noise}}^*}{d_n^*}.
\end{equation}
On the probability-one event $\Omega_0$ in the proof of
Theorem~6.3, we have
\(\widehat\sigma_n\longrightarrow\sigma,
\;
s_{k,n}^{(\mathrm{thr})}
\longrightarrow \sigma_k(C^{1/2}A)=\sigma,
\) where the last equality follows from the boundary condition.
Furthermore, Theorem~6.3 establishes the joint conditional
convergence
\[
\begin{pmatrix}
V_{n,\mathrm{sig}}^*\\
Z_{n,\mathrm{noise}}^*
\end{pmatrix}
\xrightarrow{d_*}
\begin{pmatrix}
A_k\\[2pt]
\displaystyle\frac{1}{2\sigma}B
\end{pmatrix}
\qquad\text{almost surely }[\mathbf P],
\]
and, in particular,
$d_n^*\xrightarrow{p_*}\sigma$ conditionally along $\Omega_0$.
Applying the conditional continuous mapping and Slutsky theorems
to~\eqref{eq:snr-bootstrap-decomposition}, we obtain
\[
\mathcal Z_{n,k}^*
\xrightarrow{d_*}
\frac{1}{\sigma}
\left(
A_k-\frac{1}{2\sigma}B
\right)
=\mathcal L_k
\qquad\text{almost surely }[\mathbf P].
\]
By Remark~6.3, the distribution
function $F_{\mathcal L_k}$ is continuous and strictly increasing.
Consequently, the conditional Bootstrap quantiles converge
almost surely to the corresponding quantiles of $\mathcal L_k$:
\[
q_{n,1-\alpha}^{*(k)}
\xrightarrow{\mathrm{a.s.}}
q_{1-\alpha}^{(k)}
:=
\inf\left\{
t\in\mathbf R:
\mathbf P(\mathcal L_k\leq t)\geq1-\alpha
\right\}.
\]
Combining this convergence with~\eqref{eq:sample-snr-limit}
and using the continuity of $F_{\mathcal L_k}$, we conclude that
\[
\begin{aligned}
\lim_{n\to\infty}
\mathbf P_{H_{0,k,n}^{\mathrm{boundary}}}
(\phi_{n,k}=1)
&=
\lim_{n\to\infty}
\mathbf P_{H_{0,k,n}^{\mathrm{boundary}}}
\left(
\sqrt n(\widehat{\mathrm{SNR}}_{k,n}-1)
>
q_{n,1-\alpha}^{*(k)}
\right)\\
&=
\mathbf P(\mathcal L_k>q_{1-\alpha}^{(k)})
=\alpha.
\end{aligned}
\]
This proves part~(i).

\medskip
\noindent
\textbf{Part (ii): Conservativeness Below the Benchmark.}
Suppose that
\(\limsup_{n\to\infty}\mathrm{SNR}_{k,n}<1.
\) Then there exists $\eta>0$ such that, for all sufficiently large
$n$, \(\mathrm{SNR}_{k,n}\leq1-\eta.\) We first observe that Theorem~6.2 implies
\[
\sqrt n(\widetilde{s}_{k,n}-s_{k,n})=O_p(1),
\qquad
\sqrt n(d_n-\sigma)=O_p(1),
\]
and $d_n\xrightarrow{p}\sigma$. Since
$s_{k,n}\to\sigma_k(C^{1/2}A)<\infty$, the exact decomposition
\[
\begin{aligned}
\sqrt n\big(
\widehat{\mathrm{SNR}}_{k,n}
-\mathrm{SNR}_{k,n}
\big)
&=
\frac{\sqrt n(\widetilde{s}_{k,n}-s_{k,n})}{d_n}
-
\frac{s_{k,n}}{\sigma d_n}
\sqrt n(d_n-\sigma)
\end{aligned}
\]
gives
\(\sqrt n\big(
\widehat{\mathrm{SNR}}_{k,n}
-\mathrm{SNR}_{k,n}
\big)=O_p(1).
\) It follows that
\[
\begin{aligned}
\sqrt n\big(\widehat{\mathrm{SNR}}_{k,n}-1\big)
&=
\sqrt n\big(
\widehat{\mathrm{SNR}}_{k,n}
-\mathrm{SNR}_{k,n}
\big)
+
\sqrt n(\mathrm{SNR}_{k,n}-1)\leq O_p(1)-\sqrt n\,\eta
\xrightarrow{p}-\infty.
\end{aligned}
\]
It remains to show that the Bootstrap critical value is
stochastically bounded. By Theorem~6.3,
\(V_{n,\mathrm{sig}}^*=O_{p_*}(1),
\;
Z_{n,\mathrm{noise}}^*=O_{p_*}(1)
\) almost surely along $\Omega_0$, and
\(d_n^*\xrightarrow{p_*}\sigma.
\) Furthermore, along $\Omega_0$,
\(\frac{s_{k,n}^{(\mathrm{thr})}}{\widehat\sigma_n}
\longrightarrow
\frac{\sigma_k(C^{1/2}A)}{\sigma}<\infty.
\) Thus, the decomposition~\eqref{eq:snr-bootstrap-decomposition}
implies that
\[
\mathcal Z_{n,k}^*=O_{p_*}(1)
\qquad\text{almost surely along }\Omega_0.
\]
In particular, its conditional $(1-\alpha)$-quantile satisfies
\(q_{n,1-\alpha}^{*(k)}=O_p(1).
\) Combining this with
$\sqrt n(\widehat{\mathrm{SNR}}_{k,n}-1)
\xrightarrow{p}-\infty$, we obtain
\[
\mathbf P_{H_{0,k,n}^{\mathrm{interior}}}
(\phi_{n,k}=1)
=
\mathbf P_{H_{0,k,n}^{\mathrm{interior}}}
\left(
\sqrt n(\widehat{\mathrm{SNR}}_{k,n}-1)
>
q_{n,1-\alpha}^{*(k)}
\right)
\longrightarrow0.
\]
This proves part~(ii).

\medskip
\noindent
\textbf{Part (iii): Consistency Above the Benchmark.} Suppose that
\(\liminf_{n\to\infty}\mathrm{SNR}_{k,n}>1.
\) Then there exists $\delta>0$ such that, for all sufficiently
large $n$,
\(\mathrm{SNR}_{k,n}\geq1+\delta.
\) As established in part~(ii), Theorem~6.2 and Slutsky's theorem
give
\(\sqrt n\big(
\widehat{\mathrm{SNR}}_{k,n}
-\mathrm{SNR}_{k,n}
\big)=O_p(1).
\) Consequently,
\[
\begin{aligned}
\sqrt n\big(\widehat{\mathrm{SNR}}_{k,n}-1\big)
&=
\sqrt n\big(
\widehat{\mathrm{SNR}}_{k,n}
-\mathrm{SNR}_{k,n}
\big)
+
\sqrt n(\mathrm{SNR}_{k,n}-1)\geq O_p(1)+\sqrt n\,\delta
\xrightarrow{p}+\infty.
\end{aligned}
\]
On the other hand, the conditional tightness argument in
part~(ii) remains valid, since
$s_{k,n}^{(\mathrm{thr})}/\widehat\sigma_n$ converges to the
finite constant $\sigma_k(C^{1/2}A)/\sigma$. Hence
\(q_{n,1-\alpha}^{*(k)}=O_p(1).
\) It follows that
\[
\begin{aligned}
\mathbf P_{H_{1,k,n}}(\phi_{n,k}=1)
&=
\mathbf P_{H_{1,k,n}}\left(
\sqrt n(\widehat{\mathrm{SNR}}_{k,n}-1)
>
q_{n,1-\alpha}^{*(k)}
\right)\longrightarrow1.
\end{aligned}
\]
This proves part~(iii) and completes the proof.
\hfill$\blacksquare$

\subsection{Proof of Proposition \ref{prop:subspace-test-validity}}
\label{sec:subspace-test-validity}

\noindent\textbf{Part (i).}
Under $H_{0,\ell}^U$, we have
$P_\ell^U=P_\dagger^U$. By Theorem~3.4
and the continuous mapping theorem,
\[
T_{n,\ell}^U
=
\big\|\sqrt n(\widetilde P_{\ell,n}^U-P_\ell^U)\big\|_{\mathrm F}^2
\xrightarrow{d}
\mathcal W_\ell^U
:=
\big\|DP_\ell^U(A)[U^*]\big\|_{\mathrm F}^2.
\]
We first establish that $\mathcal W_\ell^U$ has an absolutely
continuous distribution on $[0,\infty)$, with no atom at zero
and a strictly increasing distribution function on
$(0,\infty)$. Recall that
\(K_U(H):=HA^\top+AH^\top,
\;
A=\sum_{m=1}^s\mu_mU_mV_m^\top,
\) and let
\(P_0^U:=I_p-\sum_{m=1}^sP_m^U=U_0U_0^\top\) denote the orthogonal projector onto $\ker(A^\top)$.
Here, $U_0\in\mathbf R^{p\times(p-r)}$ has orthonormal
columns. Similarly, let $V_0\in\mathbf R^{T\times(T-r)}$
have orthonormal columns spanning $\ker(A)$.
Recall that $r<\min(p,T)$, so both null spaces are
non-trivial. Set
\(M:=K_U(U^*)=U^*A^\top+A(U^*)^\top.
\) Since $M$ is symmetric, the Hadamard derivative of the
left singular-subspace projector admits the representation
\[
DP_\ell^U(A)[U^*]
=
\sum_{\substack{k=1\\k\ne\ell}}^s
\frac{P_k^UMP_\ell^U+P_\ell^UMP_k^U}
     {\mu_\ell^2-\mu_k^2}
+
\frac{P_0^UMP_\ell^U+P_\ell^UMP_0^U}
     {\mu_\ell^2}.
\]
For notational convenience, define
\[
B_k:=P_k^UMP_\ell^U,
\qquad
C_k:=P_\ell^UMP_k^U,
\qquad k\in\{0,1,\ldots,s\}\setminus\{\ell\}.
\]
Since the projectors corresponding to distinct singular-value
blocks are mutually orthogonal, the matrices appearing in
distinct summands are mutually orthogonal under the
Frobenius inner product. Moreover, since $M$ is symmetric,
$C_k=B_k^\top$, and consequently
$\|C_k\|_{\mathrm F}=\|B_k\|_{\mathrm F}$.
It follows that
\[
\begin{aligned}
\mathcal W_\ell^U
&=
\big\|DP_\ell^U(A)[U^*]\big\|_{\mathrm F}^2=
2\sum_{\substack{k=1\\k\ne\ell}}^s
\frac{\|P_k^UK_U(U^*)P_\ell^U\|_{\mathrm F}^2}
     {(\mu_\ell^2-\mu_k^2)^2}
+
\frac{2}{\mu_\ell^4}
\|P_0^UK_U(U^*)P_\ell^U\|_{\mathrm F}^2.
\end{aligned}
\tag{6.1}
\label{eq:subspace-limit-decomposition}
\]
We next express the blocks in
\eqref{eq:subspace-limit-decomposition} as affine functions
of the Gaussian matrix $W$. By the definition of $U^*$,
it minimizes the convex objective
\[
H(U)
=
-2\operatorname{tr}(U^\top W)
+\operatorname{tr}(U^\top C U)
+\lambda_0\sum_{m=1}^s
\operatorname{tr}(U_m^\top U V_m)
+\lambda_0\|U_0^\top U V_0\|_*.
\]
Thus, there exists
$\Gamma^*\in\partial\|U_0^\top U^*V_0\|_*$ such that
\[
2CU^*-2W+
\lambda_0\left(
\sum_{m=1}^sU_mV_m^\top+
U_0\Gamma^*V_0^\top
\right)=0.
\tag{6.2}
\label{eq:subspace-kkt}
\]
For each $k\in\{0,1,\ldots,s\}\setminus\{\ell\}$,
multiplying \eqref{eq:subspace-kkt} on the left by
$U_k^\top C^{-1}$ and on the right by $V_\ell$, and using
$V_0^\top V_\ell=0$ and
$V_m^\top V_\ell=0$ for $m\ne\ell$, gives
\[
U_k^\top U^*V_\ell
=
U_k^\top C^{-1}WV_\ell
-\frac{\lambda_0}{2}U_k^\top C^{-1}U_\ell.
\tag{6.3}
\label{eq:subspace-kkt-first}
\]
For the positive singular-value blocks
$k\in\{1,\ldots,s\}\setminus\{\ell\}$, multiplying
\eqref{eq:subspace-kkt} on the left by
$U_\ell^\top C^{-1}$ and on the right by $V_k$ similarly
yields
\[
U_\ell^\top U^*V_k
=
U_\ell^\top C^{-1}WV_k
-\frac{\lambda_0}{2}U_\ell^\top C^{-1}U_k.
\tag{6.4}
\label{eq:subspace-kkt-second}
\]
In particular, \eqref{eq:subspace-kkt-second} is used only
for positive singular-value blocks; no such identity is
needed for $k=0$. For the null-space block, since $P_0^UA=0$ and
$A^\top P_\ell^U=\mu_\ell V_\ell U_\ell^\top$, we have
\[
\begin{aligned}
P_0^UK_U(U^*)P_\ell^U
&=
P_0^U\{U^*A^\top+A(U^*)^\top\}P_\ell^U=
P_0^UU^*(A^\top P_\ell^U)=
\mu_\ell U_0
\big(U_0^\top U^*V_\ell\big)U_\ell^\top.
\end{aligned}
\]
Consequently,
\(\|P_0^UK_U(U^*)P_\ell^U\|_{\mathrm F}^2
=
\mu_\ell^2
\|U_0^\top U^*V_\ell\|_{\mathrm F}^2.
\) Taking $k=0$ in \eqref{eq:subspace-kkt-first} gives
\[
U_0^\top U^*V_\ell
=
U_0^\top C^{-1}WV_\ell
-\frac{\lambda_0}{2}U_0^\top C^{-1}U_\ell.
\tag{6.5}
\label{eq:subspace-null-block}
\]
In particular, if
\(Z_\ell:=\operatorname{vec}(U_0^\top U^*V_\ell),
\) then
\[
Z_\ell
=
(V_\ell^\top\otimes U_0^\top C^{-1})
\operatorname{vec}(W)
-\frac{\lambda_0}{2}
\operatorname{vec}(U_0^\top C^{-1}U_\ell).
\]
Since
\(\operatorname{vec}(W)
\sim
\mathcal N_{pT}(0,I_T\otimes\sigma^2 C),
\) we obtain $\operatorname{Var}(Z_\ell)=
\sigma^2
(I_{q_\ell}\otimes U_0^\top C^{-1}U_0).$ 
Because $C\succ0$, $\sigma^2>0$, and $U_0$ has full
column rank, we have
\(U_0^\top C^{-1}U_0\succ0.
\) Therefore,
\(\operatorname{Var}(Z_\ell)\succ0.\) For the remaining positive singular-value blocks, substituting
$P_k^U=U_kU_k^\top$ and $P_\ell^U=U_\ell U_\ell^\top$
gives
\[
P_k^UK_U(U^*)P_\ell^U
=
U_k\left(
\mu_\ell U_k^\top U^*V_\ell
+
\mu_k V_k^\top(U^*)^\top U_\ell
\right)U_\ell^\top.
\]
The two block coordinates in this expression are determined
by \eqref{eq:subspace-kkt-first} and
\eqref{eq:subspace-kkt-second}, respectively. Thus every
matrix block entering
\eqref{eq:subspace-limit-decomposition} is an affine
function of $W$. To make the resulting quadratic-form structure explicit, define
\[
W_0:=\sum_{m=1}^s U_mV_m^\top,
\qquad
\widetilde W:=W-\frac{\lambda_0}{2}W_0.
\]
We first observe that, by orthogonality of the right singular
vectors,
\[
W_0V_\ell
=
\sum_{m=1}^s U_mV_m^\top V_\ell
=U_\ell.
\]
Consequently, the projected KKT identity
\eqref{eq:subspace-kkt-first} can be rewritten, for every
$k\in\{0,1,\ldots,s\}\setminus\{\ell\}$, as
\[
\begin{aligned}
U_k^\top U^*V_\ell
&=
U_k^\top C^{-1}WV_\ell
-\frac{\lambda_0}{2}U_k^\top C^{-1}U_\ell=
U_k^\top C^{-1}
\left(W-\frac{\lambda_0}{2}W_0\right)V_\ell=U_k^\top C^{-1}\widetilde W V_\ell.
\end{aligned}
\tag{6.6}
\label{eq:subspace-kkt-first-shifted}
\]
Similarly, since $W_0V_k=U_k$, the second projected KKT
identity \eqref{eq:subspace-kkt-second}, for
$k\in\{1,\ldots,s\}\setminus\{\ell\}$, becomes
\[
\begin{aligned}
U_\ell^\top U^*V_k
&=
U_\ell^\top C^{-1}WV_k
-\frac{\lambda_0}{2}U_\ell^\top C^{-1}U_k=
U_\ell^\top C^{-1}
\left(W-\frac{\lambda_0}{2}W_0\right)V_k=U_\ell^\top C^{-1}\widetilde W V_k.
\end{aligned}
\tag{6.7}
\label{eq:subspace-kkt-second-shifted}
\]
Thus, all the projected blocks needed below are linear
transformations of the same matrix $\widetilde W$. We now make this assertion explicit in the decomposition
\eqref{eq:subspace-limit-decomposition}. For
$k\in\{1,\ldots,s\}\setminus\{\ell\}$, using
$A=\sum_{m=1}^s\mu_mU_mV_m^\top$, we have
\[
\begin{aligned}
P_k^UK_U(U^*)P_\ell^U
&=
U_kU_k^\top
\{U^*A^\top+A(U^*)^\top\}
U_\ell U_\ell^\top\\
&=
U_k\left\{
\mu_\ell U_k^\top U^*V_\ell
+\mu_k V_k^\top(U^*)^\top U_\ell
\right\}U_\ell^\top\\
&=
U_k\left\{
\mu_\ell U_k^\top C^{-1}\widetilde W V_\ell
+\mu_k
\big(U_\ell^\top C^{-1}\widetilde W V_k\big)^\top
\right\}U_\ell^\top,
\end{aligned}
\tag{6.8}
\label{eq:subspace-positive-block-shifted}
\]
where the last equality follows from
\eqref{eq:subspace-kkt-first-shifted} and
\eqref{eq:subspace-kkt-second-shifted}. For the null-space block, recall that $P_0^UA=0$ and
$A^\top P_\ell^U=\mu_\ell V_\ell U_\ell^\top$. Hence,
\[
\begin{aligned}
P_0^UK_U(U^*)P_\ell^U
&=
\mu_\ell U_0
\big(U_0^\top U^*V_\ell\big)U_\ell^\top=
\mu_\ell U_0
\big(U_0^\top C^{-1}\widetilde W V_\ell\big)
U_\ell^\top,
\end{aligned}
\tag{6.9}
\label{eq:subspace-null-block-shifted}
\]
where we used \eqref{eq:subspace-kkt-first-shifted} with
$k=0$. Substituting \eqref{eq:subspace-positive-block-shifted}
and \eqref{eq:subspace-null-block-shifted} into
\eqref{eq:subspace-limit-decomposition}, and using the
orthonormality of the columns of $U_k$, $U_\ell$, and
$U_0$, gives
\[
\begin{aligned}
\mathcal W_\ell^U
={}&
2\sum_{\substack{k=1\\k\ne\ell}}^s
\frac{
\left\|
\mu_\ell U_k^\top C^{-1}\widetilde W V_\ell
+
\mu_k
\big(U_\ell^\top C^{-1}\widetilde W V_k\big)^\top
\right\|_{\mathrm F}^2
}{
(\mu_\ell^2-\mu_k^2)^2
}+
\frac{2}{\mu_\ell^2}
\left\|
U_0^\top C^{-1}\widetilde W V_\ell
\right\|_{\mathrm F}^2.
\end{aligned}
\tag{6.10}
\label{eq:subspace-limit-shifted}
\]
To express this sum of squared Frobenius norms as a single
Euclidean squared norm, define the linear map
$\mathcal L$ on $\mathbf R^{p\times T}$ by
\[
\begin{aligned}
\mathcal L(X)
:=
\Bigg(
&
\left\{
\mu_\ell U_k^\top C^{-1}XV_\ell
+
\mu_k\big(U_\ell^\top C^{-1}XV_k\big)^\top
\right\}_{\substack{k=1\\k\ne\ell}}^s,
U_0^\top C^{-1}XV_\ell
\Bigg).
\end{aligned}
\tag{6.11}
\label{eq:subspace-linear-map}
\]
Here the range of $\mathcal L$ is understood as the product
space consisting of the corresponding matrix blocks, equipped
with the Euclidean inner product induced by the Frobenius
inner product on each block. Define the weighting operator $\mathcal D$ on this product
space to act blockwise as
\[
\mathcal D
\Big(
\{H_k\}_{\substack{k=1\\k\ne\ell}}^s,H_0
\Big)
=
\Bigg(
\left\{
\frac{2}{(\mu_\ell^2-\mu_k^2)^2}H_k
\right\}_{\substack{k=1\\k\ne\ell}}^s,
\frac{2}{\mu_\ell^2}H_0
\Bigg).
\tag{6.12}
\label{eq:subspace-weighting-operator}
\]
Since the positive singular-value blocks are separated from
$\mu_\ell$ and $\mu_\ell>0$, all the weights in
$\mathcal D$ are strictly positive. Thus, $\mathcal D$ is
positive definite on the indicated product space. It now follows directly from \eqref{eq:subspace-limit-shifted} that
\[
\mathcal W_\ell^U
=
\left\|
\mathcal D^{1/2}
\mathcal L\operatorname{vec}
\left(W-\frac{\lambda_0}{2}W_0\right)
\right\|_2^2,
\tag{6.13}
\label{eq:subspace-gaussian-quadratic}
\]
where, with a slight abuse of notation, $\mathcal L$ denotes
the matrix representation of the linear map defined in
\eqref{eq:subspace-linear-map} under vectorization. The operator $\mathcal D$ incorporates the positive weights appearing
in the expression for $\mathcal W_\ell^U$. More precisely, it acts
componentwise by multiplying the $k$th positive singular-value block
by $2/(\mu_\ell^2-\mu_k^2)^2$, for $k\ne\ell$, and the null-space
block by $2/\mu_\ell^2$. We next show that $\mathcal L$ is non-zero. To this end, observe that
its null-space component is the linear map
\[
\mathcal L_0(X)=U_0^\top C^{-1}XV_\ell.
\]
As earlier,
\(\operatorname{Var}\!\left\{
\operatorname{vec}\big(\mathcal L_0(W)\big)
\right\}
=
\sigma^2\left(I_{q_\ell}\otimes
U_0^\top C^{-1}U_0\right)\succ0.\) Indeed, since $C$ is positive definite and $U_0$ has full column
rank, $U_0^\top C^{-1}U_0$ is positive definite. Consequently,
the covariance matrix above is positive definite and has dimension
$(p-r)q_\ell$. Equivalently, the linear map $\mathcal L_0$ has
rank $(p-r)q_\ell\ge1$, where the last inequality follows from
$r<p$ and $q_\ell\ge1$. In particular, $\mathcal L_0$ is non-zero,
which implies that the full map $\mathcal L$ is non-zero. This observation is important because $\widetilde W$ is a Gaussian
matrix with non-degenerate covariance, and hence
$\mathcal L(\widetilde W)$ is a non-degenerate Gaussian vector on
the range of $\mathcal L$. Since $\mathcal D$ is positive definite,
we obtain
\[
\mathbf P\big(\mathcal W_\ell^U=0\big)
=
\mathbf P\big(
\mathcal D^{1/2}\mathcal L(\widetilde W)=0
\big)
=0.
\]
Thus, $\mathcal W_\ell^U$ is a non-trivial Gaussian quadratic form
and has no point mass at zero. Also, it has an absolutely
continuous distribution on $[0,\infty)$ and has a strictly positive
density on $(0,\infty)$. Consequently, the distribution function
$F_{\mathcal W_\ell^U}$ is continuous and strictly
increasing on $(0,\infty)$.\\

By Theorem~4.2 and the
continuous mapping theorem,
\[
T_{n,\ell}^{U,*}
\xrightarrow{d^*}
\mathcal W_\ell^U
\qquad\text{a.s. }[\mathbf P].
\]
Since $F_{\mathcal W_\ell^U}$ is continuous, Pólya's
theorem yields
\[
\sup_{t\in\mathbb R}
\left|
\mathbf P_*(T_{n,\ell}^{U,*}\le t)
-
F_{\mathcal W_\ell^U}(t)
\right|
\longrightarrow0
\qquad\text{a.s. }[\mathbf P].
\]
Moreover, strict increase of
$F_{\mathcal W_\ell^U}$ on $(0,\infty)$ implies that
the $(1-\alpha)$-quantile
\(c_{\ell,1-\alpha}^U
:=
F_{\mathcal W_\ell^U}^{-1}(1-\alpha)
\) is positive and unique. Thus,
\(c_{n,\ell,1-\alpha}^{*(U)}
\xrightarrow{\mathrm{a.s.}}
c_{\ell,1-\alpha}^U.
\) Combining this convergence with
$T_{n,\ell}^U\xrightarrow{d}\mathcal W_\ell^U$
and the continuity of $F_{\mathcal W_\ell^U}$, we obtain
\[
\begin{aligned}
\lim_{n\to\infty}
\mathbf P_{H_{0,\ell}^U}
(\psi_{n,\ell}^U=1)
&=
\mathbf P\left(
\mathcal W_\ell^U>c_{\ell,1-\alpha}^U
\right)=\alpha.
\end{aligned}
\]

\medskip
\noindent\textbf{Part (ii).}
Under any fixed alternative
$\operatorname{span}(U_\ell)\ne\mathcal U_\dagger$,
the two subspaces have the same dimension but different
orthogonal projectors. Hence
\(\delta_\dagger
:=
\|P_\ell^U-P_\dagger^U\|_{\mathrm F}^2>0.
\) By consistency of the estimated singular-subspace projector,
\[
\frac{1}{n}T_{n,\ell}^U
=
\|\widetilde P_{\ell,n}^U-P_\dagger^U\|_{\mathrm F}^2
\xrightarrow{p}
\delta_\dagger>0.
\]
It follows that
\(T_{n,\ell}^U\xrightarrow{p}+\infty.
\) On the other hand, Theorem~4.2
gives
\(T_{n,\ell}^{U,*}=O_{\mathbf P_*}(1)
\;\text{a.s. }[\mathbf P],
\) and consequently
\(c_{n,\ell,1-\alpha}^{*(U)}=O_{\mathbf P}(1).
\) Therefore,
\[
\lim_{n\to\infty}
\mathbf P_{H_{1,\ell}^U}
\left(
T_{n,\ell}^U>
c_{n,\ell,1-\alpha}^{*(U)}
\right)=1.
\]
This establishes the consistency of the test under every
fixed alternative. \hfill$\blacksquare$

\end{appendix}

\bibliographystyle{amsplain}

\end{document}